\documentclass[11pt, a4paper]{article}

\usepackage{graphicx} %
\usepackage{url}
\usepackage[a4paper, margin=2.5cm]{geometry}
\usepackage{setspace}
\usepackage{amsmath, amsthm, amssymb, amsfonts}
\usepackage{bm, bbm}

\usepackage{natbib}
\usepackage{enumitem}
\usepackage{hyperref}
\usepackage{multirow, booktabs}
\usepackage[ruled, vlined]{algorithm2e}
\usepackage[dvipsnames]{xcolor}
\usepackage{csquotes}
\usepackage{todonotes}
\usepackage[caption=false]{subfig}
\usepackage{cleveref}
\crefname{appendix}{Appendix}{Appendices}
\Crefname{appendix}{Appendix}{Appendices}
\crefname{subappendix}{Appendix}{Appendices}
\Crefname{subappendix}{Appendix}{Appendices}
\usepackage{makecell}
\usepackage{xr}
\usepackage{tikz}
\usetikzlibrary{calc}

\allowdisplaybreaks
\DeclareMathAlphabet\mathbfcal{OMS}{cmsy}{b}{n}

\newcommand{\mbf}{\mathbf}
\newcommand{\mc}{\mathcal}
\newcommand{\bmx}{\begin{bmatrix}}
\newcommand{\emx}{\end{bmatrix}}

\newcommand{\eps}{\epsilon}
\newcommand{\vep}{\varepsilon}

\newcommand{\etrunc}{\mc E} %
\newcommand{\strunc}{\mc S} %

\renewcommand{\l}{\left}
\renewcommand{\r}{\right}

\def\wh{\widehat}
\def\wt{\widetilde}

\newcommand{\cp}{\theta}

\newcommand{\E}[0]{\mathsf{E}}
\newcommand{\Var}[0]{\mathsf{Var}}
\newcommand{\Cov}[0]{\mathsf{Cov}}
\newcommand{\tr}[0]{\mathsf{tr}} %
\newcommand{\er}[0]{\mathsf{r}} %
\newcommand{\es}[0]{\mathfrak{s}_{\text{eff}}} %
\newcommand{\p}{\mathsf{P}}
\newcommand{\R}{\mathbb{R}}

\newcommand{\N}{\mathbb{N}}

\newcommand{\nn}{\nonumber}

\newcommand{\Mc}{\text{\tiny \upshape M}} %
\newcommand{\Qc}{\text{\tiny \upshape Q}} %

\newcommand{\CS}{\mathrm{CS}} %

\theoremstyle{definition}
\newtheorem{thm}{Theorem}
\theoremstyle{definition}
\newtheorem{cor}[thm]{Corollary}
\theoremstyle{definition}
\newtheorem{lem}[thm]{Lemma}
\theoremstyle{definition}
\newtheorem{prop}[thm]{Proposition}
\theoremstyle{definition}
\newtheorem{assum}{Assumption}
\theoremstyle{remark}
\newtheorem{rem}{Remark}[section]
\theoremstyle{definition}

\theoremstyle{definition}

\theoremstyle{definition}
\newtheorem{cond}{Condition}

\title{Tail-robust change point detection and estimation in high-dimensional regression 
}
\author{Haeran Cho \and Housen Li}
\date{\today}

\begin{document}

\maketitle

\begin{abstract}
We study change point detection and estimation in high-dimensional linear models under weak assumptions that the design has $2 + 2\eps$ moments and noise $1 + \eps$ moments for some $\eps \in (0, 1]$. This weak moment assumption is particularly relevant to modern data analysis where the increase in dimension amplifies the probability of extreme observations. Moreover, designs formed through complex transformations of the original variables are unlikely to satisfy sub-exponential tail conditions commonly made in the existing literature. We propose a unified framework of \emph{tail-robust covariance scanning} that combines searches for changes in design--response covariances with suitably chosen truncation operators, location-dependent truncation levels and data-driven projections. We establish detection consistency and rates of estimation adaptively across sparse and dense regimes. Our analysis elucidates how the tail index~$\eps$ affects these guarantees, and shows that they match the Gaussian benchmarks at $\eps=1$ up to iterated-logarithmic factors. The proposed procedures are computationally efficient, requiring nearly linear runtime and linear memory. We further explore a Lepskii-type method for selecting truncation levels and permutation calibration of detection thresholds, establishing detection consistency for the former and finite sample Type I error control for the latter. Simulations and real data applications demonstrate the favourable performance of the proposed suite of methods.
\end{abstract}


\section{Introduction}

Change point detection in linear models has been an actively researched area with various methods ranging from penalised cost minimisation \citep{bai1998estimating} to localised testing \citep{csorgo1997limit}. 
Allowing the dimension to increase with the sample size, several methods have been shown to achieve consistency in change point detection \citep{lee2016lasso, kaul2019detection, rinaldo2020localizing, cho2022high}. 
Additionally, the problems of change point testing \citep{wang2022optimal} and constructing confidence intervals about the change point locations \citep{xu2024change} or the change vectors \citep{cho2024detection}, have also been investigated. 
Much of the aforementioned work assumes that the segment-wise regression parameters are exactly sparse, with a few notable exceptions \citep{gao2022sparse, cho2024detection}. 
In particular, \cite{cho2025covariance} offer a first insight into a phase transition with respect to the sparsity of the change vector, and proposes an adaptively (near-)optimal and computationally efficient procedure based on scanning the covariance between design and response. 

Despite these advances, the change point problem has largely been explored assuming that the data are light-tailed and, while some works explore achieving robustness against heavy-tailed noise, they require the design to be sub-exponential (cf.~Section~\ref{sec:lit:rev}).
This limits the applicability of the existing approaches particularly as heavy-tailedness is one of the stylised features of high-dimensional data \citep{fan2021shrinkage} as the chance of extreme events being observable increases with dimensions. 
It is particularly pertinent when complex relationship is modelled within the linear modelling framework by means of non-linear feature maps of the original predictors, such as higher-order interactions, which makes the typical tail assumptions highly stringent.

In this paper, we study the problem of detecting and estimating a change point under a linear model permitting heavy-tailedness on both design and noise.
Specifically, we consider the following at most one change (AMOC) model: The observations $(Y_t, \mbf x_t) \in \R^{1+p}, \, t \in [n]:= \{1, \ldots, n\}$, are distributed as 
\begin{align}
\label{eq:amoc}
Y_t = \begin{cases}
\mbf x_t^\top \bm\beta_0 + \vep_t & \text{for \ } 1 \le t \le \cp, \\
\mbf x_t^\top \bm\beta_1 + \vep_t & \text{for \ } \cp + 1 \le t \le n, 
\end{cases}
\end{align}
where $\mbf x_t$ are i.i.d.\ with $\E(\mbf x_t) = \mbf 0$ and $\Cov(\mbf x_t) = \bm\Sigma \neq \mbf O$ for some non-negative definite $\bm\Sigma \in \R^{p \times p}$ and, independently, $\vep_t$ are i.i.d.\ with $\E(\vep_t) = 0$. We denote by $\bm\delta = \bm\beta_1 - \bm\beta_0$, the differential parameter which satisfies $\bm\delta \ne 0$ if and only if $\cp < n$.
For characterising the tail behaviour of $\{(\mbf x_t, \vep_t)\}_{t \in [n]}$, let us write $\Vert Z \Vert_\nu = \{\E(\vert Z \vert^\nu)\}^{1/\nu}$ for a random variable $Z$ and any $\nu \in (0, \infty)$. 
Then, we make the following condition:
{\renewcommand{\thecond}{T}
\begin{cond}
\label{poly}
For some $\eps \in (0, 1]$, $ \Vert \mbf a^\top \mbf x_{t} \Vert_{2 + 2\eps}/\lvert\mbf a\rvert_2$ and $\Vert \vep_t \Vert_{1 + \eps}$ are bounded for all~$t$ and $\mbf a \in \R^p$.
\end{cond}}

Condition~\ref{poly} permits the data to have a polynomially-decaying tail with its tail index controlled by~$\eps$ such that the design may have fewer than four moments and the noise fewer than two.
The central aim of this paper is to develop a change point detection method for~\eqref{eq:amoc} which achieves consistency in detection and estimation regardless of whether $\bm\beta_0$, $\bm\beta_1$ or $\bm\delta$ are sparse, all under the general Condition~\ref{poly}.

\subsection{Literature review}
\label{sec:lit:rev}

Classical work on robust estimation focused on stability under contamination \citep{huber1964robust, hampel1971general}, while the seminal work of \citet{catoni2012challenging} helped spur a line of research on finite sample deviation bounds under weak moment assumptions. In high-dimensional settings, methods based on median-of-means, trimming, shrinkage or truncation achieve (near-)sub-Gaussian performance under finite moment assumptions for estimating means \citep{lugosi2019sub, cherapanamjeri2022optimal, catao2025improved}, covariances \citep{minsker2018sub} and regression parameters \citep{wang2023rate, zhou2026minimax}; see \cite{lugosi2019mean} and \cite{ke2019user} for surveys.
Such guarantees have also been extended to infinite-dimensional Hilbert and Banach spaces \citep{WCMR26}. 

For high-dimensional mean change point problems, $U$-statistics have been employed to achieve tail-robustness with calibration based on bootstrap \citep{yu2022robust} or self-normalisation \citep{jiang2023robust}.
Building upon the aforementioned advances in high-dimensional estimation with sub-Gaussian rates, 
\cite{li2023robust} and \cite{sankararaman2023online} address the offline and online testing problems, respectively.
In particular, the former proposes CUSUM-type test statistics that achieve minimax testing rates up to logarithmic factors, in addition to identifying a phase transition (or lack thereof) with respect to the sparsity, in different regimes determined by the number of existing moments.
Much of such work is devoted to change point testing and the investigation into change point estimation is largely absent.

On the regression front, several change point detection methods utilise contrasting the local parameter estimators obtained via $\ell_1$-norm penalisation, in combination with loss functions tailored for heavy-tailed noise such as Wilcoxon rank loss \citep{cui2024robust}, quantile loss \citep{lee2018oracle, wang2025quantile} and composite quantile loss \citep{liu2022change, yang2025robust}. 
In all above, the segment-wise regression parameters are assumed to be sparse and consequently, so are their differences. 
Moreover, their theoretical investigations assume sub-exponential or even bounded design. 

To summarise, there exists an outstanding gap in the literature for tail-robust change point detection in linear models under the general Condition~\ref{poly}, which permits heavy-tailedness on design as well as allowing for noise that may not even possess the variance. 
Besides, little is known about how heavy tails affect the testing rates against either sparse or dense alternatives, or how to achieve consistent estimation. %
We also remark that many high-dimensional change point detection methods rely on repeated computation of high-dimensional objects of interest over a grid via polynomial-time algorithms, which severely hinders their scalability.

%
%

\subsection{Gaussian benchmark}
\label{sec:gauss:benchmark}

We briefly review the performance of a suite of covariance scanning-based methods proposed by the authors in \citet{cho2025covariance}.
Under Gaussianity, these methods achieve consistency in change point detection as summarised in Table~\ref{tab:gauss}.
It shows that there exist two regimes with respect to the \textit{inherent sparsity} $\mathfrak{s} = \vert \bm\Sigma^{1/2} \bm\delta \vert_0$, i.e.\ the number of non-zero coordinates of $\bm\Sigma^{1/2} \bm\delta$.
Also, if the largest and the smallest non-zero eigenvalues of $\bm\Sigma$ are of the same order, %
the upper bound matches the minimax lower bound in the dense regime ($\mathfrak{s} \ge \sqrt{p\log\log(n)}$) exactly, and up to a logarithmic factor in the sparse regime.
The methods proposed therein are based on scanning the $\ell_\infty$- and $\ell_2$-norms of the CUSUM vector formed by contrasting the local empirical covariances of $\mbf x_t$ and $Y_t$ and, as such, highly computationally efficient, with runtime and memory complexity of $O(np)$. 

\begin{table}[!ht]
\caption{\textbf{Gaussian benchmark.} Minimax lower bound on $\Psi^{-2} \vert \bm\Sigma^{1/2} \bm\delta \vert_2^2 \min\{\cp, n - \cp\}$ for the detection of a single change point under the model~\eqref{eq:amoc}, and the corresponding upper bounds and the rates of estimation under Gassuainity, see \cite{cho2025covariance}.
Here, $\mathfrak{s} = \vert \bm\Sigma^{1/2} \bm\delta \vert_0$ is referred to as the inherent sparsity, $\sigma_X^2$ denotes the largest diagonal entry of $\bm\Sigma$, $\Vert \bm\Sigma \Vert$ and $\sigma_*$ its largest and smallest \textit{non-zero} eigenvalues, respectively, and $\Psi = \max_{j \in \{0, 1\}} \vert \bm\Sigma^{1/2} \bm\beta_j \vert_2 + \sigma$.}
\label{tab:gauss}
\centering
{
\begin{tabular}{c cc c}
\toprule
Regime & Lower bound & Upper bound & Rate of estimation \\ 
\cmidrule(lr){1-1} \cmidrule(lr){2-2} \cmidrule(lr){3-3} \cmidrule(lr){4-4} 
$\mathfrak{s} < \sqrt{p\log\log(n)}$ & 
$\mathfrak{s}\log\big(\tfrac{e p\log\log(n)}{\mathfrak{s}^2}\big)$ 
& 
$\tfrac{\bar{\sigma}_X^2}{\sigma_*} \mathfrak{s}\log(p\log(n))$ 
& 
$\tfrac{\bar{\sigma}_X^2 \Psi^2}{\vert \bm\Sigma\bm\delta \vert_\infty^2} \log(p\log(n))$
\\
\cmidrule(lr){1-1} \cmidrule(lr){2-2} \cmidrule(lr){3-3} \cmidrule(lr){4-4}
$\mathfrak{s} \ge \sqrt{p\log\log n}$
& 
$\sqrt{p\log\log(n)}$
& 
$\tfrac{ \Vert \bm\Sigma \Vert }{\sigma_*} \sqrt{p \log\log(n)}$
& $\tfrac{\Vert \bm\Sigma \Vert \Psi^2}{\vert \bm\Sigma \bm\delta \vert_2^2} \sqrt{p \log\log(n)}$
\\
\bottomrule
\end{tabular}}
\end{table}

\subsection{Our contributions and the organisation of the paper}\label{ss:cntr}

Against this backdrop, we summarise the main contributions of this paper to the tail-robust change point detection under the high-dimensional linear model in~\eqref{eq:amoc}.

\begin{figure}[!t]
\centering
\includegraphics[width=\linewidth]{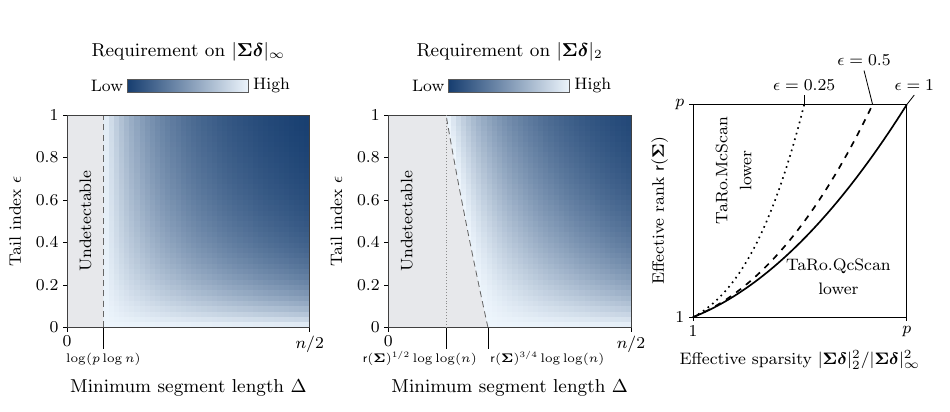}
\caption{Schematic illustration of detection boundaries. The left and middle panels show the detection requirements for TaRo.McScan (tailored to sparse changes; Theorem~\ref{thm:mcscan}) and TaRo.QcScan (tailored to dense changes; Theorem~\ref{th:rQcScan}), respectively, as functions of the tail index $\eps$ and minimum segment length $\Delta =  \min\{\cp, n - \cp\}$. Darker shades indicate weaker signal strength requirements, measured by $\lvert\bm\Sigma\bm\delta\rvert_\infty$ (left) and $\lvert\bm\Sigma\bm\delta\rvert_2$ (middle). The right panel shows illustrative transition curves in terms of the effective sparsity of $\bm\Sigma\bm\delta$, $\es = \lvert\bm\Sigma\bm\delta\rvert_2^2/\lvert\bm\Sigma\bm\delta\rvert_\infty^2$, and effective rank of $\bm\Sigma$, $\er(\bm\Sigma) = \tr(\bm\Sigma)/\Vert \bm\Sigma \Vert$, for $\eps=0.25$ (dotted), $0.5$ (dashed) and $1$ (solid). The effective sparsity $\es$ can be viewed as a surrogate for the inherent sparsity $\mathfrak s = |\bm\Sigma^{1/2}\bm\delta|_0$ and satisfies $1 \le \es \le \min\{p, \lVert\bm\Sigma\rVert\mathfrak s/\sigma_*\}$ whenever $\bm\Sigma\bm\delta \neq \bm 0$, where $\sigma_*$ is the smallest non-zero eigenvalue of $\bm\Sigma$. For each tail index, TaRo.McScan has weaker detection requirements to the left of the corresponding transition curve, and TaRo.QcScan to the right. See Section~\ref{sec:theor} for details.}
\label{fig:heatmap}
\end{figure}

\begin{enumerate}[wide, label = (\alph*)]
\item \label{contr:one} 
We propose a unified framework which, while sharing the covariance scanning principle as in \cite{cho2025covariance}, addresses the heavy-tailed scenarios under Condition~\ref{poly} where sample covariance estimators are highly prone to extreme observations (Section~\ref{sec:generic}).
A key ingredient is location-dependent data truncation, which extends the widely used truncation technique for tail-robust estimation \citep{minsker2018sub, wang2021optimal} to account for the unknown change point location~$\cp$, potentially near the boundaries.
Appropriate choices of the truncation operator and the vector norm applied to the CUSUM vectors contrasting local covariances yield two complementary methods TaRo.McScan and TaRo.QcScan, tailored respectively to sparse (Section~\ref{sec:poly:sparse}) and dense (Section~\ref{sec:poly:dense})  alternatives with respect to the inherent sparsity $\mathfrak{s}$. Their combination yields a procedure adaptive to the unknown sparsity (Section~\ref{sec:adapt}).

The location-dependent data truncation is highly effective for detecting any shift in the regression parameter, yet makes it challenging to analyse the conventional argmax-type change point estimator. To overcome this difficulty,  we equip the unified framework with a novel estimation procedure that adaptively learns a projection direction most suited for locating~$\cp$. 
The proposed framework is conceptually simple and computationally scalable with a runtime complexity of $O(pn\log(n))$ and a memory complexity $O(pn)$.

\item \label{contr:three} We show the consistency of the proposed TaRo.McScan and TaRo.QcScan described in~\ref{contr:one} under Condition~\ref{poly}, providing a first result establishing the rate of estimation under the weak moment assumption.
Our theoretical investigation elucidates the dependence of the detection boundary and the rate of estimation on $\eps$ and, moreover, recovers the Gaussian benchmark performance in Table~\ref{tab:gauss} as $\eps \to 1$ in both sparse and dense scenarios (Section~\ref{sec:theor}).

TaRo.McScan targets the largest absolute change in any predictor--response covariance, and TaRo.QcScan aggregates changes across coordinates. Figure~\ref{fig:heatmap} shows how the signal required by each method increases as the shorter segment shrinks, with the tail index governing how quickly that requirement grows. The advantage of aggregating also depends on how widely the change is spread across coordinates and on the effective rank of the design covariance.

\item \label{contr:four} 
We further complement the results in~\ref{contr:three} with the investigation into the proposed algorithms applied \textit{without} truncation under an exponentially-decaying tail condition in {Appendix~\ref{ss:expo:upper:full}}.
While such a condition is strictly stronger than Condition~\ref{poly}, this study offers an insight into the interaction between the tail index in this regime and other model parameters, on the rate of estimation. 
Moreover, by trimming off extreme boundaries, it is shown that the rates corresponding to the Gaussian benchmark are recoverable. 
This in turn reveals an additional benefit of location-dependent data truncation which naturally weighs down the boundaries and thus obviates the necessity of such a trimming step.

\item \label{contr:five} We propose a Lepskii-type method for the selection of the location-dependent truncation parameter and establish that the detection guarantee carries over with the data-driven choice (Section~\ref{sec:tau}).
Also, we explore permutation-based calibration of the proposed algorithms which guarantees finite sample Type I error control (Section~\ref{sec:permutation}).
\end{enumerate}

We support the theoretical results with simulation studies (Section~\ref{sec:sim}) and an application to the United States Census tract data where we investigate the existence of \enquote{tipping} in the dynamics of racial segregation (Section~\ref{sec:app}).

\paragraph{Notations.}
For a matrix $\mbf A \in \R^{n \times m}$, we denote by $\Vert \mbf A \Vert$ and $\Vert \mbf A \Vert_{\text{F}}$ its operator and Frobenius norms, respectively.
We denote by $\mbf A_{i \cdot} \in \R^m$ and $\mbf A_{\cdot j} \in \R^n$ its $i$th row-vector and $j$th column-vector, respectively.
By $\odot$ we denote the element-wise product, also known as the Hadamard product, of matrices. 
By $\mbf 1_m$ and $\mbf 0_m$, we denote the length-$m$ vectors of ones and zeros, respectively, and omit the subscript when the dimension is clear from the context.
Similarly, we write $\mbf I_m$ to denote the $m \times m$ identity matrix. 
For a vector $\mbf a = (a_1, \ldots, a_m)^\top \in \R^m$, we write $\lvert \mbf a \rvert_\nu = (\sum_{i = 1}^m \lvert a_i \rvert^\nu)^{1/\nu}$ for $\nu \in (0, \infty)$, and define $\lvert \mbf a \rvert_0$ as the number of nonzero entries of $\mbf a$ and $\lvert \mbf a \rvert_\infty = \max_{1 \le i \le m} \lvert a_i \rvert$.
For sequences $\{a_m\}$ and $\{b_m\}$ of positive numbers, we write $a_m \lesssim b_m$ or equivalently $a_m = O(b_m)$, if $a_m \le C b_m$ for some finite constant $C > 0$. If $a_m \lesssim b_m$ and $b_m \lesssim a_m$, we write $a_m \asymp b_m$. We write $a \vee b = \max(a, b)$, $a \wedge b = \min(a, b)$ and $(a)_+ = \max\{a, 0\}$ for $a, b \in \R$.
By $\circ$ we denote the composition of operators.

\section{Tail-robust covariance scanning methods}
\label{sec:taro}

Section~\ref{sec:generic} presents a unified algorithm for change point detection under the model in~\eqref{eq:amoc}, built on the principle of location-dependent data truncation and covariance scanning.
In combination with different data truncation operators and vector norms, the algorithm returns the tail-robust maximum or quadratic covariance scanning methods with constructions in Sections~\ref{sec:poly:sparse} and~\ref{sec:poly:dense}. 

\subsection{Unified framework}
\label{sec:generic}

We propose to detect any change point under~\eqref{eq:amoc} by scanning for any change in the covariance of $Y_t$ and $\mbf x_t$, which has been proven to achieve near-optimality under Gaussianity \citep{cho2025covariance}. 
In the presence of heavy tail, however, the sample local covariance of $\mbf x_t Y_t$, may deviate greatly from its population counterpart, particularly in high dimensions \citep{ke2019user}. 
Our proposed methods employ data truncation for mitigating the effect of unlikely but extreme observations permitted under weak moment conditions. %

To this end, let us define the scaled cumulative sum (CUSUM) operator: For a matrix $\mbf A = [\mbf a_1, \ldots, \mbf a_n]^\top \in \R^{n \times m}$, we write
\begin{align}\label{e:cs}
\CS_{k; \eps}(\mbf A)
:=
\left\{\frac{k(n-k)}{n}\right\}^{\frac{\eps}{1+\eps}}
\left(
\frac{1}{n-k}\sum_{t=k+1}^n \mbf a_t
-
\frac{1}{k}\sum_{t=1}^k \mbf a_t
\right) \in \R^m, \quad k\in[n-1],
\end{align}
for some $\eps \in (0,1]$; when $\eps = 1$, the CUSUM operator $\CS_{k; \eps}(\cdot)$ returns the conventionally adopted weighted CUSUM statistics. The choice of $\eps$ is determined by the tail behaviour of the data, see Assumption~\ref{assum:heavy} below. 
Then, with $\mbf X = [\mbf x_1, \ldots, \mbf x_n]^\top \in \R^{n \times p}$ and $\mbf Y = (Y_1, \ldots, Y_n)^\top$, the CUSUM vector process computed on $\mc T_\tau(\mbf X \odot ( \mbf Y\mbf 1_p^\top)) = [\mc T_\tau(\mbf x_1 Y_1), \ldots, \mc T_\tau(\mbf x_n Y_n)]^\top$, combined with a generic truncation operator $\mc T_\tau(\cdot)$, is given as
\begin{align}
\label{eq:cusum:vec}
\mbf T_k(\tau_k) &\equiv \mbf T_{k; \eps}(\tau_k) := \CS_{k; \eps} \circ \mc T_{\tau_k} \bigl(\mbf X \odot ( \mbf Y\mbf 1_p^\top)\bigr) 
\\
&= \l\{\frac{k(n-k)}{n}\r\}^{\frac{\eps}{1+\eps}} \l\{ \frac{1}{n - k} \sum_{t = k + 1}^n \mc T_{\tau_k}(\mbf x_{t} Y_t) - \frac{1}{k} \sum_{t = 1}^k \mc T_{\tau_k}(\mbf x_{t} Y_t) \r\},
\nn
\end{align}
where $\tau_k > 0$ denotes the location-dependent truncation level.
Finally, the change point detector statistic is given by $T_k(\tau_k) = \vert \mbf T_k(\tau_k) \vert_\nu$ for some $\nu \ge 0$, such that strategic scanning for large values of $T_k(\tau_k), \, k \in [n - 1]$, constitutes a change point detection algorithm.  
The combined choice of $\mc T_\tau(\cdot)$ and $\nu$ is critical for the success of the change point methods. 
In Sections~\ref{sec:poly:sparse} and~\ref{sec:poly:dense}, we present two methods tailored to change point alternatives formulated with $\vert \bm\Sigma \bm\delta \vert_\infty$ and $\vert \bm\Sigma \bm\delta \vert_2$, respectively, which in turn are aligned with the sparse and dense alternatives with respect to the inherent sparsity $\mathfrak{s} = \vert \bm\Sigma^{1/2} \bm\delta \vert_0$. 

To determine whether there exists a change point (i.e.\ $q = 1$) or not ($q = 0$), we evaluate $T_k(\tau_k)$ on a deterministic grid defined with some $\rho \in (0, 1)$, as
\begin{align}
\label{eq:grid}
\mc D := \{ \lfloor \rho^{l} n/2 \rfloor, \lceil n - \rho^{l} n/2 \rceil \, : \, 0 \le l \le d_\rho \}
\text{ \ with \ } d_\rho := \lfloor \log_{\rho^{-1}}(n/2) \rfloor
\end{align}
and obtain $\wh q = \mathbb{I}_{\{\max_{k \in \mc D} T_k(\tau_k) > \zeta\}}$ estimating $q$, where $\zeta > 0$ denotes the threshold.
As explored in the change point testing literature \citep{liu2021minimax}, this grid-based approach allows us to test for a change without evaluating $T_k(\tau_k)$ at all $k \in [n - 1]$, which contributes to improving both statistical and computational efficiency.

When $\wh q = 1$, existing estimation approaches typically locate the change point $\cp$ at the maximiser of $T_k(\tau_k)$ over a suitable neighbourhood, which include directly identifying $\arg\max_{k \in [n - 1]} T_k(\tau_k)$.
However, due to the location-dependent truncation involved in constructing $T_k(\tau_k)$, conventional arguments for analysing such an estimator no longer apply.
Instead, we devise a new detector statistic, say $V_k(\tau)$, which performs data-driven projection of the CUSUM vector process $\mbf T_k(\tau)$ along the direction favourable for change point estimation, with which the \emph{optimistic search} of \cite{kovacs2024optimistic} is performed. 
Specifically, a data-driven projection vector $\bm\varphi_* \in \R^p$ is identified based on the grid point $k^* = \mathop{\arg\max}_{k \in \mc D} T_k(\tau_k)$, with which we construct
$$
V_k(\tau) \equiv V_{k; \eps}(\tau) := \l\langle \mbf T_{k; \eps}(\tau), \bm\varphi_* \r\rangle.
$$
As with $T_k(\tau_k)$, the selection of $\bm\varphi_*$ depends on the truncation operator and the vector norm, and will be specified later.
Then, at strategically selected probe points $k$ and $\ell$, we set the common truncation level $\tau_{k, \ell}$ that depends on $\vert k - \ell \vert$ only, and compare the resultant $V_k(\tau_{k, \ell})$ and $V_\ell(\tau_{k, \ell})$. 
Depending on whether $V_k(\tau_{k, \ell}) \ge V_\ell(\tau_{k, \ell})$ or not, we discard a section of the search interval deemed unlikely to contain the change point, identify a new probe point, and repeat the search procedure until $\wh\cp$ is identified as the local maximiser of $T_k(\tau_k)$ over a short interval defined by the adaptively chosen probe points.

We provide the complete description of this tail-robust
covariance scanning method in Algorithm~\ref{alg:cscan}.
The truncation-based approach is conceptually simple and brings the runtime complexity of the algorithm to $O(pn\log(n))$ and the memory complexity to $O(pn)$, in contrast to those change point methods that rely on repeated evaluations of polynomial-time algorithms (Section~\ref{sec:lit:rev}).
Later, we discuss the data-driven selection of $\tau_k$ in Section~\ref{sec:tau} and the permutation-based calibration of $\zeta$ in Section~\ref{sec:permutation}. 

\begin{algorithm}[!ht]
\caption{Tail-robust covariance scanning algorithm for change point detection.}
\label{alg:cscan}
\DontPrintSemicolon
\SetKwProg{Fn}{Function}{}{}
\SetKwFunction{OS}{OS}

\KwIn{Data $(Y_t, \mbf x_t)_{t \in [n]}$, threshold $\zeta > 0$ and $\mc D$ in~\eqref{eq:grid}}
\BlankLine

\Fn{\OS{$s$, $k$, $e$} with integers $0 \le s < k  < e \le n$}{ 
    \uIf{$e - s \le 5$}{ 
        $\wh\cp \leftarrow \mathop{\arg\max}_{k \in \{s + 1, \ldots, e - 1\}} T_k(\tau_k)$
        
        \Return $\wh\cp$
    }
    \BlankLine
    
    \uIf{$e - k > k - s$}{ 
        $\ell \leftarrow \lceil e - (e - k)/2 \rceil$
        
        \lIf{$V_\ell(\tau_{k, \ell}) \ge V_k(\tau_{k, \ell})$}{
            $\OS(k, \ell, e)$
        } \lElse{
            $\OS(s, k, \ell)$
        }
    }
    \BlankLine

    \uIf{$e - k \le k - s$}{ 
        $\ell \leftarrow \lfloor s + (k - s)/2 \rfloor$
        
        \lIf{$V_\ell(\tau_{k, \ell}) \ge V_k(\tau_{k, \ell})$}{
            $\OS(s, \ell, k)$
        } \lElse{
            $\OS(\ell, k, e)$
        }
    }   
}
\BlankLine

$k^* \leftarrow \mathop{\arg\max}_{k \in \mc D} T_{k}(\tau_k)$
\BlankLine

\uIf{$T_{k^*}(\tau_{k^*}) > \zeta$}{
Identify $\bm\varphi_* \in \R^p$ (see~\eqref{eq:sparse:varphi} and~\eqref{eq:dense:varphi})

$s \leftarrow k^* - \lfloor \min\{k^*, n - k^*\}/4 \rfloor$ and $e \leftarrow k^* + \lceil \min\{k^*, n - k^*\}/4 \rceil$

$\wh\cp \leftarrow \OS(s, k^*, e)$ and $\wh q \leftarrow 1$
}
\lElse{$\wh\cp \leftarrow n$ and $\wh q \leftarrow 0$}
\BlankLine

\KwOut{$(\wh\cp, \, \wh q)$}

\end{algorithm}

\subsection{Tail-robust maximum covariance scanning}
\label{sec:poly:sparse}

Let us denote the element-wise truncation operator with some truncation parameter $\tau > 0$, by $\etrunc_\tau(\mbf A) := [\text{sign}(a_{ij}) \cdot (\vert a_{ij} \vert \wedge \tau)] \in \R^{n \times m}$, for an input matrix $\mbf A = [a_{ij}]$ of the same dimension. 
Recalling the CUSUM operator in~\eqref{e:cs}, we write
\begin{align}
T^{\Mc}_k &\equiv T^{\Mc}_{k; \eps}(\tau_k) := \vert \mbf T^{\Mc}_{k; \eps}(\tau_k) \vert_\infty \text{ \ for \ } k \in [n - 1], \quad \text{ where }
\label{eq:poly:mcscan:stat}
\\
\mbf T^{\Mc}_{k; \eps}(\tau_k) & := \CS_{k; \eps} \circ \etrunc_{\tau_k} \bigl(\mbf X \odot ( \mbf Y\mbf 1_p^\top)\bigr)
\nn \\
&
= \l\{\frac{k(n-k)}{n}\r\}^{\frac{\eps}{1+\eps}} \l( \frac{1}{n - k} \sum_{t = k + 1}^n \etrunc_{\tau_k}(\mbf x_{t} Y_t) - \frac{1}{k} \sum_{t = 1}^k \etrunc_{\tau_k}(\mbf x_{t} Y_t) \r). \nn
\end{align}
Analogously as in the McScan algorithm of \cite{cho2025covariance}, %
which aggregates the $p$-dimensional CUSUM vector via $\ell_\infty$-norm, 
the statistic $T^{\Mc}_k$ is well-suited to detect sparse changes while being robust against extreme observations through element-wise truncation.
If $\max_{k \in \mc D} T^{\Mc}_k > \zeta_{\Mc}$ for %
some threshold $\zeta_{\Mc}$, we identify $k^* = \mathop{\arg\max}_{k \in \mc D} T^{\Mc}_k$ with which $\bm\varphi^{\Mc}_* = (\varphi^{\Mc}_{*, 1}, \ldots, \varphi^{\Mc}_{*, p})^\top \in \R^p$, is determined as the $p$-vector satisfying
\begin{align}
\label{eq:sparse:varphi}
T^{\Mc}_{k^*} = \l\langle {\mbf T}^{\Mc}_{k^*; \eps}(\tau_{k^*}), {\bm\varphi}^{\Mc}_* \r\rangle, \text{ \ subject to \ } \vert \bm\varphi^{\Mc}_* \vert_1 = 1 \text{ \ and \ } \varphi^{\Mc}_{*, i} \in \{-1, 0, 1 \}.
\end{align}
With such $\bm\varphi^{\Mc}_*$, we define
${V}^{\Mc}_k(\tau) := \langle {\mbf T}^{\Mc}_{k; \eps}(\tau), {\bm\varphi}^{\Mc}_* \rangle$, which is evaluated at adaptively chosen probe points until a change point estimator is found. 
We refer to Algorithm~\ref{alg:cscan} combined with the thus-constructed statistics, as TaRo.McScan (\underline{ta}il-\underline{ro}bust \underline{m}aximum \underline{c}ovariance \underline{scan}ning) algorithm.%

\subsection{Tail-robust quadratic covariance scanning}
\label{sec:poly:dense}

For a matrix $\mbf A = [\mbf a_1, \ldots, \mbf a_m]^\top \in \R^{n \times m}$, we define the row-wise $\ell_2$-norm truncation operator as
\[
\strunc_\tau(\mbf A) := \l[\etrunc_\tau(\vert \mbf a_1 \vert_2) \cdot \frac{\mbf a_1}{\vert \mbf a_1 \vert_2},\ldots, \etrunc_\tau(\vert \mbf a_n \vert_2) \cdot \frac{\mbf a_n}{\vert \mbf a_n \vert_2}\r]^\top \in \R^{n \times m},
\]
which is closely related to the spectrum truncation adopted for sub-Gaussian estimation of the covariance matrix in \cite{minsker2018sub}.
Paralleling the QcScan algorithm of \cite{cho2025covariance}, which adopts the $\ell_2$-norm of the CUSUM vector as the detector statistic, %
we may consider a quadratic form involving
$\CS_{k; \eps} \circ \strunc_{\tau_k} \bigl(\mbf X \odot ( \mbf Y\mbf 1_p^\top)\bigr)$.
Such quadratic statistics require a de-biasing step that enables the signal term carrying the information on the change to emerge, yet it is highly non-trivial to design an adequately de-biased statistic beyond the Gaussian setting.  This motivates us to propose an alternative based on sample splitting, in which observations at odd and even time stamps are treated as separate samples.

For notational convenience, let $\{(\mbf x_t,Y_t)\}_{t\in[n]}$ and $\{(\wt{\mbf x}_t,\wt Y_t)\}_{t\in[n]}$ be independent samples from the model~\eqref{eq:amoc}, with $\wt{\mbf X}=[\wt{\mbf x}_1,\ldots,\wt{\mbf x}_n]^\top$ and $\wt{\mbf Y}=(\wt Y_1,\ldots,\wt Y_n)^\top$.
Then, we define the cross-split detector statistic  as
\begin{align}\label{e:rqs}
T^{\Qc}_k \equiv T^{\Qc}_{k; \eps}(\tau_k) := \left\langle
\CS_{k; \eps}\circ\strunc_{\tau_k} \bigl(\mbf X \odot ( \mbf Y\mbf 1_p^\top)\bigr), \,
\CS_{k; \eps}\circ\strunc_{\tau_k} \bigl(\wt{\mbf X} \odot (\wt{\mbf Y}\mbf 1_p^\top)\bigr)
\right\rangle,
\end{align}
which is formed by the inner product between the CUSUM vectors from the split samples after truncation with a location-dependent truncation level $\tau_k$.
Then with some threshold $\zeta_{\Qc} > 0$, %
if $\max_{k \in \mc D} T^{\Qc}_k > \zeta_{\Qc}$, we identify $k^* = \mathop{\arg\max}_{k \in \mc D} T^{\Qc}_k$.
Next, setting the data-driven projection vector using $\{(\wt{\mbf x}_t,\wt Y_t)\}_{t\in[n]}$ only, as
\begin{align}
\label{eq:dense:varphi}
\bm\varphi^{\Qc}_*(\tau) = \CS_{k^*; \eps}\circ\strunc_{\tau} \bigl(\wt{\mbf X} \odot (\wt{\mbf Y}\mbf 1_p^\top)\bigr),
\end{align}
we define 
$V_{k}^{\Qc}(\tau) := \langle
\CS_{k; \eps}\circ\strunc_{\tau} (\mbf X \odot ( \mbf Y\mbf 1_p^\top)), \, \bm\varphi^{\Qc}_*(\tau) \rangle$,
with which the remaining optimistic search step is performed by comparing $V_{k}^{\Qc}(\tau_{k, \ell})$ and $V_{\ell}^{\Qc}(\tau_{k, \ell})$ at adaptively chosen probe points $k$ and~$\ell$.
We refer to Algorithm~\ref{alg:cscan} combined with the detector statistic $T^{\Qc}_k$ in~\eqref{e:rqs} and the projection vector $\bm\varphi^{\Qc}_*(\tau)$ in~\eqref{eq:dense:varphi}, as TaRo.QcScan (\underline{ta}il-\underline{ro}bust \underline{q}uadratic \underline{c}ovariance \underline{scan}ning) algorithm.

\begin{rem}\label{rem:smp:split}
Our construction of $T^{\Qc}_k(\tau_k)$ and $V^{\Qc}_k(\tau)$ is in the same spirit as the cross-\(U\)-statistic principle of \citet{KiRa24} underlying dimension-agnostic inferential tools.
In the present setting,~\eqref{e:rqs} replaces the self-quadratic aggregation step of QcScan \citep{cho2025covariance} by the inner product of two independent CUSUM vectors, thereby removing self-interactions and decoupling the leading stochastic fluctuations.
Independence of the two samples centers the statistic under the null and obviates the need for de-biasing while preserving the same second-order signal, which substantially simplifies the analysis of the algorithm in high dimensions. This simplification comes at the cost of a slight loss in empirical performance, see Appendix~\ref{app:smp:split}. 
\end{rem}

\section{Consistency and estimation rates}
\label{sec:theor}
\label{sec:poly:upper}

We establish detection and estimation consistency, together with explicit testing and estimation rates, for the two tail-robust covariance scanning algorithms, TaRo.McScan (Section~\ref{sec:poly:sparse}) and TaRo.QcScan (Section~\ref{sec:poly:dense}). {We consider polynomially decaying tails here and analyse exponentially decaying tails in Appendix~\ref{ss:expo:upper:full}.} Although the results for polynomially decaying tails also imply consistency under exponentially decaying tails, a separate analysis of the latter regime reveals the benefits of data truncation.
Under the model~\eqref{eq:amoc}, when $q = 1$, we write $\Delta := \min\{\cp, n-\cp\}$ as the minimum segment length.
We make the following assumption formalising Condition~\ref{poly}:
\begin{assum}[Polynomially decaying tail]
\label[assum]{assum:heavy}
There exist constants $\eps_\circ, \omega, \sigma \in (0, \infty)$ and a non-negative definite matrix $\bm\Sigma \in \R^{p \times p}$, such that: 
\begin{enumerate}[itemsep = 0pt, label = (\roman*)] 
\item \label{assum:heavy:x} $\mbf x_t = \bm\Sigma^{1/2} \mbf v_t$ where $\E(\mbf v_t) = \mbf 0$, $\Cov(\mbf v_t) = \mbf I$ and $\sup_{\mbf a \in \R^p: \, \vert \mbf a \vert_2 = 1}
\Vert \mbf a^\top \mbf v_t \Vert_{2 + 2\eps_\circ} \le \omega$ for all $t$. 

\item \label{assum:heavy:vep} $\E(\vep_t) = 0$ and $\sigma^{-1} \Vert \vep_{t} \Vert_{1 + \eps_\circ} \le \omega$ for all $t$. 

\item \label{assum:heavy:indep} The sequences $\{\mbf x_t\}_{t \in [n]}$ and $\{\vep_t\}_{t \in [n]}$ are independent, both mutually and serially.
\end{enumerate}
\end{assum}

Under Assumption~\ref{assum:heavy}, we suppose that the CUSUM operator in~\eqref{e:cs} is defined with $\eps = \min\{1, \eps_{\circ}\}$.
We may relax the mutual independence between $\mbf x_t$ and $\vep_t$, at the price of imposing that $\Vert \vep_t \Vert_{2 + 2\eps_\circ} \le \omega$.
Let us write $\Psi := \max_{j \in \{0, 1\}} \vert \bm\Sigma^{1/2} \bm\beta_j \vert_2 + \sigma$, which satisfies $\max_{t \in [n]} \Var(Y_t) = \Psi^2$. 
Also, we write $\bar{\sigma}_X := \max_{i \in [p]} \Vert X_{it} \Vert_2$ and denote by $\er(\bm\Sigma) := \tr(\bm\Sigma)/\lVert\bm\Sigma\rVert$ the effective rank of $\bm\Sigma$. 
Then, Theorems~\ref{thm:mcscan} and~\ref{th:rQcScan} establish the consistency of TaRo.McScan and TaRo.QcScan algorithms presented in Sections~\ref{sec:poly:sparse}--\ref{sec:poly:dense}. 

\begin{thm}[Consistency and estimation rate of TaRo.McScan]
\label[thm]{thm:mcscan}
Assume that $\{(\mbf x_t, Y_t)\}_{t\in[n]}$ is from the model in~\eqref{eq:amoc} and let Assumption~\ref{assum:heavy} hold.
Suppose either that $q = 1$ and 
\begin{align}
\vert \bm\Sigma \bm\delta \vert_\infty^2 \Delta^{\frac{2\eps}{1 + \eps}} > c_0 (\omega^2 \Psi \bar{\sigma}_X)^2  \big( \log(p\log(n)) \big)^{\frac{2\eps}{1 + \eps}},
\label{eq:sparse:dlb}
\end{align}
or that there is no change point ($q = 0$ and $\cp = n$). Then, TaRo.McScan applied with $\rho \in (5/6, 1)$, the location-dependent truncation levels 
\begin{align*}
\tau_k \asymp \omega^2 \Psi \bar{\sigma}_X  \l[ \frac{k \wedge (n - k)}{\log(p\log(n))}\r]^{\frac{1}{1 + \eps}}, \, \, \tau_{k, \ell} \asymp \omega^2 \Psi \bar{\sigma}_X  \l[ \frac{\vert k - \ell \vert}{\log(p\log(n))} \r]^{\frac{1}{1 + \eps}}, 
\end{align*}
and the detection threshold $\zeta_{\Mc} \asymp \omega^2 \Psi \bar{\sigma}_X  (\log(p\log(n)))^{\frac{\eps}{1 + \eps}}$, outputs $(\wh\cp_{\Mc}, \wh q_{\Mc})$ which satisfies
\begin{align*}
\p\l\{ \wh q_{\Mc} = q \, ; \, \vert \wh\cp_{\Mc} - \cp \vert \le c_1 \l(\frac{\omega^2 \Psi \bar{\sigma}_X }{\vert \bm\Sigma\bm\delta \vert_\infty}\r)^{\frac{1 + \eps}{\eps}}\log(p\log(n)) \r\} \ge 1 - c_2 (p\log(n))^{-1}
\end{align*}
for some constants $c_i \in (0, \infty), \, 0 \le i \le 2$, which depend only on $\eps$ and $\rho$. 
\end{thm}

\begin{thm}[Consistency and estimation rate of TaRo.QcScan]
\label[thm]{th:rQcScan}
Assume that $\{(\mbf x_t, Y_t)\}_{t\in[n]}$ and $\{(\wt{\mbf x}_t, \wt{Y}_t)\}_{t \in [n]}$ are two independent samples from the model in~\eqref{eq:amoc}, and let Assumption~\ref{assum:heavy} hold. 
Suppose either that $q = 1$ and
\begin{align}
\label{eq:dense:dlb}
\lvert\bm\Sigma\bm\delta\rvert_2^2 \Delta^{\frac{2\eps}{1+\eps}} \ge c_0 \omega^{4}\Psi^{2} \lVert\bm\Sigma\rVert \er(\bm\Sigma)^{\frac{(3- \eps)\eps}{2+2\eps} } (\log\log(n))^{\frac{2\eps}{1+\eps}},
\end{align}
or that there is no change point ($q = 0$ and $\cp = n$). 
Then, TaRo.QcScan applied with $\rho \in (5/6, 1)$, the location-dependent truncation levels 
\begin{align*}
\tau_k \asymp \omega^{2}\Psi \lVert\bm\Sigma\rVert^{\frac{1}{2}} \er(\bm\Sigma)^{\frac{3\eps -1}{4+4\eps}} \l[\frac{k \wedge (n-k)}{\log\log(n)}\r]^{\frac{1}{1+\eps}},
\;  
\tau_{k, \ell} \asymp \omega^{2}\Psi \lVert\bm\Sigma\rVert^{\frac{1}{2}} \er(\bm\Sigma)^{\frac{3\eps -1}{4+4\eps}} \l[ \frac{\vert k - \ell \vert}{\log\log(n)} \r]^{\frac{1}{1+\eps}},
\end{align*}
and the detection threshold 
\[
\zeta_{\Qc} \asymp \omega^{4}\Psi^{2} \lVert\bm\Sigma\rVert \er(\bm\Sigma)^{\frac{(3- \eps)\eps}{2+2\eps} } (\log\log(n))^{\frac{2\eps}{1+\eps}} ,
\]
outputs $(\wh\cp_{\Qc}, \wh q_{\Qc})$ which satisfies
\begin{align*}
\p\l\{ \wh q_{\Qc} = q \, ; \, \vert \wh\cp_{\Qc} - \cp \vert \le
c_1 \l( \frac{ \omega^2 \Psi \Vert \bm\Sigma \Vert^{\frac12}}{ \vert \bm\Sigma \bm\delta \vert_2} \r)^{\frac{1 + \eps}{\eps}} \er(\bm\Sigma)^{\frac{3- \eps}{4}}\log\log(n) \r\} \ge 1 - c_2 \log^{-1}(n),
\end{align*}
for some constants $c_i \in (0, \infty)$, $0 \le i \le 2$, which depend only on $\eps$ and $\rho$.
\end{thm}

Theorems~\ref{thm:mcscan} and~\ref{th:rQcScan} explicitly characterise the influence of heavy tails on the detection boundary and the rate of estimation through $\eps \in (0, 1]$.
In particular, the reported estimation rates are a first of their kind in the tail regime specified in Assumption~\ref{assum:heavy}. 
The term $\Delta^{\frac{\eps}{1 + \eps}}$ appearing in~\eqref{eq:sparse:dlb} and~\eqref{eq:dense:dlb} characterises the effective sample size in this regime, and is relatable to the known minimax rate for the scalar mean estimation \citep{lugosi2019mean, devroye2016sub}; we also refer to \cite{wang2023rate} for the connection between TaRo.McScan's detection boundary and the minimax error rate in $\ell_\infty$-norm for high-dimensional (auto)covariance estimation.  
Figure~\ref{fig:heatmap} in Section~\ref{ss:cntr} illustrates the detection boundaries of TaRo.McScan and TaRo.QcScan as~$\eps$ varies, and the interactions between $\Delta$, $\er(\bm\Sigma)$ and the norms of $\bm\Sigma \bm\delta$ thereof.

Referring to the Gaussian benchmark reported in Table~\ref{tab:gauss}, the gap between the robust and non-robust guarantees widens as $\eps \to 0$.
Noticing that $\sqrt{\mathfrak{s}} \vert \bm\Sigma \bm\delta \vert_\infty \ge \vert \bm\Sigma^{1/2} \bm\delta \vert_2 \sqrt{\sigma_*}$ and $\vert \bm\Sigma \bm\delta \vert_2 \ge \sqrt{\sigma_*} \vert \bm\Sigma^{1/2} \bm\delta \vert_2$, at $\eps = 1$, both TaRo.McScan and TaRo.QcScan algorithms achieve performance comparable to the Gaussian benchmarks reported in Table~\ref{tab:gauss}, under considerably weaker tail conditions made in Assumption~\ref{assum:heavy}.
Specifically, for TaRo.McScan, the bound in~\eqref{eq:sparse:dlb} matches the near-minimax optimal guarantee achieved by its non-robust counterpart under Gaussianity whenever $\mathfrak{s} < \sqrt{p\log\log(n)}$. Likewise, for TaRo.QcScan, the bound in~\eqref{eq:dense:dlb} matches the optimal rate under Gaussianity in the dense regime $\mathfrak{s} \ge \sqrt{p\log\log(n)}$, up to a factor of $\sqrt{\log\log(n)}$. This factor can be removed under mild conditions on $\er(\bm\Sigma)$ when $\eps_\circ \ne 1$,
see Appendix~\ref{ss:refine:log:poly}.

It is noteworthy that for attaining the Gaussian benchmarks, the algorithms proposed by \cite{cho2025covariance} require trimming off the search interval, i.e.\ with some $\varpi \asymp \text{polylog}(n, p)$, the grid~$\mc D$ and the probe points are selected within the interval $(\varpi, n - \varpi)$. 
The tail-robust covariance scanning algorithms naturally weigh down the boundaries, with $\tau_k$ chosen to be proportional to $\min\{k, n - k\}^{\frac{1}{1 + \eps}}$, and thus achieve competitive performance without the trimming step. 

\begin{rem}[Comparison with high-dimensional mean changes]
To the best of our knowledge, there is no existing result on change point detection in linear models with both the design and errors heavy-tailed under dense alternatives.
For the high-dimensional mean change testing problem,
\cite{li2023robust} investigate minimax lower bounds under the moment conditions comparable to Assumption~\ref{assum:heavy}, and propose (up to iterated-log factors) rate-optimal procedures. %
We thus cast our problem as detecting any change in the mean of $\{\mbf x_tY_t\}_{t \in [n]}$, to place our results in a broader context. 
Let us write $\mbf x_tY_t = \bm\Sigma(\bm\beta_0\mathbb{I}_{\{t\le\cp\}}
+\bm\beta_1\mathbb{I}_{\{t>\cp\}}\bigr) + \mbf e_t$, where
$\mbf e_t := \bigl( \mbf x_t\mbf x_t^\top-\bm\Sigma \bigr)
\bigl(\bm\beta_0\mathbb{I}_{\{t\le\cp\}}
+\bm\beta_1\mathbb{I}_{\{t>\cp\}}\bigr)
+ \mbf x_t\vep_t$.
Then $\E(\mbf e_t) = \mbf 0$ and, under Assumption~\ref{assum:heavy}, 
$\Vert \langle\mbf v, \mbf e_t \rangle \Vert_{1+\eps_\circ} \le
\omega^2\Psi \Vert \bm\Sigma \Vert^{1/2} \vert \mbf v \vert_2$ for any $\mbf v \in \R^p$ (Lemma~\ref{lem:eps:moment}) such that apart from the coordinate-wise dependence, the assumptions of \citet{li2023robust} for polynomially decaying tails are met with $1+\eps_\circ$ denoting the number of existing moments. Their Theorems~4 and~13 would yield the detection condition 
\[
|\bm\Sigma\bm\delta|_2^2 \Delta^{\frac{2\eps}{1+\eps}}
\gtrsim
\omega^4\Psi^2\|\bm\Sigma\|
\cdot
\begin{cases}
p\Delta^{-\frac{1-\eps}{1+\eps}}
+p^{\frac{2\eps}{1+\eps}}
+\bigl(\log\log(n)\bigr)^{\frac{2\eps}{1+\eps}}
&\text{ if } 0<\eps = \min\{1, \eps_\circ\} <1,\\[0.4em]
p\log\log(n)
&\text{ if } \eps = 1,
\end{cases}
\]
which is strictly stronger than the condition~\eqref{eq:dense:dlb}, up to the multiplicative factor $\sqrt p$, whenever $p \gtrsim \log\log(n)$. 
This does not contradict the minimax optimality established in \citet{li2023robust}, as our results are obtained by exploiting the coordinate-wise dependence inherent under the linear regression model.
\end{rem}

\begin{rem}[Choice of $\eps$]
\label{rem:eps}
With $\eps_\circ$ characterising the tail behaviour of the data, we regard $\eps = \min\{1, \eps_\circ\}$ as known in constructing the detector statistics. %
This is also the case in \cite{li2023robust} %
where the index playing the similar role as $\eps_\circ$ enters into the construction of their rate optimal tests. 
For univariate mean estimation, \cite{catao2025improved} show that their shrinkage estimator adapts to the unknown tail index when the data may have at most $\nu$ moments for $\nu \in [1, 2)$, %
and there also exist literature on adaptive tail index estimation \citep{carpentier2015adaptive, boucheron2015tail}.
While these works suggest the possibility of constructing a change point detector statistic that adapts to the unknown $\eps$, one key challenge inherent to change point problems is handling of the sample size imbalance in two-sample testing and/or the multiscale nature of detection methods, which arises from scanning for any change at an unknown location; we leave this interesting topic for future research.
Empirically, on simulated data, $\eps = 1$ as the default choice works well across different data generating scenarios (Section~\ref{sec:sim:comparison}).
\end{rem}

In Appendix~\ref{ss:expo:upper:full}, we investigate the no-truncation variants of TaRo.McScan and TaRo.QcScan under a sub-Weibull tail assumption.
They are shown to attain the Gaussian detection benchmarks only up to logarithmic factors, even in the sub-Gaussian case, but also trimming the search interval is proved to recover the benchmark rates at the cost of pre-supposing that $\Delta$ exceeds the trimming length. 
This again demonstrates the benefit of location-dependent truncation which, by downweighing the boundaries, nearly recovers the Gaussian benchmarks under weaker moment assumptions without trimming.

\section{Adaptation and data-driven tuning parameter selection}

\subsection{Adaptation to unknown sparsity}
\label{sec:adapt}

As discussed in {Section~\ref{sec:theor}} and illustrated in Figure~\ref{fig:heatmap}, TaRo.McScan and TaRo.QcScan algorithms attain better power in different sparsity scenarios. 
We propose to combine the outputs from the two algorithms systematically such that the combined algorithm enjoys good detection power against both alternatives. 
Largely following the formulation of the adaptively optimal change point detection algorithm of \cite{cho2025covariance}, we set $\wh q = \max\{ \mathbb{I}_{\{\wh q_{\Mc} = 1\}}, \, \mathbb{I}_{\{\wh q_{\Qc} = 1\}} \}$
and, if $\wh q = 0$, set $\wh\cp = n$ while if $\wh q = 1$, 
\begin{align}\label{eq:Cmq}
\wh\cp = \wh\cp_{\Mc} \cdot \mathbb{I}_{\{C_{\Mc / \Qc} > 1\}} +
\wh\cp_{\Qc} \cdot \mathbb{I}_{\{C_{\Mc / \Qc} \le 1\}}, 
\quad \text{ with } \quad C_{\Mc / \Qc} = 
\bigl(T^{\Mc}_{\wh\cp_{\Mc}}/\zeta_{\Mc}\big)^2/\bigl(T^{\Qc}_{\wh\cp_{\Qc}}/\zeta_{\Qc}\bigr).
\end{align}
We refer to the resulting sparsity-adaptive procedure as TaRo.Scan.
This approach is justified by the observation that $T^{\Mc}_{\wh\cp_{\Mc}}$ (resp.\ $T^{\Qc}_{\wh\cp_{\Qc}}$) well approximates $\vert \bm\Sigma \bm\delta \vert_\infty \Delta^{\frac{\eps}{1 + \eps}}$ (resp.\ $\vert \bm\Sigma \bm\delta \vert_2^2 \Delta^{\frac{2\eps}{1 + \eps}}$), and thus $C_{\Mc / \Qc}$ serves as a good indicator of which estimator is to be preferred when $\wh q_{\Mc} = \wh q_{\Qc} = 1$.

\begin{cor}
\label{cor:poly:adapt}
With large enough constants $c_{\Mc}, c_{\Qc} > 0$, set 
$$
\zeta_{\Mc} = c_{\Mc} \omega^2 \Psi \bar{\sigma}_X \l[ \frac{k \wedge (n - k)}{\log(p\log(n))}\r]^{\frac{1}{1 + \eps}} \text{ \ and \ }
\zeta_{\Qc} = c_{\Qc} \omega^4 \Psi^2 \Vert \bm\Sigma \Vert \er(\bm\Sigma)^{\frac{(3 - \eps)\eps}{2 + 2\eps}} \l[ \frac{k \wedge (n - k)}{\log(p\log(n))}\r]^{\frac{1}{1 + \eps}}.
$$
Suppose that either there is a change point ($q = 1$) and either~\eqref{eq:sparse:dlb} or~\eqref{eq:dense:dlb} holds, or that there is no change point ($q = 0$ and $\cp = n$). 
Then there exist some constants $c_i \in (0, \infty), \, 0 \le i \le 2$, which depend only on $\eps$, $\rho$, $c_{\Mc}$ and $c_{\Qc}$, such that 
\begin{align*}
& \p\l( \wh q = q; \, \vert \wh\cp - \cp \vert \le c_1 \min\l\{ \l(\frac{\omega^2 \Psi \bar{\sigma}_X }{\vert \bm\Sigma\bm\delta \vert_\infty}\r)^{\frac{1 + \eps}{\eps}}\log(p\log(n)), \r. \r.
\\
& \qquad \qquad \qquad \qquad \qquad \qquad \l. \l. \l( \frac{ \omega^2 \Psi \Vert \bm\Sigma \Vert^{1/2}}{ \vert \bm\Sigma \bm\delta \vert_2} \r)^{\frac{1 + \eps}{\eps}} \er(\bm\Sigma)^{\frac{3- \eps}{4}}\log\log(n) \r\} \r) 
\ge 1 - c_2\log^{-1}(n).
\end{align*}
\end{cor}

\subsection{Data-driven selection of the truncation parameter}
\label{sec:tau}

Tail-robust covariance scanning algorithms introduced in {Section~\ref{sec:taro}} require the selection of location-dependent truncation parameters $\tau_k, \, k \in \mc D$. 
Lepskii's method \citep{lepskii1991problem} is popularly adopted for adaptive calibration of tuning parameters whose optimal choices are derived from balancing the bias-variance trade-off. 
We present how Lepskii's method is applied to TaRo.McScan and TaRo.QcScan algorithms, and show that the consistency in change point testing is carried over with the adaptively chosen truncation parameters.

\paragraph{Lepskii's method for TaRo.McScan.}
Recalling the optimal rate of $\tau_k$ given in Theorem~\ref{thm:mcscan}, we write for some constant $c^* > 0$,
$$ 
\tau_k = \vartheta_{\Mc}^* \l( \frac{k(n - k)}{n} \r)^{\frac{1}{1 + \eps}} \text{ \ with \ } \vartheta_{\Mc}^* = c^* \omega^2 \Psi \bar{\sigma}_X \{\log(p\log(n))\}^{-\frac{1}{1 + \eps}},
$$
which transforms the problem of selecting the location-dependent truncation parameters $\tau_k, \, k \in [n - 1]$, to that of selecting the common factor $\vartheta^*_{\Mc}$.
For given upper and lower bounds on $\vartheta^*_{\Mc}$, say $\vartheta_{\max}\ge\vartheta_{\min}>0$, define the grid of candidate truncation factors as
\begin{align}
\label{eq:lepski:grid}
\mc V=\{\vartheta_{[m]}:m\in[M]\}, \text{ \ with \ }
\vartheta_{[m]}=\vartheta_{\max}2^{-m+1} \text{ \ and \ }
M=1+\left\lceil\log_2\left(\frac{\vartheta_{\max}}{\vartheta_{\min}}\right)\right\rceil,
\end{align}
so that $\vartheta_{\min}/2<\vartheta_{[M]}\le\vartheta_{\min}$. 
Then writing $\tau_{k, [m]} = \vartheta_{[m]}(k(n - k)/n)^{\frac{1}{1 + \eps}}$, we identify
\begin{align}
\wh\vartheta_{\Mc} = \vartheta_{[\wh m]} \text{ \ with \ }
\wh m =& \, \max \Bigl\{ m \in [M] : \, 
\max_{k \in \mc D} \l\vert \mbf T_k(\tau_{k, [r]}) - \mbf T_k(\tau_{k, [m]}) \r\vert_\infty \nn \\
& \qquad \qquad \qquad \qquad \le C \vartheta_{[r]} \log(p\log(n)), \,  \text{for all } \, r \le m \Bigr\}
\label{eq:lepski:mcscan}
\end{align}
for some constant $C > 0$.
This returns data-driven choice %
$\wh\tau_k = \wh\vartheta_{\Mc} (k(n - k)/n)^{\frac{1}{1 + \eps}}$. 

\begin{prop}
\label{prop:lepski:mcscan}
Suppose that all the conditions of Theorem~\ref{thm:mcscan} are met. 
In addition, let $\vartheta_{\min}$ and $\vartheta_{\max}$ be chosen so that $\vartheta_{\Mc}^* \in (\vartheta_{\min}, \vartheta_{\max})$, and $\log(\vartheta_{\max}/\vartheta_{\min}) = o(p\log(n))$. 
Then, there exists a universal constant $C > 0$ such that the TaRo.McScan applied with $\wh\tau_k = \wh\vartheta_{\Mc} (k(n - k)/n)^{\frac{1}{1 + \eps}}$, where $\wh{\vartheta}_{\Mc}$ is chosen as in~\eqref{eq:lepski:mcscan},
returns $\wh q_{\Mc}$ which satisfies $\p\{ \wh q_{\Mc} = q \} = 1 + o(1)$.
\end{prop}

\paragraph{Lepskii's method for TaRo.QcScan.}
From Theorem~\ref{th:rQcScan}, the desired choice of $\tau_k$~is
\[
\tau_k = \vartheta_{\Qc}^* \l( \frac{k(n - k)}{n} \r)^{\frac{1}{1 + \eps}} \text{ \ with \ } \vartheta_{\Qc}^* = c^* \omega^{2}\Psi \lVert\bm\Sigma\rVert^{\frac{1}{2}} \er(\bm\Sigma)^{\frac{3\eps - 1}{4 + 4\eps}} (\log\log(n))^{-\frac{1}{1 + \eps}},
\]
for some constant $c^* > 0$.
Again, we focus on data-driven selection of $\vartheta_{\Qc}^*$ which fully specifies the location-dependent truncation parameters. 
We use the grid in~\eqref{eq:lepski:grid}, with bounds chosen to meet $\vartheta_{\Qc}^* \in (\vartheta_{\min}, \vartheta_{\max})$.
Then for some constants $C > 0$ and $c \in (0, 1]$, we find
\begin{align}
\wh\vartheta_{\Qc} = \vartheta_{[\wh m]} \text{ \ with \ }
\wh m &= \max \l\{ m \in [M]: \, \vert T_{k; \eps}(\tau_{k, [r]}) - T_{k; \eps}(\tau_{k, [m]}) \vert \le \r. 
\nn \\
& \qquad \qquad \l. C a_{[r]} \l( C a_{[r]} + c \sqrt{(T_{k; \eps}(\tau_{k, [r]}))_+} \r), \, \text{for all} \, k \in \mc D, \, r \le m \r\},
\label{eq:lepski:qcscan}
\end{align}
where $a_{[r]} = \vartheta_{[r]} \er(\bm\Sigma)^{\frac{1 - \eps}{4}} \log\log(n)$. %
Finally, we set %
$\wh\tau_k = \wh\vartheta_{\Qc} (k(n - k)/n)^{\frac{1}{1 + \eps}}$.
The choice of $\wh\vartheta_{\Qc}$ in~\eqref{eq:lepski:qcscan} requires the knowledge of the effective rank $\er(\bm\Sigma)$ through its dependence on $a_{[r]}$, unless $\eps = 1$.  
In practice, we use a plug-in estimate of $\er(\bm\Sigma)$ based on sample covariance (cf.\ Appendix~\ref{app:implementation}). Empirical results indicate that, with this choice, TaRo.QcScan achieves performance comparable to that obtained using either the true effective rank or its robust estimator, see Appendix~\ref{app:est:er}.

\begin{prop}
\label{prop:lepski:qcscan}
Suppose that all the conditions of Theorem~\ref{th:rQcScan} are met. 
In addition, let $\vartheta_{\min}$ and $\vartheta_{\max}$ be chosen so that $\vartheta_{\Qc}^* \in (\vartheta_{\min}, \vartheta_{\max})$, and $\log(\vartheta_{\max}/\vartheta_{\min}) = o(\log(n))$. 
Then, there exist universal constants $C > 0$ and $c \in (0, 1]$, such that TaRo.QcScan applied with $\wh\tau_k = \wh\vartheta_{\Qc} (k(n - k)/n)^{\frac{1}{1 + \eps}}$, where $\wh\vartheta_{\Qc}$ is chosen as in~\eqref{eq:lepski:qcscan}, 
returns $\wh q_{\Qc}$ which satisfies $\p\{ \wh q_{\Qc} = q \} = 1 + o(1)$.
\end{prop}

\begin{rem}[Choice of $\tau_{k, \ell}$]
Both Propositions~\ref{prop:lepski:mcscan} and~\ref{prop:lepski:qcscan} show that the adaptive choice of the truncation parameter guarantees change point testing consistency. 
On the other hand, the procedures do not return $\tau_{k, \ell}$ that grants the rates of estimation derived in Theorems~\ref{thm:mcscan} and~\ref{th:rQcScan}.
Within the framework of Lepskii's method, this would require finding an index as in~\eqref{eq:lepski:mcscan} or~\eqref{eq:lepski:qcscan} via pairwise comparison of the detector statistics evaluated with consecutive truncation parameters, at all probe points which are \enquote{sufficiently} separated in terms of a distance directly depending on unknown quantities such as $\bm\Sigma \bm\delta$. 
As a heuristic remedy, we suggest the use of $\wh\tau_{k, \ell} = \wh\vartheta \vert k - \ell \vert^{\frac{1}{1 + \eps}}$ with both algorithms, and the combined performance is numerically investigated in Section~\ref{sec:sim}.
\end{rem}

\subsection{Permutation calibration of the threshold}
\label{sec:permutation}

We adopt the permutation calibration for data-driven selection of the detection thresholds $\zeta_{\Mc}$ and $\zeta_{\Qc}$, which provides finite sample control on false detection error under exchangeability \citep{Hoe52, HeGo18}. In the absence of any change point under~\eqref{eq:amoc}, 
the independence assumption in either Assumptions~\ref{assum:heavy} or~\ref{a:weibull} implies that $\{(\mbf x_t,Y_t)\}_{t\in[n]}$ is exchangeable.
This continues to hold for the independent copy $\{(\wt{\mbf x}_t,\wt Y_t)\}_{t\in[n]}$ which may be obtained from sample splitting, see Section~\ref{sec:poly:dense}. 

\paragraph{Calibration of individual methods.}
Let $T_k$ be the detector statistic of either TaRo.McScan or TaRo.QcScan, and define $S_0 = \max_{k\in\mc D} T_k(\wh\tau_k)$, where $\wh\tau_k$ is the truncation level selected as in Section~\ref{sec:tau}. Independently of the data, we draw $B \ge 1$ independent uniform permutations $\pi_b$ of $[n]$ and, for TaRo.McScan, evaluate the detector statistic on $\{(\mbf x_{\pi_b(t)},Y_{\pi_b(t)})\}_{t\in[n]}$ at $k \in \mc D$, including the data-driven truncation level selection.  
For TaRo.QcScan, if an independent sample is available, we also draw independent copies $\wt\pi_b$ of the $\pi_b$ and evaluate the detector statistic on $\{(\mbf x_{\pi_b(t)},Y_{\pi_b(t)})\}_{t\in[n]}$ and $\{(\wt{\mbf x}_{\wt\pi_b(t)},\wt Y_{\wt\pi_b(t)})\}_{t\in[n]}$; if odd/even splits of a single observed sample are used, the permutation~$\pi_b$ is applied to the entire sample and the split is performed afterwards.
The resulting statistics are denoted by $T_k^{(b)}(\wh\tau_k^{(b)}), \, b \in [B]$, and we write $S_b = \max_{k\in\mc D} T_k^{(b)}(\wh\tau_k^{(b)})$.
Then, for some $\alpha\in(0,1)$, the Monte Carlo permutation $p$-value and detection decision are,
\[
\wh p_{\mathrm{perm}} = \frac{\sum_{b=1}^B \mathbb I_{\{S_b\ge S_0\}} + 1}{B + 1}
\text{ \ and \ } \wh q_{\mathrm{perm}} = \mathbb I_{\{\wh p_{\mathrm{perm}}\le\alpha\}}, \text{ \ respectively.}
\]
Equivalently, a change is declared when $S_0 > \wh\zeta_\alpha$ where, with $r_\alpha=\lceil(B+1)(1-\alpha)\rceil$ 
and $S_{(1)} \le \cdots \le S_{(B)}$ denoting the order statistics of $
\{S_b\}_{b\in [B]}$, we set $\wh\zeta_\alpha = S_{(r_\alpha)} \cdot \mathbb{I}_{\{r_\alpha\le B\}} + \infty \cdot \mathbb{I}_{\{r_\alpha=B+1\}}$.

\paragraph{Joint calibration for adaptation to unknown sparsity.}
We calibrate TaRo.Scan, the combined procedure in Section~\ref{sec:adapt}, using a permutation-based minimum-$p$-value combination \citep{westfall1993resampling}. 
We proceed analogously as before, with independently drawn permutations $\pi_b, \, b \in [B]$. 
In the case of TaRo.QcScan, if an additional sample is available, we draw $\wt\pi_b$ independently.
Denoting the detector statistics evaluated on each permuted sample by $T_k^{j,(b)}(\wh\tau_k^{j,(b)}), \, j\in\{\Mc,\Qc\}$, with $b = 0$ indicating those computed on the original sample, let us write $S_{j,b}=\max_{k\in\mc D}T_k^{j,(b)}(\wh\tau_k^{j,(b)})$.
For each $j\in\{\Mc,\Qc\}$ and $b \in \{0,\ldots,B\}$, we define the normalised upper-tail rank as
\begin{align}
\label{eq:permutation:component:pvalue}
\wh p_{j,b}=\frac{1}{B + 1} \sum_{\ell=0}^{B} \mathbb I_{\{S_{j,\ell} \ge S_{j,b}\}}
\end{align}
and write $U_b=\min\{\wh p_{\Mc,b},\wh p_{\Qc,b}\}$.
We then derive the Monte Carlo permutation $p$-value and detection decision for TaRo.Scan, respectively, as
\begin{align}
\wh p_{\mathrm{joint}}
=\frac{\sum_{b=1}^{B}\mathbb I_{\{U_b\le U_0\}} + 1}{B + 1}
\text{ \ and \ }
\wh q = \mathbb I_{\{\wh p_{\mathrm{joint}}\le\alpha\}}. \nn
\end{align}
Since the component scores are compared through their ranks, this construction requires no scale balancing between different detector statistics, and is invariant under strictly increasing transformations of either component. 

Equivalently, we draw the thresholds for each component method: Set $m_\alpha = \lfloor (B+1)\alpha \rfloor$ and let $U_{(1)} \le \cdots \le U_{(B)}$
denote the ordered values of $\{U_b\}_{b\in[B]}$. Also for each $j\in\{\Mc,\Qc\}$, let $S_{j,(1)}\le\cdots\le S_{j,(B+1)}$ denote the
ordered values of all $B+1$ scores $\{S_{j,b}\}_{b=0}^{B}$ that include $S_{j, 0}$. When $m_\alpha\ge1$, set $r_\alpha=(B+1)(1 - U_{(m_\alpha)}) + 1$,
which is an integer in $[B+1]$, since each $\wh p_{j,b}$ is a multiple of
$1/(B+1)$. Then the thresholds $\wh\zeta_{j,\alpha} = S_{j,(r_\alpha)} \cdot \mathbb{I}_{\{m_\alpha\ge1\}} + \infty \cdot \mathbb{I}_{\{m_\alpha = 0\}}$
satisfy $\wh q=\max_{j\in\{\Mc,\Qc\}}\mathbb I_{\{S_{j,0}>\wh\zeta_{j,\alpha}\}}$,
even when ties are present.

\begin{prop}[Finite sample control on false detection]
\label[prop]{prop:permutation:level}
Suppose that under $q = 0$, $\{(\mbf x_t,Y_t)\}_{t\in[n]}$ is exchangeable. %
Then, for every $\alpha \in (0, 1)$,
\[
\p\{\wh p_{\mathrm{perm}}\le\alpha\}\le\alpha \text{ \ and \ }
\p\{\wh p_{\mathrm{joint}}\le\alpha\}\le\alpha.
\]
\end{prop}

These bounds require no moment assumption such as Assumptions~\ref{assum:heavy} or~\ref{a:weibull}. Since the Monte Carlo permutation $p$-values are always at least $1/(B+1)$, we should select $B$ so that $1/(B+1) \le \alpha$. For the change point estimator, if only one component reports a rejection, we select the corresponding estimate. If both do, we select the estimate from the component with the smaller marginal permutation $p$-value $\wh p_{j,0}$, and in the case of ties, we report that from TaRo.McScan by default.

\begin{rem}[Power under permutation calibration]
\label{rem:permutation:power}
The detection power guarantee for the proposed methods in combination with the permutation-based calibration remains an open problem.
One possible approach is to follow the framework of \citet{KBW22}, comparing a lower bound on the observed detector statistic with a high probability upper bound on its random permutation critical value under the alternative. The main challenge is to control the permuted statistics uniformly over locations and truncation candidates while accounting for data-driven truncation parameter selection, individual and joint rank-based calibrations, and Monte Carlo error. The bounds established in \citet{KBW22} for the specific $U$-statistics do not directly apply to these adaptively derived detector statistics. 
\end{rem}

\section{Simulation study}
\label{sec:sim}

We investigate the empirical performance of tail-robust covariance scanning methods through simulations. 
The implementation combining TaRo.McScan, TaRo.QcScan and TaRo.Scan algorithms with Lepskii's method for truncation parameter section (Section~\ref{sec:tau}) and permutation-based calibration (Section~\ref{sec:permutation}), is provided in the R package \texttt{tacos}, available on GitHub at \url{https://github.com/housenli/tacos}, see Appendix~\ref{app:implementation} for its complete description. 

In all experiments, we fix $p=300$ and $n\in\{200,\,400\}$. All the results are based on $1{,}000$ independent replicates per setting. For each replicate, we draw a support of size $\mathfrak{s}_\delta$ uniformly from $[p]$, fill it with independent standard Gaussian entries and rescale the resulting vector $\bm\delta$ to the prescribed norm $|\bm\delta|_2$. We consider $\mathfrak{s}_\delta\in\{1,\,2,\,4,\,8,\,16,\,32,\,64,\,128,\,256,\,300\}$. In the single-change setting ($q = 1$), we set $\cp=\lfloor0.4n\rfloor$, $\bm\beta_0=-\bm\delta/2$ and $\bm\beta_1=\bm\delta/2$. In the no-change setting ($q = 0$), the parameter vector is $\bm\beta_0 = -\bm\delta/2$ throughout. %
For tail index $a\ge 0$, we generate the design and noise independently of each other and independently across time as
\begin{align}
\mbf x_t \sim t_{p,\,2+2a}(\mbf 0,\sigma_X^2\mbf I_p)
\text{ \ and \ }
\vep_t \sim t_{1+a}(0,\sigma_\varepsilon),
\tag{ST}\label{eq:sim:st}
\end{align}
where the scale parameters $\sigma_X$ and $\sigma_\varepsilon$ are chosen such that the interquartile ranges of each design coordinate and the noise coincide with the interquartile range of the standard Gaussian distribution. The design and noise moments of orders $2+2\eps$ and $1+\eps$, respectively, are finite when $\eps<a$. 
Note that $a=\infty$ corresponds to the Gaussian scenario, where $\mbf x_t\sim\mc N_p(\mbf 0,\sigma_X^2\mbf I_p)$ and $\vep_t\sim\mc N(0,\sigma_\varepsilon^2)$. We specify the tail index $a$ and the norm of $\bm\delta$ for each experiment below. 

\subsection{Evaluation of data-adaptive tuning parameter selection}
\label{sec:sim:tuning}

\paragraph{Lepskii's method for the truncation parameter.}
We consider the single-change setting and apply TaRo.McScan and TaRo.QcScan with $\eps=1$ to estimate the change point, assuming successful detection (i.e.\ setting the detection threshold to zero). We take $a\in\{1,\,2,\,3,\,\infty\}$ in~\eqref{eq:sim:st} and $|\bm\delta|_2\in\{0.8,\,1.6\}$. 
We implement Lepskii's method as described in Section~\ref{sec:tau} with data-dependent choices of $\vartheta_{\min}$ and $\vartheta_{\max}$, see Appendix~\ref{app:implementation}. 
To benchmark its performance, we consider fixed grids of truncation factors $2^j$ for TaRo.McScan and $\sqrt p\,2^j$ for TaRo.QcScan, with $j \in \{-20,\ldots,6\}$. For each method, we select the \emph{oracle} truncation factor from the corresponding grid as the one that minimises the mean localisation error across the $1{,}000$ replicates. 

\begin{figure}[!ht]
\centering
\includegraphics[width=\linewidth]{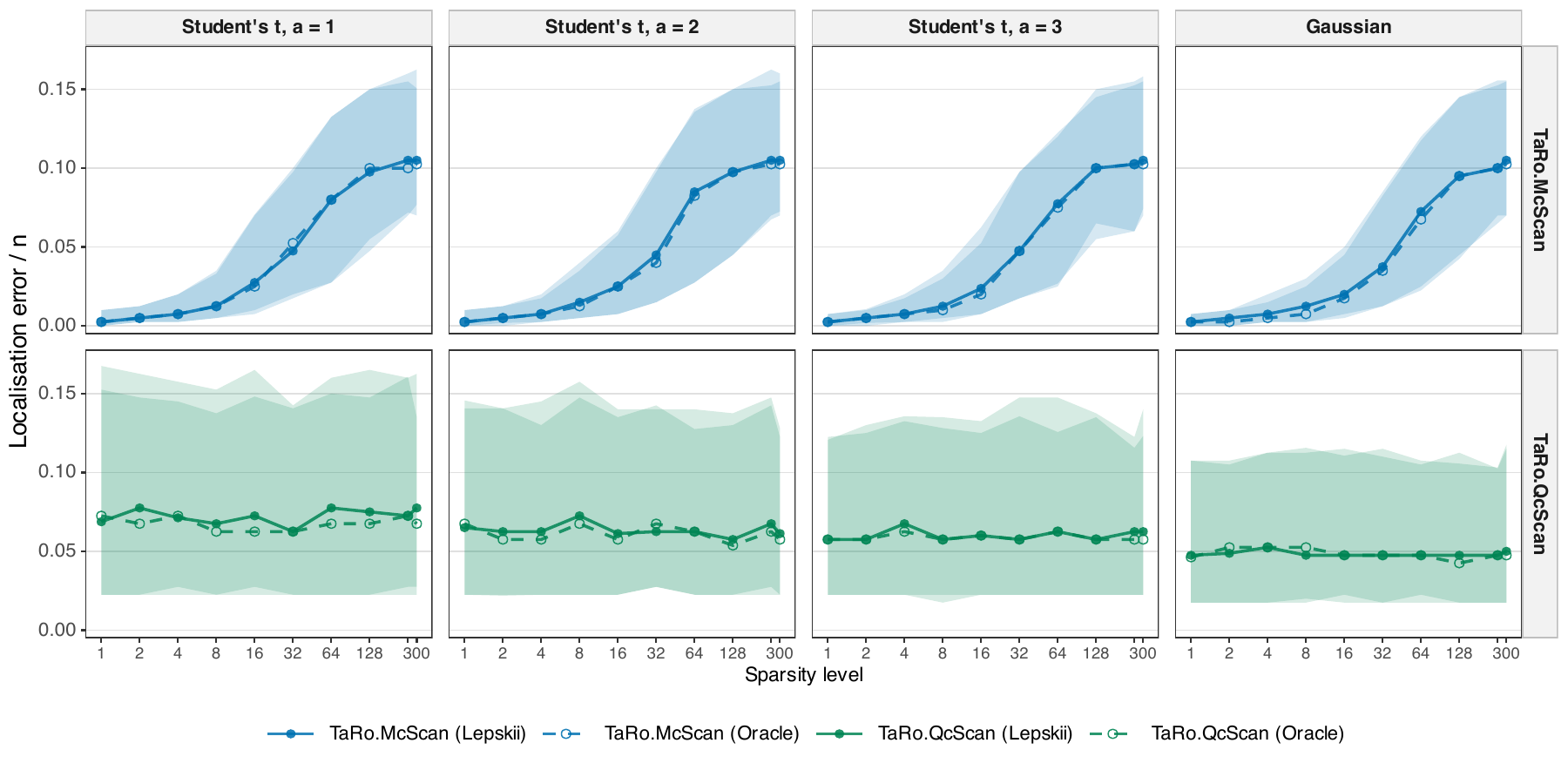}
\caption{Change point estimation errors returned by TaRo.McScan (top) and TaRo.QcScan (bottom, both applied with $\eps = 1$) in combination with Lepskii's method (solid with filled circle) and the oracle choice (dashed with open circle) of the truncation parameters; we set $n=400$, $p=300$ and $\cp=160$ with $|\bm\delta|_2=1.6$. Columns show Student's $t$ design and noise at $a=1,2,3$ and Gaussian design and noise ($a=\infty$) under~\eqref{eq:sim:st}. Points and curves show the median of $|\wh\cp-\cp|/n$ over $1{,}000$ replicates per setting, and ribbons span the first to third quartiles. 
The horizontal axis, on a $\log_2$ scale, indicates the sparsity level of $\bm\delta$.}
\label{fig:sim:lepskii}
\end{figure}

Figure~\ref{fig:sim:lepskii} compares Lepskii's method with the oracle choice for $n=400$ and $|\bm\delta|_2=1.6$ (see Figures~\ref{fig:sim:lepskii:one}--\ref{fig:sim:lepskii:three} in Appendix~\ref{app:supp:fig} for other combinations of $n$ and $\vert \bm\delta \vert_2$). For TaRo.McScan, the two median errors differ by at most two time stamps across all plotted settings while they jointly vary with the sparsity level $\mathfrak{s}_\delta$. For TaRo.QcScan, the median error varies little across the sparsity level within each panel. The two medians differ by at most two time stamps under Gaussianity and under Student's $t$ with $a\in\{2,3\}$. The largest difference is four time stamps at $a=1$, the heaviest-tailed setting. The nearly identical performance of the two selection rules supports the theoretical guarantees in Propositions~\ref{prop:lepski:mcscan} and~\ref{prop:lepski:qcscan}. With either tuning rule, median estimation errors are smaller for TaRo.McScan at the smaller sparsity levels and for TaRo.QcScan at the larger sparsity levels in all four distribution settings.

\paragraph{Permutation calibration of detection thresholds.}
We apply TaRo.McScan, TaRo.QcScan and TaRo.Scan with detection thresholds calibrated using the permutation procedure described in Section~\ref{sec:permutation}. We draw $B=500$ permutations and reapply Lepskii's method to each permuted dataset. We fix $\eps=1$ and consider $a\in\{1,\,\infty\}$ in~\eqref{eq:sim:st}.  
In the single-change setting, we set $|\bm\delta|_2=2$, while under the corresponding no-change setting, the constant regression coefficient has unit Euclidean norm.

\begin{figure}[!ht]
\centering
\includegraphics[width=\linewidth]{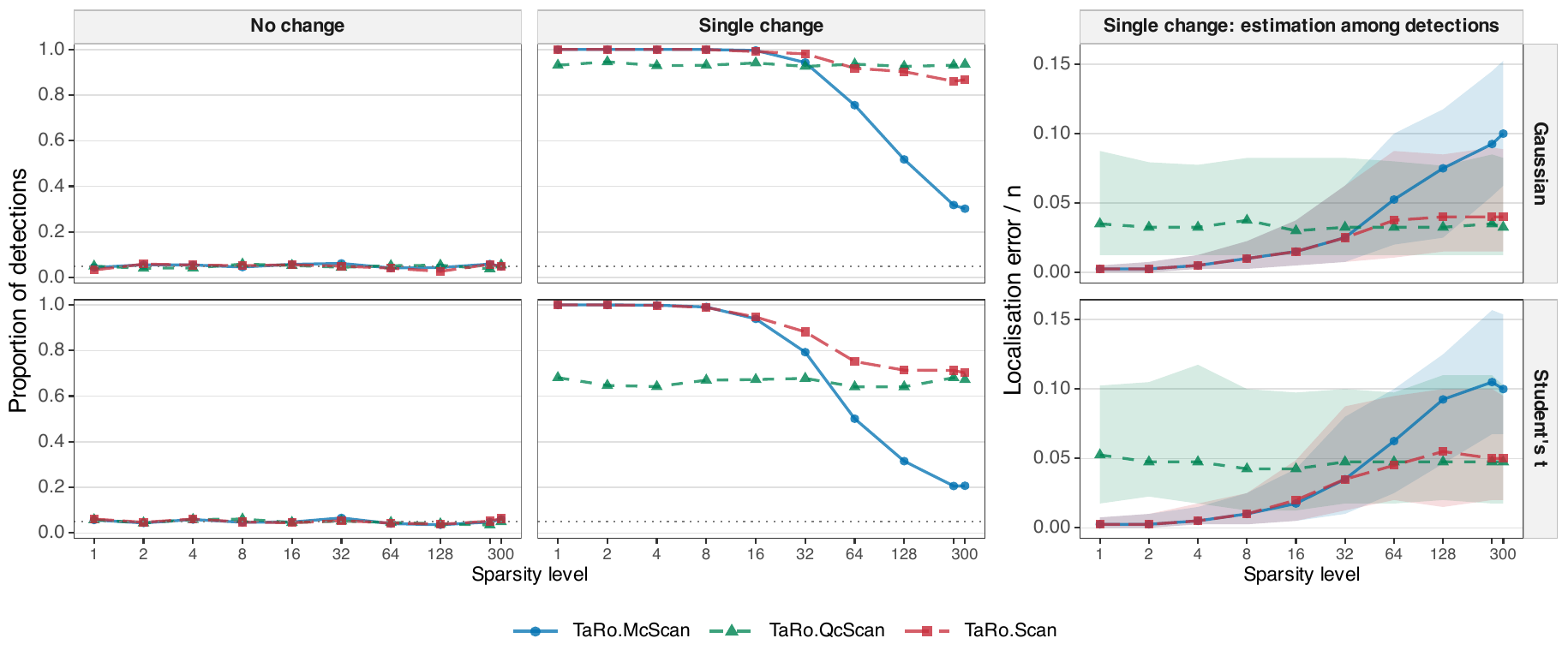}
\caption{Detection and estimation performance with permutation calibration at $\alpha=0.05$, based on $1{,}000$ replicates per setting with $n=400$ and $p=300$. 
All methods are applied with $\eps = 1$ and $B = 500$.
Rows show Gaussian (top) and Student's $t$ design and noise with $a = 1$ under~\eqref{eq:sim:st} (bottom). The left column shows false detection proportions in the no-change setting. The middle column shows detection power for a change at $\cp=160$ with $|\bm\delta|_2=2$. The dotted line marks the nominal level $\alpha$. The right column shows the median of $|\wh\cp-\cp|/n$ among detected replicates, with ribbons spanning the first to third quartiles. The horizontal axis, on a $\log_2$ scale, gives the sparsity level of $\bm\beta_0$ in the left and that of $\bm\delta$ in the middle and the right columns.}
\label{fig:sim:permutation}
\end{figure}

Figure~\ref{fig:sim:permutation} reports results for $n=400$ at level $\alpha=0.05$ (see Figure~\ref{fig:sim:permutation:additional} in \Cref{app:supp:fig} for other combinations of $n$ and $\alpha$). Under the null, the false detection proportions range from $2.7\%$ to $6.6\%$, consistent with the finite-sample control on false detection in \Cref{prop:permutation:level}. When there is a change, TaRo.McScan has near-unit power for sparse changes, with power declining as the support size increases. The power of TaRo.QcScan varies little with support size, ranging from $92.6\%$ to $94.6\%$ under Gaussianity and from $64.1\%$ to $68.1\%$ under Student's~$t$. TaRo.Scan closely tracks TaRo.McScan for sparse changes. For support sizes of at least $64$, TaRo.Scan has lower power than TaRo.QcScan under Gaussianity and higher power under Student's $t$. Conditional on detection, the median localisation error of TaRo.Scan is within three time stamps of the smaller of the two component medians.

\subsection{Comparison of change point estimators}
\label{sec:sim:comparison}

We compare TaRo.McScan, TaRo.QcScan and TaRo.Scan with the untruncated covariance scanning procedures (McScan, QcScan and OcScan; \citealp{cho2025covariance}), which are distinct from the procedures analysed in {Appendix~\ref{ss:expo:upper:full}}. Additionally, we also consider the change point estimation procedure for high-dimensional median regression (LLSS; \citealp{lee2018oracle})\footnote{The code is available at \url{https://github.com/yshin12/llss-2018-jasa}.} which proceeds in two steps: It first jointly estimates the segment-wise regression parameters and the change point via $\ell_1$-penalised median regression, and then further refines the change point estimate by minimising the check loss over the central $70\%$ of the sample; this restriction imposes upper bounds on the localisation error ($\lfloor0.25n\rfloor$ to the left and $\lceil0.45n\rceil$ to the right of the true change point $\cp =\lfloor 0.4n\rfloor$).
All the methods are supplied with the knowledge that exactly one change point exists, so that the comparison focuses on estimation accuracy. For the proposed tail-robust procedures, we consider a range of $\eps\in\{0.1,\,0.3,\,0.5,\,1\}$, and employ Lepskii's method to select the truncation level at each given~$\eps$. For TaRo.Scan, we select the component with the smaller marginal $p$-value from $500$ shared permutations, favouring TaRo.McScan on a tie, as described in Appendix~\ref{app:implementation}. This is equivalent to the procedure in Section~\ref{sec:permutation} applied with $\alpha=1$. 

\begin{figure}[!ht]
\centering
\includegraphics[width=\linewidth]{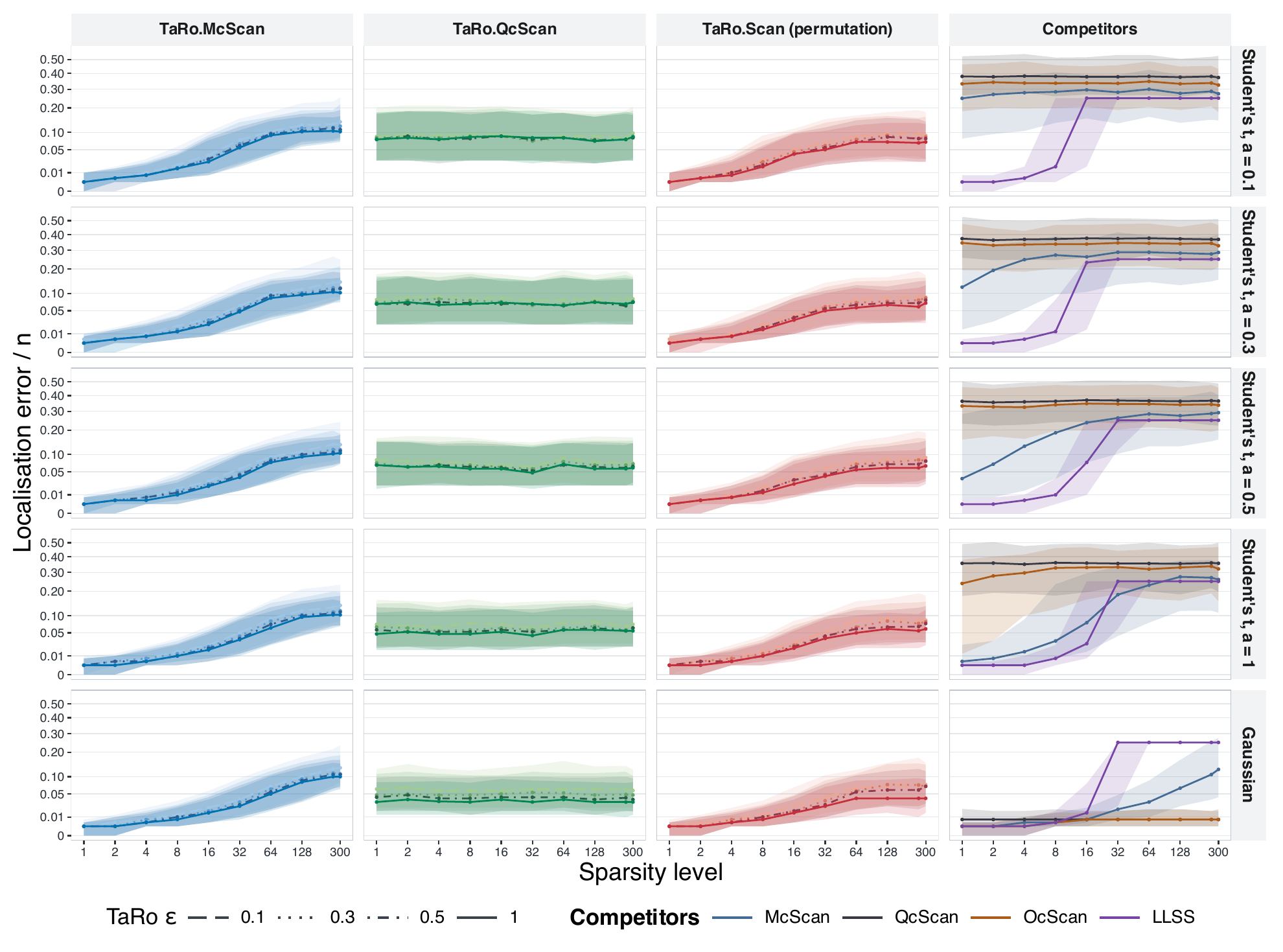}
\caption{Change point estimation errors when $n=400$, $p=300$ and $\cp=160$ with $|\bm\delta|_2=2$. Rows show Student's $t$ design and noise for $a\in\{0.1,0.3,0.5,1\}$ and Gaussian design and noise ($a=\infty$) under~\eqref{eq:sim:st}. The first three columns present the results of TaRo.McScan, TaRo.QcScan and TaRo.Scan, respectively, with TaRo.Scan using a permutation-based rule to select between its two component procedures.  
Line types distinguish the four values of $\eps$. The last column shows McScan, QcScan, OcScan and LLSS. Curves show the median of $|\wh\cp-\cp|/n$ across $1{,}000$ replicates per setting, and ribbons span the first to third quartiles. The horizontal axis, on a $\log_2$ scale, gives the sparsity level of $\bm\delta$. The vertical axis uses a square-root scale.}
\label{fig:sim:comparison}
\end{figure}

We take $|\bm\delta|_2\in\{2,\,4\}$ and $a\in\{0.1,\,0.3,\,0.5,\,1,\,\infty\}$ under~\eqref{eq:sim:st}. %
Figure~\ref{fig:sim:comparison} shows the results for $n=400$ and $|\bm\delta|_2 = 2$ (see Figures~\ref{fig:sim:comparison:add1}--\ref{fig:sim:comparison:add3} for other combinations of $n$ and $|\bm\delta|_2$).
TaRo.McScan estimates sparse jumps accurately, with median errors increasing as the support grows. TaRo.QcScan varies much less with support size and gives smaller errors than TaRo.McScan for the denser jumps. TaRo.Scan closely follows the better performed one between TaRo.McScan and TaRo.QcScan as the sparsity level varies. In the particular case of $\eps=1$, the median error of TaRo.Scan is at most six time stamps larger than the smaller of the two component medians across the plotted settings.

Among the four values of $\eps$ considered, $\eps=1$ attains the smallest median error, allowing for ties, in all $50$ settings for TaRo.McScan and TaRo.Scan and in $41$ settings for TaRo.QcScan. For TaRo.QcScan, the choice of $\eps$ matters more under Gaussianity. Across the four Student's $t$ settings, TaRo.Scan with $\eps=1$ has a smaller median error than all four competitors at every plotted support size of $16$ or more. LLSS is competitive for the sparsest jumps, and its median error rises sharply as support size increases. 
Under Gaussianity, we observe little gap between TaRo.McScan and the original McScan algorithms, but the performance discrepancy is larger between TaRo.QcScan and QcScan, the latter of which has a median error of three time stamps ($0.75\%$ of $n$) 
at the four largest support sizes, see also Appendices~\ref{app:smp:split} and \ref{app:mc}.
The relative underperformance of TaRo.QcScan may be attributed to the sample splitting, see also Remark~\ref{rem:smp:split}. 

\section{Application to US Census data}
\label{sec:app}

We analyse the United States (US) Census tract dataset constructed by \cite{card2008tipping} who investigated the existence of a \enquote{tipping point} in the dynamics of neighbourhood racial composition, whereby the white population of a tract declines substantially once the minority share (percentage) exceeds a critical threshold.
We formulate this problem as change point detection under a linear model. 
Specifically, within each metropolitan area and decade, we sort the $n$ tracts by their base-year minority share, $0\le Q_1\le\cdots\le Q_n\le100$, measured in percent, breaking ties by tract identifier.
Then $Y_t$, the ten-year change in the tract's non-Hispanic white population as a percentage of its total base-year population, is modelled as
\begin{align}
\E(Y_t \vert Q_t, \mbf x_t) = \mbf x_t^\top \bigl( \bm\beta_0 \cdot \mathbb I_{\{t \le \cp\}} + \bm\beta_1 \cdot \mathbb I_{\{t >\cp\}} \bigr), \quad t \in [n],
\label{eq:census:model}
\end{align}
The design vector $\mbf x_t$ includes an intercept, $18$ cubic $B$-spline basis terms with interior knots at the $j/16$ empirical quantiles of $Q_t$ for $j=1,\ldots,15$, and products of up to six distinct terms from the six original covariates and their squares
(unemployment rate, log of mean family income, share of single-unit housing units, share of vacant housing units, share of renter-occupied housing units, and share of workers commuting by public transport);
the nominal dimension is $p=2{,}528$. We drop degenerate columns and standardise the remaining non-intercept columns within each sample.
Under~\eqref{eq:census:model}, we regard $Q_\cp$ as the candidate tipping threshold.

This formulation largely follows \cite{lee2018oracle} who looked for a change point in a median regression model, with the important distinction that their model allows a change to occur in the intercept only while our model accommodates a change in the remaining regression parameters.
Also, their study focuses on the data collected in Chicago in the base year 1980, while the dataset covers three decades (1970--80, 1980--90 and 1990--2000) and $114$ metropolitan areas.
We perform change point analysis under the model~\eqref{eq:census:model} separately for the $331$ available metro--decade combinations. The sample size ranges from $100$ to $2{,}415$ tracts.
Tail-robust covariance scanning algorithms are applied with $\eps = 1$, data-driven truncation parameters (Section~\ref{sec:tau}) and permutation-based calibration (Section~\ref{sec:permutation}), see Appendix~\ref{app:implementation} for detail.
Figure~\ref{fig:tipping:taro} summaries the results for the individual tests. Figure~\ref{fig:tipping:taro:mult} in Appendix~\ref{app:app} presents the results from TaRo.Scan after adjusting for multiplicity across the $331$ city--decade tests.

\begin{figure}[!ht]
\centering
\includegraphics[width=\textwidth]{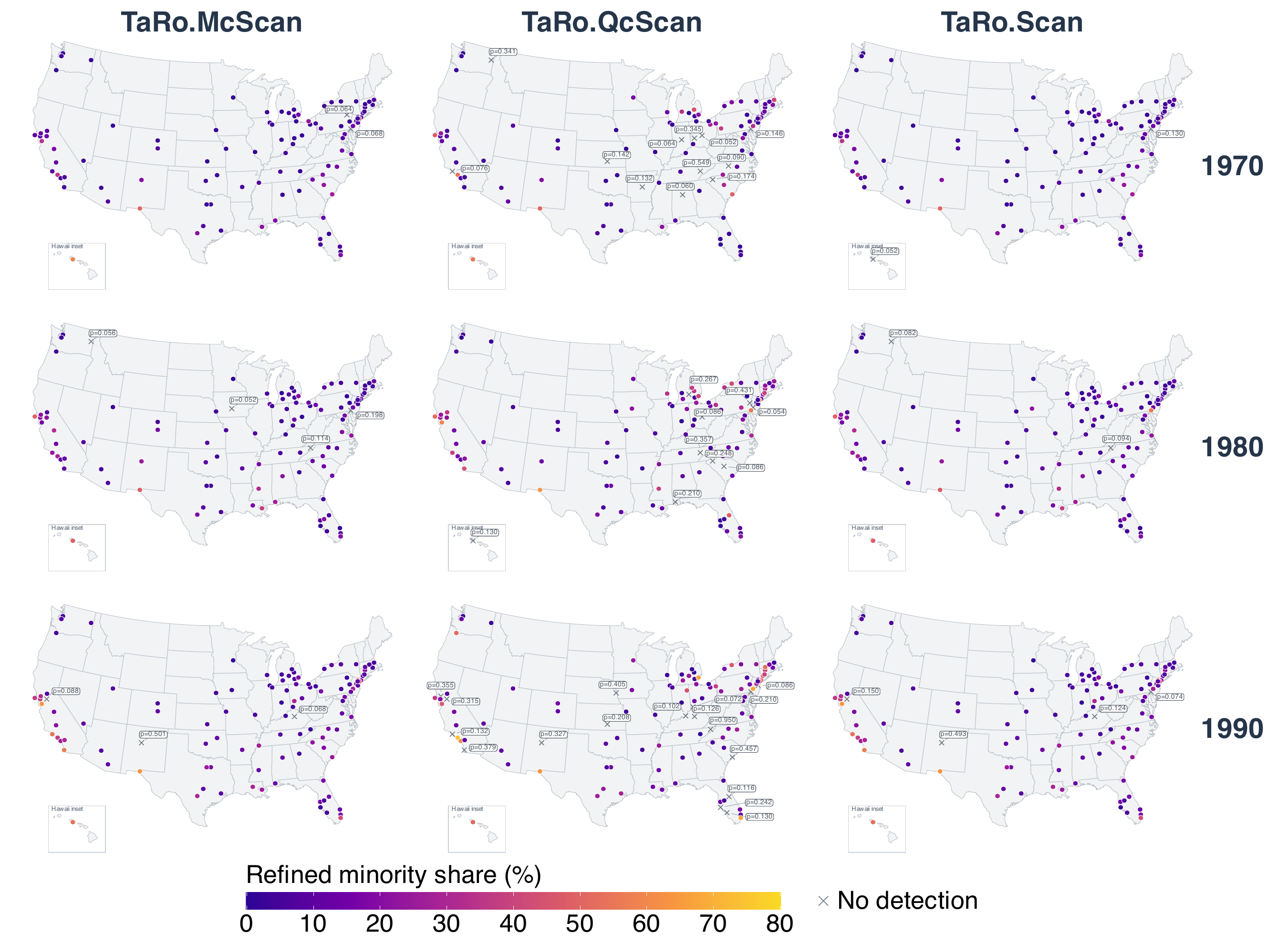}
\caption{Change point estimates for $331$ city--decade samples, with base years 1970, 1980 and 1990 in the rows and TaRo.McScan, TaRo.QcScan and TaRo.Scan in the columns. Detection thresholds are calibrated at level $\alpha = 0.05$ using $B = 500$ shared permutations, individually for each city--decade sample. %
Points mark representative city locations, with Hawaii shown in an inset.
Where a change point is detected, the colour indicates the observed minority-share percentage $Q_{\wh\cp}$ at the estimated split index $\wh\cp$.
Crosses mark non-detections, with the corresponding permutation $p$-values shown alongside.}
\label{fig:tipping:taro}
\end{figure}

TaRo.McScan detects changes more frequently than TaRo.QcScan in each decade, and TaRo.Scan manages to combine the detection results from the two methods tailored against different sparsity regimes.
Among samples with detections by both TaRo.McScan and TaRo.QcScan, the median absolute difference between their estimated minority shares is $4.0$, $5.9$ and $5.9$ percentage points across the three decades. TaRo.Scan selects TaRo.McScan in $317$ of its $323$ detections, including $183$ ties in the marginal permutation $p$-values.
Overall, Figure~\ref{fig:tipping:taro} illustrates geographic patterns in tipping behaviour, and suggests that there exists an upward temporal trend in the minority share percentages at which the neighbourhood racial composition undergoes a shift, which is in accordance with the findings of \cite{card2008tipping}.

\bibliographystyle{apalike}
\bibliography{ref}

\begin{thebibliography}{}

\bibitem[Adamczak and Lata{\oldl}a, 2012]{AdLa12}
Adamczak, R. and Lata{\oldl}a, R. (2012).
\newblock Tail and moment estimates for chaoses generated by symmetric random
  variables with logarithmically concave tails.
\newblock {\em Annales de l'Institut Henri Poincaré Probabilités et
  Statistiques}, 48(4):1103--1136.

\bibitem[Adamczak and Wolff, 2015]{adamczak2015concentration}
Adamczak, R. and Wolff, P. (2015).
\newblock Concentration inequalities for non-lipschitz functions with bounded
  derivatives of higher order.
\newblock {\em Probability Theory and Related Fields}, 162:531--586.

\bibitem[Bai and Perron, 1998]{bai1998estimating}
Bai, J. and Perron, P. (1998).
\newblock Estimating and testing linear models with multiple structural
  changes.
\newblock {\em Econometrica}, 66(1):47--78.

\bibitem[Benjamini and Hochberg, 1995]{benjamini1995controlling}
Benjamini, Y. and Hochberg, Y. (1995).
\newblock Controlling the false discovery rate: a practical and powerful
  approach to multiple testing.
\newblock {\em Journal of the Royal Statistical Society: Series B
  (Methodological)}, 57(1):289--300.

\bibitem[Benjamini and Yekutieli, 2001]{benjamini2001control}
Benjamini, Y. and Yekutieli, D. (2001).
\newblock The control of the false discovery rate in multiple testing under
  dependency.
\newblock {\em The Annals of Statistics}, 29(4):1165--1188.

\bibitem[Boucheron and Thomas, 2015]{boucheron2015tail}
Boucheron, S. and Thomas, M. (2015).
\newblock Tail index estimation, concentration and adaptivity.
\newblock {\em Electronic Journal of Statistics}, 9(2):2751--2792.

\bibitem[Card et~al., 2008]{card2008tipping}
Card, D., Mas, A., and Rothstein, J. (2008).
\newblock Tipping and the dynamics of segregation.
\newblock {\em The Quarterly Journal of Economics}, 123(1):177--218.

\bibitem[Carpentier and Kim, 2015]{carpentier2015adaptive}
Carpentier, A. and Kim, A. K.~H. (2015).
\newblock Adaptive and minimax optimal estimation of the tail coefficient.
\newblock {\em Statistica Sinica}, 25(3):1133--1144.

\bibitem[Cat{\~a}o et~al., 2025]{catao2025improved}
Cat{\~a}o, A., Resende, L., and Orenstein, P. (2025).
\newblock Improved concentration for mean estimators via shrinkage.
\newblock {\em arXiv preprint arXiv:2512.12750}.

\bibitem[Catoni, 2012]{catoni2012challenging}
Catoni, O. (2012).
\newblock Challenging the empirical mean and empirical variance: a deviation
  study.
\newblock {\em Annales de l'IHP Probabilit{\'e}s et Statistiques},
  48(4):1148--1185.

\bibitem[Cherapanamjeri et~al., 2022]{cherapanamjeri2022optimal}
Cherapanamjeri, Y., Tripuraneni, N., Bartlett, P., and Jordan, M. (2022).
\newblock Optimal mean estimation without a variance.
\newblock In {\em Conference on Learning Theory}, pages 356--357. PMLR.

\bibitem[Cho et~al., 2025]{cho2024detection}
Cho, H., Kley, T., and Li, H. (2025).
\newblock Detection and inference of changes in high-dimensional linear
  regression with non-sparse structures.
\newblock {\em Journal of the Royal Statistical Society Series B: Statistical
  Methodology}, 87(5):1528--1552.

\bibitem[Cho and Li, 2025]{cho2025covariance}
Cho, H. and Li, H. (2025).
\newblock Covariance scanning for adaptively optimal change point detection in
  high-dimensional linear models.
\newblock {\em Bernoulli (in press)}.

\bibitem[Cho and Owens, 2024]{cho2022high}
Cho, H. and Owens, D. (2024).
\newblock High-dimensional data segmentation in regression settings permitting
  temporal dependence and non-{G}aussianity.
\newblock {\em Electronic Journal of Statistics}, 18(1):2620--2664.

\bibitem[Cs\"{o}rgo and Horv{\'a}th, 1997]{csorgo1997limit}
Cs\"{o}rgo, M. and Horv{\'a}th, L. (1997).
\newblock {\em Limit Theorems in Change-point Analysis}.
\newblock John Wiley \& Sons Chichester.

\bibitem[Cui et~al., 2024]{cui2024robust}
Cui, X., Geng, H., Wang, Z., and Zou, C. (2024).
\newblock Robust estimation of high-dimensional linear regression with
  changepoints.
\newblock {\em IEEE Transactions on Information Theory}, 70(10):7297--7319.

\bibitem[Devroye et~al., 2016]{devroye2016sub}
Devroye, L., Lerasle, M., Lugosi, G., and Oliveira, R.~I. (2016).
\newblock Sub-{G}aussian mean estimators.
\newblock {\em The Annals of Statistics}, 44(6):2695--2725.

\bibitem[Einmahl and Li, 2008]{EiLi08}
Einmahl, U. and Li, D. (2008).
\newblock Characterization of {LIL} behavior in {B}anach space.
\newblock {\em Transactions of the American Mathematical Society},
  360(12):6677--6693.

\bibitem[Fan et~al., 2021]{fan2021shrinkage}
Fan, J., Wang, W., and Zhu, Z. (2021).
\newblock A shrinkage principle for heavy-tailed data: High-dimensional robust
  low-rank matrix recovery.
\newblock {\em The Annals of statistics}, 49(3):1239.

\bibitem[Gao and Wang, 2022]{gao2022sparse}
Gao, F. and Wang, T. (2022).
\newblock Sparse change detection in high-dimensional linear regression.
\newblock {\em arXiv preprint arXiv:2208.06326v2}.

\bibitem[Gin\'{e} et~al., 2000]{GiLaZi00}
Gin\'{e}, E., Lata{\oldl}a, R., and Zinn, J. (2000).
\newblock Exponential and moment inequalities for {$U$}-statistics.
\newblock In Gin{\'e}, E., Mason, D.~M., and Wellner, J.~A., editors, {\em
  {High Dimensional Probability II}}, volume~47, pages 13--38. Birkh\"{a}user,
  Boston, MA.

\bibitem[G\"{o}tze et~al., 2021]{GSS21}
G\"{o}tze, F., Sambale, H., and Sinulis, A. (2021).
\newblock Concentration inequalities for polynomials in
  {$\alpha$}-sub-exponential random variables.
\newblock {\em Electronic Journal of Probability}, 26:1--22.

\bibitem[Hampel, 1971]{hampel1971general}
Hampel, F.~R. (1971).
\newblock A general qualitative definition of robustness.
\newblock {\em The Annals of Mathematical Statistics}, 42(6):1887--1896.

\bibitem[Hemerik and Goeman, 2018]{HeGo18}
Hemerik, J. and Goeman, J. (2018).
\newblock Exact testing with random permutations.
\newblock {\em TEST}, 27(4):811--825.

\bibitem[Hoeffding, 1952]{Hoe52}
Hoeffding, W. (1952).
\newblock The large-sample power of tests based on permutations of
  observations.
\newblock {\em Ann. Math. Statistics}, 23:169--192.

\bibitem[Holm, 1979]{holm1979sequential}
Holm, S. (1979).
\newblock A simple sequentially rejective multiple test procedure.
\newblock {\em Scandinavian Journal of Statistics}, 6(2):65--70.

\bibitem[Huber, 1964]{huber1964robust}
Huber, P.~J. (1964).
\newblock Robust estimation of a location parameter.
\newblock {\em The Annals of Mathematical Statistics}, 35(1):73--101.

\bibitem[Hyt{\"o}nen et~al., 2018]{hytonen2018analysis}
Hyt{\"o}nen, T., Van~Neerven, J., Veraar, M., and Weis, L. (2018).
\newblock {\em Analysis in Banach Spaces: Volume II: Probabilistic Methods and
  Operator Theory}.
\newblock Springer.

\bibitem[Jiang et~al., 2023]{jiang2023robust}
Jiang, F., Wang, R., and Shao, X. (2023).
\newblock Robust inference for change points in high dimension.
\newblock {\em Journal of Multivariate Analysis}, 193:105114.

\bibitem[Kaul et~al., 2019]{kaul2019detection}
Kaul, A., Jandhyala, V.~K., and Fotopoulos, S.~B. (2019).
\newblock Detection and estimation of parameters in high dimensional multiple
  change point regression models via $\ell_1/\ell_0$ regularization and
  discrete optimization.
\newblock {\em arXiv preprint arXiv:1906.04396v1}.

\bibitem[Ke et~al., 2019]{ke2019user}
Ke, Y., Minsker, S., Ren, Z., Sun, Q., and Zhou, W.-X. (2019).
\newblock User-friendly covariance estimation for heavy-tailed distributions.
\newblock {\em Statistical Science}, 34(3):454--471.

\bibitem[Kim et~al., 2022]{KBW22}
Kim, I., Balakrishnan, S., and Wasserman, L. (2022).
\newblock Minimax optimality of permutation tests.
\newblock {\em The Annals of Statistics}, 50(1):225--251.

\bibitem[Kim and Ramdas, 2024]{KiRa24}
Kim, I. and Ramdas, A. (2024).
\newblock Dimension-agnostic inference using cross {U}-statistics.
\newblock {\em Bernoulli}, 30(1):683--711.

\bibitem[Kov{\'a}cs et~al., 2024]{kovacs2024optimistic}
Kov{\'a}cs, S., Li, H., Haubner, L., Munk, A., and B{\"u}hlmann, P. (2024).
\newblock Optimistic search: Change point estimation for large-scale data via
  adaptive logarithmic queries.
\newblock {\em Journal of Machine Learning Research}, 25(297):1--64.

\bibitem[Lata{\oldl}a, 2006]{Lat06}
Lata{\oldl}a, R. (2006).
\newblock Estimates of moments and tails of {G}aussian chaoses.
\newblock {\em The Annals of Probability}, 34(6):2315--2331.

\bibitem[Lee et~al., 2018]{lee2018oracle}
Lee, S., Liao, Y., Seo, M.~H., and Shin, Y. (2018).
\newblock Oracle estimation of a change point in high-dimensional quantile
  regression.
\newblock {\em Journal of the American Statistical Association},
  113(523):1184--1194.

\bibitem[Lee et~al., 2016]{lee2016lasso}
Lee, S., Seo, M.~H., and Shin, Y. (2016).
\newblock {The Lasso for high dimensional regression with a possible change
  point}.
\newblock {\em Journal of the Royal Statistical Society Series B: Statistical
  Methodology}, 78(1):193.

\bibitem[Lepskii, 1991]{lepskii1991problem}
Lepskii, O. (1991).
\newblock On a problem of adaptive estimation in gaussian white noise.
\newblock {\em Theory of Probability \& Its Applications}, 35(3):454--466.

\bibitem[Li et~al., 2026]{li2023robust}
Li, M., Chen, Y., Wang, T., and Yu, Y. (2026).
\newblock Robust mean change point testing in high-dimensional data with heavy
  tails.
\newblock {\em IEEE Transactions on Information Theory}, 72(1):571--609.

\bibitem[Liu et~al., 2022]{liu2022change}
Liu, B., Qi, Z., Zhang, X., and Liu, Y. (2022).
\newblock Change point detection for high-dimensional linear models: A general
  tail-adaptive approach.
\newblock {\em arXiv preprint arXiv:2207.11532}.

\bibitem[Liu et~al., 2021]{liu2021minimax}
Liu, H., Gao, C., and Samworth, R.~J. (2021).
\newblock Minimax rates in sparse, high-dimensional change point detection.
\newblock {\em The Annals of Statistics}, 49(2):1081--1112.

\bibitem[Lugosi and Mendelson, 2019a]{lugosi2019mean}
Lugosi, G. and Mendelson, S. (2019a).
\newblock Mean estimation and regression under heavy-tailed distributions: A
  survey.
\newblock {\em Foundations of Computational Mathematics}, 19(5):1145--1190.

\bibitem[Lugosi and Mendelson, 2019b]{lugosi2019sub}
Lugosi, G. and Mendelson, S. (2019b).
\newblock Sub-{G}aussian estimators of the mean of a random vector.
\newblock {\em The Annals of Statistics}, 47(2):783--794.

\bibitem[Minsker, 2018]{minsker2018sub}
Minsker, S. (2018).
\newblock Sub-{G}aussian estimators of the mean of a random matrix with
  heavy-tailed entries.
\newblock {\em The Annals of Statistics}, 46(6A):2871--2903.

\bibitem[Rinaldo et~al., 2021]{rinaldo2020localizing}
Rinaldo, A., Wang, D., Wen, Q., Willett, R., and Yu, Y. (2021).
\newblock Localizing changes in high-dimensional regression models.
\newblock In {\em International Conference on Artificial Intelligence and
  Statistics}, pages 2089--2097. PMLR.

\bibitem[Sambale, 2023]{sambale2023some}
Sambale, H. (2023).
\newblock Some notes on concentration for $\alpha$-subexponential random
  variables.
\newblock In {\em High Dimensional Probability IX: The Ethereal Volume}, pages
  167--192. Springer.

\bibitem[Sankararaman and Narayanaswamy, 2023]{sankararaman2023online}
Sankararaman, A. and Narayanaswamy, B. (2023).
\newblock Online heavy-tailed change-point detection.
\newblock In {\em Uncertainty in Artificial Intelligence}, pages 1815--1826.
  PMLR.

\bibitem[Vershynin, 2026]{Vershynin_2026}
Vershynin, R. (2026).
\newblock {\em High-Dimensional Probability: An Introduction with Applications
  in Data Science}.
\newblock Cambridge University Press, Cambridge, 2 edition.

\bibitem[Wang and Tsay, 2023]{wang2023rate}
Wang, D. and Tsay, R.~S. (2023).
\newblock Rate-optimal robust estimation of high-dimensional vector
  autoregressive models.
\newblock {\em The Annals of Statistics}, 51(2):846--877.

\bibitem[Wang et~al., 2021]{wang2021optimal}
Wang, D., Yu, Y., and Rinaldo, A. (2021).
\newblock Optimal covariance change point localization in high dimensions.
\newblock {\em Bernoulli}, 27(1):554--575.

\bibitem[Wang and Zhao, 2022]{wang2022optimal}
Wang, D. and Zhao, Z. (2022).
\newblock Optimal change-point testing for high-dimensional linear models with
  temporal dependence.
\newblock {\em arXiv preprint arXiv:2205.03880v1}.

\bibitem[Wang et~al., 2025]{wang2025quantile}
Wang, X., Liu, B., Zhang, X., and Liu, Y. (2025).
\newblock Efficient multiple change point detection and localization for
  high-dimensional quantile regression with heteroscedasticity.
\newblock {\em Journal of the American Statistical Association},
  120(550):976--989.

\bibitem[Westfall and Young, 1993]{westfall1993resampling}
Westfall, P.~H. and Young, S.~S. (1993).
\newblock {\em Resampling-Based Multiple Testing: Examples and Methods for
  p-Value Adjustment}.
\newblock John Wiley \& Sons, New York.

\bibitem[Whitehouse et~al., 2026]{WCMR26}
Whitehouse, J., Chugg, B., Martinez-Taboada, D., and Ramdas, A. (2026).
\newblock Nonasymptotic heavy-tailed mean estimation in smooth {B}anach spaces.
\newblock {\em Stochastic Processes and their Applications}, 198:Paper No.
  104959.

\bibitem[Xu et~al., 2024]{xu2024change}
Xu, H., Wang, D., Zhao, Z., and Yu, Y. (2024).
\newblock Change-point inference in high-dimensional regression models under
  temporal dependence.
\newblock {\em The Annals of Statistics}, 52(3):999--1026.

\bibitem[Yang et~al., 2025]{yang2025robust}
Yang, Z., Zhang, L., Sun, S., and Liu, B. (2025).
\newblock Robust change point detection for high-dimensional linear models with
  tolerance for outliers and heavy tails.
\newblock {\em Canadian Journal of Statistics}, 53(1):e11826.

\bibitem[Yu and Chen, 2022]{yu2022robust}
Yu, M. and Chen, X. (2022).
\newblock A robust bootstrap change point test for high-dimensional location
  parameter.
\newblock {\em Electronic Journal of Statistics}, 16(1):1096--1152.

\bibitem[Zhou et~al., 2026]{zhou2026minimax}
Zhou, K., Zhang, X., Zhang, W., and Wang, D. (2026).
\newblock Minimax optimal robust sparse regression with heavy-tailed designs: A
  gradient-based approach.
\newblock {\em arXiv preprint arXiv:2601.05669}.

\end{thebibliography}

\clearpage

\appendix


\setlength{\parindent}{0pt}

\numberwithin{equation}{section}
\numberwithin{figure}{section}
\numberwithin{table}{section}
\numberwithin{thm}{section}

\pdfbookmark[0]{Appendix}{appendix}

\begin{center}
\Large
Appendix to \enquote{Tail-robust change point detection and estimation in high-dimensional regression} \\ by Haeran Cho and Housen Li
\end{center}

\section{Exponentially decaying tail regime}
\label{ss:expo:upper:full}

Complementing Section~\ref{sec:poly:upper}, we analyse a no-truncation variant of the two algorithms proposed in Sections~\ref{sec:poly:sparse} and~\ref{sec:poly:dense} under the following tail assumption:

\begin{assum}[Exponentially decaying tail] %
\label[assum]{a:weibull}
\leavevmode
Let $\lVert \cdot \rVert_{\psi_\kappa}$ denotes the Orlicz quasi-norm associated with the function $\psi_\kappa(x) = \exp(x^\kappa)-1$.
There exist constants $\omega, \sigma \in (0, \infty)$ and $\kappa \in (0, 2]$, and a non-negative definite matrix $\bm\Sigma \in \R^{p \times p}$, such that:
\begin{enumerate}[itemsep = 0pt, label = (\roman*)]
\item
$\mbf x_t = \bm\Sigma^{1/2}\mbf v_t$ where $\E(\mbf v_t) = \mbf 0$, $\Cov(\mbf v_t) = \mbf I$ and $\max_{i \in [p]} \Vert v_{it} \Vert_{\psi_\kappa} \le \omega$ for all $t$.
Also, the coordinates of $\mbf v_t = (v_{1t}, \ldots, v_{pt})^\top$ are independent.

\item $\E(\vep_t) = 0$ and $\sigma^{-1} \Vert \vep_t \Vert_{\psi_{\kappa}} \le \omega$ for all $t$.

\item
The sequences $\{\mbf x_t\}_{t \in [n]}$ and $\{\vep_t\}_{t \in [n]}$ are independent, mutually and serially.
\end{enumerate}
\end{assum}
This assumption covers the Gaussian setting considered in \citet{cho2025covariance} as a special case. 
Under Assumption~\ref{a:weibull}, which is strictly stronger than Assumption~\ref{assum:heavy}, we set $\eps = 1$ and all truncation parameters at $\infty$ (i.e.\ no truncation is applied) in applying the algorithms from Sections~\ref{sec:poly:sparse} and~\ref{sec:poly:dense}; we refer to them as TaRo.McScan-NT and TaRo.QcScan-NT, respectively. Both methods, derived from Algorithm~\ref{alg:cscan}, are closely related to, but distinct from, their counterparts McScan and QcScan in \citet{cho2025covariance}. In Gaussian scenarios, TaRo.McScan-NT performs comparably to McScan, whereas TaRo.QcScan-NT exhibits slightly inferior localisation performance relative to QcScan, mainly due to sample splitting, see the simulation results in Appendices~\ref{app:smp:split} and~\ref{app:mc}.

\begin{thm}[Consistency and estimation rate of TaRo.McScan-NT]
\label{thm:exp:mcscan}
Assume that $\{(\mbf x_t, Y_t)\}_{t\in[n]}$ is from the model~\eqref{eq:amoc}, and let Assumption~\ref{a:weibull} hold. 
Suppose either that $q = 1$ and
\begin{align}
\label{eq:sparse:exp:dlb}
\vert \bm\Sigma\bm\delta \rvert_\infty^2 \Delta \ge c_0 (\omega^2 \bar{\sigma}_X \Psi)^2 (\log(p\log(n)))^{\frac{4}{\kappa}},
\end{align}
or that there is no change point ($q = 0$ and $\cp = n$).
Then, TaRo.McScan-NT applied with $\rho \in (5/6, 1)$ and the threshold $\zeta_{\Mc} \asymp \omega^2 \bar{\sigma}_X \Psi (\log(p\log(n)))^{\frac{2}{\kappa}}$, outputs $(\wh q_{\Mc}, \wh \cp_{\Mc})$ which satisfies
\begin{align*}
\p\l\{ \wh q_{\Mc} = q \, ; \, \vert \wh\cp_{\Mc} - \cp \vert \le 
c_1 \l[ \frac{\omega^4 \bar{\sigma}_X^2 \Psi^2 \log(p\log(n))}{\vert \bm\Sigma \bm\delta \vert_\infty^2} \vee \frac{\omega^2 \bar{\sigma}_X \Psi (\log(p\log(n)))^{\frac{2}{\kappa}}}{\vert \bm\Sigma \bm\delta \vert_\infty} \r] \r\} 
\\
\ge 1 - c_2(p\log(n))^{-1}, 
\end{align*}
for some constants $c_i \in (0, \infty), \, 0 \le i \le 2$, which depend only on $\kappa$ and $\rho$. 
\end{thm}

\begin{thm}[Consistency and estimation rate of TaRo.QcScan-NT]
\label[thm]{th:ds:wb}
Assume that $\{(\mbf x_t, Y_t)\}_{t\in[n]}$ and $\{(\wt{\mbf x}_t, \wt{Y}_t)\}_{t \in [n]}$ are two independent samples from the model~\eqref{eq:amoc}, and let Assumption~\ref{a:weibull} hold. Suppose either that $q = 1$ and
\begin{align}\label{e:snr:d}
\l\lvert\bm\Sigma \bm\delta\r\rvert_2^2\Delta \ge c_0 \omega^4\Psi^2  \lVert\bm\Sigma\rVert_{\text{F}} (\log\log(n))^{\frac{4}{\kappa}},
\end{align}
or that there is no change point ($q = 0$ and $\cp = n$). 
Then, TaRo.QcScan-NT applied with $\rho \in (5/6, 1)$ and the threshold
$\zeta_{\Qc} \asymp \omega^4\Psi^2  \lVert\bm\Sigma\rVert_{\text{F}} (\log\log(n))^{\frac{4}{\kappa}}$,
outputs $(\wh q_{\Qc}, \wh \cp_{\Qc})$ which satisfies 
\begin{multline*}
\p\l\{ \wh q_{\Qc} = q \, ; \, \vert \wh\cp_{\Qc} - \cp \vert \le c_1\l[\frac{\omega^4\Psi^2 \lVert\bm\Sigma\rVert (\log\log(n))^{\frac{4}{\kappa}}}{\vert \bm\Sigma \bm\delta \vert_2^{2}}\,\vee\,
\frac{\omega^8\Psi^4  \lVert\bm\Sigma\rVert_{\text{F}}^2 (\log\log(n))^{\frac{8}{\kappa}}}{\Delta\lvert\bm\Sigma\bm\delta\rvert_2^4}\r] \r\} \\
 \ge 1 -  c_2 \bigl(\log(n)\bigr)^{-1},
\end{multline*}
for some constants $c_i \in (0,\infty), \, 0 \le i \le 2$, which depend only on $\kappa$ and $\rho$.
\end{thm}

Detection boundaries in Theorems~\ref{thm:exp:mcscan} and~\ref{th:ds:wb} match the Gaussian benchmark rates reported in Table~\ref{tab:gauss} only up to logarithmic factors, in the respective sparsity regimes even when $\kappa = 2$.
Note that the benchmarks are attained by the methods which trim off the boundaries of the search interval with a trimming parameter, say $\varpi$, that is logarithmic in $n$ and $p$, which pre-supposes the knowledge that $\Delta > \varpi$.
In Proposition~\ref{thm:exp:mcscan:refine} and Theorem~\ref{th:ds:wb:sharp} of Appendix~\ref{app:refine:log}, we propose suitable trimming parameters for TaRo.McScan-NT and TaRo.QcScan-NT, respectively, with which the Gaussian benchmarks are recovered. See Appendices~\ref{app:smp:split} and~\ref{app:mc} for empirical evidence of the benefits of boundary trimming.
This re-iterates the benefit of the data truncation applied in TaRo.McScan and TaRo.QcScan algorithms, which adaptively weighs down the contribution from the boundaries and (nearly) recovers the Gaussian benchmarks under considerably weaker conditions without any trimming.

\clearpage

\section{Proofs}\label{app:proof}

\subsection{Preliminary lemmas}

\begin{lem}[Bernstein's inequality; Theorem~2.9.5 of \citealp{Vershynin_2026}] 
\label{lem:bernstein}
Let $X_1, \ldots, X_n$ be independent, mean zero random variables such that $\left|X_i\right| \leq K$ for all $i$, and write $v^2=\sum_{i=1}^n \E \l(X_i^2\r)$. Then, for every $z \geq 0$, we have
$$
\p\left\{\left|\sum_{i=1}^n X_i\right| \geq z\right\} \leq 2 \exp \left(-\frac{z^2 / 2}{v^2+K z / 3}\right).
$$
For the corresponding one-sided tail bound, the factor \(2\) on the right-hand side can be omitted.
\end{lem}

The next result follows from a Bernstein-type exponential inequality for canonical $U$-statistics \citep{GiLaZi00}.

\begin{lem}[Inner product of independent, bounded and centred random vectors]
\label[lem]{lem:inner:prod}
Let $\bm\xi_1,\ldots,\bm\xi_n$ and $\wt{\bm\xi}_1,\ldots,\wt{\bm\xi}_n$ be two independent copies of independent random vectors in $\R^p$. 
Assume that
\[
\E[\bm\xi_i] =0 \text{ \ and \ }
\lvert\bm\xi_i\rvert_2\le K, \quad i \in [n],
\]
and for $\mbf w, \wt{\mbf w} \in \R^n$ with $\mbf w=(w_1,\ldots,w_n)^\top$ and $\wt{\mbf w} =(\wt{w}_1,\ldots,\wt{w}_n)^\top$, define
\[
\bm\Gamma = \sum_{i = 1}^n w_i^2\E[\bm\xi_i \bm\xi_i^\top] \quad\text{and}\quad \wt{\bm\Gamma} = \sum_{i = 1}^n \wt{w}_i^2\E[\bm\xi_i \bm\xi_i^\top].
\]
Then there exist universal constants $C_U, c_U\in(0,\infty)$ such that, for $z\ge 0$,
\begin{align*}
& \p\l\{\Bigl\lvert\Bigl\langle \sum_{i=1}^n w_i\bm\xi_i,\sum_{i=1}^n\wt{w}_i\wt{\bm\xi}_i\Bigr\rangle\Bigr\rvert\ge z\r\}
\\
\le & \,
C_U\exp\left[
-c_U\min\left\{
\frac{z^2}{\tr(\bm\Gamma \wt{\bm\Gamma})},
\frac{z}{\sqrt{\|\bm\Gamma\| \|\wt{\bm\Gamma}\|}},
\frac{z^{2/3}}{
\max\left(K^2|\wt{\mathbf w}|_\infty^2\|\bm\Gamma\|, K^2|\mathbf w|_\infty^2\|\wt{\bm\Gamma}\|\right)^{1/3}
},
\frac{z^{1/2}}{K |\mathbf w|_\infty^{1/2} |\wt{\mathbf w}|_\infty^{1/2}}
\right\}
\right].
\end{align*}
If $\mbf w = \wt{\mbf w}$, it further simplifies to
\[
\p\l\{\Bigl\lvert\Bigl\langle \sum_{i=1}^n w_i\bm\xi_i,\sum_{i=1}^n w_i\wt{\bm\xi}_i\Bigr\rangle\Bigr\rvert\ge z\r\}
\le
C_U\exp\left(
-c_U\min\left\{
\frac{z^2}{\tr(\bm\Gamma^2)},\,
\frac{z}{\lVert\bm\Gamma\rVert},\,
\frac{z^{1/2}}{K\lvert\mbf w\rvert_{\infty}}
\right\}
\right).
\]
\end{lem}

\begin{proof}
Define kernels $ h_{ij}(\mbf x,\mbf y)=w_i\wt{w}_j\langle \mbf x, \mbf y\rangle$ for $\mbf x,\mbf y\in\R^p$, and set
\[
Z
:=
\left\langle
\sum_{i=1}^n w_i\bm\xi_i,\,
\sum_{j=1}^n \wt{w}_j\wt{\bm\xi}_j
\right\rangle
=
\sum_{i=1}^n\sum_{j=1}^n h_{ij}(\bm\xi_i,\wt{\bm\xi}_j).
\]
Since $\E[\bm\xi_i]=0$ and
$\E[\wt{\bm\xi}_j]=0$, the kernels $h_{i,j}(\cdot, \cdot)$ are canonical, i.e.\ for
fixed $\mbf x,\mbf y\in\mathbb R^p$,
\begin{align*}
\E[h_{ij}(\bm\xi_i,\mbf y)] &
=
w_i\wt{w}_j\langle \E[\bm\xi_i],\mbf y\rangle
=
0, \\
\text{and}\quad \E[h_{ij}(\mbf x,\wt{\bm\xi}_j)] &
=
w_i\wt{w}_j\langle \mbf x,\E[\wt{\bm\xi}_j]\rangle
=
0.
\end{align*}

By Theorem~3.3 of \citet{GiLaZi00}, there exist universal constants $C_U,c_U\in(0,\infty)$ such that
\begin{align}\label{e:ad:ineq}
\p\{|Z|\ge z\}
\le
C_U\exp\left(
-c_U\min\left\{
\frac{z^2}{\mathsf C^2},
\frac{z}{\mathsf D},
\frac{z^{2/3}}{\mathsf B^{2/3}},
\frac{z^{1/2}}{\mathsf A^{1/2}}
\right\}
\right),
\end{align}
where 
\begin{align*}
\mathsf A
& =
\max_{i,j\in[n]}
\sup_{\lvert \mbf x\rvert_2\le K, \lvert \mbf y\rvert_2\le K}
\lvert h_{ij}(\mbf x,\mbf y)\rvert ,\\
\mathsf B^2 &
=
\max\left\{\max_{j\in[n]}
\sup_{ \lvert \mbf y\rvert_2\le K}
\sum_{i=1}^n
\E [h_{ij}^2(\bm\xi_i,\mbf y)],
\,
\max_{i\in[n]}\sup_{\lvert \mbf x\rvert_2\le K}
\sum_{j=1}^n
\E [h_{ij}^2(\mbf x,\wt{\bm\xi}_j)]
\right\}, \\
\mathsf C^2 &
=
\sum_{i=1}^n\sum_{j=1}^n
\E [h_{ij}^2(\bm\xi_i,\wt{\bm\xi}_j)], \\
\mathsf D &
=
\sup
\l\{
\E\biggl[\sum_{i=1}^n\sum_{j=1}^n
h_{ij}(\bm\xi_i,\wt{\bm\xi}_j)
f_i(\bm\xi_i)g_j(\wt{\bm\xi}_j)\biggr]
:
\sum_{i=1}^n\E[ f_i^2(\bm\xi_i)]\le1,\ 
\sum_{j=1}^n\E[ g_j^2(\wt{\bm\xi}_j)]\le1
\r\}.
\end{align*}

We now bound these four quantities. Clearly, 
\[
\mathsf A
\le
K^2|\mathbf w|_\infty |\wt{\mathbf w}|_\infty.
\]
For the quantity $\mathsf B$, if $\lvert \mbf y \rvert_2\le K$, then 
\begin{align*}
\sum_{i=1}^n
\E [h_{ij}^2(\bm\xi_i,\mbf y)]
=
\wt{w}_j^2
\sum_{i=1}^n
w_i^2
\E[\langle \bm\xi_i,\mbf y\rangle^2] 
=
\wt{w}_j^2 \mbf y^\top\bm\Gamma \mbf y 
\le
K^2|\wt{\mathbf w}|_\infty^2\|\bm\Gamma\|.
\end{align*}
By the symmetry of $h_{ij}(\cdot, \cdot)$, we have 
\[
\mathsf B^2
\le
K^2 \max\l\{ |\wt{\mathbf w}|_\infty^2\|\bm\Gamma\|, |\mathbf w|_\infty^2\|\wt{\bm\Gamma}\| \r\}.
\]

Next, by independence of
$\bm\xi_i$ and $\wt{\bm\xi}_j$,
\begin{align*}
\mathsf C^2
=
\sum_{i=1}^n\sum_{j=1}^n
w_i^2\wt{w}_j^2
\E[\langle \bm\xi_i,\wt{\bm\xi}_j\rangle^2]  
=
\sum_{i=1}^n\sum_{j=1}^n
w_i^2\wt{w}_j^2
\tr\left\{
\E[\bm\xi_i\bm\xi_i^\top]
\E[\wt{\bm\xi}_j\wt{\bm\xi}_j^\top]
\right\}  
=
\tr(\bm\Gamma \wt{\bm\Gamma}).
\end{align*}

Finally, consider $\mathsf D$, and let $f_i$ and $g_j$ be measurable functions from $\R^p$ to $\R$ satisfying
\[
\sum_{i=1}^n\E [f_i^2(\bm\xi_i)]\le1,
\qquad
\sum_{j=1}^n\E [g_j^2(\wt{\bm\xi}_j)]\le1.
\]
Define
\[
\mbf u
=
\sum_{i=1}^n
w_i\E[\bm\xi_i f_i(\bm\xi_i)],
\qquad
\mbf v
=
\sum_{j=1}^n
\wt{w}_j\E[\wt{\bm\xi}_j g_j(\wt{\bm\xi}_j)].
\]
Then
\[
\E\biggl[\sum_{i=1}^n\sum_{j=1}^n
h_{ij}(\bm\xi_i,\wt{\bm\xi}_j)
f_i(\bm\xi_i)g_j(\wt{\bm\xi}_j)\biggr]
=
\langle \mbf u,\mbf v\rangle .
\]
For every $\mbf a\in\mathbb R^p$, by the Cauchy--Schwarz inequality,
\begin{align*}
\langle \mbf a,\mbf u\rangle^2
=
\left(
\sum_{i=1}^n
w_i\E\left[\langle \mbf a,\bm\xi_i\rangle f_i(\bm\xi_i)\right]
\right)^2 
\le
\left(
\sum_{i=1}^n
w_i^2\E[\langle \mbf a,\bm\xi_i\rangle^2]
\right)
\left(
\sum_{i=1}^n
\E [f_i^2(\bm\xi_i)]
\right)
\le
\mbf a^\top\bm\Gamma \mbf a.
\end{align*}
Similarly, 
\(
\langle \mbf a,\mbf v\rangle^2
\le
\mbf a^ \top\wt{\bm\Gamma} \mbf a\) for
\(\mbf  a\in\mathbb R^p .
\)
Then, 
\[
\mbf u^\top\bm\Gamma^\dagger \mbf u\le1,
\qquad
\mbf v^\top\wt{\bm\Gamma}^\dagger \mbf v\le1,
\]
where $\dagger$ denotes the Moore--Penrose inverse. Therefore, 
\[
|\langle \mbf u, \mbf v\rangle|
=
\left|
\left\langle
(\bm\Gamma^{\dagger})^{{1}/{2}} \mbf u,\,
\bm\Gamma^{1/2} \wt{\bm\Gamma}^{1/2} (\wt{\bm\Gamma}^{\dagger})^{{1}/{2}} \mbf v
\right\rangle
\right|
\le
\|\bm\Gamma\|^{1/2} \|\wt{\bm\Gamma}\|^{1/2}.
\]
Taking the supremum over all measurable $f_i,g_j$ gives
\[
\mathsf D\le \|\bm\Gamma\|^{1/2} \|\wt{\bm\Gamma}\|^{1/2}.
\]

Combining these estimates with~\eqref{e:ad:ineq} gives
\begin{align*}
& \p\{|Z|\ge z\}
\\
\le & \,
C_U\exp\left[
-c_U\min\left\{
\frac{z^2}{\tr(\bm\Gamma \wt{\bm\Gamma})},
\frac{z}{\sqrt{\|\bm\Gamma\| \|\wt{\bm\Gamma}\|}},
\frac{z^{2/3}}{
\max\left(K^2|\wt{\mathbf w}|_\infty^2\|\bm\Gamma\|, K^2|\mathbf w|_\infty^2\|\wt{\bm\Gamma}\|\right)^{1/3}
},
\frac{z^{1/2}}{K |\mathbf w|_\infty^{1/2} |\wt{\mathbf w}|_\infty^{1/2}}
\right\}
\right].
\end{align*}
When $\mbf w= \wt{\mbf w}$, the third term is redundant since
\[
\frac{z^{2/3}}{
\left(K^2|\mathbf w|_\infty^2\|\bm\Gamma\|\right)^{1/3}
}
=
\left[
\frac{z}{\|\bm\Gamma\|}
\left(
\frac{z^{1/2}}{K|\mbf w|_\infty}
\right)^2
\right]^{1/3} \ge
\min\left\{
\frac{z}{\|\bm\Gamma\|},
\frac{z^{1/2}}{K|\mbf w|_\infty}
\right\}.
\]
\end{proof}

\begin{lem}[Hanson--Wright inequality; Theorem 2.1 of \citealp{sambale2023some}]
\label{lem:sambale}
For any $\alpha \in (0, 2]$, let $\eta_1,\ldots,\eta_m$ be independent, centered random variables such that $\Vert \eta_i \Vert_{\psi_\alpha} \le K$ for every $i$, and let $\mbf A = [a_{ij}]_{i, j = 1}^m$ be a matrix.
Then, for every $z \geq 0$, with $\bm\eta = (\eta_1, \ldots, \eta_m)^\top$,
\[ 
\p\l( \l\vert \bm\eta^\top \mbf A \bm\eta - \E[\bm\eta^\top \mbf A \bm\eta] \r\vert \ge z \r) \le 2\exp\!\l[ -\frac{1}{C_\alpha} \min\l\{ \frac{z^2}{K^4\Vert \mbf A\Vert_{\text{F}}^2}, \, \l( \frac{z}{K^2\Vert \mbf A\Vert } \r)^{\frac{\alpha}{2}} \r\} \r]. 
\]
\end{lem}

\begin{proof}
Observe that 
$$ 
\bm\eta^\top \mbf A \bm\eta  =  \bm\eta^\top \frac{\mbf A + \mbf A^\top}{2} \bm\eta.
$$
Thus, the assertion follows from Theorem 2.1 of \citet{sambale2023some} using the symmetric matrix $({\mbf A + \mbf A^\top})/{2}$.
\end{proof}

\begin{rem}
The tail probability bound in Lemma~\ref{lem:sambale} can be sharpened, see Corollary~1.4 in \citet{GSS21} for $\alpha \in (0,1]$, and Theorem~3.2 in \citet{AdLa12} for $\alpha \in [1,2]$. 
\end{rem}

\begin{lem}
\label[lem]{lem:eps:moment}
Suppose Assumption~\ref{assum:heavy} hold, Let $\Psi = \max_{j \in \{0, 1\}} \vert \bm\Sigma^{1/2} \bm\beta_j \vert_2 + \sigma$, and $\bar{\sigma}_X = \max_{i \in [p]} \Vert X_{it} \Vert_2$. Then:
\begin{enumerate}[itemsep = 0pt, label = (\alph*)]
\item\label{i:eps:moment:1}
We have for any $\mbf a \in \R^p$,
\begin{align*}
\max_{t \in [n]} \Vert \mbf a^\top \mbf x_t Y_t \Vert_{1 + \eps_{\circ}} \le \omega^2 \Psi \vert \bm\Sigma^{1/2} \mbf a \vert_2.
\end{align*}
In particular, 
\begin{align*}
\max_{t \in [n]} \max_{i \in [p]} \Vert X_{it} Y_t \Vert_{1 +  \eps_{\circ}} \le \omega^2 \Psi \bar{\sigma}_X.
\end{align*}

\item\label{i:eps:moment:2}
It holds that
\[
\max_{t \in [n]} \Vert \lvert \mbf x_{t} Y_t\rvert_2 \Vert_{1 +  \eps_{\circ}} \le \omega^2\Psi\tr(\bm\Sigma)^{{1}/{2}}. 
\]
\end{enumerate}
\end{lem}

\begin{proof}
We first prove~\ref{i:eps:moment:1}.
For $t \in \{\cp_{j - 1} + 1, \ldots, \cp_j\}$, $j \in \{1,2\}$ (with $\cp_0 = 0$ and $\cp_2 = n$) and $\mbf a \in \R^p$,
\begin{align*}
\Vert \mbf a^\top \mbf x_t Y_t \Vert_{1 +  \eps_{\circ}} &\le \Vert \mbf a^\top \bm\Sigma^{1/2} \mbf v_t \mbf v_t^\top \bm\Sigma^{1/2} \bm\beta_j \Vert_{1 +  \eps_{\circ}} + \Vert \mbf a^\top \bm\Sigma^{1/2} \mbf v_t \vep_t \Vert_{1 +  \eps_{\circ}}
\\
&\le \Vert \mbf a^\top \bm\Sigma^{1/2} \mbf v_t \Vert_{2 + 2 \eps_{\circ}} \Vert \bm\beta_j^\top \bm\Sigma^{1/2} \mbf v_t \Vert_{2 + 2 \eps_{\circ}} + \Vert \mbf a^\top \bm\Sigma^{1/2} \mbf v_t \Vert_{1 +  \eps_{\circ}} \Vert \vep_t \Vert_{1 +  \eps_{\circ}}
\\
&\le \omega^2 \vert \bm\Sigma^{1/2} \mbf a \vert_2 \vert \bm\Sigma^{1/2} \bm\beta_j \vert_2 + \omega^2 \sigma \vert \bm\Sigma^{1/2} \mbf a \vert_2 
\\
&\le \omega^2 \vert \bm\Sigma^{1/2} \mbf a \vert_2 \Psi,
\end{align*}
where the first inequality follows from Minkowski inequality, the second from H\"{o}lder's inequality and the independence between $\mbf x_t$ and $\vep_t$ (Assumption~\ref{assum:heavy}~\ref{assum:heavy:indep}), and the third from Assumption~\ref{assum:heavy}~\ref{assum:heavy:x} and~\ref{assum:heavy:vep}.
Let us denote by $\bm\varphi_i \in \R^p$ the vector of zeros except for its $i$th element at one. Then,
$$
\Vert X_{it} Y_t \Vert_{1 +  \eps_{\circ}} =\Vert \bm \varphi_i^\top \mbf x_t Y_t \Vert_{1 +  \eps_{\circ}} \quad\text{and}\quad \max_{i\in[p]}\vert \bm\Sigma^{1/2} \bm\varphi_i \vert_2 = \max_{i \in[p]}\Vert X_{it} \Vert_2 = \bar{\sigma}_X.
$$
To prove~\ref{i:eps:moment:2}, for $t \in \{\cp_{j - 1} + 1, \ldots, \cp_j\}$, $j \in \{0, 1\}$ (with $\cp_0 = 0$ and $\cp_2 = n$), we have
\begin{align*}
\lVert \lvert \mbf x_{t} Y_t\rvert_2\rVert_{1+ \eps_{\circ}} &\le \lVert \lvert \mbf x_{t} \mbf x_t^\top\bm\beta_j\rvert_2\rVert_{1+ \eps_{\circ}} + \lVert \lvert \mbf x_{t} \vep_t\rvert_2\rVert_{1+ \eps_{\circ}}  \\
&\le  \lVert \lvert \mbf x_{t} \rvert_2\rVert_{2+2 \eps_{\circ}} \lVert  \mbf x_t^\top\bm\beta_j\rVert_{2+2 \eps_{\circ}} + \lVert \lvert \mbf x_{t} \rvert_2\rVert_{1+ \eps_{\circ}}  \lVert \vep_t\rVert_{1+ \eps_{\circ}} \\
& \le \lVert \lvert \mbf x_{t} \rvert_2\rVert_{2+2 \eps_{\circ}}\l(\lvert\bm\Sigma^{1/2}\bm\beta_j\rvert_2 + \sigma\r)\omega.
\end{align*}
Let $\bm\Sigma = \sum_{i \in [p]}\lambda_i \mbf u_i \mbf u_i^\top$ be the eigendecomposition of $\bm\Sigma$. Then, by Jensen's inequality,
\begin{align*}
\lVert \lvert \mbf x_{t} \rvert_2\rVert_{2+2\eps}^{2+2 \eps_{\circ}} & = \E\l[\l(\mbf v_t^\top \bm\Sigma\mbf v_t\r)^{1+ \eps_{\circ}}\r]  = \E\l[\biggl(\sum_{i\in[p]}\lambda_i(\mbf u_i^\top\mbf v_t)^2\biggr)^{1+ \eps_{\circ}}\r] \\
& \le \tr(\bm\Sigma)^{ \eps_{\circ}}\sum_{i\in[p]}\lambda_i\E\l[\lvert\mbf u_i^\top\mbf v_t\rvert^{2+2 \eps_{\circ}}\r] \le \tr(\bm\Sigma)^{1+ \eps_{\circ}}\omega^{2+2 \eps_{\circ}}.
\end{align*}
Combining the above calculation leads to the assertion. 
\end{proof}

\begin{lem} \label[lem]{lem:samworth_lem7}
For any $n \in \N$ and $\cp \in\{1, \ldots, n-1\}$, define $\bm\gamma = (\gamma_1, \ldots, \gamma_{n - 1})^\top \in \R^{n-1}$ as
\begin{align*}
\gamma_k = \l( \frac{k(n - k)}{n} \r)^{\frac{\eps}{1 + \eps}} \l( \frac{n - \cp}{n - k} \mathbb{I}_{\{k \le \cp\}} + \frac{\cp}{k} \mathbb{I}_{\{k > \cp\}} \r),
\end{align*}
and recall that $\Delta = \min\{\cp, n - \cp\}$. Then, we have for $k$ and $\ell$ satisfying $(k - \cp)(\ell - \cp) \ge 0$ and $\vert k - \cp \vert \le \vert \ell - \cp \vert$,  
\begin{align}
\gamma_k - \gamma_\ell = \begin{cases}
\frac{(n - \cp) k^{\frac{\eps}{1 + \eps}}  }{n^{\frac{\eps}{1 + \eps}} (n - k)^{\frac{1}{1 + \eps}} } \l[1 - \frac{\ell^{\frac{\eps}{1 + \eps}} (n - k)^{\frac{1}{1 + \eps}} }{k^{\frac{\eps}{1 + \eps}} (n - \ell)^{\frac{1}{1 + \eps}} } \r] & \text{if \ } \ell \le k \le \cp,
\\
\frac{\cp (n - k)^{\frac{\eps}{1 + \eps}}  }{n^{\frac{\eps}{1 + \eps}} k^{\frac{1}{1 + \eps}} } \l[1 - \frac{(n - \ell)^{\frac{\eps}{1 + \eps}} k^{\frac{1}{1 + \eps}} }{(n - k)^{\frac{\eps}{1 + \eps}} \ell^{\frac{1}{1 + \eps}} } \r] & \text{if \ } \cp \le k \le \ell.
\end{cases}
\label{eq:gamma:diff}
\end{align}
Further, if $k, \ell \in [\cp - \rho \Delta, \cp + \rho \Delta]$ with some $\rho \in (0, 1/2]$, there exist constants $c', c'' \in (0, \infty)$, which depend on $\eps$ and $\rho$ only, such that
\begin{align*}
c' \vert k - \ell \vert \Delta^{-\frac{1}{1+\eps}} \le \gamma_k - \gamma_\ell \le c'' \vert k - \ell \vert \Delta^{-\frac{1}{1+\eps}}.
\end{align*}
\end{lem}

\begin{proof}
We note first that $\gamma_k$ is maximised at $k = \cp$. 
The result in~\eqref{eq:gamma:diff} follows from direct calculations.
WLOG, we suppose that $\ell \le k \le \cp$, and define
\begin{align*}
f(x) = \l(\frac{x}{n}\r)^{\frac{\eps}{1+\eps}}\frac{n-\cp}{(n-x)^{\frac{1}{1+\eps}}} \text{ \ for \ } x \in [1, n-1].
\end{align*}
By the mean value theorem, there exists some $\xi \in (\ell, k)$ satisfying
\begin{align} 
\label{eq:MVT}
\gamma_k - \gamma_\ell = (k - \ell) f^{\prime}(\xi).
\end{align}
We bound the derivative $f^{\prime}(x)$ from the below, as
\begin{align} 
\label{eq:deriv:lb}
f^{\prime}(x) =& \, \frac{\eps}{1+\eps} \l(\frac{1}{x}\r)^{\frac{1}{1+\eps}}\l(\frac{1}{n}\r)^{\frac{\eps}{1+\eps}} \frac{(n-\cp)}{(n-x)^{\frac{1}{1+\eps}}} + \frac{1}{1+\eps} \frac{1}{(n - x)^{\frac{2+\eps}{1+\eps}}} (n - \cp)\l(\frac{x}{n}\r)^{\frac{\eps}{1+\eps}} \nonumber\\
=& \, \frac{1}{1+\eps} \cdot \frac{(n - \cp)}{n^{\frac{\eps}{1+\eps}} x^{\frac{1}{1+\eps}} (n-x)^{\frac{2+\eps}{1+\eps}}} \cdot (\eps(n-x) + x) \nonumber\\
\geq & \, \frac{1}{1+\eps} \cdot \frac{(n - \cp)}{n^{\frac{\eps}{1+\eps}} x^{\frac{1}{1+\eps}} (n-x)^{\frac{2+\eps}{1+\eps}}} \cdot \eps n 
= \frac{\eps}{1+\eps} \cdot \frac{(n-\cp)n^{\frac{1}{1+\eps}}}{x^{\frac{1}{1+\eps}} (n-x)^{\frac{2+\eps}{1+\eps}}}
\end{align}
and similarly,
\begin{align} 
\label{eq:deriv:ub}
f^{\prime}(x) \leq 
\frac{1}{1+\eps} \cdot \frac{(n-\cp)n^{\frac{1}{1+\eps}}}{x^{\frac{1}{1+\eps}} (n-x)^{\frac{2+\eps}{1+\eps}}}.
\end{align}

We now consider two cases.
If $\cp \leq n/2$ such that $\Delta = \cp$. From that $\xi \in (\ell, k)$, we have $\xi \in [(1 - \rho)\cp, \cp]$ such that by~\eqref{eq:MVT} and~\eqref{eq:deriv:lb},
\begin{align*}
\gamma_k - \gamma_\ell &\geq 
\frac{\eps}{1+\eps} \cdot \frac{(k - \ell)(n-\cp)n^{\frac{1}{1+\eps}}}{\xi^{\frac{1}{1+\eps}} (n-\xi)^{\frac{2+\eps}{1+\eps}}} \gtrsim \frac{\eps (k - \ell)}{2(1 + \eps) \Delta^{\frac{1}{1 + \eps}}}.
\end{align*}
Also, by~\eqref{eq:MVT} and~\eqref{eq:deriv:ub},
\begin{align*}
\gamma_k - \gamma_\ell &\leq 
\frac{1}{1+\eps} \cdot \frac{(k - \ell) (n-\cp)n^{\frac{1}{1+\eps}}}{\xi^{\frac{1}{1+\eps}} (n-\xi)^{\frac{2+\eps}{1+\eps}}} \le \frac{2^{\frac{1}{1 + \eps}} (k - \ell)}{(1 + \eps) \Delta^{\frac{1}{1 + \eps}}}.
\end{align*}
Next, consider $\cp > n/2$ such that $\Delta = n - \cp$. 
From that $k, \ell \in [(1 + \rho)\cp - \rho n, (1 - \rho) \cp + \rho n]$, we have $(n - \xi) \in [(1 - \rho)(n - \cp), (1 + \rho)(n - \cp)]$.
This gives
\begin{align*} 
    \l(\frac{1}{1 + \rho}\r)^{\frac{2+\eps}{1+\eps}}  \le \frac{(n-\cp)^{\frac{2+\eps}{1+\eps}} n^{\frac{1}{1+\eps}}}{\xi^{\frac{1}{1+\eps}} (n-\xi)^{\frac{2+\eps}{1+\eps}}} \le \l(\frac{1}{1 - \rho}\r)^{\frac{2+\eps}{1+\eps}}
\end{align*} 
which, combined with~\eqref{eq:MVT} and~\eqref{eq:deriv:lb}, leads to
\begin{align*}
    \gamma_k - \gamma_\ell \ge \frac{\eps}{1+\eps} \l(\frac{1}{1 + \rho}\r)^{\frac{2+\eps}{1+\eps}} \cdot \frac{k - \ell}{\Delta^{\frac{1}{1 + \eps}}}
\end{align*}
and analogously, from~\eqref{eq:deriv:ub},
\begin{align*}
    \gamma_k - \gamma_\ell \le \frac{1}{1+\eps} \l(\frac{1}{1 - \rho} \r)^{\frac{2+\eps}{1+\eps}} \cdot \frac{k - \ell}{\Delta^{\frac{1}{1 + \eps}}},
\end{align*}
concluding the proof.
\end{proof}

\begin{lem}
\label{lem:wkl}
For distinct $k, \ell \in [\cp - \rho \Delta, \cp + \rho \Delta]$ with some $\rho \in (0, 1/2]$, $(k - \cp)(\ell - \cp) \ge 0$ and $\vert k - \cp \vert \le \vert \ell - \cp \vert$, we have constants $c_0',c_1', c_0'', c_1'' \in (0, \infty)$, depending on $\eps$ and $\rho$ only, such that
\begin{align*}
c_0' \vert k - \ell \vert \Delta^{-\frac{1}{1 + \eps}} \le \lvert \mbf w_\eps(k, \ell) \rvert_1 \le c_1' \vert k - \ell \vert \Delta^{-\frac{1}{1 + \eps}}
\text{ \ and \ }
c_0'' \Delta^{-\frac{1}{1 + \eps}}\le\lvert \mbf w_\eps(k, \ell) \rvert_\infty \le c_1'' \Delta^{-\frac{1}{1 + \eps}},
\end{align*}
where $\mbf w_\eps(k, \ell)$ is defined in~\eqref{eq:w:kl}.
\end{lem}

\begin{proof}
WLOG, we suppose that $\ell \le k \le \cp$, and define
\begin{align*}
f_1(x) = \frac{(n - x)^{\frac{\eps}{1+\eps}}}{n^{\frac{\eps}{1+\eps}} x^{\frac{1}{1+\eps}}}
\text{\ and \ }
f_2(x) = \frac{x^{\frac{\eps}{1+\eps}}}{n^{\frac{\eps}{1+\eps}} (n-x)^{\frac{1}{1+\eps}}}
\end{align*}
for $x \in [1, n-1]$.
Then,
\begin{align*}
\mbf w_\eps(k) - \mbf w_\eps(\ell) &= 
\l( \underbrace{-f_1(k) + f_1(\ell), \ldots, -f_1(k) + f_1(\ell)}_{\text{$=: \mbf w_{\eps, 1}(k, \ell)$ ($\ell$ times)}}, \overbrace{-f_1(k) - f_2(\ell), \ldots, -f_1(k) - f_2(\ell)}^{\text{$=: \mbf w_{\eps, 2}(k, \ell)$ ($k - \ell$ times)}}, \r. 
\\
& \qquad \l. \underbrace{f_2(k) - f_2(\ell), \ldots, f_2(k) - f_2(\ell)}_{\text{$=: \mbf w_{\eps, 3}(k, \ell)$ ($n - k$ times)}} \r)^\top.
\end{align*}
From this, and also from that $\min\{x, n - x\} \ge (1 - \rho)\Delta$ for $x \in \{k, \ell\}$, it is easily seen that 
\begin{align*}
\lvert \mbf w_\eps(k) - \mbf w_\eps(\ell) \rvert_\infty &\le 
\l(\frac{k(n - k)}{n}\r)^{\frac{\eps}{1 + \eps}} \frac{1}{\min\{k, n - k\}} + \l(\frac{\ell(n - \ell)}{n}\r)^{\frac{\eps}{1 + \eps}} \frac{1}{\min\{\ell, n - \ell\}}
\\
&\le \frac{2}{((1 - \rho)\Delta)^{\frac{1}{1 + \eps}}} \lesssim \Delta^{-\frac{1}{1 + \eps}} \\
\text{and}\quad
\lvert \mbf w_\eps(k) - \mbf w_\eps(\ell) \rvert_\infty &\ge \lvert \mbf w_{2; \eps}(k,\ell) \rvert_\infty = 
\l(\frac{k(n - k)}{n}\r)^{\frac{\eps}{1 + \eps}} \frac{1}{n - k} + \l(\frac{\ell(n - \ell)}{n}\r)^{\frac{\eps}{1 + \eps}} \frac{1}{\ell}
\\
&\ge \l(\frac{(1-\rho)\Delta}{2}\r)^{\frac{\eps}{1 + \eps}}\l(\frac{1}{n - k} + \frac{1}{\ell}\r) \gtrsim \Delta^{-\frac{1}{1 + \eps}}.
\end{align*}
Next, by the mean value theorem, there exists some $\xi \in (\ell, k)$ satisfying
\begin{align} 
\label{eq:MVT:two}
f_2(k) - f_2(\ell) = (k - \ell) f_2^{\prime}(\xi).
\end{align}
We bound the derivative $f_2^{\prime}(x)$ from the below and the above, as 
\begin{align}
\frac{\eps}{1+\eps} \cdot \frac{n^{\frac{1}{1+\eps}}}{x^{\frac{1}{1+\eps}} (n-x)^{\frac{2+\eps}{1+\eps}}} \le f_2^{\prime}(x) 
\leq 
\frac{1}{1+\eps} \cdot \frac{n^{\frac{1}{1+\eps}}}{x^{\frac{1}{1+\eps}} (n-x)^{\frac{2+\eps}{1+\eps}}},
\label{eq:deriv:bounds}
\end{align}
(see also~\eqref{eq:deriv:lb} and~\eqref{eq:deriv:ub}).
We now consider two cases.
If $\cp \leq n/2$ then $\Delta = \cp$. From that $\xi \in (\ell, k)$, we have $\xi \in [(1 - \rho)\cp, \cp]$ such that by~\eqref{eq:MVT:two} and~\eqref{eq:deriv:bounds},
\begin{align*}
\vert f_2(k) - f_2(\ell) \vert &\leq 
\frac{1}{1+\eps} \cdot \frac{(k - \ell) n^{\frac{1}{1+\eps}}}{\xi^{\frac{1}{1+\eps}} (n-\xi)^{\frac{2+\eps}{1+\eps}}} \le \frac{2^{\frac{1}{1 + \eps}} (k - \ell)}{(1 + \eps) \Delta^{\frac{1}{1 + \eps}} (n - \cp)},
\end{align*}
which gives
\begin{align*}
\lvert \mbf w_{\eps, 3}(k, \ell) \rvert_1 \le \frac{2^{\frac{1}{1 + \eps}} (k - \ell)}{(1 + \eps) \Delta^{\frac{1}{1 + \eps}} (n - \cp)} \cdot (n - (1 - \rho) \cp)  \le \frac{4\vert k - \ell \vert}{\Delta^{\frac{1}{1 + \eps}}}.
\end{align*}
Next, consider $\cp > n/2$ such that $\Delta = n - \cp$. 
From that $k, \ell \in [(1 + \rho)\cp - \rho n, (1 - \rho) \cp + \rho n]$, we have $\xi \ge \cp - \rho\Delta \ge \cp/2$ and $(n - \xi) \in [(1 - \rho)(n - \cp), (1 + \rho)(n - \cp)]$.
This, combined with~\eqref{eq:MVT:two} and~\eqref{eq:deriv:bounds}, leads to
\begin{align*}
\vert f_2(k) - f_2(\ell) \vert \le \frac{4^\frac{1}{1 + \eps}}{1+\eps} \l(\frac{1}{1 - \rho}\r)^{\frac{2+\eps}{1+\eps}} \cdot \frac{k - \ell}{\Delta^{\frac{1}{1 + \eps}} (n - \cp)},
\end{align*}
which gives
\begin{align*}
\lvert \mbf w_{\eps, 3}(k, \ell) \rvert_1 \le \frac{4^{\frac{1}{1 + \eps}} (k - \ell)}{(1 + \eps) \Delta^{\frac{1}{1 + \eps}} (n - \cp)} \cdot (n - (1 - \rho) \cp)  \le \frac{8\vert k - \ell \vert}{\Delta^{\frac{1}{1 + \eps}}}.
\end{align*}
We can analogously bound $\lvert \mbf w_{\eps, 1}(k, \ell) \rvert_1$ while from the bound on $\lvert \mbf w_\eps(k, \ell) \rvert_\infty$, we derive that
\begin{align*}
\lvert \mbf w_{\eps, 2}(k, \ell) \rvert_1 \le \vert k - \ell \vert \lvert \mbf w_\eps(k, \ell) \rvert_\infty.
\end{align*}
Using the left-side inequality of~\eqref{eq:deriv:bounds} and similar calculations, we can show that 
\[
\lvert \mbf w_\eps(k) - \mbf w_\eps(\ell) \rvert_1 \ge \lvert \mbf w_{1; \eps}(k,\ell) \rvert_1+ \lvert\mbf w_{3; \eps}(k,\ell) \rvert_1 \gtrsim \frac{\vert k - \ell \vert}{\Delta^{\frac{1}{1 + \eps}}},
\]
which concludes the proof.
\end{proof}

\subsection{Proof of Theorem~\ref{thm:mcscan}}

Throughout, we write $\bar{\Phi} := \omega^2 \Psi \bar{\sigma}_X$.
Let us write
\begin{align}
\label{eq:bar:f}
\bar{\mbf f}_k \equiv \bar{\mbf f}_{k; \eps} := \CS_{k; \eps} \bigl(\E[\mbf X \odot ( \mbf Y\mbf 1_p^\top)] \bigr)
= \l(\frac{k(n-k)}{n}\r)^{\frac{\eps}{1+\eps}} \l(\frac{\cp}{k} \wedge \frac{n - \cp}{n - k} \r) \bm\Sigma \bm\delta.
\end{align}
For $k \in [n-1]$, define
\begin{align}
\label{eq:w}
\mbf w_\eps(k) := \l(\frac{k(n-k)}{n}\r)^{\frac{\eps}{1+\eps}} \cdot \biggl(\underbrace{-\frac{1}{k}, \ldots, -\frac{1}{k},}_{k \text{ times}}\underbrace{\frac{1}{n - k}, \ldots, \frac{1}{n - k}}_{n - k \text{ times}}\biggr)^\top \in \R^{n},
\end{align}
with which we write
\begin{align*}
{\mbf T}_k(\tau) \equiv {\mbf T}_{k; \eps}(\tau) &= \l( \langle \mbf w_\eps(k), \, \etrunc_{\tau} (\mbf X_{\cdot i} \odot \mbf Y)\rangle, \, i \in [p] \r)^\top \text{ \ and}
\\
\bar{\mbf f}_{k; \eps} &= \l( \E\l[ \langle \mbf w_\eps(k), \, \mbf X_{\cdot i} \odot \mbf Y \rangle \r], \, i \in [p] \r)^\top.
\end{align*}
Note that if $q = 1$ and $\cp < n$, we have $\cp = \mathop{\arg\max}_{k \in [n - 1]} \vert \bar{\mbf f}_{k; \eps} \vert_\infty$.

\begin{lem}
\label{lem:trunc}
Let $\mbf X = (X_1, \ldots, X_n)^\top \in \R^n$ be a random vector with independent entries. Assume that for some $\eps \in (0,1]$ and $m \in (0,\infty)$, we have $\lVert X_i\rVert_{1+\eps} \le m$ for all $i \in [n]$.
Fix $\mbf w = (w_1, \ldots, w_n)^{\top} \in \R^{n}$. Then for any $z \ge 0$ and $\tau \ge \bigl(2 \lvert \mbf w\rvert_1/z)^{\frac{1}{\eps}} m^{1 + \frac{1}{\eps}}$,
\[
\p\Bigl\{\bigl\lvert\langle \mbf w, {\etrunc}_\tau (\mbf X)\rangle - \langle \mbf w,\E[\mbf X]\rangle\bigr\rvert \ge z \Bigr\} \le 
2\exp\l(-\frac{z^2/8}{\tau^{1-\eps}\lvert\mbf w\rvert_1 \lvert\mbf w\rvert_\infty m^{1+\eps} +\tau \lvert\mbf w\rvert_{\infty} z/6 }\r). 
\]
\end{lem}

\begin{proof}
For any $\mbf a = (a_1, \ldots, a_n)^\top\in \R^n$, let us write $(\mbf a)_+ = (a_i \cdot \mathbb{I}_{\{a_i > 0\}}, \, i \in [n])^\top$.
Then
\[
\bigl\lvert\langle \mbf w, \E[{\etrunc}_\tau (\mbf X)]\rangle - \langle \mbf w,\E[\mbf X]\rangle\bigr\rvert \le \E\bigl[\langle \lvert\mbf w\rvert, (\lvert\mbf X\rvert -\tau)_+\rangle  \bigr] \le \lvert \mbf w \rvert_1 \frac{m^{1+\eps}}{\tau^\eps} \le \frac{z}{2},
\]
where the second inequality follows by H\"older's inequality and from noting that
\[
\max_{i \in [n]} \E\l[(\vert X_i \vert - \tau)_+\r] \le \max_{i \in [n]} \E\l[ \vert X_i \vert \cdot \mathbf{I}_{\{\vert X_i \vert > \tau\}} \r] \le \max_{i \in [n]} \frac{\E[\vert X_i \vert^{1 + \eps}]}{\tau^\eps}.
\]
Then, we have
\begin{align*}
& \p\Bigl\{\bigl\lvert\langle \mbf w, {\etrunc}_\tau (\mbf X)\rangle - \langle \mbf w,\E[\mbf X]\rangle\bigr\rvert \ge z \Bigr\} 
\\
\le\; &\p\Bigl\{\bigl\lvert\langle \mbf w, {\etrunc}_\tau (\mbf X)\rangle - \langle \mbf w,\E[{\etrunc}_\tau (\mbf X)]\rangle\bigr\rvert \ge z - \bigl\lvert\langle \mbf w, \E[{\etrunc}_\tau (\mbf X)]\rangle - \langle \mbf w,\E[\mbf X]\rangle\bigr\rvert\Bigr\} 
\\
\le\; &\p\Bigl\{\bigl\lvert\langle \mbf w, {\etrunc}_\tau (\mbf X)\rangle - \langle \mbf w,\E[{\etrunc}_\tau (\mbf X)]\rangle\bigr\rvert \ge \frac{z}{2}\Bigr\}
\end{align*}
Note that $\lvert w_i {\etrunc}_\tau(X_i)\rvert \le \tau \lvert\mbf w\rvert_{\infty}$ for $i \in [n]$, and 
\begin{align*}
\sum_{i \in [n]} \E\l[w_i^2{\etrunc}_\tau(X_i)^2\r] 
&= \tau^2 \sum_{i \in [n]}w_i^2\E\l[\l(\frac{\lvert X_i\rvert}{\tau}\wedge 1\r)^2 \r] 
\\
&\le \tau^2\sum_{i \in [n]}w_i^2\E\l[\l(\frac{\lvert X_i\rvert}{\tau}\wedge 1\r)^{1 + \eps} \r] \le \tau^{1-\eps}\lvert\mbf w\rvert_2^2 m^{1+\eps}.
\end{align*}

Applying the Bernstein inequality (Lemma~\ref{lem:bernstein}), we have 
\begin{align*}
&\p\Bigl\{\bigl\lvert\langle \mbf w, {\etrunc}_\tau (\mbf X)\rangle - \langle \mbf w,\E[{\etrunc}_\tau (\mbf X)]\rangle\bigr\rvert \ge \frac{z}{2}\Bigr\} 
\nn \\
\le\;& 2\exp\l(-\frac{z^2/8}{\tau^{1-\eps}\lvert\mbf w\rvert_2^2 m^{1+\eps} +\tau \lvert\mbf w\rvert_{\infty} z/6 }\r) 
\nn \\
\le\;& 2\exp\l(-\frac{z^2/8}{\tau^{1-\eps}\lvert\mbf w\rvert_1 \lvert\mbf w\rvert_\infty m^{1+\eps} +\tau \lvert\mbf w\rvert_{\infty} z/6 }\r).
\end{align*}
\end{proof}

\begin{cor}
\label{cor:trunc}
Let Assumption~\ref{assum:heavy} hold and suppose that for $\vartheta > 0$, we set
\begin{align}
\label{eq:tau:vartheta}
\tau_k = \vartheta\l(\frac{k(n-k)}{n}\r)^{\frac{1}{1+\eps}} .
\end{align}
Then with $\mbf w_\eps(k)$ defined in~\eqref{eq:w}, for every $z \ge 4\bar\Phi^{1+\eps}\vartheta^{-\eps}$,
\[
\begin{aligned}
&\p\Big\{\big|\langle\mbf w_\eps(k),\mc E_{\tau_k}(\mbf X_{\cdot i}\odot\mbf Y)\rangle - \langle\mbf w_\eps(k),\mathsf E[\mbf X_{\cdot i}\odot\mbf Y]\rangle\big|\ge z\Big\}\\
&\qquad\le 2\exp\bigg\{-\frac1{16}\min\bigg(\frac{z^2}{2\vartheta^{1-\eps}\bar\Phi^{1+\eps}},\ \frac{6z}{\vartheta}\bigg)\bigg\}.
\end{aligned}
\]
\end{cor}

\begin{proof}
We apply Lemma~\ref{lem:trunc} with $\mbf X = \mbf X_{\cdot i}\odot\mbf Y$, $\mbf w = \mbf w_\eps(k)$ and $\tau = \tau_k$. 
From Lemma~\ref{lem:eps:moment}~\ref{i:eps:moment:1}, we can set $m = \bar\Phi$ .
Note that
\begin{align}
\label{eq:w:eps}
\lvert\mbf w_\eps(k) \rvert_1 = 2\l(\frac{k(n-k)}{n}\r)^{\frac{\eps}{1+\eps}} \text{ \ and \ }
\lvert\mbf w_\eps(k)\rvert_{\infty}\le \l(\frac{k(n-k)}{n}\r)^{\frac{\eps}{1+\eps}}\l(\frac{1}{k}+\frac{1}{n-k}\r).
\end{align}
The condition $\tau_k\ge(2|\mbf w_\eps(k)|_1/z)^{\frac1\epsilon}\bar\Phi^{1+\frac1\epsilon}$ of 
Lemma~\ref{lem:trunc} is equivalent to $|\mbf w_\eps(k)|_1\bar\Phi^{1+\eps}\tau_k^{-\eps}\le z/2$, which becomes $z\ge4\bar\Phi^{1+\eps}\vartheta^{-\eps}$.
Also, it holds that
\[
\frac{z^2/8}{\tau_k^{1-\eps}|\mbf w_\eps(k)|_1|\mbf w_\eps(k)|_\infty\bar\Phi^{1+\eps} + \tau_k|\mbf w_\eps(k)|_\infty z/6}
\ge \frac1{16}\min\bigg(\frac{z^2}{2\vartheta^{1-\eps}\bar\Phi^{1+\eps}},\ \frac{6z}{\vartheta}\bigg),
\]
which completes the proof.
\end{proof}

\begin{proof}[Proof of Theorem~\ref{thm:mcscan}]
Throughout the proof, for notational convenience, we assume that there is no rounding in determining the dyadic search locations and the probe points.
We omit $\Mc$ and $\eps$ from the superscript or the subscript and write $T_k \equiv T_{k, \eps}(\tau_k)$ where there is no confusion.

\paragraph{Step 1.}
We first show that $\p({\mc A}_0^c) \lesssim (p\log(n))^{-1}$, where
\begin{align*}
{\mc A}_0 := \l\{ \max_{k \in \mc D} \l\vert {\mbf T}_k(\tau_k) - \bar{\mbf f}_k \r\vert_\infty \le 8 \bar{\Phi} \log^{\frac{\eps}{1+\eps}}(p\log(n)) \r\} \text{ \ with \ } \tau_k = \bar{\Phi} \l[ \frac{k(n - k)} {n\log(p\log(n))} \r]^{\frac{1}{1 + \eps}}.
\end{align*}
To see this, we take $\vartheta = \bar\Phi\log^{-\frac{1}{1+\eps}}(p\log(n))$ in~\eqref{eq:tau:vartheta}, and $z = x\,\bar\Phi\log^{\frac{\eps}{1+\eps}}(p\log(n))$ with $x > 0$. 
Then, %
\[
\frac{z^2}{2\vartheta^{1-\eps}\bar\Phi^{1+\eps}} = \frac{x^2}{2}\log(p\log(n)) \text{ \ and \ }
\frac{6z}{\vartheta} = 6x\log(p\log(n)).
\]
For any $x\ge8$, we have $z \ge 4\bar\Phi^{1+\eps}\vartheta^{-\eps}$ so that by Corollary~\ref{cor:trunc},
\begin{align}
\label{eq:dev}
&\p\l\{\l\vert\langle\mbf w_\epsilon(k),\mc E_{\tau_k}(\mbf X_{\cdot i}\odot\mbf Y)\rangle - \langle\mbf w_\epsilon(k),\E[\mbf X_{\cdot i}\odot\mbf Y]\rangle\r\vert \ge x\,\bar\Phi\log^{\frac{\eps}{1+\eps}}(p\log(n))\r\} \le \frac{2}{(p\log(n))^2}.
\end{align}
From the construction of $\mc D$, it holds that
\[
|\mc D| \le 2 + 2\log_{\rho^{-1}}(n/2) \le \frac{4\log(n)}{\log(1/\rho)},
\]
so that~\eqref{eq:dev} and the union bound over $i\in[p]$ and $k\in\mc D$, gives
\[
\p(\mc A_0^c) \le p\,|\mc D|\,\frac{2}{(p\log(n))^2} \le \frac{8}{\log(1/\rho)\,p\log(n)}.
\]
This implies that on $\mc A_0$, if $q = 0$, we have $\max_{k\in\mc D}T_k < \zeta$ provided that $\zeta = c\,\bar\Phi\log^{\frac{\eps}{1+\eps}}(p\log(n))$ is chosen with $c>8$.

\paragraph{Step 2.} Now suppose that $q = 1$ and further, WLOG, that $\cp \le n / 2$. Then, we can always find $l^* \in \{0, \ldots, d_\rho - 1\}$ such that $\rho^{l^* + 1}n/2 < \cp \le \rho^{l^*}n/2$. 
In this step, we establish that the probe point $k^*$ selected from $\mc D$ is such that the event 
$$ 
{\mc A}_1 := \l\{ k^* \in \{ \rho^{l^*+1}n/2, \rho^{l^*}n/2 \} \text{ \ and \ } {T}_{k^*} > \zeta \r\},
$$ 
satisfies $\p({\mc A}_1^c) \lesssim (p\log(n))^{-1}$. 
For convenience, let us write $a^* = \rho^{l^* + 1}n/2$ and $b^* = \rho^{l^*}n/2$.

First, suppose that $\mc D \cap (0, a^*) \ne \emptyset$.
For $m \in \mc D \cap (0, a^*)$ it holds that $m/a^* \le \rho$.
Then, from~\eqref{eq:gamma:diff}, 
\begin{align*}
\min_{m \in \mc D \cap (0, a^*)} \l\vert \bar{\mbf f}_{a^*} - \bar{\mbf f}_m \r\vert_\infty &= \l\vert \bar{\mbf f}_{a^*} - \bar{\mbf f}_{\rho a^*} \r\vert_\infty  
\\
&\ge \frac{(n - \cp) (a^*)^{\frac{\eps}{1 + \eps}}}{n^{\frac{\eps}{1 + \eps}} (n - a^*)^{\frac{1}{1 + \eps}}} \l( 1 - \rho^{\frac{\eps}{1 + \eps}} \r) \vert \bm\Sigma \bm\delta \vert_\infty
\\
&\ge \frac{(\rho\Delta)^{\frac{\eps}{1 + \eps}}}{2} \l( 1 - \rho^{\frac{\eps}{1 + \eps}} \r) \vert \bm\Sigma \bm\delta \vert_\infty.
\end{align*}
For large enough $c_0$ in~\eqref{eq:sparse:dlb}, we then have
\[
\frac{|\bar{\mbf f}_{a^*} - \bar{\mbf f}_{\rho a^*}|_\infty}{2\bar\Phi\log^{\frac{\eps}{1+\eps}}(p\log(n))}
\ge \frac{\rho^{\frac{\eps}{1+\eps}}}{4}\Big(1-\rho^{\frac{\eps}{1+\eps}}\Big)\frac{|\bm\Sigma\bm\delta|_\infty\Delta^{\frac{\eps}{1+\eps}}}{\bar\Phi\log^{\frac{\eps}{1+\eps}}(p\log(n))}
\ge \frac{\rho}{4}\Big(1-\rho^{\frac{\eps}{1+\eps}}\Big)\sqrt{c_0} \ \ge\ 8.
\]
Hence, by~\eqref{eq:dev} and the union bound,
\begin{align}
& \p\l\{ {T}_{a^*} < \max_{m \in \mc D \cap (0, a^*)} {T}_m \r\}
\nn \\
\le & \, \p\l\{ \l\vert {\mbf T}_{a^*}(\tau_{a^*}) - \bar{\mbf f}_{a^*} \r\vert_\infty \ge \frac{1}{2}\l\vert \bar{\mbf f}_{a^*} - \bar{\mbf f}_{\rho a^*} \r\vert_\infty \r\} 
\nn \\
& \qquad + 
\p\l\{ \max_{m \in \mc D \cap (0, a^*)} \l\vert {\mbf T}_{m}(\tau_{m}) - \bar{\mbf f}_{m} \r\vert_\infty \ge \frac{1}{2}\l\vert \bar{\mbf f}_{a^*} - \bar{\mbf f}_{\rho a^*} \r\vert_\infty \r\}
\nn \\
\le & \, 2 p (1 + \log_{\rho^{-1}}(n)) \cdot \frac{2}{(p\log(n))^2} \lesssim \frac{1}{p\log(n)}.
\label{eq:thm:mcscan:one}
\end{align}
Next, denote by $m^*$ the smallest element of $\mc D \cap (b^*, n]$, for which we have either $m^* = \rho^{l^* - 1}n/2 \le n / 2$, or $m^* = n - \rho n / 2$ such that $b^*/m^* \le \max\{\rho, 1/(2 - \rho)\} = 1/(2-\rho)$. This gives, together with~\eqref{eq:gamma:diff}, 
\begin{align}
\min_{m \in \mc D \cap (b^*, n]} \l\vert \bar{\mbf f}_{b^*} - \bar{\mbf f}_m \r\vert_\infty &= \l\vert \bar{\mbf f}_{b^*} - \bar{\mbf f}_{m^*} \r\vert_\infty 
\nn \\
&\ge \frac{\cp (n - b^*)^{\frac{\eps}{1 + \eps}}}{n^{\frac{\eps}{1 + \eps}} (b^*)^{\frac{1}{1 + \eps}}} \l( 1 - (2-\rho)^{-\frac{1}{1 + \eps}} \r) \vert \bm\Sigma \bm\delta \vert_\infty
\nn \\
&\ge \frac{\rho^{\frac{1}{1+\eps}}\l(1 - (2-\rho)^{-\frac{1}{1+\eps}}\r)}{2} \vert \bm\Sigma \bm\delta \vert_\infty \Delta^{\frac{\eps}{1 + \eps}}.
\label{eq:fb-fm}
\end{align}
Then, noticing that $(2-\rho)^{-\frac{1}{1+\epsilon}}\le(2-\rho)^{-\frac{1}{2}}$,
\[
\frac{|\bar{\mbf f}_{b^*} - \bar{\mbf f}_{m^*}|_\infty}{2\bar\Phi\log^{\frac{\eps}{1+\eps}}(p\log(n))}
\ge \frac{\rho^{\frac{1}{1+\epsilon}}}{4}\Big(1-(2-\rho)^{-\frac{1}{1+\epsilon}}\Big)\sqrt{c_0}
\ge \frac{\rho}{4}\Big(1-(2-\rho)^{-\frac{1}{2}}\Big)\sqrt{c_0} \ \ge\ 8,
\]
for large enough $c_0$.
Hence, by \eqref{eq:dev} and the union bound as above,
\begin{align}
& \p\l( {T}_{b^*} < \max_{m \in \mc D \cap (b^*, n]} {T}_m \r)
\nn \\
\le & \, \p\l\{ \l\vert {\mbf T}_{b^*}(\tau_{b^*}) - \bar{\mbf f}_{b^*} \r\vert_\infty \ge \frac{1}{2}\l\vert \bar{\mbf f}_{b^*} - \bar{\mbf f}_{m^*} \r\vert_\infty \r\} 
\nn \\
& \qquad + 
\p\l\{ \max_{m \in \mc D \cap (b^*, n]} \l\vert {\mbf T}_{m}(\tau_{m}) - \bar{\mbf f}_{m} \r\vert_\infty \ge \frac{1}{2}\l\vert \bar{\mbf f}_{b^*} - \bar{\mbf f}_{m^*} \r\vert_\infty \r\}
\nn \\
\le & \, 2 p (1 + \log_{\rho^{-1}}(n)) \cdot \frac{2}{(p\log(n))^2} \lesssim \frac{1}{p\log(n)}.
\label{eq:thm:mcscan:two}
\end{align}
Finally, from the definition of $l^*$, we have
\begin{align*}
\min\l\{ \vert \bar{\mbf f}_{a^*} \vert_\infty, \vert \bar{\mbf f}_{b^*} \vert_\infty \r\} &\ge \min\l\{ \frac{(a^*)^{\frac{\eps}{1 + \eps}}(n - \cp)}{n^{\frac{\eps}{1 + \eps}} (n - a^*)^{\frac{1}{1 + \eps}}}, \, \frac{(n - b^*)^{\frac{\eps}{1 + \eps}}\cp}{n^{\frac{\eps}{1 + \eps}} (b^*)^{\frac{1}{1 + \eps}}} \r\} \vert \bm\Sigma \bm\delta \vert_\infty 
\\
&\ge \min\l\{ \frac{\rho^{\frac{\eps}{1 + \eps}}}{2}, \, \frac{\rho^{\frac{1}{1 + \eps}}}{2^{\frac{\eps}{1 + \eps}}} \r\} \vert \bm\Sigma \bm\delta \vert_\infty \Delta^{\frac{\eps}{1 + \eps}}
\ge \frac{\rho}{2} \vert \bm\Sigma \bm\delta \vert_\infty \Delta^{\frac{\eps}{1 + \eps}}.
\end{align*}
From this, we obtain
\[
\frac{\min\{|\bar{\mbf f}_{a^*}|_\infty, |\bar{\mbf f}_{b^*}|_\infty\} - \zeta}{\bar\Phi\log^{\frac{\epsilon}{1+\epsilon}}(p\log(n))} \ge \frac{\rho}{2}\sqrt{c_0} - 9 \ \ge\ 8.
\]
Hence, by \eqref{eq:dev},
\begin{align}
\p\l( \max_{k\in\{a^*,b^*\}}T_k\le\zeta \r)
&\le \p\l( \max_{k\in\{a^*,b^*\}} \l|\mbf T_k(\tau_k) - \bar{\mbf f}_k\r|_\infty \ge \min\l\{|\bar{\mbf f}_{a^*}|_\infty, |\bar{\mbf f}_{b^*}|_\infty\r\} - \zeta\r)
\nn \\
&\le \frac{4}{p\log^2(n)}.
\label{eq:thm:mcscan:three}
\end{align}
In summary, from~\eqref{eq:thm:mcscan:one}--\eqref{eq:thm:mcscan:three},
\begin{align*}
\p({\mc A}_1^c) \lesssim \frac{1}{p\log(n)}.
\end{align*}

\paragraph{Step 3.} 
Based on Step~2, provided that ${\mc A}_1$ holds, it is sufficient to consider the case where we have $k^* \in \{a^*, b^*\}$ in Algorithm~\ref{alg:cscan}.
Note that since $1 - \rho < \rho^{-1} - 1$, we have
\begin{align}
\label{eq:kstar}
\vert k^* - \cp \vert \le (\rho^{-1} - 1) \Delta,
\end{align}
from which $r^* = \min\{k^*, n - k^*\}$ satisfies
\begin{align}
\label{eq:rstar}
(2 - \rho^{-1}) \Delta \le r^* \le \rho^{-1} \Delta.
\end{align}
From these, we show that on ${\mc A}_1$:
\begin{enumerate}[label = (\alph*)]
\item \label{os:loc:one} $\cp \in (s, e) := (k^* - r^*/4, k^* + r^*/4)$, and
\item \label{os:loc:two} $\max\{\cp - s, e - \cp\} \le \Delta/2$.
\end{enumerate}
Firstly, when $k^* = b^*$, it trivially holds that $\cp < k^* + r^*/4$, while $\cp >  k^* - r^*/4$ provided that%
\begin{align*}
\frac{\rho^{-1} - 1}{2 - \rho^{-1}} < \frac{1}{4},
\end{align*}
which holds for $\rho \in (5/6, 1)$ leading to~\ref{os:loc:one}. 
Also, a sufficient condition for~\ref{os:loc:two} is that $\max\{ (\rho^{-1} - 1) + \rho^{-1}/4, (1 - \rho) + \rho^{-1}/4 \} < 1/2$, which also holds for such $\rho$.
We can similarly handle the situation where $k^* = a^*$.

Next, on  ${\mc A}_0\cap  {\mc A}_1$, it follows from~\eqref{eq:kstar} and the definition of $\bar{\mbf f}_k$ that 
\begin{align*}
{T}_{k^*} &= {\bm\varphi}_*^\top \bar{\mbf f}_{k^*} + {\bm\varphi}_*^\top \l( {\mbf T}_{k^*}(\tau_{k^*}) - \bar{\mbf f}_{k^*} \r)
\ge \frac{5}{6}\vert \bar{\mbf f}_\cp \vert_\infty -\max_{k\in\mc D} \vert {\mbf T}_k(\tau_k) - \bar{\mbf f}_k \vert_\infty,
\end{align*}
which implies that ${\bm\varphi}_*^\top \bm\Sigma \bm\delta > 0$ and, further,
\begin{align}
\label{eq:half}
{\bm\varphi}_*^\top \bm\Sigma \bm\delta > \frac{1}{2} \vert \bm\Sigma \bm\delta \vert_\infty
\end{align}
provided that $c_0$ in~\eqref{eq:sparse:dlb} is large enough.

\paragraph{Step 4.} To derive the rate of the estimation for $\wh\cp$ returned by Algorithm~\ref{alg:cscan}, it is sufficient to consider the pairs of the probe points $(k, \ell)$ considered by the \texttt{OS} function which lie on the same side of $\cp$, since otherwise no matter which side is dropped off, no mistake occurs.
Thus we define
\begin{align*}
\mc P :=& \, \l\{(k, \ell) \;:\; \text{ pairs of the probe points in the same step of a call \texttt{OS}$(s, k^*, e)$} \r. 
\\
& \quad \l. \text{such that $k$ and $\ell$ lie on the same side of $\cp$ with $\vert k - \cp \vert < \vert \ell - \cp \vert$}, \r. 
\\
& \quad \l. \text{and \ } \vert k - \ell \vert > c_1 (\vert \bm\Sigma \bm\delta \vert_\infty^{-1} \bar{\Phi})^{\frac{1 + \eps}{\eps}} \log(p\log(n)) \r\}.
\end{align*}
Then, there exists a deterministic set, say $\mc Q$, which depends only on $\{\bar{\mbf f}_k\}_{k \in [n - 1]}$ and further, it satisfies that
\begin{align}
\label{eq:set:P}
\mc P \subset \mc Q \text{ \ and \ } \vert \mc Q \vert \le 16\log^2(n),
\end{align}
see page~52 of \cite{kovacs2024optimistic}.
The claim on the rate of estimation follows from controlling the following event:
\begin{align*}
{\mc A}_2 := \l\{ {\bm\varphi}_*^\top {\mbf T}_k(\tau_{k, \ell}) > {\bm\varphi}_*^\top {\mbf T}_\ell(\tau_{k, \ell}) \quad \text{for all} \, (k, \ell) \in \mc P \r\},
\end{align*}
on which the desired rate of estimation is guaranteed.
From here on, we suppose that ${\mc A}_1$ holds.
Defining 
\begin{align}
\label{eq:w:kl}
\mbf w_\eps(k,\ell) := \mbf w_\eps(k) - \mbf w_\eps(\ell), 
\end{align}
we have from Lemma~\ref{lem:wkl} and~\ref{os:loc:one}--\ref{os:loc:two},  
\begin{align*}
\lvert \mbf w_\eps(k,\ell) \rvert_1 \asymp \vert k - \ell \vert \Delta^{-\frac{1}{1 + \eps}} \text{ \ and \ }
\lvert \mbf w_\eps(k,\ell) \rvert_\infty \asymp \Delta^{-\frac{1}{1 + \eps}}.
\end{align*}
Let us set
\[
\tau_{k, \ell} = C_2 \bar{\Phi} \l[\frac{\lvert \mbf w_\eps(k,\ell)\rvert_1}{\lvert\mbf w_\eps(k,\ell)\rvert_\infty \log(p\log(n))}\r]^{\frac{1}{1+\eps}} \asymp \bar{\Phi} \l[ \frac{\vert k - \ell \vert}{\log(p\log(n))} \r]^{\frac{1}{1 + \eps}},
\] 
which satisfies 
\begin{align}
\label{eq:bias:half} 
\lvert \mbf w_\eps(k, \ell) \rvert_1 \frac{\bar{\Phi}^{1+\eps}}{\tau_{k, \ell}^\eps} \le \frac{c'}{4} \frac{\vert \bm\Sigma \bm\delta \vert_{\infty} \vert k - \ell \vert}{\Delta^{\frac{1}{1 + \eps}}}
\end{align}
with $c'$ as in Lemma~\ref{lem:samworth_lem7}, for all $(k, \ell) \in \mc P$ provided that $c_1$ is large enough.
Noticing that 
\begin{align*}
{\mbf T}_k(\tau) - {\mbf T}_\ell(\tau) = \l( \l\langle \mbf w_\eps(k, \ell), \, \etrunc_\tau( \mbf X_{\cdot i} \odot \mbf Y) \r\rangle, \, i \in [p] \r)^\top.
\end{align*}
we have
\begin{align*}
& \p({\mc A}_2^c) \le \p({\mc A}_2^c \cap {\mc A}_1) + \p({\mc A}_1^c) 
\\
\le & \,
\p\l\{ \exists \, (k, \ell) \in \mc P: \, \l\vert {\bm\varphi}_*^\top \l( {\mbf T}_k(\tau_{k, \ell}) - {\mbf T}_\ell(\tau_{k, \ell}) - (\bar{\mbf f}_k - \bar{\mbf f}_\ell) \r) \r\vert > {\bm\varphi}_*^\top (\bar{\mbf f}_k - \bar{\mbf f}_\ell), \, {\mc A}_1 \r\} + \p({\mc A}_1^c) 
\\
\le & \,
\p\l\{ \exists \, (k, \ell) \in \mc P: \, \l\vert {\mbf T}_k(\tau_{k, \ell}) - {\mbf T}_\ell(\tau_{k, \ell}) - (\bar{\mbf f}_k - \bar{\mbf f}_\ell) \r\vert_\infty > c' {\bm\varphi}_*^\top \bm\Sigma \bm\delta \vert k - \ell \vert \Delta^{-\frac{1}{1 + \eps}}, \, {\mc A}_1 \r\} + \p({\mc A}_1^c) 
\\
\le & \, 
16\log^2(n) \max_{(k, \ell) \in \mc P}
\p\l\{ \l\vert {\mbf T}_k(\tau_{k, \ell}) - {\mbf T}_\ell(\tau_{k, \ell}) - (\bar{\mbf f}_k - \bar{\mbf f}_\ell) \r\vert_\infty > \frac{c'}{2} \vert \bm\Sigma \bm\delta \vert_\infty \vert k - \ell \vert \Delta^{-\frac{1}{1 + \eps}}, \, {\mc A}_1 \r\} + \p({\mc A}_1^c) 
\\
\le & \, 32p\log^2(n) \max_{(k, \ell) \in \mc P} 
\exp\l\{ - \frac{1}{16} \min\l[ \frac{ (c' \vert \bm\Sigma \bm\delta \vert_\infty \vert k - \ell \vert \Delta^{-\frac{1}{1 + \eps}} / 2 )^2 }{\tau_{k, \ell}^{1 - \eps} \vert \mbf w_\eps(k, \ell) \vert_1 \vert \mbf w_\eps(k, \ell) \vert_\infty \bar{\Phi}^{1 + \eps} }, \r. \r. 
\\
& \qquad \qquad \qquad \qquad \qquad \qquad \qquad \qquad \qquad \qquad  \l. \l. \frac{c' \vert \bm\Sigma \bm\delta \vert_\infty \vert k - \ell \vert \Delta^{-\frac{1}{1 + \eps}} / 2}{\tau_{k, \ell} \vert \mbf w_\eps(k, \ell) \vert_\infty / 6 } \r] \r\} + \p({\mc A}_1^c)
\\
\le & \, 32p\log^2(n) \exp( - C \log(p\log(n))) + \p({\mc A}_1^c)
\end{align*}
with $C \in (0, \infty)$ which can be made arbitrarily large by increasing $c_1$; here, the third inequality follows by Lemma~\ref{lem:samworth_lem7},
the fourth by~\eqref{eq:half} and~\eqref{eq:set:P},
the fifth by~\eqref{eq:bias:half} and %
Lemma~\ref{lem:trunc}, and the last from noting the lower bound on $\vert k - \ell \vert$ for $(k, \ell) \in \mc P$.
This establishes that $\p({\mc A}_2^c) \lesssim (p\log(n))^{-1}$, which completes the proof.
\end{proof}

\subsection{Proof of Theorem~\ref{th:rQcScan}}

Throughout, we write
$\Phi := \omega^2 \Psi \lVert \bm\Sigma \rVert^{1/2}$.

\begin{prop}\label[prop]{p:monorm}
Assume that $\{(\mbf x_t, Y_t)\}_{t\in[n]}$ and $\{(\wt{\mbf x}_t, \wt{Y}_t)\}_{t \in [n]}$ are two independent samples from the model~\eqref{eq:amoc}, and let Assumption~\ref{assum:heavy} hold. 
Then, there exist universal constants $c_i \in (0,\infty)$, $3 \le i \le 5$, such that for any $\tau > 0$ and every $z$ satisfying  
\begin{align}
\label{eq:p:monorm}
z \ge c_3\l(\frac{k (n - k)}{n}\r)^{\frac{2\eps}{1+\eps}}\frac{\Phi^{1+\eps}  \er(\bm\Sigma)^{\frac{\eps}{2}}}{\tau^\eps}\l\{ \frac{\Phi^{1+\eps} \er(\bm\Sigma)^{\frac{\eps}{2}} }{\tau^{\eps}} + \lvert\bm\Sigma\bm\delta\rvert_2 \l( \frac{\cp}{k} \wedge \frac{n - \cp}{n - k} \r) \r\},
\end{align}
it holds that, with $\ell_k := (\frac{\cp}{k} \wedge \frac{n - \cp}{n - k})$,
\begin{align*}
& \p\l(\l\lvert T_{k;\eps}(\tau) - \E [T_{k;\eps}(\infty)] \r\rvert > z\r)  
\\
\le & \, c_4 \exp\Biggl( -c_5 \min\Biggl\{
\frac{z^2[k\wedge(n-k)]^{\frac{1-3\eps}{1+\eps}}}{\tau^{1-3\eps} \Phi^{3+3\eps} \er(\bm\Sigma)^{\eps}}, \,
\frac{z^2[k\wedge(n-k)]^{\frac{1-3\eps}{1+\eps}}}{\tau^{1-\eps} \Phi^{1+\eps} \lvert\bm\Sigma\bm\delta\rvert_2^2\ell_k^2},  \,
\\
& \, \qquad \qquad \qquad 
\frac{z[k\wedge(n-k)]^{\frac{1-\eps}{1+\eps}}}{\tau^{1-\eps} \Phi^{1+\eps} \er(\bm\Sigma)^{\frac{\eps}{2}}}, \,
\frac{z[k\wedge(n-k)]^{\frac{1-\eps}{1+\eps}}}{\tau\lvert\bm\Sigma\bm\delta\rvert_2 \ell_k}, \,
\\
& \, \qquad \qquad \qquad 
\frac{z^2[k\wedge(n-k)]^{\frac{2-2\eps}{1+\eps}}}{ \tau^{2-2\eps} \Phi^{2+2\eps} \er(\bm\Sigma)^{\frac{1+\eps}{2}} }, \,
\frac{{z}^{\frac{1}{2}}{[k\wedge(n-k)]^{\frac{1}{1+\eps}}}}{\tau} \Biggr\}\Biggr).
\end{align*}
\end{prop}

\begin{proof}
Let us recall $\mbf w_\eps(k)$ defined in~\eqref{eq:w} and write $\mbf w_1(k) \equiv \mbf d(k) = (d_1(k), \ldots, d_n(k))^\top$. 
Then, $\lvert \mbf d(k) \rvert_2 = 1$ and 
\begin{align*}
\sqrt{2[{k \wedge (n-k)}]}\le & \, \lvert \mbf d(k)\rvert_1 = 2\sqrt{\frac{k(n-k)}{n}} \le 2\sqrt{k \wedge (n-k)},\\
\frac{1}{\sqrt{2[k \wedge (n-k)]}}\le & \, \lvert \mbf d(k)\rvert_\infty = \sqrt{\frac{k \vee (n-k)}{n[k \wedge (n-k)]}}\le \frac{1}{\sqrt{k \wedge (n-k)}}.
\end{align*}
We make the following decomposition and bound each term separately:
\begin{align*}
&\Bigl(T_{k;\eps}(\tau) - \E[T_{k;\eps}(\infty)]\Bigr)\cdot\l(\frac{k(n-k)}{n}\r)^{\frac{1-\eps}{1+\eps}}
\\
=& \,  T_{k;1}(\tau) - \E[T_{k;1}(\infty)]
\\
=& \, \l\langle \sum_{t = 1}^n d_t(k)\bigl(\E[{\strunc}_{\tau}(Y_t  \mbf x_t)] - \E[Y_t  \mbf x_t]\bigr),\, \sum_{t = 1}^nd_t(k)\bigl(\E[{\strunc}_{\tau}(Y_t  \mbf x_t)] + \E[Y_t  \mbf x_t]\bigr)\r\rangle \\
&\mbox{}\qquad +\l\langle \sum_{t = 1}^n d_t(k)\E[{\strunc}_{\tau}(\wt{Y}_t  \wt{\mbf x}_t)],\,\sum_{t=1}^nd_t(k)\bigl({\strunc}_{\tau} (Y_t  \mbf x_t) - \E[{\strunc}_{\tau}(Y_t  \mbf x_t)]\bigr)\r\rangle  \\
&\mbox{}\qquad + \l\langle  \sum_{t = 1}^n d_t(k)\E[{\strunc}_{\tau}(Y_t  \mbf x_t)] ,\,\sum_{t=1}^nd_t(k)\bigl({\strunc}_{\tau} (\wt Y_t  \wt{\mbf x}_t) - \E[{\strunc}_{\tau}(\wt Y_t  \wt{\mbf x}_t)]\bigr)\r\rangle \\
&\mbox{}\qquad + \l\langle\sum_{t=1}^nd_t(k)\bigl({\strunc}_{\tau} (Y_t  \mbf x_t) - \E[{\strunc}_{\tau}(Y_t  \mbf x_t)]\bigr),\, \sum_{t=1}^nd_t(k)\bigl({\strunc}_{\tau} (\wt Y_t  \wt{\mbf x}_t) - \E[{\strunc}_{\tau}(\wt Y_t  \wt{\mbf x}_t)]\bigr)\r\rangle
\\
=: & \, U^{(1)}_k + U^{(2)}_k + U^{(3)}_k + U^{(4)}_k.
\end{align*}

For the term $U^{(1)}_k$, we introduce the notations
\begin{align*}
\mbf u_{k}(\tau) = \sum_{t = 1}^n d_t(k)\E[{\strunc}_{\tau}(Y_t  \mbf x_t)] \text{ \ and \ } \mbf u_k \equiv \mbf u_{k}(\infty) = \sum_{t = 1}^n d_t(k)\E[Y_t  \mbf x_t].
\end{align*}
Applying Lemma~\ref{lem:eps:moment}, we have, for any $\mbf a \in \R^p$, 
\begin{align}
\lvert\langle \mbf a, \mbf u_k - \mbf u_{k}(\tau)\rangle\rvert & = \biggl\lvert\sum_{t =1}^n d_t(k) \E\l[\l( 1- \frac{\tau}{\lvert Y_t  \mbf x_t \rvert_2} \r)_+ Y_t \mbf x_t^\top \mbf a \r]\biggr\rvert 
\nn \\
& \le \sum_{t = 1}^n \lvert d_t(k)\rvert \lVert Y_t \mbf x_t^\top \mbf a\rVert_{1+\eps} \p\{\lvert Y_t  \mbf x_t \rvert_2 > \tau\}^{\frac{\eps}{1+ \eps}}
\nn \\
& \le \sum_{t = 1}^n \lvert d_t(k)\rvert \omega^2\Psi\lvert \bm\Sigma^{\frac{1}{2}} \mbf a\rvert_2\frac{\lVert\lvert Y_t  \mbf x_t \rvert_2\rVert_{1+\eps}^{\eps}}{\tau^\eps}
\nn \\
& \le \frac{2}{\tau^\eps}\sqrt{\frac{k (n - k)}{n}}\omega^{2+2\eps} \Psi^{1+\eps}  \lvert \bm\Sigma^{\frac{1}{2}} \mbf a\rvert_2 \tr(\bm\Sigma)^{\frac{\eps}{2}}
\label{eq:bias:l2}
\end{align}
which, maximised over $\mbf a$ with $\lvert \mbf a \rvert_2 \le 1$, gives
\[
\lvert\mbf u_k - \mbf u_{k}(\tau)\rvert_2 \le \frac{2}{\tau^\eps}\sqrt{\frac{k (n - k)}{n}} \omega^{2+2\eps} \Psi^{1+\eps}  \lVert \bm\Sigma \rVert^{\frac{1+\eps}{2}} \er(\bm\Sigma)^{\frac{\eps}{2}} = \frac{2}{\tau^\eps}\sqrt{\frac{k (n - k)}{n}} \Phi^{1+\eps} \er(\bm\Sigma)^{\frac{\eps}{2}}. 
\]
We have
$
\lvert \mbf u_k\rvert_2 = \lvert\bm\Sigma\bm\delta\rvert_2 \sqrt{k(n-k)/n} \cdot \ell_k,
$
where $\ell_k = (\frac{\cp}{k} \wedge \frac{n - \cp}{n - k})$.
Then
\begin{align}
 \lvert \mbf u_{k}(\tau) \rvert_2 & \le \lvert \mbf u_k - \mbf u_{k}(\tau) \rvert_2 +  \lvert \mbf u_k \rvert_2 \nonumber\\
  & \le  \frac{2}{\tau^\eps}\sqrt{\frac{k (n - k)}{n}} \Phi^{1+\eps} \er(\bm\Sigma)^{\frac{\eps}{2}} + \lvert\bm\Sigma\bm\delta\rvert_2 \sqrt{\frac{k(n-k)}{n}} \cdot \ell_k.
\label{e:utau}
\end{align}
Thus, 
\begin{align*}
\bigl\lvert U^{(1)}_k\bigr\rvert & = \l\lvert \lvert \mbf u_{k}(\tau) \rvert_2^2 - \lvert\mbf u_k \rvert_2^2\r\rvert \le  \lvert \mbf u_{k}(\tau) - \mbf u_k\rvert_2 (\lvert\mbf u_{k}(\tau) \rvert_2 + \lvert\mbf u_k \rvert_2) \\
& \le  \frac{4k (n - k)}{\tau^{2\eps}n} \Phi^{2+2\eps} \er(\bm\Sigma)^{\eps} +   \frac{4k (n - k)}{\tau^\eps n} \Phi^{1+\eps} \er(\bm\Sigma)^{\frac{\eps}{2}}  \lvert\bm\Sigma\bm\delta\rvert_2 \ell_k.
\end{align*}

For the second term $U^{(2)}_k$, we have, for $\mbf a \in \R^p$,
\begin{align}
& \E[\langle \mbf a, {\strunc}_{\tau} (Y_t  \mbf x_t) - \E[{\strunc}_{\tau}(Y_t  \mbf x_t)]\rangle^2]   \le  \E[\langle \mbf a, {\strunc}_{\tau} (Y_t  \mbf x_t) \rangle^2]   \le  \E[\lvert\langle \mbf a, {\strunc}_{\tau} (Y_t  \mbf x_t) \rangle\rvert^{1+\eps}] \lvert\mbf a\rvert_2^{1-\eps}\tau^{1-\eps}
\nn \\
\le & \,  \E[\lvert\langle \mbf a, Y_t  \mbf x_t \rangle\rvert^{1+\eps}] \lvert\mbf a\rvert_2^{1-\eps}\tau^{1-\eps}
\le \omega^{2+2\eps} \Psi^{1+\eps}  \vert \bm\Sigma^{\frac{1}{2}} \mbf a \vert_2^{1+\eps} \lvert\mbf a\rvert_2^{1-\eps}\tau^{1-\eps} \le \Phi^{1+\eps}\lvert\mbf a\rvert_2^{2}\tau^{1-\eps},
\label{e:bd:aYx}
\end{align}
where the last inequality is due to Lemma~\ref{lem:eps:moment}. Then we apply Bernstein's inequality (Lemma~\ref{lem:bernstein}) and obtain, for $z \ge 0$,
\begin{align*}
\p\l\{\lvert U^{(2)}_k\rvert \ge z \r\} & = \p\l\{\l\lvert\sum_{t= 1}^n d_t(k)\l\langle \mbf u_{k}(\tau), {\strunc}_{\tau} (Y_t  \mbf x_t) - \E[{\strunc}_{\tau}(Y_t  \mbf x_t)]\r\rangle\r\rvert\ge z\r\}\\
& \le 2\exp\l(-\frac{z^2/2}{\Phi^{1 + \eps}  \lvert\mbf u_{k}(\tau)\rvert_2^{2}\tau^{1-\eps} + 2z \tau \lvert\mbf u_{k}(\tau)\rvert_2 / \bigl(3\sqrt{k \wedge (n-k)}\bigr)}\r)\\
& \le 2\exp\Biggl( -\frac{1}{8}\min\Biggl\{\frac{z^2}{8\tau^{1-3\eps} \Phi^{3+3\eps}\er(\bm\Sigma)^{\eps}[k\wedge(n-k)]}, \\
& \mbox{}\qquad\qquad\qquad\qquad\frac{z^2}{2\tau^{1-\eps} \Phi^{1+\eps} \lvert\bm\Sigma\bm\delta\rvert_2^2[k\wedge(n-k)]\ell_k^2}, \\
& \mbox{}\qquad\qquad\qquad\qquad \frac{3z}{4\tau^{1-\eps} \Phi^{1+\eps} \er(\bm\Sigma)^{\frac{\eps}{2}}}, \, \frac{3z}{2\tau\lvert\bm\Sigma\bm\delta\rvert_2 \ell_k }\Biggr\}\Biggr),
\end{align*}
where we use~\eqref{e:utau} in the last inequality. 
The term $U^{(3)}_k$ is bounded analogously.

Now consider the last term $U^{(4)}_k$. Let us write
\[
\bm\xi_t
:=
{\strunc}_{\tau}(\mbf x_t Y_t)
-
\E[{\strunc}_{\tau}(\mbf x_t Y_t)]
\text{ \ and \ }
\wt {\bm\xi}_t
:=
{\strunc}_{\tau}(\widetilde Y_t\wt{\mbf x}_t)
-
\E[{\strunc}_{\tau}(\widetilde Y_t\wt{\mbf x}_t)],
\]
omitting the dependence on $\tau$ for simplicity.
Then,
\(
|\bm\xi_t|_2
\le
|{\strunc}_{\tau}(\mbf x_t Y_t)|_2
+
\E[ |{\strunc}_{\tau}(\mbf x_t Y_t)|_2 ]
\le
2\tau
\).
We next bound the quantities related to
\[
\bm\Gamma := \sum_{t = 1}^n d_t(k)^2 \E[\bm\xi_t {\bm\xi}_t^\top].
\]
By~\eqref{e:bd:aYx}, for every $\mbf a\in\R^p$,
\[
\mbf a^\top\bm\Gamma \mbf a
=
\sum_{t=1}^n d_t(k)^2
\E[\langle \mbf a,{\strunc}_{\tau}(\mbf x_t Y_t)- \E[{\strunc}_{\tau}(Y_t  \mbf x_t)]\rangle^2]   \le
\tau^{1-\eps} \Phi^{1+\eps} |\mbf a|_2^2,
\]
and thus
\[
\lVert\bm\Gamma\rVert \le \tau^{1-\eps} \Phi^{1+\eps}.
\]
Similarly, by Lemma~\ref{lem:eps:moment}, 
\[
\tr(\bm\Gamma)
\le
\sum_{t=1}^n d_t(k)^2
\E[|{\strunc}_{\tau}(\mbf x_t Y_t)|_2^2] 
\le
\tau^{1-\eps}
\sum_{t=1}^n d_t(k)^2
\E[|\mbf x_t Y_t|_2^{1+\eps}] \le
\tau^{1-\eps} \Phi^{1+\eps}
\er(\bm\Sigma)^{\frac{1+\eps}{2}}.
\]
Thus, by Lemma~\ref{lem:inner:prod}, and from that $\tr(\bm\Gamma^2)\le \|\bm\Gamma\|\tr(\bm\Gamma)$,
\begin{align*}
& \p\{|U^{(4)}_k|\ge z\}
 \le
C_U\exp\left[
-c_U\min\left\{
\frac{z^2}{\|\bm\Gamma\|\tr(\bm\Gamma)},
\frac{z}{\|\bm\Gamma\|},
\frac{z^{1/2}}{\tau\lvert \mbf d(k)\rvert_\infty}
\right\}
\right]\\
\le\,&
C_U\exp\Biggl(
-c_U\min\Biggl\{
\frac{
z^2
}{
\tau^{2-2\eps} \Phi^{2+2\eps} \er(\bm\Sigma)^{\frac{1+\eps}{2}}
},
\frac{
z
}{
\tau^{1-\eps} \Phi^{1+\eps}
},
\frac{
\sqrt{z[k\wedge(n-k)]}
}{\tau}
\Biggr\}
\Biggr).
\end{align*}

Finally, combining all above bounds with 
\[
\p\l(\l\lvert T_{k;\eps}(\tau) - \E [T_{k;\eps}(\infty)] \r\rvert > z\r) \le\sum_{i = 1}^4 \p\l(\bigl\lvert U^{(i)}_k\bigr\rvert > \frac{z}{4}\l(\frac{k(n-k)}{n}\r)^{\frac{1-\eps}{1+\eps}}\r)
\] 
leads to the asserted bound on the tail probability, noting that the lower bound condition on $z$ is designed to ensure that
\[
\bigl\lvert U^{(1)}_k\bigr\rvert \le \frac{z}{4}\l(\frac{k(n-k)}{n}\r)^{\frac{1-\eps}{1+\eps}}. \qedhere
\]
\end{proof}

\begin{proof}[Proof of Theorem~\ref{th:rQcScan}]
Throughout the proof, for notational convenience, we assume that there is no rounding in determining the dyadic search locations and the probe points, and denote by $C$ any constant that depends only on $\eps$ and $\rho$ which may differ from one instance to another.
Recall that $\Phi = \omega^2\Psi \lVert\bm\Sigma\rVert^{1/2}$.
We omit $\Qc$ from the superscript or the subscript and write $T_k \equiv T_k(\tau_k)$ where there is no confusion.

\paragraph{Step 1.} First consider the situation where $q = 0$, in which case we have $\bm\delta = 0$, $\cp = n$ and  $\E[T_{k;\eps}(\infty)] = 0$.
Let us set, with some constants $c, C_0 \in (0, \infty)$ which only depend on $\eps$ and $\rho$, such that
\begin{align}
\label{eq:qcscan:param}
\zeta &= c\, \Phi^2 \er(\bm\Sigma)^{\frac{(3- \eps)\eps}{2+2\eps} } (\log\log(n))^{\frac{2\eps}{1+\eps}} 
\text{ \ and }
\tau_k = C_0 \Phi\, \er(\bm\Sigma)^{\frac{3\eps -1}{4+4\eps}} \l[ \frac{k \wedge (n-k)}{\log\log(n)} \r]^{\frac{1}{1+\eps}}.
\end{align}
For large enough $c$, we have
$$
\zeta \ge  c_3 \l(\frac{k (n - k)}{n}\r)^{\frac{2\eps}{1+\eps}}\frac{\Phi^{2+2\eps} \er(\bm\Sigma)^{{\eps}}}{\tau_k^{2\eps}}
$$ 
and thus $z = \zeta$ fulfils~\eqref{eq:p:monorm}.
Applying Proposition~\ref{p:monorm}, we obtain %
\begin{align*}
&\p\l\{\max_{k \in \mc D} \, \lvert T_{k} \rvert > \zeta \r\} 
\\
\le & \, c_4 \sum_{k\in \mc D}\exp\Biggl( -C \min\Biggl\{\frac{
\Phi^4 \er(\bm\Sigma)^{\frac{(3- \eps)\eps}{1+\eps} } [k\wedge(n-k)]^{\frac{1-3\eps}{1+\eps}} \log\log(n) }{\Phi^4 [k\wedge(n-k)]^{\frac{1-3\eps}{1+\eps}} \er(\bm\Sigma)^{\eps + \frac{(3\eps -1)(1 - 3\eps)}{4+4\eps}}}, 
\\
& \, \qquad \qquad \qquad
\frac{\Phi^4 \er(\bm\Sigma)^{\frac{(3- \eps)\eps}{1+\eps} } [k\wedge(n-k)]^{\frac{2-2\eps}{1+\eps}} (\log\log(n))^2 }{ \Phi^{4} \er(\bm\Sigma)^{\frac{1+\eps}{2} + \frac{(2 - 2\eps)(3\eps - 1)}{4 + 4\eps}} [k\wedge(n-k)]^{\frac{2-2\eps}{1+\eps}} }, 
\\
& \, \qquad \qquad \qquad \frac{\Phi^2 \er(\bm\Sigma)^{\frac{(3 - \eps)\eps}{2 + 2\eps}} [k\wedge(n-k)]^{\frac{1-\eps}{1+\eps}} \log\log(n) }{\Phi^2 \er(\bm\Sigma)^{\frac{\eps}{2} + \frac{(1 - \eps)(3\eps - 1)}{4 + 4\eps} } [k\wedge(n-k)]^{\frac{1-\eps}{1+\eps}} }, 
\\
& \, \qquad \qquad \qquad 
\frac{ \Phi \er(\bm\Sigma)^{\frac{(3 - \eps)\eps}{4 + 4\eps}} [k\wedge(n-k)]^{\frac{1}{1+\eps}} \log\log(n) }{ \Phi \er(\bm\Sigma)^{\frac{3\eps -1}{4+4\eps}} [k\wedge(n-k)]^{\frac{1}{1+\eps}} } \Biggr\}\Biggr).
\\ 
\le \,& \frac{2c_4 \log(n)}{\log(1/\rho)} \exp\l(- C \log\log(n)\min\l\{\er(\bm\Sigma)^{\frac{1+\eps}{4}},\, \log\log(n),\, \er(\bm\Sigma)^{\frac{1-\eps}{4}} \r\}\r) \lesssim \frac{1}{\log(n)}.
\end{align*}
In short, if $q = 0$, we have the assertion of the theorem holds provided that $c$ is sufficiently large compared to $c_3$ and $C_0$. 

\paragraph{Step 2.} Now suppose that $q = 1$. WLOG, let $\cp \le n/2$ such that $\Delta = \min\{\cp, n - \cp\} = \cp$. We continue with the parameters chosen as in~\eqref{eq:qcscan:param}.
Note that 
\[
\E[T_{k;\eps}(\infty)] = \bm \delta^\top \bm\Sigma^2 \bm \delta
\cdot
\l(\frac{k(n-k)}{n}\r)^{\frac{2\eps}{1+\eps}} \cdot
\left(
\frac{(n-\cp)^2}{(n-k)^2}
\wedge
\frac{\cp^2}{k^2}
\right) =: f_{k; \eps} \equiv f_k.
\]
As in Step~2 of Theorem~\ref{thm:mcscan}, we can always find $l^* \in \{0, \ldots, d_\rho - 1\}$ such that $\rho^{l^* + 1}n/2 < \cp \le \rho^{l^*} n/2$. In this step, we establish that the probe point $k^*$ selected from $\mc D$ is such that the event 
$$
\mc A_1 := \bigl\{ k^* \in \{ \rho^{l^* + 1}n/2, \rho^{l^*} n/2 \} \text{ \ and \ } T_{k^*}(\tau_k) > \zeta \bigr\},
$$ 
satisfies $\p(\mc A_1^c) \lesssim (\log(n))^{-1}$. 
For convenience, let us write $a^* = \rho^{l^* + 1}n/2$ and $b^* = \rho^{l^*} n/2$.
First, suppose that $\mc D \cap (0, a^*) \ne \emptyset$.
Consider some $m \in \mc D \cap (0, a^*)$ such that $m/a^* \le \rho$. 
Then, from~\eqref{eq:gamma:diff}, with $\gamma_k$ defined in Lemma~\ref{lem:samworth_lem7}, we have
\begin{align}
\frac{f_{a^*} - f_m}{\bm\delta^\top\bm\Sigma^2\bm\delta} & = \gamma^2_{a^*} - \gamma^2_{m} \ge ( \gamma_{a^*} - \gamma_{m}) \gamma_{a^*} 
\nn \\
& \ge \frac{(n - \cp)^2 (a^*)^{\frac{2\eps}{1 + \eps}}}{n^{\frac{2\eps}{1 + \eps}}(n - a^*)^{\frac{2}{1 + \eps}}} \l[ 1-\l(\frac{m}{a^*}\r)^{\frac{\eps}{1+\eps}} \r]
\nn \\
& \ge \frac{\rho^{\frac{2\eps}{1+\eps}}}{4}\l[ 1-\l(\frac{m}{a^*}\r)^{\frac{\eps}{1+\eps}} \r] \Delta^{\frac{2\eps}{1+\eps}}.
\label{eq:fa-fm}
\end{align}
Notice that for any $k \in \mc D \cap (0, a^*]$, we have
\begin{align*}
f_{a^*} - f_{\rho a^*}
\ge 
c_3 \l(\frac{k (n - k)}{n}\r)^{\frac{2\eps}{1+\eps}} \l( \frac{\Phi^{2+2\eps}  \er(\bm\Sigma)^{\eps}}{\tau_k^{2\eps}} + \frac{\Phi^{1+\eps} \er(\bm\Sigma)^{\frac{\eps}{2}} \lvert\bm\Sigma\bm\delta\rvert_2 }{\tau_k^{\eps}} \r)
\end{align*}
for large enough $c_0$ in~\eqref{eq:dense:dlb}, such that with $z = f_{a^*} - f_{\rho a^*}$, we have~\eqref{eq:p:monorm} fulfilled.
Then by Proposition~\ref{p:monorm}, noting that $\ell_k \le 1$,
\begin{align*}
& \p\l\{ T_{a^*} < \max_{m \in \mc D \cap (0, a^*)} T_{m} \r\} 
\\
\le \, & \p\l\{ \max_{m \in \mc D \cap (0, a^*)} \l\vert T_{a^*} - T_{m} - (f_{a^*} - f_{\rho a^*}) \r\vert \ge f_{a^*} - f_{\rho a^*} \r\}
\\
\le\, & %
2 \p\l\{ \max_{k \in \mc D \cap (0, a^*]} \l\vert T_{k} - f_k \r\vert \ge \frac{1}{2}(f_{a^*} - f_{\rho a^*}) \r\}
\\
\le \, & 2c_4 \sum_{k \in \mc D \cap (0, a^*]} 
\exp\Biggl( - C \min\Biggl\{ 
\frac{ \vert \bm\Sigma \bm\delta \vert_2^4 \Delta^{\frac{4\eps}{1 + \eps}} (\log\log(n))^{\frac{1 - 3\eps}{1 + \eps}} }
{\Phi^4 \er(\bm\Sigma)^{\eps + \frac{(1 - 3\eps) (3\eps - 1)}{4 + 4\eps} }}, 
\, \frac{ \vert \bm\Sigma \bm\delta \vert_2^2 \Delta^{\frac{4\eps}{1 + \eps}} (\log\log(n))^{\frac{1 - \eps}{1 + \eps}}}
{\Phi^2 [k\wedge(n-k)]^{\frac{2\eps}{1+\eps}} \er(\bm\Sigma)^{\frac{(1 - \eps) (3\eps - 1)}{4 + 4\eps}} }, 
\\
& \, \qquad \qquad \qquad \qquad
\frac{ \vert \bm\Sigma \bm\delta \vert_2^4 \Delta^{\frac{4\eps}{1 + \eps}}  (\log\log(n))^{\frac{2 - 2\eps}{1 + \eps}} }
{ \Phi^4 \er(\bm\Sigma)^{\frac{1+\eps}{2} + \frac{(2 - 2\eps)(3\eps - 1)}{4 + 4\eps}} }, 
\, 
\frac{ \vert \bm\Sigma \bm\delta \vert_2^2 \Delta^{\frac{2\eps}{1 + \eps}}  (\log\log(n))^{\frac{1 - \eps}{1 + \eps}} }
{\Phi^2 \er(\bm\Sigma)^{\frac{\eps}{2} + \frac{(1 - \eps)(3\eps - 1)}{4 + 4\eps}}},
\\
& \, \qquad \qquad \qquad \qquad
\frac{\vert \bm\Sigma \bm\delta \vert_2 \Delta^{\frac{2\eps}{1 + \eps}} (\log\log(n))^{\frac{1}{1 + \eps}} }
{\Phi [k \wedge (n - k)]^{\frac{\eps}{1 + \eps}} \er(\bm\Sigma)^{\frac{3\eps - 1}{4 + 4\eps}} }
\Biggr\}\Biggr)
\\
\le\,& \frac{4c_4 \log(n)}{\log(1/\rho)} \exp\Bigl(-C \log\log(n) \min\Bigl\{
\er(\bm\Sigma)^{\frac{1+\eps}{4}}, \,
\log\log(n), \,
\er(\bm\Sigma)^{\frac{1-\eps}{4}}
\Bigr\}\Bigr)
\lesssim \frac{1}{\log(n)}.
\end{align*}
Similarly, we can show that 
$$
\p\l\{ T_{b^*} < \max_{m \in \mc D \cap (b^*, n)} T_{m} \r\} \lesssim \frac{1}{\log(n)}.
$$
Finally, noting that
\begin{align}
\min_{k \in \{a^*, b^*\}} f_{k} &= 
\min\l\{ \frac{(n - \cp)^2 (a^*)^{\frac{2\eps}{1 + \eps}}}{n^{\frac{2\eps}{1 + \eps}} (n - a^*)^{\frac{2}{1 + \eps}} }, \, 
\frac{\cp^2 (n - b^*)^{\frac{2\eps}{1 + \eps}}}{n^{\frac{2\eps}{1 + \eps}} (b^*)^{\frac{2}{1 + \eps}} } \r\} \vert \bm\Sigma \bm\delta \vert_2^2
\nn \\
&\ge \min\l\{ \frac{\rho^{\frac{2\eps}{1 + \eps}}}{4} , \, \frac{\rho^{\frac{2}{1 + \eps}}}{2^{\frac{2\eps}{1 + \eps}}} \r\} \vert \bm\Sigma \bm\delta \vert_2^2 \Delta^{\frac{2\eps}{1 + \eps}} > 2 \zeta
\label{eq:dense:f:lb}
\end{align}
for large enough $c_0$. 
Therefore, by similar calculations, we have
\begin{align*}
& \p\l( \max\{ T_{a^*}, T_{b^*} \} < \zeta \r)
\\
\le & \, \p\l\{ \max_{k \in \{a^*, b^*\}} \vert T_{k} - f_k \vert > \min_{k \in \{a^*, b^*\}} f_k - \zeta \r\}
\\
\le & \, \p\l\{ \max_{k \in \{a^*, b^*\}} \vert T_{k} - f_k \vert > \min_{k \in \{a^*, b^*\}} \frac{ f_k }{2} \r\} \lesssim \frac{1}{\log(n)},
\end{align*}
which establishes that $\p(\mc A_1^c) \lesssim (\log(n))^{-1}$.

\paragraph{Step 3.}
Based on Step~2, provided that $\mc A_1$ holds, it is sufficient to consider the case where we have $k^* \in \{a^*, b^*\}$ in Algorithm~\ref{alg:cscan}.
By the arguments analogous to Step~3 in the proof of Theorem~\ref{thm:mcscan}, we have~\ref{os:loc:one}--\ref{os:loc:two} therein as well as~\eqref{eq:kstar} and~\eqref{eq:rstar} hold for $k^*$ and $r^*$ on $\mc A_1$.
Also, as in Step~4 in the proof of Theorem~\ref{thm:mcscan}, we consider the set
\begin{align*}
\mc P :=& \, \l\{(k, \ell) \;:\; \text{ pairs of the probe points in the same step of a call \texttt{OS}$(s, k^*, e)$} \r. 
\\
& \quad \l. \text{such that $k$ and $\ell$ lie on the same side of $\cp$ with $\vert k - \cp \vert < \vert \ell - \cp \vert$}, \r. 
\\
& \quad \l. \text{and \ } \vert k - \ell \vert > c_1 \l[ \frac{ \Phi \er(\bm\Sigma)^{\frac{(3 - \eps)\eps}{4 + 4\eps}}  }{\vert \bm\Sigma \bm\delta \vert_2} \r]^{\frac{1 + \eps}{\eps}} \log\log(n) \r\}.
\end{align*}
As before, there exists $\mc Q$ which depends only on $\{f_k\}_{k \in [n - 1]}$ and satisfies~\eqref{eq:set:P}.
Consider the following event
\begin{align*}
\mc A_2 := \l\{ V_k(\tau_{k, \ell}) > V_\ell(\tau_{k, \ell}) \quad \text{for all} \, (k, \ell) \in \mc P \r\},
\end{align*}
on which the desired rate of estimation is guaranteed.
From here on, we suppose that $\mc A_1$ holds and set, with some $C_1 \in (0, \infty)$,
\begin{align*}
\tau_{k, \ell} = C_1 \Phi\, \er(\bm\Sigma)^{\frac{3\eps -1}{4+4\eps}} \l[ \frac{ \vert k - \ell \vert }{\log\log(n)} \r]^{\frac{1}{1+\eps}}.
\end{align*}
We also write
\begin{align*}
\bm\xi_t(\tau) &:= \strunc_{\tau}(\mbf x_tY_t) - \E\l[ \strunc_{\tau}(\mbf x_tY_t) \r], \quad 
\wt{\bm\xi}_t(\tau) := \strunc_{\tau}(\wt{\mbf x}_t\wt{Y}_t) - \E\l[ \strunc_{\tau}(\wt{\mbf x}_t\wt{Y}_t) \r],
\\
\bm\eta_t(\tau) &:= \E\l[ \strunc_{\tau}(\mbf x_tY_t) \r] \text{ \ and \ } \bm\eta_t \equiv \bm\eta_t(\infty) = \E[ \mbf x_t Y_t],
\end{align*}
and recall the definitions of $\mbf w_\eps(k) = (w_{\eps, i}(k), \, i \in [n])^\top$ in~\eqref{eq:w} and $\mbf w_\eps(k, \ell) = (w_{\eps, i}(k, \ell), \, i \in [n])^\top$ in~\eqref{eq:w:kl}.
Then, we have $\vert \bm\xi_t(\tau) \vert_2 \le 2\tau$, and 
$$ 
V_k(\tau) - V_\ell(\tau) = \l\langle \sum_{t = 1}^n w_{\eps, t}(k, \ell) \strunc_\tau(\mbf x_t Y_t), \, 
\sum_{u = 1}^n w_{\eps, u}(k^*) \strunc_{\tau}(\wt{\mbf x}_u \wt{Y}_u) \r\rangle.
$$
Further, we can write, with $\bar{\mbf f}_k$ defined in~\eqref{eq:bar:f},
\begin{align*}
& V_k(\tau_{k, \ell}) - V_\ell(\tau_{k, \ell}) - \l\langle \bar{\mbf f}_k - \bar{\mbf f}_\ell, \, \bar{\mbf f}_{k^*} \r\rangle
\\
= &\, \l( \l\langle \sum_{t = 1}^n w_{\eps, t}(k, \ell) \bm\eta_t(\tau_{k, \ell}), \, \sum_{u = 1}^n w_{\eps, t}(k^*) \bm\eta_u(\tau_{k, \ell}) \r\rangle - \l\langle \sum_{t = 1}^n w_{\eps, t}(k, \ell) \bm\eta_t, \, \sum_{u = 1}^n w_{\eps, u}(k^*) \bm\eta_u \r\rangle \r)
\\
&\, + \l\langle \sum_{t = 1}^n w_{\eps, t}(k, \ell) \bm\xi_t(\tau_{k, \ell}), \, \sum_{u = 1}^n w_{\eps, u}(k^*) \bm\eta_u(\tau_{k, \ell}) \r\rangle
\\
&\,  + \l\langle \sum_{t = 1}^n w_{\eps, t}(k, \ell) \bm\eta_t(\tau_{k, \ell}), \, \sum_{u = 1}^n w_{\eps, u}(k^*) \wt{\bm\xi}_u(\tau_{k, \ell}) \r\rangle
\\
&\, + \l\langle \sum_{t = 1}^n w_{\eps, t}(k, \ell) \bm\xi_t(\tau_{k, \ell}), \, \sum_{u = 1}^n w_{\eps, u}(k^*) \wt{\bm\xi}_u(\tau_{k, \ell}) \r\rangle
=: U^{(1)}_{k, \ell} + U^{(2)}_{k, \ell} + U^{(3)}_{k, \ell} + U^{(4)}_{k, \ell}.
\end{align*}

Note that we have for all $(k, \ell) \in \mc P$, 
\begin{align}
\label{eq:dense:fkl}
\l\langle \bar{\mbf f}_k - \bar{\mbf f}_\ell, \, \bar{\mbf f}_{k^*} \r\rangle = \vert \bm\Sigma \bm\delta \vert_2^2 (\gamma_k - \gamma_\ell) \gamma_{k^*} 
\ge \frac{C \vert k - \ell \vert}{ \Delta^{\frac{1 - \eps}{1 + \eps}} } \vert \bm\Sigma \bm\delta \vert_2^2,
\end{align}
by Lemma~\ref{lem:samworth_lem7} and~\eqref{eq:dense:f:lb}.
Then, writing
\begin{align*}
\p\l\{ \exists (k, \ell) \in \mc P: \, V_k(\tau_{k, \ell}) \le V_\ell(\tau_{k, \ell}), \, \mc A_1 \r\}
& \le \sum_{i = 1}^4 \p\l\{ \exists (k, \ell) \in \mc P: \, \vert U^{(i)}_{k, \ell} \vert \ge \frac{\l\langle \bar{\mbf f}_k - \bar{\mbf f}_\ell, \, \bar{\mbf f}_{k^*} \r\rangle}{4}, \, \mc A_1 \r\}
\\
&=: P_1 + P_2 + P_3 + P_4,
\end{align*}
we bound each $P_i, \, i \in [4]$.
From here on, all the constants omitted in $\lesssim$ or $\asymp$ depend only on $\eps$ and $\rho$.

\begin{enumerate}[label = \textbf{(\roman*)}]
\item \textbf{Bounding $P_1$.}
Note that from Lemma~\ref{lem:samworth_lem7} together with~\eqref{eq:kstar} and~\eqref{eq:rstar}, we have for all $(k, \ell) \in \mc P$,
\begin{align}
\label{eq:dense:kl}
\l\vert \sum_{t = 1}^n w_{\eps, t}(k, \ell) \bm\eta_t \r\vert_2 \asymp \frac{\vert k - \ell \vert}{\Delta^{\frac{1}{1 + \eps}}} \vert \bm\Sigma \bm\delta \vert_2.
\end{align}
Also, from~\eqref{eq:dense:f:lb}, we have 
\begin{align}
\label{eq:dense:kstar}
\l\vert \sum_{t = 1}^n w_{\eps, t}(k^*) \bm\eta_t \r\vert_2 \asymp 
\vert \bm\Sigma \bm\delta \vert_2 \Delta^{\frac{\eps}{1 + \eps}}.
\end{align}
Next, following the steps analogous to those in~\eqref{eq:bias:l2} 
\begin{align}
\l\vert \sum_{t = 1}^n w_{\eps, t}(k, \ell) \l[ \bm\eta_t(\tau_{k, \ell}) - \bm\eta_t \r] \r\vert_2 
&\le 
\frac{ \vert \mbf w_{\eps}(k, \ell) \vert_1 }{\tau_{k, \ell}^\eps} \Phi^{1 + \eps} \er(\bm\Sigma)^{\frac{\eps}{2}}
\lesssim \frac{ \vert k - \ell \vert }{\tau_{k, \ell}^\eps \Delta^{\frac{1}{1 + \eps}}} \Phi^{1 + \eps} \er(\bm\Sigma)^{\frac{\eps}{2}}
\nn \\
&\lesssim \frac{ \vert k - \ell \vert^{\frac{1}{1 + \eps}} }{\Delta^{\frac{1}{1 + \eps}}} \Phi \, \er(\bm\Sigma)^{\frac{\eps(3 - \eps)}{4 + 4\eps}} (\log\log(n))^{\frac{\eps}{1 + \eps}} 
\nn\\
&\lesssim \l\vert \sum_{t = 1}^n w_{\eps, t}(k, \ell) \bm\eta_t \r\vert_2\label{eq:dense:bias:kl} 
\end{align} 
where the second inequality follows from Lemma~\ref{lem:wkl}, and the last from~\eqref{eq:dense:kl} and from the lower bound on $\vert k - \ell \vert$ in $\mc P$.
Similarly, we have
\begin{align}
\l\vert \sum_{t = 1}^n w_{\eps, t}(k^*) \l[ \bm\eta_t(\tau_{k, \ell}) - \bm\eta_t \r] \r\vert_2 
&\le 
\frac{ \vert \mbf w_{\eps}(k) \vert_1 }{\tau_{k, \ell}^\eps} \Phi^{1 + \eps} \er(\bm\Sigma)^{\frac{\eps}{2}}
\nn \\
&\lesssim \frac{[k^* \wedge (n - k^*) ]^{\frac{\eps}{1 + \eps}} }{\vert k - \ell \vert^{\frac{\eps}{1 + \eps}}} \Phi\, \er(\bm\Sigma)^{\frac{\eps(3 - \eps)}{4 + 4\eps}} (\log\log(n))^{\frac{\eps}{1 + \eps}}
\nn \\
&\lesssim \l\vert \sum_{t = 1}^n w_{\eps, t}(k^*) \bm\eta_t \r\vert_2,
\label{eq:dense:bias:kstar}
\end{align} 
where the second inequality follows from~\eqref{eq:w:eps}, and the last from~\eqref{eq:dense:kstar} and the lower bound on $\vert k - \ell \vert$ in $\mc P$.
With~\eqref{eq:dense:kl},~\eqref{eq:dense:kstar},~\eqref{eq:dense:bias:kl} and~\eqref{eq:dense:bias:kstar}, we have
\begin{align}
U^{(k, \ell)}_1 \le & \,
\l\vert \l\langle \sum_{t = 1}^n w_{\eps, t}(k, \ell) \l[ \bm\eta_t(\tau_{k, \ell}) - \bm\eta_t \r], \, \sum_{u = 1}^n w_{\eps, u}(k^*) \bm\eta_u(\tau_{k, \ell}) \r\rangle \r\vert
+
\nn \\
& \qquad \l\vert \l\langle \sum_{t = 1}^n w_{\eps, t}(k, \ell) \bm\eta_t, \, \sum_{u = 1}^n w_{\eps, u}(k^*) \l[ \bm\eta_u(\tau_{k, \ell}) - \bm\eta_u \r] \r\rangle \r\vert
\nn \\
\lesssim & \,  \l\vert \sum_{t = 1}^n w_{\eps, t}(k, \ell) \bm\eta_t \r\vert_2 \cdot \l\vert \sum_{t = 1}^n w_{\eps, t}(k^*) \bm\eta_t \r\vert_2
\lesssim \frac{\vert k - \ell \vert}{\Delta^{\frac{1 - \eps}{1 + \eps}}} \vert \bm\Sigma \bm\delta \vert_2^2,
\label{eq:dense:u:one}
\end{align}
where the hidden multiplying constants in \enquote{$\lesssim$} can be made arbitrarily small for sufficiently large $c_1$ in $\mc P$.
This, together with~\eqref{eq:dense:fkl}, gives $P_1 = 0$.

\item \textbf{Bounding $P_2$.}
Following the steps analogous to those taken in~\eqref{e:bd:aYx}, we have for any $\mbf a \in \R^p$, $\tau > 0$ and $\mbf w = (w_1, \ldots, w_n)^\top \in \R^n$,
\begin{align}
\E\l[ \l\langle \mbf a, \, \sum_{t = 1}^n w_t \bm\xi_t(\tau) \r\rangle^2 \r]
&= \sum_{t = 1}^n w_t^2
\E\l[ \l\langle \mbf a, \, \bm\xi_t(\tau) \r\rangle^2 \r]
\nn \\
&\le \sum_{t = 1}^n w_t^2 \vert \mbf a \vert_2^{1 - \eps} \tau^{1 - \eps} \E\l[ \l\langle \mbf a, \, \strunc_{\tau}(\mbf x_t Y_t) \r\rangle^{1 + \eps} \r]
\nn \\
&\le \Phi^{1 + \eps} \tau^{1 - \eps} \vert \mbf a \vert_2^2  \vert \mbf w \vert_2^2.
\label{eq:dense:xi:var}
\end{align}
In particular, this gives
\begin{align*}
\E\l[ \l\langle \mbf a, \, \sum_{t = 1}^n w_{\eps, t}(k, \ell) \bm\xi_t(\tau_{k, \ell}) \r\rangle^2 \r]
&\le \Phi^{1 + \eps} \tau_{k, \ell}^{1 - \eps} \vert \mbf a \vert_2^2  \vert \mbf w_\eps(k, \ell) \vert_2^2
\\
&\lesssim \Phi^{1 + \eps} \tau_{k, \ell}^{1 - \eps} \vert \mbf a \vert_2^2 \frac{\vert k - \ell \vert}{\Delta^{\frac{2}{1 + \eps}}},
\end{align*}
where the last inequality follows from Lemma~\ref{lem:wkl}.
Then we apply Bernstein's inequality (Lemma~\ref{lem:bernstein}) and obtain, for $z \ge 0$,
\begin{align*}
& \p\l\{ \vert U^{(2)}_{k, \ell} \vert \ge z, \, \mc A_1 \r\}
\\
\le & \, 2 \exp\l( - C \min\l\{ \frac{z^2}{ \Phi^{1 + \eps} \tau_{k, \ell}^{1 - \eps} \vert k - \ell \vert \vert \bm\Sigma \bm\delta \vert_2^2 \Delta^{\frac{2\eps - 2}{1 + \eps}} }, \, \frac{z}{\tau_{k, \ell} \vert \bm\Sigma \bm\delta \vert_2 \Delta^{\frac{\eps - 1}{1 + \eps}}} \r\} \r),
\end{align*}
where the upper bound follows from~\eqref{eq:w:eps},~\eqref{eq:kstar},~\eqref{eq:dense:kstar} and Lemma~\ref{lem:wkl}.
This gives
\begin{align*}
P_2 \le & \, 
\p\l\{ \max_{ (k, \ell) \in \mc P } \vert U^{(2)}_{k, \ell} \vert \ge \frac{\l\langle \bar{\mbf f}_k - \bar{\mbf f}_\ell, \, \bar{\mbf f}_{k^*} \r\rangle}{4} , \, \mc A_1 \r\}
\\
\le & \, 32 \log^2(n) \max_{ (k, \ell) \in \mc P } \exp\l( - C \min\l\{ \frac{\vert k - \ell \vert^{\frac{2\eps}{1 + \eps}} \vert \bm\Sigma \bm\delta \vert_2^2 (\log\log(n))^{\frac{1 - \eps}{1 + \eps}} }
{ \Phi^2 \er(\bm\Sigma)^{\frac{(1 - \eps)(3\eps - 1)}{4 + 4\eps}} }, \r. \r.
\\
& \qquad \qquad \qquad \qquad \qquad \l. \l. 
\frac{ \vert k - \ell \vert^{\frac{\eps}{1 + \eps}} \vert \bm\Sigma \bm\delta \vert_2 (\log\log(n))^{\frac{1}{1 + \eps}} }
{ \Phi \er(\bm\Sigma)^{\frac{3\eps - 1}{4 + 4\eps}} } \r\} \r) 
\\
\le & \, 32 \log^2(n) \exp\l( - C \log\log(n) \min\l\{ \er(\bm\Sigma)^{\frac{1 + \eps}{4}}, \, \er(\bm\Sigma)^{\frac{1 - \eps}{4}} \r\} \r) \lesssim \frac{1}{\log(n)},
\end{align*}
where the second inequality follows from~\eqref{eq:set:P}
and~\eqref{eq:dense:fkl}, and the penultimate one from the lower bound on $\vert k - \ell \vert$ in $\mc P$ for large enough $c_1$.

\item \textbf{Bounding $P_3$.}
By~\eqref{eq:dense:xi:var}, we have
\begin{align*}
\E\l[ \l\langle \mbf a, \, \sum_{t = 1}^n w_{\eps, t}(k^*) \bm\xi_t(\tau_{k, \ell}) \r\rangle^2 \r]
&\le \Phi^{1 + \eps} \tau_{k, \ell}^{1 - \eps} \vert \mbf a \vert_2^2  \vert \mbf w_\eps(k^*) \vert_2^2
\\
&\lesssim \Phi^{1 + \eps} \tau_{k, \ell}^{1 - \eps} \vert \mbf a \vert_2^2 \Delta^{\frac{\eps - 1}{1 + \eps}},
\end{align*}
where the last inequality follows from~\eqref{eq:w:eps} and~\eqref{eq:kstar}.
Then applying Bernstein's inequality (Lemma~\ref{lem:bernstein}), we obtain for $z \ge 0$,
\begin{align*}
& \p\l\{ \vert U^{(3)}_{k, \ell} \vert \ge z, \, \mc A_1 \r\}
\\
\le & \, 2 \exp\l( - C \min\l\{ \frac{z^2}{ \Phi^{1 + \eps} \tau_{k, \ell}^{1 - \eps} \vert \bm\Sigma \bm\delta \vert_2^2 \vert k - \ell \vert^2  \Delta^{-\frac{3 - \eps}{1 + \eps}} }, \, 
\frac{z}
{\tau_{k, \ell} \vert \bm\Sigma \bm\delta \vert_2 \vert k - \ell \vert \Delta^{-\frac{2}{1 + \eps}}} \r\} \r),
\end{align*}
where the inequality follows from~\eqref{eq:w:eps},~\eqref{eq:kstar} and~\eqref{eq:dense:kl}.
This gives
\begin{align*}
P_3 \le & \, 
\p\l\{ \max_{ (k, \ell) \in \mc P } \vert U^{(3)}_{k, \ell} \vert \ge \frac{\l\langle \bar{\mbf f}_k - \bar{\mbf f}_\ell, \, \bar{\mbf f}_{k^*} \r\rangle}{4} , \, \mc A_1 \r\}
\\
\le & \, 32 \log^2(n) \max_{ (k, \ell) \in \mc P } \exp\l( - C \min\l\{ \frac{ \vert \bm\Sigma \bm\delta \vert_2^2 \Delta (\log\log(n))^{\frac{1 - \eps}{1 + \eps}} }
{ \Phi^2 \er(\bm\Sigma)^{\frac{(1 - \eps)(3\eps - 1)}{4 + 4\eps}} \vert k - \ell \vert^{\frac{1 - \eps}{1 + \eps}} }, \r. \r.
\\
& \qquad \qquad \qquad \qquad \qquad \qquad  \l. \l. \frac{ \vert \bm\Sigma \bm\delta \vert_2 \Delta (\log\log(n))^{\frac{1}{1 + \eps}} }
{ \Phi \er(\bm\Sigma)^{\frac{3\eps - 1}{4 + 4\eps}} \vert k - \ell \vert^{\frac{1}{1 + \eps}}} \r\} \r) 
\\
\le & \, 32 \log^2(n) \max_{ (k, \ell) \in \mc P } \exp\l( - C \min\l\{ \frac{ \vert \bm\Sigma \bm\delta \vert_2^2 \Delta^{\frac{2\eps}{1 + \eps}} (\log\log(n))^{\frac{1 - \eps}{1 + \eps}} }
{ \Phi^2 \er(\bm\Sigma)^{\frac{(1 - \eps)(3\eps - 1)}{4 + 4\eps}} }, \r. \r.
\\
& \qquad \qquad \qquad \qquad \qquad \qquad  \l. \l. \frac{ \vert \bm\Sigma \bm\delta \vert_2 \Delta^{\frac{\eps}{1 + \eps}} (\log\log(n))^{\frac{1}{1 + \eps}} }
{ \Phi \er(\bm\Sigma)^{\frac{3\eps - 1}{4 + 4\eps}}} \r\} \r) 
\\
\le & \, 32 \log^2(n) \exp\l( - C \log\log(n) \min\l\{ \er(\bm\Sigma)^{\frac{1 + \eps}{4}}, \, \er(\bm\Sigma)^{\frac{1 - \eps}{4}} \r\} \r) \lesssim \frac{1}{\log(n)},
\end{align*}
where the second inequality follows from~\eqref{eq:set:P}
and~\eqref{eq:dense:fkl}, the third from that $\vert k - \ell \vert \lesssim \Delta$ thanks to~\ref{os:loc:two}, and the penultimate one holds under~\eqref{eq:dense:dlb} for large enough $c_0$.

\item \textbf{Bounding $P_4$.}
Let us define 
\begin{align*}
\bm\Gamma_{k, \ell}(\tau) = \sum_{t = 1}^n w_{t; \eps}(k, \ell)^2 \E[ \bm\xi_t(\tau) \bm\xi_t(\tau)^\top ]
\text{ \ and \ }
\wt{\bm\Gamma}_{k}(\tau) = \sum_{u = 1}^n w_{t; \eps}(k)^2 \E[\wt{\bm\xi}_u(\tau) \wt{\bm\xi}_u(\tau)^\top].
\end{align*}
By Lemmas~\ref{lem:eps:moment} and~\ref{lem:wkl} and~\eqref{e:bd:aYx}, for every $\mbf a\in\R^p$,
\begin{align*}
\mbf a^\top \bm\Gamma_{k, \ell}(\tau) \mbf a & \le 
\sum_{t = 1}^n w_{t; \eps}(k, \ell)^2
\E[\langle \mbf a, \strunc_{\tau}(\mbf x_t Y_t) \rangle^2] %
\lesssim \frac{ \omega^{2 + 2\eps} \Psi^{1+\eps} \lVert\bm\Sigma \rVert^{\frac{1+\eps}{2}} \vert \mbf a \vert_2^{2} \tau^{1-\eps} \vert k - \ell \vert}{\Delta^{\frac{2}{1 + \eps}}}\\
\tr\l( \bm\Gamma_{k, \ell}(\tau)\r) & \le
\sum_{t = 1}^n w_{t; \eps}(k, \ell)^2
\E[\lvert \strunc_{\tau}(\mbf x_t Y_t) \rvert_2^2] %
\lesssim \frac{ \omega^{2 + 2\eps} \Psi^{1+\eps} \tr\l(\bm\Sigma \r)^{\frac{1+\eps}{2}} \tau^{1-\eps} \vert k - \ell \vert}{\Delta^{\frac{2}{1 + \eps}}}
\end{align*}
and similarly,
\begin{align*}
\mbf a^\top \wt{\bm\Gamma}_{k}(\tau) \mbf a & \le
\sum_{t = 1}^n w_{t; \eps}(k)^2
\E[\langle \mbf a, \strunc_{\tau}(\mbf x_t Y_t) \rangle^2] 
\lesssim \frac{ \omega^{2 + 2\eps} \Psi^{1+\eps} \lVert\bm\Sigma\rVert^{\frac{1+\eps}{2}} \lvert \mbf a \rvert_2^{2} \tau^{1-\eps} }{\Delta^{\frac{1 - \eps}{1 + \eps}}}\\
\tr\l( \wt{\bm\Gamma}_{k}(\tau) \r)& \le
\sum_{t = 1}^n w_{t; \eps}(k)^2
\E[\lvert\strunc_{\tau}(\mbf x_t Y_t) \rvert_2^2] 
\lesssim \frac{ \omega^{2 + 2\eps} \Psi^{1+\eps} \tr\l(\bm\Sigma\r)^{\frac{1+\eps}{2}}\tau^{1-\eps} }{\Delta^{\frac{1 - \eps}{1 + \eps}}}
\end{align*}
by~\eqref{eq:w:eps}. 
From these, we derive
\begin{align*}
\Vert \bm\Gamma_{k, \ell}(\tau) \Vert &\lesssim \frac{\Phi^{1+\eps} \tau^{1-\eps} \vert k - \ell \vert}{\Delta^{\frac{2}{1 + \eps}}}, \quad 
\Vert \wt{\bm\Gamma}_{k}(\tau) \Vert \lesssim  \frac{\Phi^{1+\eps} \tau^{1-\eps} }{\Delta^{\frac{1 - \eps}{1 + \eps}}},
\\
\tr(\bm\Gamma_{k, \ell}(\tau)) &\lesssim \frac{\Phi^{1+\eps} \tau^{1-\eps} \er(\bm\Sigma)^{\frac{1 + \eps}{2}} \vert k - \ell \vert}{\Delta^{\frac{2}{1 + \eps}}} \text{ \ and \ }
\tr(\wt{\bm\Gamma}_{k}(\tau)) \lesssim  \frac{\Phi^{1+\eps} \tau^{1-\eps} \er(\bm\Sigma)^{\frac{1 + \eps}{2}} }{\Delta^{\frac{1 - \eps}{1 + \eps}}}.
\end{align*}
Then, we apply Lemma~\ref{lem:inner:prod} and obtain, for any $z \ge 0$,
\begin{align*}
& \p\l\{ \vert U^{(4)}_{k, \ell} \vert \ge z, \mc A_1 \r\} 
\\
\lesssim & \, \exp\l(
-C \min\left\{
\frac{z^2}{\tr(\bm\Gamma_{k, \ell}(\tau_{k, \ell}) \wt{\bm\Gamma}_{k^*}(\tau_{k, \ell}))},
\frac{z}{\sqrt{\|\bm\Gamma_{k, \ell}(\tau_{k, \ell}) \| \|\wt{\bm\Gamma}_{k^*}(\tau_{k, \ell})\|}}, \r. \r.
\\
& \, \qquad \qquad 
\l( \frac{z^2}{
\tau_{k, \ell}^2 \max\{ |{\mathbf w}_\eps(k^*)|_\infty^2\|\bm\Gamma_{k, \ell}(\tau_{k, \ell})\|, |\mathbf w_\eps(k, \ell)|_\infty^2\|\wt{\bm\Gamma}_{k^*}(\tau_{k, \ell})\| \}} \r)^{1/3},
\\
& \, \qquad \qquad \l.\l.
\frac{z^{1/2}}{\tau_{k, \ell} |\mathbf w_\eps(k, \ell)|_\infty^{1/2} |{\mathbf w}_\eps(k^*)|_\infty^{1/2}}
\right\}
\r)
\\
\lesssim & \, \exp\l(
-C \min\left\{
\frac{z^2}{ \Phi^{2 + 2\eps} \tau_{k, \ell}^{2 - 2\eps} \er(\bm\Sigma)^{\frac{1 + \eps}{2}} \vert k - \ell \vert \Delta^{-\frac{3 - \eps}{1 + \eps}}
}, \, 
\frac{z}{ \Phi^{1 + \eps} \tau_{k, \ell}^{1 - \eps} \sqrt{ \vert k - \ell \vert } \Delta^{ - \frac{3 - \eps}{2 + 2\eps}} }, \r. \r.
\\
& \, \qquad \qquad \l.\l.
\l( \frac{z^2}{
\Phi^{1 + \eps} \tau_{k, \ell}^{3 - \eps} \Delta^{- \frac{3 - \eps}{1 + \eps}}} \r)^{1/3}, \, 
\frac{z^{1/2}}{\tau_{k, \ell} \Delta^{-\frac{1}{1 + \eps}}}
\right\}
\r),
\end{align*}
where we use~\eqref{eq:w:eps} and Lemma~\ref{lem:wkl}.
This gives, together with~\eqref{eq:dense:fkl}
\begin{align*}
P_4 \le & \, 
\p\l\{ \max_{ (k, \ell) \in \mc P } \vert U^{(4)}_{k, \ell} \vert \ge \frac{\l\langle \bar{\mbf f}_k - \bar{\mbf f}_\ell, \, \bar{\mbf f}_{k^*} \r\rangle}{4} , \, \mc A_1 \r\}
\\
\lesssim & \, \log^2(n)\max_{ (k, \ell) \in \mc P }
\exp\l(
-C \min\left\{
\frac{  \vert \bm\Sigma \bm\delta \vert_2^4 \Delta \vert k - \ell \vert^{\frac{3\eps - 1}{1 + \eps}} (\log\log(n))^{\frac{2 - 2\eps}{1 + \eps}} }
{ \Phi^4 \er(\bm\Sigma)^{\frac{\eps(3 - \eps)}{1 + \eps}} 
}, \r. \r.
\\
& \, \qquad \qquad 
\frac{ \vert \bm\Sigma \bm\delta \vert_2^2 \Delta^{\frac{1}{2}} \vert k - \ell \vert^{\frac{3\eps - 1}{2 + 2\eps}} (\log\log(n))^{\frac{1 - \eps}{1 + \eps}} }
{ \Phi^2 \er(\bm\Sigma)^{\frac{(1 - \eps)(3\eps - 1)}{4 + 4\eps}} }, 
\\
& \, \qquad \qquad 
\l( \frac{ \vert \bm\Sigma \bm\delta \vert_2^4 \Delta \vert k - \ell \vert^{\frac{3\eps - 1}{1 + \eps}} (\log\log(n))^{\frac{3 - \eps}{1 + \eps}} }
{\Phi^4 \er(\bm\Sigma)^{\frac{(3 - \eps)(3\eps - 1)}{4 + 4\eps}} } \r)^{1/3},
\\
& \, \qquad \qquad \l.\l.
\frac{ \vert \bm\Sigma \bm\delta \vert_2 \Delta^{\frac{1}{2}} (\log\log(n))^{\frac{1}{1 + \eps}} }
{ \Phi \er(\bm\Sigma)^{\frac{3\eps - 1}{4 + 4\eps}} \vert k - \ell \vert^{\frac{1 - \eps}{2 + 2\eps}} }
\right\}
\r)
\\
\lesssim & \, \log^2(n)\max_{ (k, \ell) \in \mc P }
\exp\l(
-C \log\log(n) \min\left\{ \log\log(n),  %
\er(\bm\Sigma)^{\frac{1 + \eps}{4}},  %
\er(\bm\Sigma)^{\frac{3 - \eps}{12}}, %
\er(\bm\Sigma)^{\frac{1 - \eps}{4}}
\right\}
\r)
\\
\lesssim & \, \frac{1}{\log(n)},
\end{align*}
where the third inequality follows from separately considering when $\eps \in [1/3, 1)$ (in which case we evoke the lower bound on $\vert k - \ell \vert$) and when $\eps \in (0, 1/3)$ (in which case we use that $\vert k - \ell \vert \lesssim \Delta$).
\end{enumerate}
Altogether, we establish that $\p(\mc A_1 \cap \mc A_2^c) \lesssim (\log(n))^{-1}$, which proves the claim in combination with that $\p(\mc A_1^c) \lesssim (\log(n))^{-1}$.
\end{proof}

\subsection{Proof of Theorem~\ref{thm:exp:mcscan}}

\begin{prop}
\label{prop:exp:sparse}
Under the AMOC model~\eqref{eq:amoc}, suppose that \Cref{a:weibull} holds. 
Fix $\mbf w = (w_1, \ldots, w_n)^\top \in \R^n$.
Then there exist some constants $C_0, C_1 \in (0, \infty)$ which depend only on $\kappa$, such that
for any $z > 0$, 
\begin{align*}
\p\l\{ \l\vert \sum_{t \in [n]} w_t \l( \mbf x_t Y_t - \E\l[ \mbf x_t Y_t\r] \r) \r\vert_\infty \ge C_0 \omega^2 \bar{\sigma}_X \Psi z \r\} \le C_1 p \exp\l[ - \min\l\{\frac{z^2}{\vert \mbf w \vert_2^2}, \, \l(\frac{z}{\vert \mbf w \vert_\infty}\r)^{\frac{\kappa}{2}} \r\} \r].
\end{align*}
\end{prop}

\begin{proof}
Let us write $\bm\eta_t = (\mbf v_t^\top, \vep_t/\sigma)^\top$.
For any fixed $\mbf a, \mbf b_1, \ldots, \mbf b_n \in \R^{p + 1}$, we have
\begin{align*}
& \sum_{t \in [n]} w_t \mbf a^\top \bm\eta_t \bm\eta_t^\top \mbf b_t  
= \bm\eta^\top \mbf A \bm\eta = \bm\eta^\top \mbf A^\top \bm\eta, \text{ \ where \ } \\
& \mbf A = \bmx 
w_1 \mbf a \mbf b_1^\top & \mbf O & \ldots & \mbf O \\
\mbf O & w_2 \mbf a \mbf b_2^\top & \ldots & \mbf O \\
\vdots & & \ddots & \vdots \\
\mbf O & \mbf O & \ldots & w_n \mbf a \mbf b_n^\top 
\emx \in \R^{(p+1)n \times (p + 1)n}.
\end{align*}
Noting that
\begin{align*}
\Vert \mbf A \Vert_{\text{F}}^2 = \vert \mbf a \vert_2^2 \sum_{t \in [n]} w_t^2 \vert \mbf b_t \vert_2^2 \text{ \ and \ } \Vert \mbf A \Vert \le \vert \mbf a \vert_2 \vert \mbf w \vert_\infty \vert \mbf b_t \vert_2,
\end{align*}
by Lemma~\ref{lem:sambale}, we have for any $z > 0$,
\begin{align}
& \p\l\{ \l\vert \sum_{t \in [n]} w_t \l( \mbf a^\top \bm\eta_t \bm\eta_t^\top \mbf b_t - \E\l[ \mbf a^\top \bm\eta_t \bm\eta_t^\top \mbf b_t \r] \r) \r\vert \ge z \r\}
\nn \\
\le & \, 2 \exp\l[ - \frac{1}{C_\kappa} \min\l\{ \frac{z^2}{\omega^4 \vert \mbf a \vert_2^2 \sum_{t \in [n]} w_t^2 \vert \mbf b_t \vert_2^2 }, \, \l( \frac{z}{\omega^2 \vert \mbf a \vert_2 \vert \mbf w \vert_\infty \vert \mbf b_t \vert_2} \r)^{\frac{\kappa}{2}} \r\} \r].
\label{eq:sambale}
\end{align}
Next, we may write, with $\bm\beta^\circ_t = \bm\beta_0 \mathbb{I}_{\{t \le \cp\}} + \bm\beta_1 \mathbb{I}_{\{t > \cp\}}$,
\begin{align*}
& \p\l\{ \l\vert \sum_{t \in [n]} w_t \l( \mbf x_t Y_t - \E\l[ \mbf x_t Y_t\r] \r) \r\vert_\infty \ge C_0 \omega^2 \bar{\sigma}_X \Psi z \r\} \\
\le & \, 
\p\l\{ \l\vert \sum_{t \in [n]} w_t \mbf x_t \vep_t \r\vert_\infty \ge \frac{C_0}{2} \omega^2 \bar{\sigma}_X \Psi z \r\} + 
\p\l\{ \l\vert \sum_{t \in [n]} w_t \l( \mbf x_t \mbf x_t^\top  \bm\beta^\circ_t - \bm\Sigma \bm\beta^\circ_t \r) \r\vert_\infty \ge \frac{C_0}{2} \omega^2 \bar{\sigma}_X \Psi z \r\}.
\end{align*}
Let us denote by $\bm\varphi_m(i) \in \R^m$ the vector of zeros except for its $i$th element set to be one.
Then, applying~\eqref{eq:sambale} with $\mbf a = \sigma \bm\varphi_{p + 1}(p + 1)$ and $\mbf b_t = \bm\Sigma^{1/2} \bm\varphi_{p + 1}(i)$ for all $t$ and $i \in [p]$, gives
\begin{align*}
& \p\l\{ \l\vert \sum_{t \in [n]} w_t \mbf x_t \vep_t \r\vert_\infty \ge \frac{C_0}{2} \omega^2 \bar{\sigma}_X \Psi z \r\} 
\le 2 p \exp\l[ - \frac{1}{C_\kappa} \min\l\{ \frac{C_0^2 z^2}{4 \vert \mbf w \vert_2^2 } , \, \l( \frac{C_0 z}{2 \vert \mbf w \vert_\infty } \r)^{\frac{\kappa}{2}} \r\} \r]
\end{align*}
and similarly, with $\mbf a = \bm\Sigma^{1/2} \bm\varphi_{p + 1}(i)$ for $i \in [p]$, and $\mbf b_t = \bm\Sigma^{1/2} \bm\beta^\circ_t$, we derive that
\begin{align*}
& \p\l\{ \l\vert \sum_{t \in [n]} w_t \l( \mbf x_t \mbf x_t^\top  \bm\beta^\circ_t - \bm\Sigma \bm\beta^\circ_t \r) \r\vert_\infty \ge \frac{C_0}{2} \omega^2 \bar{\sigma}_X \Psi z \r\} 
\\
\le & \, 
2 p \exp\l[ - \frac{1}{C_\kappa} \min\l\{ \frac{C_0^2\omega^4 \bar{\sigma}_X^2 \Psi^2 z^2}{4 \bar{\sigma}_X^2 \vert \mbf w \vert_2^2 \max_{j \in \{0, 1\}} \vert \bm\Sigma^{1/2} \bm\beta_j \vert_2^2 } , \r. \r. 
\\
& \qquad \qquad \l. \l. \l( \frac{C_0 \omega^2 \bar{\sigma}_X \Psi z}{2 \omega^2 \bar{\sigma}_X \vert \mbf w \vert_\infty \max_{j \in \{0, 1\}} \vert \bm\Sigma^{1/2} \bm\beta_j \vert_2 } \r)^{\frac{\kappa}{2}} \r\} \r]
\\
\le & \, 
2 p \exp\l[ - \frac{1}{C_\kappa} \min\l\{ \frac{C_0^2 z^2}{4 \vert \mbf w \vert_2^2 } , \, \l( \frac{C_0 z}{2 \vert \mbf w \vert_\infty } \r)^{\frac{\kappa}{2}} \r\} \r],
\end{align*}
which concludes the proof.
\end{proof}

\begin{proof}[Proof of Theorem~\ref{thm:exp:mcscan}]
Throughout the proof, for notational convenience, we assume that there is no rounding in determining the dyadic search locations and the probe points.
We follow similar steps as in the proof of Theorem~\ref{thm:mcscan}, with $\bar{\Phi} = \omega^2 \Psi \bar{\sigma}_X$.
We omit $\Mc$ from the superscript or the subscript and write $T_k \equiv T_k(\infty)$, ${\mbf T}_k = {\mbf T}_{k; 1}(\infty)$ and, recalling~\eqref{eq:bar:f}, $\bar{\mbf f}_k \equiv \bar{\mbf f}_{k; 1}$. 
Throughout, $C$ denotes a constant that only depends on $\kappa$ and $\rho$, whose value may differ from one instance to another.

\paragraph{Step 1.}
Let us write
\begin{align*}
{\mc A}_0 := \l\{ \max_{k \in \mc D} \l\vert {\mbf T}_k - \bar{\mbf f}_k \r\vert_\infty \le C_0 \bar{\Phi} (\log(p\log(n)))^{\frac{2}{\kappa}} \r\}.
\end{align*}
With $\mbf w(k) \equiv \mbf w_1(k)$ in~\eqref{eq:w}, note that
\[
\vert \mbf w(k) \vert_2 = 1 \text{ \ and \ } \vert \mbf w(k) \vert_\infty \le \frac{1}{\sqrt{k \wedge (n - k)}}.
\]
Recalling that $\mbf T_k = ( \langle \mbf w(k), \, \mbf X_{\cdot i} \odot \mbf Y \rangle, \, i \in [p])^\top$, by Proposition~\ref{prop:exp:sparse}, there exist some constants $C_0, C_1\in (0, \infty)$ which only depend on $\kappa$, such that
\begin{align*}
& \p(\mc A_0^c) = \p\l\{ \max_{k \in \mc D} \vert \mbf T_k - \bar{\mbf f}_k \vert_\infty \ge C_0 \bar{\Phi} (\log(p\log(n)))^{\frac{2}{\kappa}} \r\} \\
\le & \, C_1 p \vert \mc D \vert \exp\l[ - \min\l\{ (C_0 \bar{\Phi})^2 (\log(p\log(n)))^{\frac{4}{\kappa}}, 
(C_0 \bar{\Phi})^{\frac{\kappa}{2}} \log(p\log(n)) \r\} \r]
\lesssim \frac{1}{p\log(n)}.
\end{align*}
This implies that on ${\mc A}_0$, if $q = 0$, we have $\max_{k \in \mc D} {T}_k < \zeta$ provided that $\zeta = c \,\bar{\Phi} (\log(p\log(n)))^{\frac{2}{\kappa}}$ is chosen with $c > C_0$.

\paragraph{Step 2.} Now suppose that $q = 1$ and further, WLOG, that $\cp \le n / 2$. Then, we can always find $l^* \in \{0, \ldots, d_\rho - 1\}$ such that $\rho^{l^* + 1}n/2 < \cp \le \rho^{l^*}n/2$. 
In this step, we establish that the probe point $k^*$ selected from $\mc D$ is such that the event 
$$ 
{\mc A}_1 := \l\{ k^* \in \{ \rho^{l^*+1}n/2, \rho^{l^*}n/2 \} \text{ \ and \ } {T}_{k^*} > \zeta \r\},
$$ 
satisfies $\p({\mc A}_1^c) \lesssim (p\log(n))^{-1}$. 
For convenience, let us write $a^* = \rho^{l^* + 1}n/2$ and $b^* = \rho^{l^*}n/2$.

First, suppose that $\mc D \cap (0, a^*) \ne \emptyset$.
For $m \in \mc D \cap (0, a^*)$ it holds that $m/a^* \le \rho$.
Then, from~\eqref{eq:gamma:diff}, 
\begin{align*}
\min\l\{ \min_{m \in \mc D \cap (0, a^*)} \l\vert \bar{\mbf f}_{a^*} - \bar{\mbf f}_m \r\vert_\infty, \, 
\min_{m \in \mc D \cap (b^*, n]} \l\vert \bar{\mbf f}_{b^*} - \bar{\mbf f}_m \r\vert_\infty \r\} &\gtrsim \vert \bm\Sigma \bm\delta \vert_\infty \sqrt{\Delta},
\end{align*}
with the constant omitted depending only on $\rho$.
This, combined with Proposition~\ref{prop:exp:sparse}, gives
\begin{align}
& \p\l( \l\{ {T}_{a^*} < \max_{m \in \mc D \cap (0, a^*)} {T}_m \r\} \cup \l\{ {T}_{b^*} < \max_{m \in \mc D \cap (b^*, n]} {T}_m \r\} \r)
\nn \\
\le & \, \p\l\{ \l\vert {\mbf T}_{a^*} - \bar{\mbf f}_{a^*} \r\vert_\infty \ge \frac{1}{2}\l\vert \bar{\mbf f}_{a^*} - \bar{\mbf f}_{\rho a^*} \r\vert_\infty \r\} 
\nn \\
& \qquad + 
\p\l\{ \max_{m \in \mc D \cap (0, a^*)} \l\vert {\mbf T}_{m} - \bar{\mbf f}_{m} \r\vert_\infty \ge \frac{1}{2}\l\vert \bar{\mbf f}_{a^*} - \bar{\mbf f}_{\rho a^*} \r\vert_\infty \r\}
\nn \\
& \qquad + \p\l\{ \l\vert {\mbf T}_{b^*} - \bar{\mbf f}_{b^*} \r\vert_\infty \ge \frac{1}{2} \min_{m \in \mc D \cap (b^*, n]} \l\vert \bar{\mbf f}_{b^*} - \bar{\mbf f}_{m} \r\vert_\infty \r\} 
\nn \\
& \qquad + 
\p\l\{ \max_{m \in \mc D \cap (b^*, n]} \l\vert {\mbf T}_{m} - \bar{\mbf f}_{m} \r\vert_\infty \ge \frac{1}{2} \min_{m \in \mc D \cap (b^*, n]} \l\vert \bar{\mbf f}_{b^*} - \bar{\mbf f}_{m} \r\vert_\infty \r\}
\nn \\
\lesssim & \, 4 p\log(n) \exp\l\{ - C \l( \frac{\vert \bm\Sigma \bm\delta \vert_\infty \sqrt{\Delta}}{C_0 \bar{\Phi}} \r)^{\frac{\kappa}{2}} \r\} \lesssim \frac{1}{p\log(n)},
\label{eq:thm:mcscan:exp:one}
\end{align}
for large enough $c_0$ in~\eqref{eq:sparse:exp:dlb}.
Finally, from the definition of $l^*$, we have
\begin{align*}
\min\l\{ \vert \bar{\mbf f}_{a^*} \vert_\infty, \vert \bar{\mbf f}_{b^*} \vert_\infty \r\} &\ge \min\l\{ \frac{\sqrt{a^*}(n - \cp)}{\sqrt{n(n - a^*)}}, \, \frac{\sqrt{n - b^*}\cp}{\sqrt{nb^*}} \r\} \vert \bm\Sigma \bm\delta \vert_\infty 
\\
&\ge \min\l\{ \frac{\sqrt{\rho}}{2}, \, \sqrt{\frac{\rho}{2}} \r\} \vert \bm\Sigma \bm\delta \vert_\infty \sqrt{\Delta}.
\end{align*}
From this and Proposition~\ref{prop:exp:sparse},
\begin{align}
& \p\l( \max_{k \in \{a^*, b^*\}} {T}_k \le \zeta \r)
\le \p\l[ \max_{k \in \{a^*, b^*\}} \vert {\mbf T}_k - \bar{\mbf f}_k \vert_\infty \ge \min\l\{ \vert \bar{\mbf f}_{a^*} \vert_\infty, \vert \bar{\mbf f}_{b^*} \vert_\infty \r\} - \zeta \r]
\nn \\
\le & \, \p\l[ \max_{k \in \mc D} \vert {\mbf T}_k - \bar{\mbf f}_k \vert_\infty \gtrsim \vert \bm\Sigma \bm\delta \vert_\infty \sqrt{\Delta} \r] 
\lesssim \frac{1}{p\log(n)}.
\label{eq:thm:mcscan:exp:three}
\end{align}
In summary, from~\eqref{eq:thm:mcscan:exp:one} and~\eqref{eq:thm:mcscan:exp:three},
\begin{align*}
\p({\mc A}_1^c) \lesssim \frac{1}{p\log(n)}.
\end{align*}

\paragraph{Step 3.} 
Based on Step~2, provided that ${\mc A}_1$ holds, it is sufficient to consider the case where we have $k^* \in \{a^*, b^*\}$ in Algorithm~\ref{alg:cscan}.
By the arguments analogous to Step~3 in the proof of Theorem~\ref{thm:mcscan}, we have~\ref{os:loc:one}--\ref{os:loc:two} therein as well as~\eqref{eq:kstar} and~\eqref{eq:rstar} hold for $k^*$ and $r^*$ and, further,~\eqref{eq:half} is met by $\bm\varphi_*^\top\bm\Sigma\bm\delta$ on $\mc A_1$.

As before, to derive the rate of the estimation for $\wh\cp$ returned by Algorithm~\ref{alg:cscan}, %
we define
\begin{align*}
\mc P :=& \, \l\{(k, \ell) \;:\; \text{ pairs of the probe points in the same step of a call \texttt{OS}$(s, k^*, e)$} \r. 
\\
& \quad \l. \text{such that $k$ and $\ell$ lie on the same side of $\cp$ with $\vert k - \cp \vert < \vert \ell - \cp \vert$}, \r. 
\\
& \quad \l. \text{and \ } \vert k - \ell \vert > c_1 \l[ \frac{\omega^4 \bar{\sigma}_X^2 \Psi^2 \log(p\log(n))}{\vert \bm\Sigma \bm\delta \vert_\infty^2} \vee \frac{\omega^2 \bar{\sigma}_X \Psi (\log(p\log(n)))^{\frac{2}{\kappa}}}{\vert \bm\Sigma \bm\delta \vert_\infty} \r] \r\},
\end{align*}
and show that the following event holds with large probability:
\begin{align*}
{\mc A}_2 := \l\{ {\bm\varphi}_*^\top {\mbf T}_k > {\bm\varphi}_*^\top {\mbf T}_\ell \quad \text{for all} \, (k, \ell) \in \mc P \r\},
\end{align*}
on which the desired rate of estimation is guaranteed.
From here on, we suppose that ${\mc A}_1$ holds.
Writing $\mbf w(k,\ell) \equiv \mbf w_1(k,\ell)$ (see~\eqref{eq:w:kl}), 
we have from Lemma~\ref{lem:wkl} and~\ref{os:loc:one}--\ref{os:loc:two},  
\begin{align*}
\lvert \mbf w(k,\ell) \rvert_1 \asymp \frac{\vert k - \ell \vert}{\sqrt{\Delta}}, \quad
\lvert \mbf w(k,\ell) \rvert_\infty \asymp \frac{1}{\sqrt{\Delta}}
\text{ \ and \ }
\lvert \mbf w(k,\ell) \rvert_2 \lesssim \sqrt{\frac{\vert k - \ell \vert}{\Delta}}.
\end{align*}
Noticing that 
${\mbf T}_k - {\mbf T}_\ell = ( \langle \mbf w(k, \ell), \, \mbf X_{\cdot i} \odot \mbf Y\rangle, \, i \in [p] )^\top$,
we have
\begin{align}
& \p({\mc A}_2^c) \le \p({\mc A}_2^c \cap {\mc A}_1) + \p({\mc A}_1^c) 
\nn \\
\le & \,
\p\l\{ \exists \, (k, \ell) \in \mc P: \, \l\vert {\bm\varphi}_*^\top \l( {\mbf T}_k - {\mbf T}_\ell - (\bar{\mbf f}_k - \bar{\mbf f}_\ell) \r) \r\vert > {\bm\varphi}_*^\top (\bar{\mbf f}_k - \bar{\mbf f}_\ell), \, {\mc A}_1 \r\} + \p({\mc A}_1^c) 
\nn \\
\le & \,
\p\l\{ \exists \, (k, \ell) \in \mc P: \, \l\vert {\mbf T}_k - {\mbf T}_\ell - (\bar{\mbf f}_k - \bar{\mbf f}_\ell) \r\vert_\infty > c' \frac{{\bm\varphi}_*^\top \bm\Sigma \bm\delta \vert k - \ell \vert}{\sqrt{\Delta}}, \, {\mc A}_1 \r\} + \p({\mc A}_1^c) 
\nn \\
\le & \, 
16\log^2(n) \max_{(k, \ell) \in \mc P}
\p\l\{ \l\vert {\mbf T}_k - {\mbf T}_\ell - (\bar{\mbf f}_k - \bar{\mbf f}_\ell) \r\vert_\infty > \frac{c' \vert \bm\Sigma \bm\delta \vert_\infty \vert k - \ell \vert }{2\sqrt{\Delta}}, \, {\mc A}_1 \r\} + \p({\mc A}_1^c) 
\nn \\
\lesssim & \, p\log^2(n) \max_{(k, \ell) \in \mc P} 
\exp\l\{ - C \min \l[ \l( \frac{ \vert \bm\Sigma \bm\delta \vert_\infty \vert k - \ell \vert }{ C_0 \bar{\Phi} \vert \mbf w(k, \ell) \vert_2 \sqrt{\Delta} } \r)^2, \, \l( \frac{ \vert \bm\Sigma \bm\delta \vert_\infty \vert k - \ell \vert }{ C_0 \bar{\Phi} \vert \mbf w(k, \ell) \vert_\infty \sqrt{\Delta}} \r)^{\frac{\kappa}{2}} \r] \r\} + \p({\mc A}_1^c)
\nn \\
\le & \, 32p\log^2(n) \exp( - C \log(p\log(n))) + \p({\mc A}_1^c)
\label{eq:thm:mcscan:exp:four}
\end{align}
with $C \in (0, \infty)$ which can be made arbitrarily large by increasing $c_1$; here, the third inequality follows by Lemma~\ref{lem:samworth_lem7},
the fourth by~\eqref{eq:half} and~\eqref{eq:set:P},
the fifth by Proposition~\ref{prop:exp:sparse}, and the last from noting the lower bound on $\vert k - \ell \vert$ for $(k, \ell) \in \mc P$.
This establishes that $\p({\mc A}_2^c) \lesssim (p\log(n))^{-1}$, which completes the proof.
\end{proof}

\subsection{Proof of Theorem~\ref{th:ds:wb}}

\begin{prop}\label[prop]{p:weibull}
Assume that $\{(\mbf x_t, Y_t)\}_{t\in[n]}$ and $\{(\wt{\mbf x}_t, \wt{Y}_t)\}_{t \in [n]}$ are two independent samples generated from  model~\eqref{eq:amoc}. Suppose that \Cref{a:weibull} holds for some $\kappa\in(0,2]$. Fix arbitrary vectors $\mbf w=(w_1,\ldots,w_n)^\top$ and $\wt{\mbf w} =(\wt{w}_1,\ldots,\wt{w}_n)^\top$ in $\R^n$, and define  
$$
\bm\gamma := \sum_{t=1}^\cp w_t \bm\beta_0 + \sum_{t=\cp+1}^n w_t\bm\beta_1\quad \text{ and } \quad\wt{\bm\gamma}:= \sum_{t=1}^\cp \wt{w}_t\bm\beta_0 + \sum_{t=\cp+1}^n \wt{w}_t\bm\beta_1.
$$ 
Then there exists a constant \(C_\kappa\in(0,\infty)\), depending only on \(\kappa\), such that for every \(z\ge 0\),
\begin{align*}
&\p\l\{\biggl\lvert \Bigl\langle\sum_{t = 1}^n w_t \mbf x_t Y_t, \, \sum_{t = 1}^n\wt{w}_t \wt{\mbf x}_t \wt{Y}_t\Bigr\rangle -\Bigl\langle\sum_{t = 1}^n w_t \E[\mbf x_t Y_t], \, \sum_{t = 1}^n\wt{w}_t \E[\wt{\mbf x}_t \wt{Y}_t]\Bigr\rangle \biggr\rvert \ge z\r\}  \\ 
\le\, & 2\exp\l(-\frac{C_{\kappa}}{\omega^{\kappa}\Psi^{\frac\kappa2}}\min\l\{ \l(\frac{z}{\bigl(\lvert\bm w\rvert_2\lvert\bm\Sigma{\wt{\bm\gamma}}\rvert_2 +\lvert\wt{\bm w}\rvert_2\lvert\bm\Sigma{\bm\gamma}\rvert_2\bigr) \lVert\bm\Sigma\rVert^{\frac{1}{2}}}\r)^{\frac\kappa2}, \l(\frac{z}{\lvert\bm w\rvert_2\lvert\wt{\bm w}\rvert_2\lVert\bm\Sigma\rVert_{\text{F}}}\r)^{\frac\kappa4}\r\}\r).
\end{align*}
\end{prop}

\begin{proof}
We denote by $\wt{\mbf v}_t$ and $\wt{\vep}_t$ the independent copies of $\mbf v_t$ and $\vep_t$ for the sample $\{(\wt{\mbf x}_t, \wt{Y}_t)\}_{t \in [n]}$.
With $\mbf b_t = (b_{t,j})_{j\in[p]}:= \bm\Sigma^{\frac{1}{2}}(\mathbb{I}_{\{t\le\cp\}}\bm\beta_0 + \mathbb{I}_{\{t>\cp\}}\bm\beta_1)$ and $T := \bigl\langle\sum_{t = 1}^n w_t \mbf x_t Y_t, \, \sum_{t = 1}^n\wt{w}_t \wt{\mbf x}_t \wt{Y}_t\bigr\rangle,$ we write
\begin{align*}
T -\E[T] & =   \l\langle \sum_{t = 1}^n w_t \bm\Sigma^{\frac{1}{2}} \mbf v_t\mbf v_t^\top\mbf b_t,\, \sum_{t = 1}^n \wt{w}_t  \bm\Sigma^{\frac{1}{2}}\wt{\mbf v}_t \wt{\mbf v}_t^\top\mbf b_t \r\rangle \\
&\mbox{}\qquad +  \l\langle \sum_{t = 1}^n w_t   \bm\Sigma^{\frac{1}{2}}\mbf v_t\mbf v_t^\top\mbf b_t,\, \sum_{t = 1}^n\wt{w}_t \wt{\vep}_t  \bm\Sigma^{\frac{1}{2}}\wt{\mbf v}_t \r\rangle\\
&\mbox{}\qquad +  \l\langle \sum_{t = 1}^n w_t \vep_t  \bm\Sigma^{\frac{1}{2}}\mbf v_t, \,\sum_{t = 1}^n \wt{w}_t\bm\Sigma^{\frac{1}{2}} \wt{\mbf v}_t \wt{\mbf v}_t^\top\mbf b_t \r\rangle\\
&\mbox{}\qquad
  + \l\langle \sum_{t = 1}^n w_t \vep_t \bm\Sigma^{\frac{1}{2}} \mbf v_t,\, \sum_{t = 1}^n\wt{w}_t \wt{\vep}_t  \bm\Sigma^{\frac{1}{2}}\wt{\mbf v}_t\r\rangle  - \E[T]\\
  & =: T^{(1)} + T^{(2)} + T^{(3)} + T^{(4)}  - \E[T].
\end{align*}
We treat each of the above four terms separately, and introduce the sub-Weibull vector $\mbf u$ as 
\[
\mbf u = (\mbf v_1^\top, \vep_1/\sigma, \ldots, \mbf v_n^\top, \vep_n/\sigma, \wt{\mbf v}_1^\top, \wt{\vep}_1/\sigma,\ldots, \wt{\mbf v}_n^\top, \wt{\vep}_n/\sigma)^\top,
\]
where the coordinates are independent, centred and have the $\psi_\kappa$-Orlicz (quasi-)norm upper bounded by $\omega$. 
We index the elements of $\mbf u$ in two equivalent ways: Either by $ i \in [2n(p+1)]$, or by $(t, j)$, $t\in[2n]$, $j\in[p+1]$, which are linked via 
\[
i = (t-1)(p+1) + j.
\]
We rewrite $T^{(\ell)}$, $\ell \in [4]$, as a polynomial of $\mbf u$, i.e.
\[
T^{(\ell)} = f_{\ell}(\mbf u) = \sum_{i_1,i_2,i_3,i_4 \in [2n(p+1)]} c^{(\ell)}_{i_1,i_2,i_3,i_4} u_{i_1}u_{i_2}u_{i_3}u_{i_4} 
\] 
where $c^{(\ell)}_{i_1,i_2,i_3,i_4} = c^{(\ell)}_{i_{\pi(1)},i_{\pi(2)},i_{\pi(3)},i_{\pi(4)}}$ for every permutation $\pi$ on $(1,2,3,4)$.

Specifically, we have, for $(i_1 \vee i_2) \le (i_3 \wedge i_4)$,
\begin{align*}
& c^{(1)}_{i_1,i_2,i_3,i_4}   = c^{(1)}_{(t_1,j_1),(t_2,j_2),(t_3,j_3),(t_4,j_4)} \\
 =\; &  \frac{2^{\mathbb{I}(j_1 = j_2)}2^{\mathbb{I}(j_3 = j_4)}}{4!}\mathbb{I}(t_1 = t_2 \in [n])\mathbb{I}(t_3 = t_4\in [2n]\setminus [n])\mathbb{I}(j_1,j_2,j_3,j_4\in[p])w_{t_1}\wt{w}_{t_3-n}b_{t_1,j_1}b_{t_3-n,j_3}\Sigma_{j_2,j_4},
\end{align*}
and, for $(i_1 \vee i_2) \le i_3\le i_4$,
\begin{align*}
& c^{(2)}_{i_1,i_2,i_3,i_4}   = c^{(2)}_{(t_1,j_1),(t_2,j_2),(t_3,j_3),(t_4,j_4)} \\
 =\; & \frac{2^{\mathbb{I}(j_1 = j_2)}}{4!}\mathbb{I}(t_1 = t_2 \in [n])\mathbb{I}(t_3 = t_4\in [2n]\setminus [n])\mathbb{I}(j_1,j_2,j_3\in[p])\mathbb{I}(j_4 = p+1)\sigma w_{t_1}\wt{w}_{t_3-n}b_{t_1,j_1}\Sigma_{j_2,j_3},
\end{align*}
and, for $i_1 \le i_2 \le (i_3\wedge i_4)$,
\begin{align*}
& c^{(3)}_{i_1,i_2,i_3,i_4}   = c^{(3)}_{(t_1,j_1),(t_2,j_2),(t_3,j_3),(t_4,j_4)} \\
 =\; & \frac{2^{\mathbb{I}(j_3 = j_4)}}{4!}\mathbb{I}(t_1 = t_2 \in [n])\mathbb{I}(t_3 = t_4\in [2n]\setminus [n])\mathbb{I}(j_1,j_3,j_4\in[p])\mathbb{I}(j_2  = p+1)\sigma w_{t_1}\wt{w}_{t_3-n}b_{t_3-n,j_3}\Sigma_{j_1,j_4},
\end{align*}
and,  for $i_1\le i_2\le i_3\le i_4$, 
\begin{align*}
& c^{(4)}_{i_1,i_2,i_3,i_4}   = c^{(4)}_{(t_1,j_1),(t_2,j_2),(t_3,j_3),(t_4,j_4)} \\
 =\; & \frac{1}{4!}\mathbb{I}(t_1 = t_2 \in [n])\mathbb{I}(t_3 = t_4\in [2n]\setminus [n])\mathbb{I}(j_1,j_3\in[p])\mathbb{I}(j_2 = j_4 = p+1)\sigma^2w_{t_1}\wt{w}_{t_3-n}\Sigma_{j_1,j_3}.
\end{align*}

\bigskip

Now we employ \citet[Theorem~1.5]{GSS21}.  

For $T^{(1)}$ it holds that $\E[\partial^d f_{1}(\mbf u)] = 0$ when $d\in\{1,3\}$, and 
\begin{align*}
\lVert\E[\partial^2 f_{1}(\mbf u)]\rVert_{\text{F}}& \lesssim  \bigl(\lvert\bm w\rvert_2\lvert\bm\Sigma\wt{\bm\gamma}\rvert_2 + \lvert\wt{\bm w}\rvert_2\lvert\bm\Sigma{\bm\gamma}\rvert_2 \bigr)\max_{t\in[n]}\lvert{\mbf b}_t\rvert_2 \lVert\bm\Sigma\rVert^{\frac{1}{2}} \\
\lVert\E[\partial^4 f_{1}(\mbf u)]\rVert_{\text{F}} &\lesssim \lvert\mbf w\rvert_2\lvert\wt{\mbf w}\rvert_2\max_{t\in[n]}\lvert{\mbf b}_t\rvert_2^2 \lVert\bm\Sigma\rVert_{\text{F}}.
\end{align*}

For $T^{(2)}$ it holds that $\E[\partial^d f_{2}(\mbf u)] = 0$ when $d\in\{1,3\}$, and 
\begin{align*}
\lVert\E[\partial^2 f_{2}(\mbf u)]\rVert_{\text{F}} & \lesssim \sigma\lvert\wt{\bm w}\rvert_2\lvert\bm\Sigma{\bm\gamma}\rvert_2 \lVert\bm\Sigma\rVert^{\frac{1}{2}}\\
\lVert\E[\partial^4 f_{2}(\mbf u)]\rVert_{\text{F}} & \lesssim \sigma \lvert\mbf w\rvert_2\lvert\wt{\mbf w}\rvert_2\max_{t\in[n]}\lvert{\mbf b}_t\rvert_2 \lVert\bm\Sigma\rVert_{\text{F}}.
\end{align*}
Similarly, for $T^{(3)}$, it holds that $\E[\partial^d f_{3}(\mbf u)] = 0$ when $d\in\{1,3\}$, and 
\begin{align*}
\lVert\E[\partial^2 f_{3}(\mbf u)]\rVert_{\text{F}} & \lesssim \sigma\lvert{\bm w}\rvert_2\lvert\bm\Sigma\wt{\bm\gamma}\rvert_2 \lVert\bm\Sigma\rVert^{\frac{1}{2}}\\
\lVert\E[\partial^4 f_{3}(\mbf u)]\rVert_{\text{F}} & \lesssim \sigma \lvert\mbf w\rvert_2\lvert\wt{\mbf w}\rvert_2\max_{t\in[n]}\lvert{\mbf b}_t\rvert_2 \lVert\bm\Sigma\rVert_{\text{F}}.
\end{align*}
For $T^{(4)}$ it holds that $\E[\partial^d f_{4}(\mbf u)] = 0$ when $d \in\{1,2,3\}$ and $\lVert\E[\partial^4 f_{4}(\mbf u)]\rVert_{\text{F}} = {\sigma^2}\lvert\mbf w\rvert_2\lvert\wt{\mbf w}\rvert_2\lVert\bm\Sigma\rVert_{\text{F}}.$ Thus, combining all the above bounds, by \citet[Theorem~1.5]{GSS21},  we have
\begin{multline*}
\p\l(\lvert T -\E[T] \rvert \ge z\r) \le \\
2\exp\l(-\frac{C_{\kappa}}{\omega^{\kappa}\Psi^{\frac\kappa2}}\min\l\{ \l(\frac{z}{\bigl(\lvert\bm w\rvert_2\lvert\bm\Sigma{\wt{\bm\gamma}}\rvert_2 +\lvert\wt{\bm w}\rvert_2\lvert\bm\Sigma{\bm\gamma}\rvert_2\bigr) \lVert\bm\Sigma\rVert^{\frac{1}{2}}}\r)^{\frac\kappa2}, \l(\frac{z}{\lvert\bm w\rvert_2\lvert\wt{\bm w}\rvert_2\lVert\bm\Sigma\rVert_{\text{F}}}\r)^{\frac\kappa4}\r\}\r)
\end{multline*}
where $\E[T] = \E[T^{(1)}]$, and constant $C_\kappa$, depending only on $\kappa$, may differ at different places. 
\end{proof}

\bigskip

\begin{proof}[Proof of Theorem~\ref{th:ds:wb}]
We follow similar steps as in the proof of Theorem~\ref{th:rQcScan}, and assume that there is no rounding in determining the dyadic search locations and the probe points.
Recall that $\Phi = \omega^2\Psi \lVert\bm\Sigma\rVert^{1/2}$.
We omit $\Qc$ from the superscript or the subscript and write $T_k \equiv T_{k, 1}(\infty)$ and $V_k \equiv V_{k, 1}(\infty)$ where there is no confusion.

\paragraph{Step 1.} Consider the situation where $q = 0$, i.e.~$\bm\delta = 0$, $\cp = n$ and  $\E[T_{k}] = 0$. Applying Proposition~\ref{p:weibull}, we obtain
\begin{align*}
\p\l\{\max_{k \in \mc D} \, \lvert T_{k} \rvert > \zeta \r\} 
\lesssim \log(n) \exp\l( -\frac{C_\kappa \zeta^{\frac{\kappa}{4}}}{\omega^\kappa\Psi^{\frac\kappa2}\lVert\bm\Sigma\rVert_{\text{F}}^{\frac{\kappa}{4}}}\r) 
\lesssim \frac{1}{\log(n)},
\end{align*}
provided that $\zeta_{\Qc} = c\omega^4\Psi^2  \lVert\bm\Sigma\rVert_{\text{F}} (\log\log(n))^{\frac{4}{\kappa}}$ with sufficiently large $c$.

\paragraph{Step 2.} Now suppose that $q = 1$. WLOG, let $\cp \le n/2$ such that $\Delta = \min\{\cp, n - \cp\} = \cp$. We can always find $l^* \in \{0, \ldots, d_\rho - 1\}$ such that $\rho^{l^* + 1}n/2 < \cp \le \rho^{l^*} n/2$. In this step, we establish that the probe point $k^*$ selected from $\mc D$ is such that the event 
$$
\mc A_1 := \bigl\{ k^* \in \{ \rho^{l^* + 1}n/2, \rho^{l^*} n/2 \} \text{ \ and \ } T_{k^*}> \zeta \bigr\},
$$ 
satisfies $\p(\mc A_1^c) \lesssim (\log(n))^{-1}$. 
For convenience, let us write $a^* = \rho^{l^* + 1}n/2$ and $b^* = \rho^{l^*} n/2$.
First, suppose that $\mc D \cap (0, a^*) \ne \emptyset$.
For $m \in \mc D \cap (0, a^*)$ it holds that $m/a^* \le \rho$. 
Then, from~\eqref{eq:gamma:diff}, with $\gamma_k$ defined in Lemma~\ref{lem:samworth_lem7}, we have
\begin{align*}
\frac{f_{a^*} - f_m}{\bm\delta^\top\bm\Sigma^2\bm\delta} & = \gamma^2_{a^*} - \gamma^2_{m} \ge ( \gamma_{a^*} - \gamma_{m}) \gamma_{a^*} 
\\
& \ge \frac{(n - \cp)^2 a^*}{n(n - a^*)} \l[ 1-\l(\frac{m}{a^*}\r)^{\frac{1}{2}} \r]
\\
& \ge \frac{\rho}{4}\l[ 1-\l(\frac{m}{a^*}\r)^{\frac{1}{2}} \r] \Delta.
\end{align*}
By Proposition~\ref{p:weibull}, 
\begin{align*}
& \p\l\{ T_{a^*} < \max_{m \in \mc D \cap (0, a^*)} T_{m} \r\} 
\\
\le \, & \p\l\{ \max_{m \in \mc D \cap (0, a^*)} \l\vert T_{a^*} - T_{m} - (f_{a^*} - f_{\rho a^*}) \r\vert \ge f_{a^*} - f_{\rho a^*} \r\}
\\
\le\, & 
2 \p\l\{ \max_{k \in \mc D \cap (0, a^*]} \l\vert T_k - f_k \r\vert \ge \frac{1}{2}(f_{a^*} - f_{\rho a^*}) \r\}
\\
\le \, & 16 \sum_{k \in \mc D \cap (0, a^*]} 
\exp\l( - \frac{C_\kappa'}{\omega^\kappa\Psi^{\frac{\kappa}{2}}} \min\l\{
\l(\frac{\Delta\lvert\bm\Sigma\bm\delta\rvert_2^2}{\lvert\bm\Sigma\bm\delta\rvert_2\lVert\bm\Sigma\rVert^{\frac{1}{2}}\sqrt{k\wedge(n-k)}}\r)^{\frac{\kappa}{2}},\,
\l(\frac{\Delta\lvert\bm\Sigma\bm\delta\rvert_2^2}{\lVert\bm\Sigma\rVert_{\text{F}}}\r)^{\frac{\kappa}{4}}
\r\}\r)\\
\lesssim\,& \log(n) \exp\l(-c_0^{\frac{\kappa}{4}}C_\kappa' \log\log(n)\r)
\lesssim \frac{1}{\log(n)},
\end{align*}
provided that $c_0$ in~\eqref{e:snr:d} is sufficiently large.  
Similarly, we can show that 
$$
\p\l\{ T_{b^*} < \max_{m \in \mc D \cap (b^*, n)} T_m \r\} \lesssim \frac{1}{\log(n)}.
$$
Finally, noting that
\begin{align*}
\min_{k \in \{a^*, b^*\}} f_{k} &= 
\min\l\{ \frac{(n - \cp)^2 a^*}{n (n - a^*)}, \, 
\frac{\cp^2 (n - b^*)}{n b^* } \r\} \vert \bm\Sigma \bm\delta \vert_2^2
\\
&\ge \min\l\{ \frac{\rho}{4} , \, \frac{\rho}{2} \r\} \vert \bm\Sigma \bm\delta \vert_2^2 \Delta^{\frac{2\eps}{1 + \eps}} > 2 \zeta
\end{align*}
for large enough $c_0$. 
Therefore, by similar calculations, we have
\begin{align*}
\p\l( \max\{ T_{a^*}, T_{b^*} \} < \zeta \r)
&\le \p\l\{ \max_{k \in \{a^*, b^*\}} \vert T_k - f_k \vert > \min_{k \in \{a^*, b^*\}} f_k - \zeta \r\}
\\
&\le \p\l\{ \max_{k \in \{a^*, b^*\}} \vert T_k - f_k \vert > \min_{k \in \{a^*, b^*\}} \frac{ f_k }{2} \r\} \lesssim \frac{1}{\log(n)},
\end{align*}
which establishes that $\p(\mc A_1^c) \lesssim (\log(n))^{-1}$.

\paragraph{Step 3.}
Based on Step~2, provided that $\mc A_1$ holds, it is sufficient to consider the case where we have $k^* \in \{a^*, b^*\}$ in Algorithm~\ref{alg:cscan}. As in Step~3 in the proof of Theorem~\ref{thm:mcscan}, we have~\ref{os:loc:one}--\ref{os:loc:two} therein as well as~\eqref{eq:kstar} and~\eqref{eq:rstar} for $k^*$ and $r^*$ on $\mc A_1$.
Also, as in Step~4 in the proof of Theorem~\ref{thm:mcscan}, we consider the set
\begin{align*}
\mc P :=& \, \Biggl\{(k, \ell) \;:\; \text{ pairs of the probe points in the same step of a call \texttt{OS}$(s, k^*, e)$} 
\\
& \quad  \text{such that $k$ and $\ell$ lie on the same side of $\cp$ with $\vert k - \cp \vert < \vert \ell - \cp \vert$}, 
\\
& \quad  \text{and \ } \vert k - \ell \vert > c_1 \l[\frac{\omega^4\Psi^2  \lVert\bm\Sigma\rVert (\log\log(n))^{\frac{4}{\kappa}}}{\vert \bm\Sigma \bm\delta \vert_2^{2}}\,\vee\,
\frac{\omega^8\Psi^4  \lVert\bm\Sigma\rVert_{\text{F}}^2 (\log\log(n))^{\frac{8}{\kappa}}}{\Delta\lvert\bm\Sigma\bm\delta\rvert_2^4}\r] \Biggr\}.
\end{align*}
Recall that there is $\mc Q$ that depends only on $\{f_k\}_{k \in [n - 1]}$ and satisfies~\eqref{eq:set:P}.
Consider 
\begin{align*}
\mc A_2 := \l\{ \l\langle \mbf T_{k; 1}(\infty) - \mbf T_{\ell;1}(\infty),\, \mbf T_{k^*; 1}(\infty) \r\rangle > 0,  \quad \text{for all} \, (k, \ell) \in \mc P \r\},
\end{align*}
on which the desired rate of estimation is guaranteed. 

From here on, we suppose that $\mc A_1$ holds. Then, for $(k, \ell) \in \mc P$,
\begin{align*}
\langle \bar{\mbf f}_{k; 1} - \bar{\mbf f}_{\ell; 1}, \, \bar{\mbf f}_{k^*; 1}\rangle  \gtrsim \lvert k - \ell \rvert\, \lvert \bm\Sigma \bm\delta \rvert_2^2,
\end{align*}
by Lemma~\ref{lem:samworth_lem7}, where $\bar{\mbf f}_{k; \eps}$ is defined in ~\eqref{eq:bar:f}, see also~\eqref{eq:dense:fkl}.
Then, 
\begin{align*}
&\p\l\{ \exists (k, \ell) \in \mc P: \, \langle \mbf T_{k; 1}(\infty) - \mbf T_{\ell;1}(\infty),\, \mbf T_{k^*; 1}(\infty)\rangle \le 0, \, \mc A_1 \r\}
\\
\le \,& \p\l\{ \exists (k, \ell) \in \mc P: \, \lvert\langle \mbf T_{k; 1}(\infty) - \mbf T_{\ell;1}(\infty),\, \mbf T_{k^*; 1}(\infty)\rangle- \langle \bar{\mbf f}_{k; 1} - \bar{\mbf f}_{\ell; 1}, \, \bar{\mbf f}_{k^*; 1}\rangle\rvert \ge \r. 
\\
& \qquad \qquad \qquad \l. \langle \bar{\mbf f}_{k; 1} - \bar{\mbf f}_{\ell; 1}, \, \bar{\mbf f}_{k^*; 1}\rangle,\, \mc A_1 \r\}
\\
\le\,& \sum_{(k, \ell) \in \mc P} \p\l\{\lvert\langle \mbf T_{k; 1}(\infty) - \mbf T_{\ell;1}(\infty),\, \mbf T_{k^*; 1}(\infty)\rangle- \langle \bar{\mbf f}_{k; 1} - \bar{\mbf f}_{\ell; 1}, \, \bar{\mbf f}_{k^*; 1}\rangle\rvert \ge \langle \bar{\mbf f}_{k; 1} - \bar{\mbf f}_{\ell; 1}, \, \bar{\mbf f}_{k^*; 1}\rangle,\, \mc A_1\r\} \\
\lesssim\,&  \sum_{(k, \ell) \in \mc P} \exp\l(-\frac{C_\kappa''}{\omega^\kappa\Psi^{\frac{\kappa}{2}}}\min\l\{\l(\frac{\lvert k - \ell \rvert\, \lvert \bm\Sigma \bm\delta \rvert_2^2}{\lvert\bm\Sigma\bm\delta\rvert_2\lVert\bm\Sigma\rVert^{\frac{1}{2}}(\sqrt{|k-\ell|}+|k-\ell|/\sqrt{\Delta})}\r)^{\frac{\kappa}{2}}, \r. \r. 
\\
& \qquad \qquad \qquad \qquad \qquad \l. \l. 
\l(\frac{\lvert k - \ell \rvert\, \lvert \bm\Sigma \bm\delta \rvert_2^2}{\sqrt{|k-\ell|/\Delta}\lVert\bm\Sigma\rVert_{\text{F}}}\r)^{\frac{\kappa}{4}}\r\}\r) \\
\lesssim\, & \bigl(\log(n)\bigr)^{-1}
\end{align*}
where the third inequality is by Lemmas~\ref{lem:samworth_lem7}, \ref{lem:wkl} and Proposition~\ref{p:weibull}\footnote{Here $z \asymp |k-\ell|\lvert\bm\Sigma\bm\delta\rvert_2^2$, $\bm\gamma\asymp |k-\ell|\bm\delta/\sqrt{\Delta}$, $\wt{\bm\gamma}\asymp \sqrt{\Delta}\bm\delta$, $\lvert\mbf w\rvert_2 \asymp \sqrt{|k-\ell|/\Delta}$ and $\lvert\wt{\mbf w}\rvert_2 = 1$.}, and the fourth is from the lower bound on $\lvert k-\ell\rvert$ in $\mc P$.
Thus, we establish that $\p(\mc A_1 \cap \mc A_2^c) \lesssim (\log(n))^{-1}$, which proves the claim in combination with that $\p(\mc A_1^c) \lesssim (\log(n))^{-1}$.
\end{proof}

\subsection{Proof of Proposition~\ref{prop:lepski:mcscan}}

Throughout, we use the notation $\bar{\Phi} = \omega^2 \Psi \bar{\sigma}_X$ and write $\mbf T_k(\tau) \equiv \mbf T_{k; \eps}(\tau)$; we also omit the subscript $\Mc$ where relevant.

Let $\tau_k = \vartheta (k(n - k)/n)^{\frac{1}{1 + \eps}}$ and $z = 8 \vartheta \log(p\log(n))$. Then, $z \ge 4 \bar{\Phi}^{1 + \eps} \vartheta^{-\eps}$ so that by Corollary~\ref{cor:trunc} and the union bound, we have
\begin{align*}
\p\l\{ \max_{k \in \mc D} \l\vert \mbf T_k(\tau_k) - \bar{\mbf f}_{k; \eps} \r\vert_\infty > 8 \vartheta \log(p\log(n)) \r\} 
\lesssim \frac{1}{\log(1/\rho) p \log(n)},
\end{align*}
for all $\vartheta \ge \vartheta^*$. 
Let us define $m^* = \max\{m \in [M]: \, \vartheta_{[m]} \ge \vartheta^*\}$. 
Then, we have $\vartheta_{[m^*]} \le 2\vartheta^*$ by the construction of $\mc V$.
From the above arguments, it holds with some $C \ge 16$,
\begin{align*}
\p\l\{ \wh m < m^* \r\} &\le \p\l( \bigcup_{1 \le r < m^*} \l\{ \max_{k \in \mc D} \l\vert \mbf T_k(\tau_{k, [r]}) - \mbf T_k(\tau_{k, [m^*]}) \r\vert_\infty > C \vartheta_{[r]} \log(p\log(n)) \r\} \r)
\\
&\le \p\l( \max_{k \in \mc D} \l\vert \mbf T_k(\tau_{k, [m^*]}) - \bar{\mbf f}_{k; \eps} \r\vert_\infty > \frac{C}{2} \vartheta_{ [m^*]} \log(p\log(n)) \r)
\\
& \qquad +
\sum_{r = 1}^{m^* - 1}\p\l( \max_{k \in \mc D} \l\vert \mbf T_k(\tau_{k, [r]}) - \bar{\mbf f}_{k; \eps} \r\vert_\infty \ge \frac{C}{2} \vartheta_{[r]} \log(p\log(n)) \r)
\\
&\lesssim \log\l(\frac{2\vartheta_{\max}}{\vartheta_{\min}}\r) \cdot \frac{1}{p\log(n)},
\end{align*}
where we use that $M \le \lceil \log_2(2\vartheta_{\max}/\vartheta_{\min}) \rceil$.
This establishes that $\p\{\wh m \ge m^*\} = 1 + o(1)$, provided that $\log_2(2\vartheta_{\max}/\vartheta_{\min}) = o(p\log(n))$. 
With $\wh\vartheta = \vartheta_{[\wh m]}$ and $\wh\tau_k$ determined with such~$\wh\vartheta$, 
\begin{align*}
\max_{k \in \mc D} \l\vert \mbf T_k(\wh\tau_k) - \bar{\mbf f}_{k; \eps} \r\vert_\infty    
&\le \max_{k \in \mc D} \l\vert \mbf T_k(\wh\tau_k) - \mbf T_k(\tau_{k, [m^*]}) \r\vert_\infty + \max_{k \in \mc D} \l\vert \mbf T_k(\tau_{k, [m^*]}) - \bar{\mbf f}_{k; \eps} \r\vert_\infty
\\
&\le C \vartheta_{[m^*]} \log(p\log(n)) + 8 \vartheta_{[m^*]} \log(p\log(n))
\\
&\le  2(C + 8) \vartheta^* \log(p\log(n)) = 2 (C + 8) c^* \bar{\Phi} (\log(p\log(n)))^{\frac{\eps}{1 + \eps}},
\end{align*}
with probability tending to one.
This ensures that for the events $\mc A_0$ and $\mc A_1$ appearing in the proof of Theorem~\ref{thm:mcscan}, we have $\p(\mc A_0^c \cup \mc A_1^c) = o(1)$, which completes the proof.

\subsection{Proof of Proposition~\ref{prop:lepski:qcscan}}

Throughout, we use the notation $\Phi = \omega^2 \Psi \lVert \bm\Sigma \rVert^{1/2}$ and write $T_k(\tau) \equiv T_{k; \eps}(\tau)$; we also omit the subscript $\Qc$ where relevant.
Recall that $\vartheta^* = c^* \Phi \er(\bm\Sigma)^{\frac{3\eps - 1}{4 + 4\eps}} (\log\log(n))^{-\frac{1}{1 + \eps}}$.

\begin{lem}\label{lem:prop:lepski:qcscan}
Let $c^* \ge 1$ and $c\in(0,1]$, and let
\[
C_0 \ \ge\ \max\Big\{1,\, \sqrt{c_3},\, \frac{c_3}{c},\, \frac{4}{c_5\,c}\Big\} .
\]
For $\vartheta \ge \vartheta^*$, define the event
\begin{multline*}
\mc E(\vartheta) := \bigcap_{k\in\mc D}\Big\{\Big|T_k\Big(\vartheta\Big(\frac{k(n-k)}{n}\Big)^{\frac{1}{1+\eps}}\Big) - f_{k;\eps}\Big| \\
\le C_0\,\vartheta\,\er(\bm\Sigma)^{\frac{1-\eps}{4}}\log\log(n)\Big(C_0\,\vartheta\,\er(\bm\Sigma)^{\frac{1-\eps}{4}}\log\log(n) + c\sqrt{f_{k;\eps}}\Big)\Big\} .
\end{multline*}
Then $\p\{\mc E(\vartheta)^c\} \le 4c_4\{\log(1/\rho)\log(n)\}^{-1}$ for every $\vartheta \ge \vartheta^*$.
\end{lem}

\begin{proof}
We apply Proposition~\ref{p:monorm} with
\begin{align}
\tau = \vartheta\Big(\frac{k(n-k)}{n}\Big)^{\frac{1}{1+\eps}}
\text{ \ and \ }
z = C_0\,\vartheta\,\er(\bm\Sigma)^{\frac{1-\eps}{4}}\log\log(n)\Big(C_0\,\vartheta\,\er(\bm\Sigma)^{\frac{1-\eps}{4}}\log\log(n) + c\sqrt{f_{k;\eps}}\Big),
\label{eq:tau:z}
\end{align}
at some $k\in\mc D$ for $\vartheta\ge\vartheta^*$.
We use repeatedly that $k(n-k)/n \le k\wedge(n-k) \le 2k(n-k)/n$; consequently, 
\[
\l\{ \frac{k\wedge(n-k)}{k(n-k)/n}\r\}^a \ge 1/2 \text{ \ for all \ } a\in[-1,1], \text{ \ and \ } \l\{ \frac{k\wedge(n-k)}{k(n-k)/n} \r\}^a \ge 1 \text{ \ for all \ } a\ge0.
\]
We also use that $\er(\bm\Sigma)\ge1$ and, with $\ell_k = (\frac{\cp}{k} \wedge \frac{n - \cp}{n - k})$,
\[
\sqrt{f_{k;\eps}} = |\bm\Sigma\bm\delta|_2\ell_k \Big(\frac{k(n-k)}{n}\Big)^{\frac{\eps}{1+\eps}}  \text{ \ and \ }
\vartheta^{1+\eps} \ge (c^*)^{1+\eps}\Phi^{1+\eps}\er(\bm\Sigma)^{\frac{3\eps-1}{4}}(\log\log(n))^{-1} ,
\]
where the last inequality holds because $\vartheta\ge\vartheta^*$.
For such $\vartheta$,
\begin{align*} %
\frac{\Phi^{1+\eps}\er(\bm\Sigma)^{\eps/2}\vartheta^{-\eps}}{\vartheta\,\er(\bm\Sigma)^{\frac{1-\eps}{4}}\log\log(n)}
= \frac{\Phi^{1+\eps}\er(\bm\Sigma)^{\frac{3\eps-1}{4}}}{\vartheta^{1+\eps}\log\log(n)}
\le (c^*)^{-(1+\eps)} \le 1,
\end{align*}
which ensures that~\eqref{eq:p:monorm} holds with $\tau$ and $z$ chosen as in~\eqref{eq:tau:z}.
Next, we bound each of the six terms appearing in the minimum of the exponent in the Proposition~\ref{p:monorm} from below, using the lower bound on $z$.
This gives
\begin{align*}
\frac{z^2(k\wedge(n-k))^{\frac{1-3\eps}{1+\eps}}}{\tau^{1-3\eps}\Phi^{3+3\eps}\er(\bm\Sigma)^{\eps}}
&\ge \frac{C_0^4\vartheta^{3+3\eps}\er(\bm\Sigma)^{1-2\eps}(\log\log(n))^4}{2\,\Phi^{3+3\eps}}
\ge \frac{1}{2} C_0^4(c^*)^{3+3\eps}\,\er(\bm\Sigma)^{\frac{1+\eps}{4}}\log\log(n) ,\\
\frac{z^2(k\wedge(n-k))^{\frac{1-3\eps}{1+\eps}}}{\tau^{1-\eps}\Phi^{1+\eps}|\bm\Sigma\bm\delta|_2^2\ell_k^2}
&\ge \frac{C_0^2c^2\vartheta^{1+\eps}\er(\bm\Sigma)^{\frac{1-\eps}{2}}(\log\log(n))^2}{2\,\Phi^{1+\eps}}
\ge \frac{1}{2} C_0^2c^2(c^*)^{1+\eps}\,\er(\bm\Sigma)^{\frac{1+\eps}{4}}\log\log(n) ,\\ \er
\frac{z\,(k\wedge(n-k))^{\frac{1-\eps}{1+\eps}}}{\tau^{1-\eps}\Phi^{1+\eps}\er(\bm\Sigma)^{\eps/2}}
&\ge \frac{C_0^2\vartheta^{1+\eps}\er(\bm\Sigma)^{\frac{1-2\eps}{2}}(\log\log(n))^2}{\Phi^{1+\eps}}
\ge C_0^2(c^*)^{1+\eps}\,\er(\bm\Sigma)^{\frac{1-\eps}{4}}\log\log(n) ,\\
\frac{z\,(k\wedge(n-k))^{\frac{1-\eps}{1+\eps}}}{\tau|\bm\Sigma\bm\delta|_2\ell_k}
&\ge C_0c\,\er(\bm\Sigma)^{\frac{1-\eps}{4}}\log\log(n) ,\\
\frac{z^2(k\wedge(n-k))^{\frac{2-2\eps}{1+\eps}}}{\tau^{2-2\eps}\Phi^{2+2\eps}\er(\bm\Sigma)^{\frac{1+\eps}{2}}}
&\ge \frac{C_0^4\vartheta^{2+2\eps}\er(\bm\Sigma)^{\frac{1-3\eps}{2}}(\log\log(n))^4}{\Phi^{2+2\eps}}
\ge C_0^4(c^*)^{2+2\eps}(\log\log(n))^2 ,\\
\frac{z^{1/2}(k\wedge(n-k))^{\frac{1}{1+\eps}}}{\tau}
&\ge C_0\,\er(\bm\Sigma)^{\frac{1-\eps}{4}}\log\log(n) .
\end{align*}
Since $c^*\ge1$, $C_0\ge c^{-1}$, $\er(\bm\Sigma)\ge1$ and $\log\log(n)\ge1$, every term is at least $C_0c\,\log\log(n)/2$. Proposition~\ref{p:monorm} thus gives
\[
\p\big\{|T_k(\tau) - f_{k;\eps}| > z\big\} \le c_4\exp\l(-\frac{1}{2}c_5C_0c\,\log\log(n)\r) \le \frac{c_4}{(\log(n))^{2}},
\]
where the last step uses $c_5C_0c \ge 4$. Finally, $|\mc D| \le 2+2\log_{\rho^{-1}}(n/2) \le 4\log(n)/\log(1/\rho)$, and the union bound over $k\in\mc D$ completes the proof.
\end{proof}

\begin{proof}[Proof of Proposition~\ref{prop:lepski:qcscan}]
Fix $c\in(0,1]$ and $c^* = 1$, let $C_0$ be as in Lemma~\ref{lem:prop:lepski:qcscan}, and set $C = 3C_0$.
Let $m^* := \max\{m\in[M] : \vartheta_{[m]}\ge\vartheta^*\}$; this is well-defined since $\vartheta_{[1]} = \vartheta_{\max} > \vartheta^*$ and $\vartheta_{[M]}\le\vartheta_{\min} < \vartheta^*$. Moreover, $\vartheta^*\le\vartheta_{[m^*]} < 2\vartheta^*$ by the construction of the grid in~\eqref{eq:lepski:grid}.
Let us recall 
\begin{align}\label{eq:Er}
\mc E(\vartheta_{[r]}) = \l\{ |T_k(\tau_{k,[r]}) - f_{k;\epsilon}| \le C_0a_{[r]}\big(C_0a_{[r]} + c\sqrt{f_{k;\epsilon}}\big) \text{ \ for all \ } k\in\mc D \r\}.
\end{align}
Then, since $m^*\le M \le 2+\log_2(\vartheta_{\max}/\vartheta_{\min}) = o(\log(n))$,
by Lemma~\ref{lem:prop:lepski:qcscan}, we have
\[
\p\l\{ \l( \bigcap_{r=1}^{m^*}\mc E(\vartheta_{[r]}) \r)^c\r\} \le \frac{4c_4\,M}{\log(1/\rho)\log(n)} = o(1) .
\]
From here on, we work on $\mc E := \bigcap_{r=1}^{m^*}\mc E(\vartheta_{[r]})$.

\paragraph{Step 1: $\wh m \ge m^*$.}
Fix $r\le m^*$ and $k\in\mc D$. By~\eqref{eq:Er}, we have $f_{k;\epsilon} \le (T_k(\tau_{k,[r]}))_+ + C_0^2a_{[r]}^2 + C_0c\,a_{[r]}\sqrt{f_{k;\epsilon}}$. Solving this quadratic inequality in $\sqrt{f_{k;\epsilon}}$ gives
\begin{align}\label{eq:sqrtf}
\sqrt{f_{k;\epsilon}} \le C_0c\,a_{[r]} + \sqrt{(T_k(\tau_{k,[r]}))_+ + C_0^2a_{[r]}^2} \le \sqrt{(T_k(\tau_{k,[r]}))_+} + 2C_0a_{[r]} .
\end{align}
Using~\eqref{eq:Er} for $r$ and $m^*$, that $a_{[m^*]}\le a_{[r]}$, and then~\eqref{eq:sqrtf},
\begin{align*}
|T_k(\tau_{k,[r]}) - T_k(\tau_{k,[m^*]})|
&\le C_0a_{[r]}\big(C_0a_{[r]} + c\sqrt{f_{k;\epsilon}}\big) + C_0a_{[m^*]}\big(C_0a_{[m^*]} + c\sqrt{f_{k;\epsilon}}\big)\\
&\le 2C_0a_{[r]}\big(C_0a_{[r]} + c\sqrt{f_{k;\epsilon}}\big)\\
&\le 2C_0a_{[r]}\Big((1+2c)C_0a_{[r]} + c\sqrt{(T_k(\tau_{k,[r]}))_+}\Big)\\
&\le 6C_0^2a_{[r]}^2 + 2C_0c\,a_{[r]}\sqrt{(T_k(\tau_{k,[r]}))_+}\\
&\le Ca_{[r]}\Big(Ca_{[r]} + c\sqrt{(T_k(\tau_{k,[r]}))_+}\Big),
\end{align*}
since $C = 3C_0$. Hence $m = m^*$ belongs to the set in~\eqref{eq:lepski:qcscan}, so $\wh m\ge m^*$.
    
\paragraph{Step 2: Deviation of $T_k(\widehat\tau_k)$.}
Fix $k\in\mc D$.
By~\eqref{eq:Er} with $r = m^*$,
\[
T_k(\tau_{k,[m^*]}) \le f_{k;\epsilon} + C_0^2a_{[m^*]}^2 + C_0c\,a_{[m^*]}\sqrt{f_{k;\epsilon}} \le \big(\sqrt{f_{k;\epsilon}} + C_0a_{[m^*]}\big)^2,
\]
so $\sqrt{(T_k(\tau_{k,[m^*]}))_+}\le\sqrt{f_{k;\epsilon}} + C_0a_{[m^*]}$.
Since $\wh m\ge m^*$, together with $C_0\le C$, \eqref{eq:lepski:qcscan} gives
\begin{align*}
|T_k(\widehat\tau_k) - f_{k;\epsilon}|
&\le |T_k(\tau_{k,[\wh m]}) - T_k(\tau_{k,[m^*]})| + |T_k(\tau_{k,[m^*]}) - f_{k;\epsilon}|\\
&\le Ca_{[m^*]}\big(Ca_{[m^*]} + cC_0a_{[m^*]} + c\sqrt{f_{k;\epsilon}}\big) + C_0a_{[m^*]}\big(C_0a_{[m^*]} + c\sqrt{f_{k;\epsilon}}\big)\\
&\le 3C^2a_{[m^*]}^2 + 2Cc\,a_{[m^*]}\sqrt{f_{k;\epsilon}} .
\end{align*}
Since $\vartheta_{[m^*]} < 2\vartheta^*$ and $c^* = 1$,
\[
a_{[m^*]} < 2\vartheta^*\mathsf r(\bm\Sigma)^{\frac{1-\eps}{4}}\log\log(n)
= 2\Phi\,\mathsf r(\bm\Sigma)^{\frac{(3-\eps)\epsilon}{4+4\epsilon}}(\log\log(n))^{\frac{\eps}{1+\eps}} .
\]
Thus we obtain uniformly over $k\in\mc D$,
\begin{align}
|T_k(\widehat\tau_k) - f_{k;\epsilon}| \le & \, 12\,C^2\Phi^2\mathsf r(\bm\Sigma)^{\frac{(3-\eps)\epsilon}{2+2\epsilon}}(\log\log(n))^{\frac{2\epsilon}{1+\eps}} 
\nn
\\ 
& \qquad + 4\,Cc\,\Phi\,\mathsf r(\bm\Sigma)^{\frac{(3-\eps)\epsilon}{4+4\epsilon}}(\log\log(n))^{\frac{\eps}{1+\eps}}\sqrt{f_{k;\epsilon}}.
\label{eq:Dk}
\end{align}

\paragraph{Step 3: No change point.}
If $q = 0$, then $f_{k;\epsilon} = 0$ for all $k$. By~\eqref{eq:Dk},
\[
\max_{k\in\mc D}T_k(\widehat\tau_k) \le 12C^2\Phi^2\mathsf r(\bm\Sigma)^{\frac{(3-\eps)\epsilon}{2+2\epsilon}}(\log\log(n))^{\frac{2\epsilon}{1+\eps}} < \zeta
\]
for large enough constant involved in setting $\zeta$,
so $\wh q = 0$.

\paragraph{Step 4: One change point.}
Let $q = 1$ and, without loss of generality, $\theta\le n/2$. 
Let $a^*$ and $b^*$ be the grid points defined in Step~2 of the proof of Theorem~\ref{th:rQcScan}. 
We establish the event $\mc A_1$ therein, which in particular gives $\wh q_{\Qc} = 1$.
Since $\gamma_k$ defined in Lemma~\ref{lem:samworth_lem7} is maximised at $k = \theta$ and $\theta(n-\theta)/n\le\Delta$, we have
\[
f_{k;\epsilon} = |\bm\Sigma\bm\delta|_2^2\gamma_k^2 \le |\bm\Sigma\bm\delta|_2^2\Delta^{\frac{2\epsilon}{1+\eps}} \quad\text{for all } k.
\]
Condition~\eqref{eq:dense:dlb} is equivalent to
\[
\Phi^2\mathsf r(\bm\Sigma)^{\frac{(3-\eps)\epsilon}{2+2\epsilon}}(\log\log(n))^{\frac{2\epsilon}{1+\eps}} \le \frac{1}{c_0}|\bm\Sigma\bm\delta|_2^2\Delta^{\frac{2\epsilon}{1+\eps}} .
\]
Substituting both bounds into~\eqref{eq:Dk},
\begin{align}\label{eq:Dmax}
\max_{k\in\mc D}|T_k(\widehat\tau_k) - f_{k;\epsilon}| \le \Big(\frac{12C^2}{c_0} + \frac{4Cc}{\sqrt{c_0}}\Big)|\bm\Sigma\bm\delta|_2^2\Delta^{\frac{2\epsilon}{1+\eps}} .
\end{align}
Since $f_{k;\epsilon}$ is increasing in $k$ on $(0,\theta]$, every $m\in\mc D\cap(0,a^*)$ satisfies $f_{m;\epsilon}\le f_{\rho a^*;\epsilon}$. Then, \eqref{eq:fa-fm} gives
\[
f_{a^*;\epsilon} - f_{m;\epsilon} \ge \frac{\rho^{\frac{2\epsilon}{1+\eps}}}{4}\Big(1-\rho^{\frac{\eps}{1+\eps}}\Big)|\bm\Sigma\bm\delta|_2^2\Delta^{\frac{2\epsilon}{1+\eps}} \ge \frac{\rho^2}{4}\Big(1-\rho^{\frac{\eps}{1+\eps}}\Big)|\bm\Sigma\bm\delta|_2^2\Delta^{\frac{2\epsilon}{1+\eps}} .
\]
For $m\in\mc D\cap(b^*,n)$, the arguments analogous to those adopted in~\eqref{eq:fb-fm}, together with $(2-\rho)^{-1/(1+\eps)}\le(2-\rho)^{-1/2}$, give
\begin{align*}
f_{b^*;\epsilon} - f_{m;\epsilon} &= |\bm\Sigma\bm\delta|_2^2(\gamma_{b^*}^2-\gamma_m^2) \ge |\bm\Sigma\bm\delta|_2^2(\gamma_{b^*}-\gamma_m)\gamma_{b^*}    
\\
&\ge \frac{\rho^{\frac{2}{1+\eps}}}{2\cdot2^{\frac{\eps}{1+\eps}}}\Big(1-(2-\rho)^{-\frac{1}{1+\eps}}\Big)|\bm\Sigma\bm\delta|_2^2\Delta^{\frac{2\epsilon}{1+\eps}} \ge \frac{\rho^2}{4}\Big(1-(2-\rho)^{-\frac{1}{2}}\Big)|\bm\Sigma\bm\delta|_2^2\Delta^{\frac{2\epsilon}{1+\eps}} .
\end{align*}
Hence, for every $m\in\mc D\setminus\{a^*,b^*\}$, the gaps studied above are at least
\[
\frac{\rho^2}{4}\min\Big\{1-\rho^{\frac{\eps}{1+\eps}},\ 1-(2-\rho)^{-\frac{1}{2}}\Big\}|\bm\Sigma\bm\delta|_2^2\Delta^{\frac{2\epsilon}{1+\eps}} .
\]
Using that $\rho, c \le1$ and $\min\{1-\rho^{\frac{\eps}{1+\eps}},\ 1-(2-\rho)^{-\frac{1}{2}}\}\le1$, with large enough $c_0$ in~\eqref{eq:dense:dlb},
\[
\max\l\{ \frac{12C^2}{c_0},\ \frac{4Cc}{\sqrt{c_0}} \r\} \le \frac{\rho^2}{16}\min\Big\{1-\rho^{\frac{\eps}{1+\eps}},\ 1-(2-\rho)^{-\frac{1}{2}}\Big\} .
\]
By~\eqref{eq:Dmax}, therefore,
\[
\max_{k\in\mc D}|T_k(\widehat\tau_k) - f_{k;\epsilon}| < \frac{\rho^2}{8}\min\Big\{1-\rho^{\frac{\eps}{1+\eps}},\ 1-(2-\rho)^{-\frac{1}{2}}\Big\}|\bm\Sigma\bm\delta|_2^2\Delta^{\frac{2\epsilon}{1+\eps}} .
\]
This implies that for $m\in\mc D\cap(0,a^*)$, 
\[
T_{a^*}(\widehat\tau_{a^*}) - T_m(\widehat\tau_m) \ge (f_{a^*;\epsilon} - f_{m;\epsilon}) - |T_{a^*}(\widehat\tau_{a^*}) - f_{a^*;\epsilon}| - |T_m(\widehat\tau_m) - f_{m;\epsilon}| > 0 ,
\]
and likewise $T_{b^*}(\widehat\tau_{b^*}) > T_m(\widehat\tau_m)$ for $m\in\mc D\cap(b^*,n)$. Hence $k^*\in\{a^*,b^*\}$.
Finally, note that by~\eqref{eq:dense:f:lb}, 
$$
\min\{f_{a^*;\epsilon},f_{b^*;\epsilon}\}\ge  \frac{\rho^2}{4} |\bm\Sigma\bm\delta|_2^2\Delta^{\frac{2\epsilon}{1+\eps}}.
$$
Then, 
with large enough $c_0$ in~\eqref{eq:dense:dlb}, 
\[
T_{k^*}(\widehat\tau_{k^*}) \ge \min\{f_{a^*;\epsilon},f_{b^*;\epsilon}\} - \max_{k\in\mc D}|T_k(\widehat\tau_k) - f_{k;\epsilon}| > \frac{\rho^2}{8}|\bm\Sigma\bm\delta|_2^2\Delta^{\frac{2\epsilon}{1+\eps}} > \zeta.
\]
Thus $\mc A_1$ holds and $\wh q = 1$.
\end{proof}

\subsection{Proof of Proposition~\ref{prop:permutation:level}}
\label{app:proof:permutation}

The proof uses the random-permutation argument of \citet{HeGo18}.

By construction, both individual scores $\{S_b\}_{b=0}^{B}$ and  component-score pairs $\{(S_{\Mc,b},S_{\Qc,b})\}_{b=0}^{B}$ are exchangeable. 
The transformation in~\eqref{eq:permutation:component:pvalue} is equivariant under re-labelling the $B+1$ replicates: Re-labelling the score pairs re-labels their component ranks and hence their minima in exactly the same way. Thus $\{U_b\}_{b=0}^{B}$ is exchangeable, despite the dependence induced by reusing scores in the rank calculations.
Let us define the ranks
\[
R_b^{\mathrm{perm}}=\sum_{\ell=0}^{B}\mathbb I_{\{S_\ell\ge S_b\}}
\text{ \ and \ }
R_b^{\mathrm{joint}}=\sum_{\ell=0}^{B}\mathbb I_{\{U_\ell\le U_b\}}.
\]
The permutation $p$-values for individual and joint methods equal $R_0^{\mathrm{perm}}/(B + 1)$ and $R_0^{\mathrm{joint}}/(B + 1)$, respectively. For either choice of the ranks as $R_b$, the aforementioned exchangeability gives
\[
\p\l\{\frac{R_0}{B + 1}\le\alpha\r\}
=\frac{1}{B + 1}\E\left[\sum_{b=0}^{B}\mathbb I_{\{R_b\le\alpha (B + 1)\}}\right]
\le\frac{\lfloor\alpha (B + 1)\rfloor}{B + 1}\le\alpha.
\]
The first inequality holds because at most $\lfloor\alpha (B + 1)\rfloor$ scores can have the corresponding inclusive tail rank at most $\alpha (B + 1)$, including when ties occur. This proves both assertions.

\clearpage

\section{Refinement of the consistency results}
\label{app:refine:log}

This section refines the main results of the paper by sharpening their dependence on logarithmic factors. The underlying proof idea remains unchanged, but the refinements require additional technical arguments and are therefore presented separately.

\subsection{Refinement of Theorem~\ref{th:rQcScan}}\label{ss:refine:log:poly}

\begin{thm}[Refinement of Theorem~\ref{th:rQcScan}]
\label[thm]{th:rQcScan:sharp}
Assume that $\{(\mbf x_t,Y_t)\}_{t\in[n]}$ and $\{(\wt{\mbf x}_t,\wt Y_t)\}_{t\in[n]}$ are two independent samples from model~\eqref{eq:amoc}, and let Assumption~\ref{assum:heavy} hold with
$\eps_\circ\in(0,1)\cup(1,\infty)$.
Let $n\ge 16$ and $\eps=\eps_\circ\wedge1$. Suppose that either there is a change point ($q=1$) and
\begin{align}
\label{eq:dense:dlb:sharp}
|\bm\Sigma\bm\delta|_2\Delta^{\frac{\eps}{1+\eps}}
\ge
c_0\omega^2\Psi\|\bm\Sigma\|^{1/2}
\er(\bm\Sigma)^{\frac{(3-\eps)\eps}{4+4\eps}}
(\log\log(n))^{\frac{\eps}{2+2\eps}},
\end{align}
or there is no change point ($q=0$ and $\cp=n$). 
Denote by $(\wh\cp_{\Qc}, \wh q_{\Qc})$ the output of TaRo.QcScan applied with the threshold
\[
\zeta_{\Qc}\asymp
\omega^4\Psi^2\|\bm\Sigma\|
\er(\bm\Sigma)^{\frac{(3-\eps)\eps}{2+2\eps}}
(\log\log(n))^{\frac{\eps}{1+\eps}},
\]
and the grid specified as below.
Then there exist $c_0 \in (0, \infty), \, 0 \le i \le 2$, depending only on~$\eps_\circ$ and some constant $\rho \in (5/6, 1)$, which satisfy the followings.
\begin{enumerate}[wide, label=(\roman*)]
\item\label{i:qs:sharp:i}
If $\eps_\circ = \eps <1$, we assume that
\[
\er(\bm\Sigma)^{\frac{1-\eps}{2}}\ge\log\log(n),
\]
retain the original search grid $\mc D$ in~\eqref{eq:grid} with $\rho\in(5/6,1)$, and set
\begin{align*}
\tau_k
\asymp
\omega^2\Psi\|\bm\Sigma\|^{\frac{1}{2}}
\er(\bm\Sigma)^{\frac{3\eps-1}{4+4\eps}}
\left(\frac{k\wedge(n-k)}{\sqrt{\log\log(n)}}\right)^{\frac1{1+\eps}},
\quad
\tau_{k,\ell}
\asymp
\omega^2\Psi\|\bm\Sigma\|^{\frac{1}{2}}
\er(\bm\Sigma)^{\frac{3\eps-1}{4+4\eps}}
\left(\frac{|k-\ell|}{\sqrt{\log\log(n)}}\right)^{\frac1{1+\eps}}.
\end{align*}
Then, we have
\begin{align*}
\p\l\{ \wh q_{\Qc} = q \, ; \, |\wh\cp_{\Qc}-\cp|
\le c_1 \l( \frac{\omega^2\Psi\|\bm\Sigma\|^{1/2}}{|\bm\Sigma\bm\delta|_2} \r)^{\frac{1+\eps}{\eps}} \er(\bm\Sigma)^{\frac{3-\eps}{4}} \sqrt{\log\log(n)} \r\} \ge 1 - c_2 \log^{-1}(n).
\end{align*}

\item\label{i:qs:sharp:ii}
If $\eps_\circ>1 = \eps$, we assume that
$\er(\bm\Sigma)\ge\log\log(n)$, set
\begin{align*}
\tau_k
\asymp
\omega^2\Psi\|\bm\Sigma\|^{\frac{1}{2}}
\er(\bm\Sigma)^{\frac{1}{2}}
(n\log(n))^{\frac1{1+\eps_\circ}},
\quad
\tau_{k,\ell}
\asymp
\omega^2\Psi\|\bm\Sigma\|^{\frac{1}{2}}
\er(\bm\Sigma)^{\frac{\eps_\circ}{2+2\eps_\circ}}
\left(\frac{|k-\ell|}{\log\log(n)}\right)^{\frac1{1+\eps_\circ}},
\end{align*} 
and adopt the search grid
\[
\mc D_{\mathrm{tr}}
=
\left\{
k\in\mc D:
k\wedge(n-k)\ge
C_{\mathrm{tr}}
\varpi
\right\} \text{ \ with \ } \varpi = \frac{(\log(n))^{2/(\eps_\circ-1)}}
     {(\log\log(n))^{(1+\eps_\circ)/(\eps_\circ-1)}},
\]
where $\mc D$ is as in~\eqref{eq:grid} and $C_{\mathrm{tr}} > 0$ depends only on $\eps_\circ$ and $\rho$.
Suppose that $\mc D_{\mathrm{tr}} \neq \emptyset$ and when $q=1$, that \(\Delta\ge
{C_{\mathrm{tr}}}\varpi/{\rho}\). 
Then,
\begin{align*}
\p\l\{ \wh q_{\Qc} = q \, ; \, |\wh\cp_{\Qc}-\cp|
\le c_1(\log\log(n))\Biggl[
\frac{\omega^4\Psi^2\|\bm\Sigma\|}
     {|\bm\Sigma\bm\delta|_2^2}
\vee
\frac{\omega^8\Psi^4\|\bm\Sigma\|^2
      \er(\bm\Sigma)}
     {\Delta|\bm\Sigma\bm\delta|_2^4}
\vee
\left(
\frac{\omega^2\Psi\|\bm\Sigma\|^{1/2}}
     {|\bm\Sigma\bm\delta|_2}
\right)^{\frac{1+\eps_\circ}{\eps_\circ}}
\er(\bm\Sigma)^{\frac{1}{2}}
\Biggr] \r\} \\
\ge 1 - c_2 \log^{-1}(n).
\end{align*}
\end{enumerate}
\end{thm}

\begin{rem}[Simplified localisation rate]
\label{rem:heavy:sharp:common}
In case~\ref{i:qs:sharp:ii} of \Cref{th:rQcScan:sharp}, suppose further that
\[
\frac{|\bm\Sigma\bm\delta|_2}
     {\omega^2\Psi\|\bm\Sigma\|^{1/2}}
\le
(\log\log(n))^{-\frac{\eps_\circ}{2(\eps_\circ-1)}}.
\]
Then, in both cases \ref{i:qs:sharp:i} and \ref{i:qs:sharp:ii}, the localisation bound simplifies to
\[
|\wh\cp_{\Qc}-\cp|
\le
c_1
\left(
\frac{\omega^2\Psi\|\bm\Sigma\|^{1/2}}
     {|\bm\Sigma\bm\delta|_2}
\right)^{\frac{1+\eps}{\eps}}
\er(\bm\Sigma)^{\frac{3-\eps}{4}}
\sqrt{\log\log(n)},
\]
with the same probability guarantee.
Thus, under these additional assumptions, the factor $\log\log(n)$ in the original localisation rate is replaced by $\sqrt{\log\log(n)}$. The case of $\eps_\circ=1$ is not covered by this refinement.
\end{rem}

\begin{proof}[Proof of \Cref{th:rQcScan:sharp}]
We retain the notation and rounding convention of the proof of \Cref{th:rQcScan} in Appendix~\ref{app:proof}. Also we write $\eps=\eps_\circ\wedge1$, $\Psi=\max_{j\in\{0,1\}}|\bm\Sigma^{1/2}\bm\beta_j|_2+\sigma$, 
\[
\Phi=\omega^2\Psi\|\bm\Sigma\|^{\frac{1}{2}},\quad f_k=\E[T_{k;\eps}(\infty)], \quad m_k=k\wedge(n-k)\quad\text{ and }\quad L=\log\log(n). 
\]
All implicit constants as well as the fixed tuning constants below depend only on $\eps_\circ$ and $\rho$. 
\Cref{lem:eps:moment} and Markov's inequality give, for every unit vector $\mbf a \in \R^p$ and every $0<a\le\eps_\circ$,
\[
\left|\mbf a^\top\E[
\strunc_\tau(\mbf x_tY_t)-\mbf x_tY_t]\right|
\le \|\mbf a^\top\mbf x_tY_t\|_{1+a}
\p\{|\mbf x_tY_t|_2>\tau\}^{\frac{a}{1+a}}\le \Phi\left(\frac{\Phi\sqrt{\er(\bm\Sigma)}}{\tau}\right)^a.
\]
Taking the supremum over all unit vectors $\mbf a$ yields
\begin{align}
\label{eq:heavy:sharp:bias}
\max_{t\in[n]}
\l|\E[\strunc_\tau(\mbf x_tY_t)]-\E[\mbf x_tY_t]\r|_2
\le\beta_a(\tau)
:=\Phi^{1+a}\er(\bm\Sigma)^{\frac{a}{2}}\tau^{-a}.
\end{align}
Let $\bm\xi_t(\tau) =\strunc_\tau(\mbf x_tY_t)
-\E[\strunc_\tau(\mbf x_tY_t)]$, $\wt{\bm\xi}_t(\tau)=\strunc_\tau(\wt{\mbf x}_t\wt{Y}_t)
-\E[\strunc_\tau(\wt{\mbf x}_t\wt{Y}_t)]$, and 
\[
v_\tau:= \Phi^{1+\eps}\tau^{1-\eps} =
\begin{cases}
\Phi^{1+\eps_\circ}\tau^{1-\eps_\circ}& \text{ if } \eps_\circ<1,\\
\Phi^2& \text{ if }  \eps_\circ>1.
\end{cases}
\]
Then $|\bm\xi_t(\tau)|_2\le2\tau$ and, as in~\eqref{e:bd:aYx}, $\|\Cov(\bm\xi_t(\tau))\|\le v_\tau$ and $\tr\{\Cov(\bm\xi_t(\tau))\} \le v_\tau\er(\bm\Sigma)^{(1+\eps)/2}$.

\paragraph*{Concentration bounds in case~\ref{i:qs:sharp:i}.}
By~\eqref{eq:w:eps}, we have
\[
|\mbf w_\eps(k)|_1\lesssim m_k^{\frac{\eps}{1+\eps}},
\quad
|\mbf w_\eps(k)|_2^2\lesssim m_k^{\frac{\eps-1}{1+\eps}},
\quad
|\mbf w_\eps(k)|_\infty\lesssim m_k^{-\frac{1}{1+\eps}}.
\]
Recall $\bar{\mbf f}_{k} \equiv \bar{\mbf f}_{k; \eps}$ in~\eqref{eq:bar:f} and $f_k \equiv f_{k; \eps}=|\bar{\mbf f}_{k; \eps}|_2^2$, and let us write
\[
\mbf b_k(\tau)=\sum_{t=1}^n w_{\eps,t}(k)
\bigl\{\E[\strunc_\tau(\mbf x_tY_t)-\mbf x_tY_t]\bigr\},\;
\mbf S_k(\tau)
=\sum_{t=1}^n w_{\eps,t}(k)\bm\xi_t(\tau),\;
\wt{\mbf S}_k(\tau)
=\sum_{t=1}^n w_{\eps,t}(k)\wt{\bm\xi}_t(\tau).
\]
We employ the decomposition 
\begin{multline*}
T_{k;\eps}(\tau_k)-f_k
=
\underbrace{2\langle\bar{\mbf f}_{k},\mbf b_k(\tau_k)\rangle
+|\mbf b_k(\tau_k)|_2^2}_{\text{clipping bias}} 
+\underbrace{\langle\bar{\mbf f}_{k}+\mbf b_k(\tau_k),
\mbf S_k(\tau_k)\rangle}_{\text{centred linear term}}\\
+\underbrace{\langle\bar{\mbf f}_{k}+\mbf b_k(\tau_k),
\wt{\mbf S}_k(\tau_k)\rangle}_{\text{centred linear term}}
+\underbrace{\langle\mbf S_k(\tau),
\wt{\mbf S}_k(\tau_k)\rangle}_{\text{centred bilinear term}}.
\end{multline*}
Lemmas~\ref{lem:bernstein} and \ref{lem:inner:prod}, applied at a sufficiently large multiple of $L$, give
\begin{align*}
|T_{k;\eps}(\tau_k)-f_k|
& \lesssim
\underbrace{\sqrt{f_k}m_k^{\frac{\eps}{1+\eps}}\beta_\eps(\tau_k) + m_k^{\frac{2\eps}{1+\eps}}\beta_\eps(\tau_k)^2}_{\text{clipping bias}}  \\
&\qquad + \underbrace{\l(\sqrt{f_k} + m_k^{\frac{\eps}{1+\eps}}\beta_\eps(\tau_k)\r)\l(v_{\tau_k}^{\frac{1}{2}}m_k^{-\frac{1-\eps}{2 + 2\eps}}L^{\frac{1}{2}} + \tau_k m_k^{-\frac{1}{1+\eps}}L\r)}_{\text{centred linear term}} \\
&\qquad+ \underbrace{v_{\tau_k}m_k^{-\frac{1-\eps}{1+\eps}}\er(\bm\Sigma)^{\frac{1+\eps}{4}}L^{\frac{1}{2}} + v_{\tau_k} m_k^{-\frac{1-\eps}{1+\eps}}L + \tau_k^2m_k^{-\frac{2}{1+\eps}}L^2}_{\text{centred bilinear term}}\\
&\lesssim m_k^{\frac{2\eps}{1+\eps}}\beta_\eps(\tau_k)^2 +v_{\tau_k} m_k^{-\frac{1-\eps}{1+\eps}}L
+\tau_k^2m_k^{-\frac{2}{1+\eps}}L^2 
+v_{\tau_k}m_k^{-\frac{1-\eps}{1+\eps}}\er(\bm\Sigma)^{\frac{1+\eps}{4}}L^{\frac{1}{2}}\\
& \qquad + \sqrt{f_k}\l(m_k^{\frac{\eps}{1+\eps}}\beta_\eps(\tau_k) + v_{\tau_k}^{\frac{1}{2}}m_k^{-\frac{1-\eps}{2 + 2\eps}}L^{\frac{1}{2}} + \tau_k m_k^{-\frac{1}{1+\eps}}L\r),
\end{align*}
with failure probability at most $Ce^{-6L}$. Substitution of the stated $\tau_k$ yields
\begin{align*}
m_k^{\frac{\eps}{1+\eps}}\beta_\eps(\tau_k)
&\asymp\Phi\er(\bm\Sigma)^{\frac{\eps(3-\eps)}{4+4\eps}}
L^{\frac{\eps}{2+2\eps}}, & v_{\tau_k}m_k^{-\frac{1-\eps}{1+\eps}}
\er(\bm\Sigma)^{\frac{1+\eps}{4}} L^{\frac{1}{2}}
&\asymp\Phi^2\er(\bm\Sigma)^{\frac{\eps(3-\eps)}{2+2\eps}}
L^{\frac{\eps}{1+\eps}}, \\
\frac{{v_{\tau_k}m_k^{(\eps-1)/(1+\eps)}L}}
{m_k^{2\eps/(1+\eps)}\beta_\eps(\tau_k)^2}
&\lesssim\er(\bm\Sigma)^{-\frac{1+\eps}{4}}L^{\frac{1}{2}}\le1, &
\frac{\tau_k m_k^{-1/(1+\eps)}L}
{m_k^{\eps/(1+\eps)}\beta_\eps(\tau_k)}
&\lesssim\er(\bm\Sigma)^{-\frac{1-\eps}{4}}L^{\frac{1}{2}}\le1,
\end{align*}
where we use $\er(\bm\Sigma)^{(1-\eps)/2}\ge L$. A union bound over $|\mc D|\lesssim\log(n)$ therefore gives
\begin{align}
\label{eq:heavy:sharp:new:scan}
|T_{k;\eps}(\tau_k)-f_k|
\lesssim
\Phi^2\er(\bm\Sigma)^{\frac{\eps(3-\eps)}{2+2\eps}}L^{\frac{\eps}{1+\eps}}
+\Phi\er(\bm\Sigma)^{\frac{\eps(3-\eps)}{4+4\eps}}
L^{\frac{\eps}{2+2\eps}}\sqrt{f_k}
\end{align}
simultaneously on the search grid, with probability at least $1-C/\log(n)$.

\paragraph*{Concentration bounds in case~\ref{i:qs:sharp:ii}.}
By \Cref{lem:eps:moment}, Markov's inequality and the initial truncation
level, whose multiplier is denoted by $c_\tau>0$, we have
\begin{align*}
\p\left\{\max_{t\in[n]}
\{|\mbf x_tY_t|_2,|\wt{\mbf x}_t\wt Y_t|_2\}
>\min_{k\in\mc D_{\mathrm{tr}}}\tau_k\right\} 
& \le\sum_{t=1}^n
\frac{\E[|\mbf x_tY_t|_2^{1+\eps_\circ}]
+\E[|\wt{\mbf x}_t\wt Y_t|_2^{1+\eps_\circ}]}
{\left(\min_{k\in\mc D_{\mathrm{tr}}}\tau_k\right)^{1+\eps_\circ}}\\
& \le
\frac{2n\left(\Phi\sqrt{\er(\bm\Sigma)}\right)^{1+\eps_\circ}}
{c_\tau^{1+\eps_\circ}\left(\Phi\sqrt{\er(\bm\Sigma)}\right)^{1+\eps_\circ}n\log(n)}
=\frac{2c_\tau^{-(1+\eps_\circ)}}{\log(n)}
\lesssim\frac1{\log(n)}.
\end{align*}
On its complement all initial clipped statistics equal their untruncated versions. We now apply \Cref{prop:heavy:sharp} at each search grid point.  The geometric structure of the grid gives
\[
\sum_{k\in\mc D_{\mathrm{tr}}}
m_k^{-(\eps_\circ-1)/2}
\lesssim
(C_{\mathrm{tr}}\varpi)^{-\frac{\eps_\circ-1}{2}}.
\]
Its product with $L^{-(1+\eps_\circ)/2}$ is $O(1/\log(n))$
by the stated definition of $\varpi$.
The union bound thus proves
\eqref{eq:heavy:sharp:new:scan} for $\eps=1$ on the trimmed grid,
since $\Phi\sqrt{f_kL}\le
\Phi\er(\bm\Sigma)^{1/4}L^{1/4}\sqrt{f_k}$.

\paragraph*{Detection and selection of the initial probe.}
Assume without loss of generality that $\cp\le n/2$. Let $k^*$ maximise $T_{k;\eps}(\tau_k)$ over the search grid ($\mc D$ or $\mc D_{\mathrm{tr}}$). Under the null, $f_k=0$, so~\eqref{eq:heavy:sharp:new:scan} proves $\p\{\wh q_{\Qc}=0\}\ge1-C/\log(n)$ for a sufficiently large multiplying constant in $\zeta_{\Qc}$. Under the alternative, choose consecutive left-grid points $a^*=\rho b^*<\cp\le b^*$ and set $\mc J_*:=\{a^*,b^*\}$. In case~\ref{i:qs:sharp:ii}, both points belong to the trimmed grid, since $m_{a^*}=a^*\ge\rho\Delta\ge C_{\mathrm{tr}}\varpi$ and $b^*\le n/2$. By~\eqref{eq:dense:dlb:sharp}, the simultaneous error in~\eqref{eq:heavy:sharp:new:scan} is at most
\[
C(c_0^{-1}+c_0^{-1/2})
|\bm\Sigma\bm\delta|_2^2\Delta^{2\eps/(1+\eps)}.
\]
The population-gap argument in Step~2 of the original proof shows that the maximum over $\mc J_*$ exceeds every population value outside $\mc J_*$ by at least $c_{\eps,\rho}|\bm\Sigma\bm\delta|_2^2\Delta^{2\eps/(1+\eps)}$; the population values on $\mc J_*$ have the same lower bound. Choosing $c_0$ sufficiently large therefore gives
\[
\mc A_1:=\{k^*\in\mc J_*,\;T_{k^*;\eps}(\tau_{k^*})>\zeta_{\Qc}\},
\qquad \p(\mc A_1^c)\lesssim(\log(n))^{-1}.
\]
For either $j\in\mc J_*$, the initial localisation interval contains $\cp$ and lies in $[\cp-\Delta/2,\cp+\Delta/2]$.

\paragraph*{Local comparison bounds.}
Fix $j \in \mc J_* = \{a^*,b^*\}$ and probes $k,\ell$ in its initial interval such that $k<\ell\le\cp$ or $\cp\le\ell<k$. Then $|k-\ell|\lesssim\Delta$. 
Lemma~\ref{lem:samworth_lem7}  gives
\[
\langle\bar{\mbf f}_{k}-\bar{\mbf f}_{\ell},
\bar{\mbf f}_{j}\rangle
\gtrsim |\bm\Sigma\bm\delta|_2^2|k-\ell|
\Delta^{\frac{\eps-1}{1+\eps}}.
\]
Use the four-term decomposition in Step~3 of the original proof: $U^{(1)}_{k,\ell}$ is the bias, $U^{(2)}_{k,\ell},U^{(3)}_{k,\ell}$ are the linear terms, and $U^{(4)}_{k,\ell}$ is the bilinear term. Applying~\eqref{eq:heavy:sharp:bias}, Lemmas~\ref{lem:bernstein} and~\ref{lem:inner:prod} at a sufficiently large multiple of $L$ yields
\begin{align}
\frac{\sum_{i=1}^4|U^{(i)}_{k,\ell}|}
{\langle\bar{\mbf f}_{k}-\bar{\mbf f}_{\ell},
\bar{\mbf f}_{j}\rangle}
\lesssim{}&
\frac{\beta_{\eps_\circ}(\tau_{k,\ell})}{|\bm\Sigma\bm\delta|_2}
+\frac{\beta_{\eps_\circ}(\tau_{k,\ell})^2}{|\bm\Sigma\bm\delta|_2^2}
\nonumber\\
&+\left(1+\frac{\beta_{\eps_\circ}(\tau_{k,\ell})}{|\bm\Sigma\bm\delta|_2}\right)
\left(\frac{\sqrt{v_{\tau_{k,\ell}} L}}{|\bm\Sigma\bm\delta|_2\sqrt{|k-\ell|}}
+\frac{\tau_{k,\ell} L}{|\bm\Sigma\bm\delta|_2|k-\ell|}\right)
\nonumber\\
&+\frac{v_{\tau_{k,\ell}}\er(\bm\Sigma)^{(1+\eps)/4}\sqrt L}
{|\bm\Sigma\bm\delta|_2^2\sqrt{|k-\ell|\Delta}}
+\frac{\tau_{k,\ell}\sqrt{v_{\tau_{k,\ell}}}L^{3/2}}
{|\bm\Sigma\bm\delta|_2^2|k-\ell|\sqrt\Delta}
+\frac{\tau_{k,\ell}^2L^2}{|\bm\Sigma\bm\delta|_2^2|k-\ell|\Delta},
\label{eq:heavy:sharp:new:comparison}
\end{align}
with failure probability at most $Ce^{-6L}$. The three lines in~\eqref{eq:heavy:sharp:new:comparison} bound the bias, linear and bilinear terms, respectively. 

Let $R$ be the localisation bound in the theorem without its constant $c_1$.
In case~\ref{i:qs:sharp:i}, 
\begin{align*}
\frac{\beta_\eps(\tau_{k,\ell})}{|\bm\Sigma\bm\delta|_2}
&\asymp\l(\frac{R}{|k-\ell|}\r)^{\frac{\eps}{1+\eps}}, &
\frac{\sqrt{v_{\tau_{k,\ell}} L}}{\beta_\eps(\tau_{k,\ell})\sqrt{|k-\ell|}}
&\lesssim\er(\bm\Sigma)^{-\frac{1+\eps}{8}}L^{\frac14}\le1,\\
\frac{\tau_{k,\ell} L}{\beta_\eps(\tau_{k,\ell})|k-\ell|}
&\lesssim\er(\bm\Sigma)^{-\frac{1-\eps}{4}}L^{\frac{1}{2}}\le1, &
\frac{v_{\tau_{k,\ell}}\er(\bm\Sigma)^{(1+\eps)/4}\sqrt L}
{|\bm\Sigma\bm\delta|_2^2\sqrt{|k-\ell|\Delta}}
&\lesssim\l(\frac{R}{|k-\ell|}\r)^{\frac{2\eps}{1+\eps}}\sqrt{\frac{|k-\ell|}{\Delta}}.
\end{align*}
In case~\ref{i:qs:sharp:ii}, the three terms defining $R$ give
\begin{align*}
\frac{\beta_{\eps_\circ}(\tau_{k,\ell})}{|\bm\Sigma\bm\delta|_2}
+\frac{\tau_{k,\ell} L}{|\bm\Sigma\bm\delta|_2|k-\ell|}
\lesssim\l(\frac{R}{|k-\ell|}\r)^{\frac{\eps_\circ}{1+\eps_\circ}},\quad
\frac{\Phi\sqrt L}{|\bm\Sigma\bm\delta|_2\sqrt{|k-\ell|}}
+\frac{\Phi^2\sqrt{\er(\bm\Sigma)L}}
{|\bm\Sigma\bm\delta|_2^2\sqrt{|k-\ell|\Delta}}
\lesssim\sqrt{\frac{R}{|k-\ell|}}.
\end{align*}
The last two terms in~\eqref{eq:heavy:sharp:new:comparison} equal
\[
\left(\frac{\sqrt{v_{\tau_{k,\ell}} L}}{|\bm\Sigma\bm\delta|_2\sqrt{|k-\ell|}}\right)
\left(\frac{\tau_{k,\ell} L}{|\bm\Sigma\bm\delta|_2|k-\ell|}\right)\sqrt{\frac{|k-\ell|}{\Delta}},
\qquad
\left(\frac{\tau_{k,\ell} L}{|\bm\Sigma\bm\delta|_2|k-\ell|}\right)^2\frac{|k-\ell|}{\Delta}.
\]
Since $|k-\ell|\lesssim\Delta$, the right-hand side of
\eqref{eq:heavy:sharp:new:comparison} is at most
$C(R/|k-\ell|)^{\eps/(1+\eps)}$ for $|k-\ell|\ge R$ in either case.
Choosing $c_1$ sufficiently large makes this ratio less than one
when $|k-\ell|>c_1R$. Hence each such fixed comparison has the correct
sign with probability at least $1-Ce^{-6L}$. The rest of the proof follows similarly as that of Theorem~\ref{th:rQcScan}. 
\end{proof}

\begin{prop}[Untruncated detector statistic under higher moments]
\label[prop]{prop:heavy:sharp}
Suppose that \Cref{assum:heavy} holds, $\eps_\circ>1$,
$n\ge16$ and $\er(\bm\Sigma)\ge \log\log(n)$.
Let $\Phi=\omega^2\Psi\|\bm\Sigma\|^{\frac{1}{2}}$,
$m_k=k\wedge(n-k)$ and $f_k=\E[T^{\Qc}_{k;1}(\infty)]$.
Then there is a constant $C$, depending only on $\eps_\circ$, such that
for every $k\in[n-1]$,
\begin{align*}
\p\left\{
|T^{\Qc}_{k;1}(\infty)-f_k|
>
C\left(\Phi^2\sqrt{\er(\bm\Sigma)\log\log(n)}+\Phi\sqrt{f_k\log\log(n)}\right)
\right\}
\\
\le
Ce^{-6\log\log(n)}
+
C m_k^{-\frac{\eps_\circ-1}{2}}
(\log\log(n))^{-\frac{1+\eps_\circ}{2}}.
\end{align*}
\end{prop}

\begin{proof}
Fix $k\in[n-1]$. Note that $1+\eps_\circ>2$ and
$\er(\bm\Sigma)\ge L:=\log\log(n)>1$. Throughout the proof, constants
$C,c>0$ depend only on $\eps_\circ$ and may change from line to line.
We omit $\Qc$ from the superscript or subscript where there is no confusion.

\paragraph*{Moment bounds.}
Define $\mbf Z_t=\mbf x_tY_t-\E[\mbf x_tY_t]$,
\[
\mbf S=\sum_{t=1}^n w_t\mbf Z_t, \text{ \ and \ }
w_t= \sqrt{\frac{k(n-k)}{n}}
\left(-\frac{1}{k} \mathbb I_{\{t\le k\}}
+\frac{1}{n-k} \mathbb I_{\{t>k\}}\right).
\]
\Cref{lem:eps:moment}, together with the triangle inequality and Jensen's inequality, implies
\begin{align}\label{e:Zt}
\|\langle\mbf a,\mbf Z_t\rangle\|_{1+\eps_\circ}\le2\Phi|\mbf a|_2
\text{ \ and \ } \bigl\| |\mbf Z_t|_2\bigr\|_{1+\eps_\circ}\le2\Phi\sqrt{\er(\bm\Sigma)}.
\end{align}
Since $1+\eps_\circ>2$, monotonicity of moment norms and independence give
\begin{align}\label{e:vecS}
V:=\sup_{|\mbf a |_2\le1}\sum_{t=1}^n
\E[\langle\mbf a, w_t\mbf Z_t\rangle^2]\le4\Phi^2,
\qquad
\E[|\mbf S|_2^2]\le4\Phi^2\er(\bm\Sigma),
\qquad \E[|\mbf S|_2]\le2\Phi\sqrt{\er(\bm\Sigma)}.
\end{align}
Moreover, we claim that%
\begin{align}
\label{eq:heavy:sharp:FN:moment}
\E\l[|\mbf S|_2^{1+\eps_\circ}\r]\le C\Phi^{1+\eps_\circ}\er(\bm\Sigma)^{\frac{1+\eps_\circ}{2}}.
\end{align}
To see this, let $\eta_t, \, t \in [n]$, be independent symmetric Rademacher variables, independently generated from $\{(\mbf x_t, Y_t)\}_{t \in [n]}$.
By symmetrisation \citep[Exercise~6.20]{Vershynin_2026}, the Kahane--Khintchine inequality \citep[Theorem~6.2.4]{hytonen2018analysis} and Jensen's inequality, we obtain
\begin{align*}
\E\l[|\mbf S|_2^{1+\eps_\circ}\r]
&\le 2^{1+\eps_\circ}\E\l[\E_\eta\l(\left|\sum_{t=1}^n \eta_t w_t\mbf Z_t\right|_2^{1+\eps_\circ}\r)\r]\\
&\le 2^{1+\eps_\circ} \eps_{\circ}^{\frac{1+\eps_\circ}{2}}\E\l[\l\{\E_\eta\l(\left|\sum_{t=1}^n\eta_t w_t\mbf Z_t\right|_2^2\r)\r\}^\frac{1+\eps_\circ}{2}\r]\\
&\le C\E\l[\left(\sum_{t=1}^n w_t^2|\mbf Z_t|_2^2\right)^{\frac{1+\eps_\circ}{2}}\r] \\
& \le C\sum_{t=1}^n w_t^2\E\l[|\mbf Z_t|_2^{1+\eps_\circ}\r] \le C\Phi^{1+\eps_\circ}\er(\bm\Sigma)^{\frac{1+\eps_\circ}{2}},
\end{align*}
where $\E_\eta(\cdot)$ denotes the conditional expectation given $\{\eta_t\}_{t\in[n]}$.

\paragraph*{Tail probability bounds.} 
By~\eqref{e:Zt},
$$
\sum_{t=1}^n\E\l[|w_t\mbf Z_t|_2^{1+\eps_\circ}\r] \le \l(2\Phi\sqrt{\er(\bm\Sigma)}\r)^{1+\eps_\circ}\sum_{t = 1}^n |w_t|^{1+\eps_\circ} \le C m_k^{-\frac{\eps_\circ-1}{2}}\Phi^{1+\eps_\circ}\er(\bm\Sigma)^{\frac{1+\eps_\circ}{2}}.
$$
By a Fuk--Nagaev type inequality \citep[Theorem~3.1]{EiLi08}, for every $x >0$,
\[
\p\left\{|\mbf S|_2
>2\E[|\mbf S|_2]+x \right\}
\le\exp\left(-\frac{x^2}{3V}\right)
+Cx^{-(1+\eps_\circ)}m_k^{-\frac{\eps_\circ-1}{2}}\Phi^{1+\eps_\circ}\er(\bm\Sigma)^{\frac{1+\eps_\circ}{2}}.
\]
This together with~\eqref{e:vecS} implies that for all $x \ge 1$,
\begin{align}
\label{eq:heavy:sharp:FN:normtail}
\p\l\{|\mbf S|_2 > 5 x \Phi\sqrt{\er(\bm\Sigma)} \r\}
\le \exp\l(-\frac{\er(\bm\Sigma)x^2}{12}\r)+Cx^{-(1+\eps_\circ)}m_k^{-\frac{\eps_\circ-1}{2}}.
\end{align}
By the same Fuk--Nagaev type inequality, %
for every $\mbf a\in \R^p$ and every $x>0$,
\[
\p\l\{|\langle\mbf a,\mbf S\rangle|>2\E[|\langle\mbf a,\mbf S\rangle|] + x\r\}
\le \exp\left(-\frac{x^2}{12\Phi^2|\mbf a|_2^2}\right)
+C x^{-(1+\eps_\circ)}m_k^{-\frac{\eps_\circ-1}{2}}\Phi^{1+\eps_\circ}|\mbf a|_2^{1+\eps_\circ}.
\]
Note that $\E[|\langle\mbf a,\mbf S\rangle|]\le \sqrt{\E[|\langle\mbf a,\mbf S\rangle|^2]} \le 2\Phi|\mbf a |_2$, and that, for $x \le 4\E[|\langle\mbf a,\mbf S\rangle|] \le 8\Phi|\mbf a |_2$, 
\[
\exp\left(-\frac{x^2}{48\Phi^2|\mbf a|_2^2}\right)\ge \exp\l(-\frac{4}{3}\r) > \frac{1}{4}.
\]
Thus, for every $\mbf a\in \R^p$ and every $x>0$,
\begin{align}
\label{eq:heavy:sharp:FN:scalartail}
\p\bigl\{|\langle\mbf a,\mbf S\rangle|> x\bigr\}
\le 4\exp\left(-\frac{x^2}{48\Phi^2|\mbf a|_2^2}\right)
+C x^{-(1+\eps_\circ)}m_k^{-\frac{\eps_\circ-1}{2}}\Phi^{1+\eps_\circ}|\mbf a|_2^{1+\eps_\circ}.
\end{align}

\paragraph*{Decomposition.} Let $\wt{\mbf S}$ be the analogue of $\mbf S$ defined with the independent sample $\{(\wt{\mbf x}_t,\wt Y_t)\}_{t\in[n]}$, and we set $\mbf u = \sum_{t=1}^n w_t\E[\mbf x_tY_t] = \bar{\mbf f}_{k;1}$. Then
\begin{align*}%
T_{k;1}(\infty)-f_k
=\langle\mbf u,\mbf S\rangle
+\langle\mbf u,\wt{\mbf S}\rangle
+\langle\mbf S,\wt{\mbf S}\rangle.
\end{align*}
If $f_k=0$, then $\mbf u=\mbf0$ and both linear terms vanish. Otherwise, by~\eqref{eq:heavy:sharp:FN:scalartail} 
\[
\p\l\{|\langle\mbf u,\mbf S\rangle|>x\Phi\sqrt{f_kL}\r\}
\le Ce^{-cx^2L}+C m_k^{-\frac{\eps_\circ-1}{2}}x^{-(1+\eps_\circ)}L^{-\frac{1+\eps_\circ}{2}};
\]
setting $x$ large enough such that $cx^2\ge6$, the RHS becomes $Ce^{-6L}+C m_k^{-(\eps_\circ-1)/2}L^{-(1+\eps_\circ)/2}$. 
The term $\langle\mbf u,\wt{\mbf S}\rangle$ is bounded analogously.

Regarding the bilinear term, conditionally on $\wt{\mbf S}$, we utilise the independence between $\mbf S$ and $\wt{\mbf S}$ and apply
\eqref{eq:heavy:sharp:FN:scalartail}, which gives
\begin{multline*}
\p\l\{|\langle\mbf S,\wt{\mbf S}\rangle|>x\Phi^2\sqrt{\er(\bm\Sigma) L}\r\}
\le C\E\l[\exp\left(-\frac{cx^2\Phi^2\er(\bm\Sigma) L}{|\wt{\mbf S}|_2^2}\right)\r] \\
+C x^{-(1+\eps_\circ)} \er(\bm\Sigma)^{-\frac{1+\eps_\circ}{2}} L^{-\frac{1+\eps_\circ}{2}} m_k^{-\frac{\eps_\circ-1}{2}}\Phi^{-(1+\eps_\circ)}\E\l[|\wt{\mbf S}|_2^{1+\eps_\circ}\r].
\end{multline*}
By~\eqref{eq:heavy:sharp:FN:moment}, the second term in the RHS is bounded by $C x^{-(1+\eps_\circ)}L^{-(1+\eps_\circ)/2}m_k^{-(\eps_\circ-1)/2}$. For the first term, we set
\[
W=\frac{|\wt{\mbf S}|_2}{5\Phi\sqrt{\er(\bm\Sigma)}}, \quad
 a=\frac{cx^2}{5^2} \text{ \ and \ } g(w)= \begin{cases}
     e^{-aL/w^2} & \text{for } w>0, \\
     0 & \text{for } w = 0.
 \end{cases}
\]
Here $g$ is increasing and $g'(w)=2aLw^{-3}e^{-aL/w^2}$.
Then, Fubini's theorem and~\eqref{eq:heavy:sharp:FN:normtail} yield
\begin{align*}
\E [g(W)]
&=\int_0^\infty g'(w)\p(W>w)\,\mathrm{d}w\\
&\le e^{-aL}
+\int_1^\infty2aLw^{-3}e^{-aL/w^2-c\er(\bm\Sigma)w^2}\,\mathrm{d}w
+C m_k^{-\frac{\eps_\circ-1}{2}}\int_1^\infty2aLw^{-\eps_\circ-4}e^{-aL/w^2}\,\mathrm{d}w.
\end{align*}
For the first integral, use $\er(\bm\Sigma)\ge L$ to show
\[
\frac{aL}{w^2}+c\er(\bm\Sigma)w^2
\ge\frac{aL}{2w^2}+\sqrt{2ac\er(\bm\Sigma)L}
\ge\frac{aL}{2w^2}+\sqrt{2ac}\,L.
\]
Consequently,
\[
\int_1^\infty2aLw^{-3}e^{-aL/w^2-c\er(\bm\Sigma)w^2}\,\mathrm{d}w
\le e^{-\sqrt{2ac}\,L}
\int_1^\infty2aLw^{-3}e^{-aL/(2w^2)}\,\mathrm{d}w\le2e^{-\sqrt{2ac}\,L}.
\]
For the second integral, the substitution $y=aL/v^2$ gives
\[
\int_1^\infty2aLv^{-\eps_\circ-4}e^{-aL/v^2}\,\mathrm{d}v
=(aL)^{-\frac{1+\eps_\circ}{2}}\int_0^{aL}y^{\frac{1+\eps_\circ}{2}}e^{-y}\,\mathrm{d}y
\le\Gamma\l(\frac{3+\eps_\circ}{2}\r)(aL)^{-\frac{1+\eps_\circ}{2}}.
\]
Increasing $x$ so that $a\ge6$ and $\sqrt{2ac}\ge6$, we obtain
\[
\E[ g(V)] \le Ce^{-6L}+C m_k^{-\frac{\eps_\circ-1}{2}}L^{-\frac{1+\eps_\circ}{2}},
\]
and therefore
\[
\p\l\{|\langle\mbf S,\wt{\mbf S}\rangle|
>x\Phi^2\sqrt{\er(\bm\Sigma)L}\r\}
\le Ce^{-6L}+C m_k^{-\frac{\eps_\circ-1}{2}}L^{-\frac{1+\eps_\circ}{2}}.
\]

Combining these bounds, we obtain
\[
|T_{k;1}(\infty)-f_k|
\le x\Phi^2\sqrt{\er(\bm\Sigma)L}+2x\Phi\sqrt{f_kL},
\]
except for an event with probability at most $Ce^{-6L}+C m_k^{-\frac{\eps_\circ-1}{2}}L^{-\frac{1+\eps_\circ}{2}}$. 
\end{proof}

\subsection{Refinement of Theorem~\ref{thm:exp:mcscan}}\label{ss:refine:exp:mcscan}

\begin{prop}[Refinement of Theorem~\ref{thm:exp:mcscan}]
\label{thm:exp:mcscan:refine}
Assume that $\{(\mbf x_t, Y_t)\}_{t\in[n]}$ is from the model~\eqref{eq:amoc}, and let Assumption~\ref{a:weibull} hold.
For $\mc D$ generated with some $\rho \in (5/6, 1)$ as in~\eqref{eq:grid}, let
\[
\varpi = \lfloor C_{\mathrm{tr}} (\log(p\log(n)))^{\frac{4 - \kappa}{\kappa}} \rfloor \text{ \ and \ } \mc D_{\mathrm{tr}} := \l\{ k \in \mc D: \, k \wedge (n - k) \ge \varpi \r\}.
\]
Suppose that either there is a change point ($q = 1$) and
\begin{align}
\label{eq:sparse:exp:dlb:refine}
\Delta \ge \rho^{-1} \varpi, \qquad \vert \bm\Sigma\bm\delta \vert_\infty \sqrt{\Delta} \ge c_0 \omega^2 \bar{\sigma}_X \Psi \sqrt{\log(p\log(n))},
\end{align}
or that there is no change point ($q = 0$ and $\cp = n$) and that $\varpi \le \rho n/ 2$.
Then, TaRo.McScan-NT applied with $\mc D_{\mathrm{tr}}$ as its search grid and the threshold $\zeta_{\Mc} \asymp \omega^2 \bar{\sigma}_X \Psi \sqrt{\log(p\log(n))}$, outputs $(\wh q_{\Mc}, \wh \cp_{\Mc})$ which satisfies
\begin{multline*}
\p\l\{ \wh q_{\Mc} = q \, ; \, \vert \wh\cp_{\Mc} - \cp \vert \le
c_1 \l[ \frac{\omega^4 \bar{\sigma}_X^2 \Psi^2 \log(p\log(n))}{\vert \bm\Sigma \bm\delta \vert_\infty^2}
\vee \frac{\omega^2 \bar{\sigma}_X \Psi (\log(p\log(n)))^{\frac{2}{\kappa}}}{\vert \bm\Sigma \bm\delta \vert_\infty} \r] \r\}
\\
\ge 1 - c_2(p\log(n))^{-1},
\end{multline*}
for some constants $c_i \in (0, \infty), \, 0 \le i \le 2$ and $C_{\mathrm{tr}}$ which depend only on $\kappa$ and $\rho$.
\end{prop}

\begin{rem}
\label{rem:exp:mcscan:refine}
\begin{enumerate}[label = (\alph*)]
\item When $\kappa = 2$, the second term in the rate of estimation is dominated by the first.
Indeed, $\vert \bm\Sigma\bm\delta \vert_\infty \le \max_{i \in [p]} \vert \bm\Sigma^{1/2} \mbf e_i \vert_2 \, \vert \bm\Sigma^{1/2} \bm\delta \vert_2 \le 2 \bar{\sigma}_X \Psi$, where $\mbf e_i$ denotes the $i$th standard basis vector of $\mathbb{R}^p$. Moreover, $\E(v_{it}^2) = 1$ and $\Vert v_{it} \Vert_{\psi_\kappa} \le \omega$ imply that $\omega \ge c_\kappa$ for some $c_\kappa \in (0, \infty)$ depending only on $\kappa$.
Hence $\vert \bm\Sigma\bm\delta \vert_\infty \lesssim \omega^2 \bar{\sigma}_X \Psi$, and the rate reduces to the Gaussian benchmark in Table~\ref{tab:gauss}.

\item When $\kappa \in (0, 2)$, the rate of estimation coincides with that of Theorem~\ref{thm:exp:mcscan}, and the refinement concerns the detection condition: \eqref{eq:sparse:exp:dlb:refine} replaces~\eqref{eq:sparse:exp:dlb}.
\end{enumerate}
\end{rem}

\begin{proof}[Proof of Proposition~\ref{thm:exp:mcscan:refine}]
Recall that $\bar{\Phi} = \omega^2 \Psi \bar{\sigma}_X$.
We omit $\Mc$ from the superscript or the subscript and write $T_k \equiv T_k(\infty)$, $\mbf T_k = \mbf T_{k; 1}(\infty)$ and $\bar{\mbf f}_k = \bar{\mbf f}_{k; 1}$.
We follow the proof of Theorem~\ref{thm:exp:mcscan} and only describe the changes.

\paragraph{Step 1.}
Recall $\mbf w(k) \equiv \mbf w_1(k)$ in~\eqref{eq:w}, for which $\vert \mbf w(k) \vert_2 = 1$ and $\vert \mbf w(k) \vert_\infty \le (k \wedge (n - k))^{-1/2}$.
Fix $C \in (0, \infty)$ and let $C_{\mathrm{tr}} \ge 2 C^{\frac{2(4 - \kappa)}{\kappa}}$, so that $\varpi \ge (C^2 \log(p\log(n)))^{\frac{4 - \kappa}{\kappa}}$ whenever $\varpi \ge 1$.
Then, for every $k \in \mc D_{\mathrm{tr}}$ and every $z \ge C \sqrt{\log(p\log(n))}$,
\begin{align}
\l( \frac{z}{\vert \mbf w(k) \vert_\infty} \r)^{\frac{\kappa}{2}}
\ge \l( C \sqrt{\log(p\log(n))} \cdot \sqrt{\varpi} \r)^{\frac{\kappa}{2}}
\ge C^2 \log(p\log(n)),
\nonumber
\end{align}
and consequently,
\begin{align}
\min\l\{ \frac{z^2}{\vert \mbf w(k) \vert_2^2}, \l( \frac{z}{\vert \mbf w(k) \vert_\infty} \r)^{\frac{\kappa}{2}} \r\} \ge C^2 \log(p\log(n)).
\label{eq:exp:mcscan:refine:exponent}
\end{align}
Let
\begin{align*}
\mc A_0 := \l\{ \max_{k \in \mc D_{\mathrm{tr}}} \vert \mbf T_k - \bar{\mbf f}_k \vert_\infty \le C_0 C \bar{\Phi} \sqrt{\log(p\log(n))} \r\},
\end{align*}
with $C_0, C_1 \in (0, \infty)$ as in Proposition~\ref{prop:exp:sparse}.
By Proposition~\ref{prop:exp:sparse},~\eqref{eq:exp:mcscan:refine:exponent} and the union bound over $k \in \mc D_{\mathrm{tr}}$, using that $\vert \mc D_{\mathrm{tr}} \vert \le \vert \mc D \vert \le 4 \log(n)/\log(1/\rho)$,
\begin{align*}
\p(\mc A_0^c) \le C_1 p \vert \mc D_{\mathrm{tr}} \vert \exp\l( - C^2 \log(p\log(n)) \r) \lesssim \frac{1}{p\log(n)},
\end{align*}
provided that $C^2 \ge 2$.
This implies that on $\mc A_0$, if $q = 0$, we have $\max_{k \in \mc D_{\mathrm{tr}}} T_k < \zeta$ for $\zeta = c \bar{\Phi} \sqrt{\log(p\log(n))}$ with $c > C_0 C$.
Note that $\mc D_{\mathrm{tr}} \ne \emptyset$ since $\varpi \le \rho n/2$.

\paragraph{Step 2.}
Now suppose that $q = 1$ and further, WLOG, that $\cp \le n/2$, and let $a^*$ and $b^*$ be as in Step~2 of the proof of Theorem~\ref{thm:exp:mcscan}.
Since $a^* \ge \rho \cp = \rho \Delta \ge \varpi$ by~\eqref{eq:sparse:exp:dlb:refine} and $b^* \le n/2$, both $a^*$ and $b^*$ belong to $\mc D_{\mathrm{tr}}$.
We repeat the arguments leading to~\eqref{eq:thm:mcscan:exp:one} and~\eqref{eq:thm:mcscan:exp:three} with $\mc D_{\mathrm{tr}}$ in place of $\mc D$.
The population gaps therein are bounded below by a constant multiple of $\vert \bm\Sigma\bm\delta \vert_\infty \sqrt{\Delta}$, which, by~\eqref{eq:sparse:exp:dlb:refine}, is at least $c_0 \bar{\Phi} \sqrt{\log(p\log(n))}$.
Hence, for $c_0$ large enough, each deviation in~\eqref{eq:thm:mcscan:exp:one} and~\eqref{eq:thm:mcscan:exp:three} is of the form $C_0 \bar{\Phi} z$ with $z \ge C \sqrt{\log(p\log(n))}$ and, by Proposition~\ref{prop:exp:sparse} and~\eqref{eq:exp:mcscan:refine:exponent}, we obtain $\p(\mc A_1^c) \lesssim (p\log(n))^{-1}$.

\paragraph{Step 3.}
On $\mc A_1$, the arguments in Step~3 of the proof of Theorem~\ref{thm:exp:mcscan} apply verbatim.
We define $\mc P$ as therein, with the lower bound on $\vert k - \ell \vert$ replaced by
\[
c_1 \l[ \frac{\bar{\Phi}^2 \log(p\log(n))}{\vert \bm\Sigma \bm\delta \vert_\infty^2} \vee \frac{\bar{\Phi} (\log(p\log(n)))^{\frac{2}{\kappa}}}{\vert \bm\Sigma \bm\delta \vert_\infty} \r].
\]
Following the steps in~\eqref{eq:thm:mcscan:exp:four} up to the application of Proposition~\ref{prop:exp:sparse}, and using that $\vert \mbf w(k, \ell) \vert_2 \lesssim \sqrt{\vert k - \ell \vert / \Delta}$ and $\vert \mbf w(k, \ell) \vert_\infty \asymp \Delta^{-1/2}$, the exponent therein is bounded below by, up to some constant that depends only on $\kappa$ and $\rho$,
\begin{align*}
\min\l\{ \frac{\vert \bm\Sigma\bm\delta \vert_\infty^2 \vert k - \ell \vert}{\bar{\Phi}^2}, \l( \frac{\vert \bm\Sigma\bm\delta \vert_\infty \vert k - \ell \vert}{\bar{\Phi}} \r)^{\frac{\kappa}{2}} \r\}
\ge \min\big\{ c_1, c_1^{\frac{\kappa}{2}} \big\} \log(p\log(n))
\end{align*}
for all $(k, \ell) \in \mc P$.
Since the right-hand side can be made arbitrarily large by increasing $c_1$, we obtain $\p(\mc A_2^c) \lesssim (p\log(n))^{-1}$ as in~\eqref{eq:thm:mcscan:exp:four}, which completes the proof.
\end{proof}

\subsection{Refinement of Theorem~\ref{th:ds:wb}}\label{ss:refine:log:exp}

\begin{thm}[Refinement of Theorem~\ref{th:ds:wb}]
\label[thm]{th:ds:wb:sharp}
Assume that $\{(\mbf x_t,Y_t)\}_{t\in[n]}$ and $\{(\wt{\mbf x}_t,\wt Y_t)\}_{t\in[n]}$ are two independent samples from model~\eqref{eq:amoc}, and let Assumption~\ref{a:weibull} hold with $\kappa\in(0,1]\cup\{2\}$. Suppose that $n \ge 16$ and
\begin{align}
\label{eq:wb:sharp:cov}
\|\bm\Sigma\|_{\mathrm F}
\ge
C_\Sigma\|\bm\Sigma\|
(\log\log(n))^{\frac{4-\kappa}{2\kappa}}.
\end{align}
For $\mc D$ generated with some $\rho\in(5/6,1)$ as in~\eqref{eq:grid}, let
\[
\varpi :=\left\lceil C_{\mathrm{tr}}(\log\log(n))^{2/\kappa}\right\rceil \text{ \ and \ }
\mc D_{\mathrm{tr}}
:=
\{k\in\mc D:k\wedge(n-k)\ge \varpi\}.
\]
Suppose that either there is a change point ($q = 1$) and 
\begin{align*}
\Delta\ge\rho^{-1}\varpi,
\qquad
|\bm\Sigma\bm\delta|_2^2\Delta
\ge
c_0\omega^4\Psi^2\|\bm\Sigma\|_{\mathrm F}\sqrt{\log\log(n)},
\end{align*}
or that there is no change point ($q = 0$ and $\cp = n$), and that $\varpi\le\rho n/2$.  
Then, TaRo.QcScan-NT applied with $\mc D_{\mathrm{tr}}$ as its search grid and the threshold
\begin{align}
\label{eq:wb:sharp:threshold}
\zeta_{\Qc}
=
c\,\omega^4\Psi^2\|\bm\Sigma\|_{\mathrm F}\sqrt{\log\log(n)},
\end{align}
outputs $(\wh q_{\Qc}, \wh\cp_{\Qc})$ which satisfies
\begin{multline*}
\p\Biggl\{
\wh q_{\Qc}=q,\;
|\wh\cp_{\Qc}-\cp|
\le c_1\left[ 
\frac{\omega^2\Psi\|\bm\Sigma\|^{\frac{1}{2}}{(\log\log(n))}^{\frac{2}{\kappa}}}
     {|\bm\Sigma\bm\delta|_2}
\vee
\frac{\omega^4\Psi^2\|\bm\Sigma\|{\log\log(n)}}
     {|\bm\Sigma\bm\delta|_2^2}
\vee
\frac{\omega^8\Psi^4\|\bm\Sigma\|_{\mathrm F}^2\log\log(n)}
     {\Delta|\bm\Sigma\bm\delta|_2^4}
\right]
\Biggr\} \\
\ge1-\frac{c_2}{\log(n)}.
\end{multline*}
Here $C_\Sigma,C_{\mathrm{tr}},c,c_0,c_1,c_2$ are positive constants which depend only on $\kappa$ and $\rho$.
\end{thm}

\begin{rem}
As $|\bm\Sigma\bm\delta|_2 \le \Psi\|\bm\Sigma\|^{1/2}$, a simplified error bound from Theorem~\ref{th:ds:wb:sharp} can be  
\[
\frac{\omega^4\Psi^2\|\bm\Sigma\|{(\log\log(n))^{\frac{2}{\kappa}}}}
     {|\bm\Sigma\bm\delta|_2^2}
\vee
\frac{\omega^8\Psi^4\|\bm\Sigma\|_{\mathrm F}^2\log\log(n)}
     {\Delta|\bm\Sigma\bm\delta|_2^4},
\]
which improves upon the rate of estimation reported in Theorem~\ref{th:ds:wb} by a logarithmic factor.
\end{rem}

\begin{proof}[Proof of Theorem~\ref{th:ds:wb:sharp}]
We retain the notation and deterministic arguments from the proof of \Cref{th:ds:wb}, and describe the changes to the probability bounds. As there, rounding of the search locations and probe points is suppressed. Write
\[
A=\omega^4\Psi^2\|\bm\Sigma\|,
\qquad
B=\omega^4\Psi^2\|\bm\Sigma\|_{\mathrm F},
\qquad
\mu=|\bm\Sigma\bm\delta|_2, \qquad L = \log\log(n).
\]
Thus~\eqref{eq:wb:sharp:cov} implies
\begin{align}
\label{eq:wb:sharp:AB}
B\gtrsim A L^{\frac{4 - \kappa}{2\kappa}}. %
\end{align}
All implicit constants below depend only on $\kappa$ and $\rho$.

\paragraph*{Changes to Steps 1 and 2 (detection).}
For $\wt{\mbf w}=\mbf w_1(k)$, we have
\[
|\mbf w_1(k)|_2=1,\qquad
|\mbf w_1(k)|_\infty\le m_k^{-1/2},
\qquad m_k=k\wedge(n-k).
\]
By Proposition~\ref{p:weibull:sharp}, we obtain, except on an event of probability at most $2e^{-4L}$, 
\begin{align}
|T_k-f_k|
\lesssim\;&
\sqrt{Af_k}
\left(\sqrt L+\frac{L^{2/\kappa}}{\sqrt{m_k}}\right)
+B\sqrt L
\nonumber\\
&+
\left(A+\frac{B}{\sqrt{m_k}}\right)L^{1/\kappa+1/2}
+
\left(\frac{B}{m_k}+\frac{A}{\sqrt{m_k}}\right)
L^{2/\kappa+1/2}
+\frac{A}{m_k}L^{4/\kappa}
\nonumber\\
\lesssim\;&
{B\sqrt L+\sqrt{Af_k}\,L^{1/\kappa}}
\lesssim
B\sqrt L+\sqrt{B\sqrt L\,f_k}.
\label{eq:wb:sharp:scan}
\end{align}
The last two inequalities use $m_k\ge \varpi \gtrsim L^{2/\kappa}$ and~\eqref{eq:wb:sharp:AB}. Since $|\mc D_{\mathrm{tr}}|\lesssim\log(n)$, a union bound gives an event $\mc E$ with
\(
\p(\mc E^c)\lesssim(\log(n))^{-1},
\)
on which~\eqref{eq:wb:sharp:scan} holds simultaneously over $\mc D_{\mathrm{tr}}$.

Under the null, $f_k=0$, so~\eqref{eq:wb:sharp:threshold} and a sufficiently large $c$ give the assertion of Step 1.

Under the alternative,  since $\max_k f_k\le \mu^2\Delta$, on $\mc E$,
\[
\max_{k\in\mc D_{\mathrm{tr}}}|T_k-f_k|
\lesssim
B\sqrt L+\sqrt{B\sqrt L\,\mu^2\Delta}
\lesssim
(c_0^{-1}+c_0^{-1/2})\mu^2\Delta.
\]
The condition $\Delta\ge\rho^{-1}\varpi$ ensures that the two geometric grid points bracketing $\cp$ are retained. The population gaps used in Step 2 are unchanged.

For completeness, when $\cp\le n/2$, write
$a^*=\rho b^*<\cp\le b^*$.
For grid points to their left and right, respectively,
\begin{align*}
&f_{a^*}-f_m
\ge \frac{\rho(1-\rho)}4 \mu^2\Delta
&&\text{for }\; m<a^*,\\
\text{and }\; &
f_{b^*}-f_m
\ge \frac{\rho(1-(2-\rho)^{-1})}2 \mu^2\Delta
&&\text{for }\; m>b^*.
\end{align*}
The latter case also covers the situation when $b^*=n/2$.
Further,
$\min\{f_{a^*},f_{b^*}\}\ge\rho \mu^2\Delta/4$.
Consequently, choosing $c_0$ sufficiently large yields
\(
\p(\mc A_1^c)\lesssim(\log(n))^{-1}.
\)
The case of $\cp>n/2$ follows by reflection.

\paragraph*{Changes to Step 3 (localisation).}
Define $\mc P$ as in the original proof, replacing its
lower bound on $|k-\ell|$ by $c_1R$ with $R= R_1 \vee R_2 \vee R_3$
\[
R_1 = 
\frac{A L}{\mu^2},\qquad R_2 = 
\frac{\sqrt{A} L^{2/\kappa}}{\mu},\qquad R_3 = 
\frac{B^2L}{\Delta\mu^4}.
\]
and retain the event
\(
\mc A_2
=
\{V_k>V_\ell\text{ for every }(k,\ell)\in\mc P\}.
\)
Thus the deterministic localisation argument is unchanged; we only need to update the probability bound for
$\mc A_1\cap\mc A_2^c$.

For any fixed $k^*$, by \Cref{p:weibull:sharp}, except on an event of probability at most $2e^{-4L}$, 
\begin{align*}
&\l|\left\langle
\mbf T_{k;1}(\infty)-\mbf T_{\ell;1}(\infty),\,
\wt{\mbf T}_{k^*;1}(\infty)
\right\rangle-\left\langle
\bar{\mbf f}_{k;1}-\bar{\mbf f}_{\ell;1},\,
\bar{\mbf f}_{k^*;1}
\right\rangle\r| \\
\lesssim \;&
\sqrt A\,\mu\bigl(\sqrt{|k-\ell|L}+L^{2/\kappa}\bigr)
+B\sqrt{\frac{|k-\ell|L}{\Delta}}
\\
&+
\left(A\sqrt{\frac{|k-\ell|}{\Delta}}+\frac B{\sqrt\Delta}\right)
L^{1/\kappa+1/2}+
\left(\frac B\Delta+\frac A{\sqrt\Delta}\right)
L^{2/\kappa+1/2}
+\frac A\Delta L^{4/\kappa}
\\
\lesssim\;&
\sqrt A\,\mu\bigl(\sqrt{|k-\ell|L}+L^{2/\kappa}\bigr)
+
\frac B{\sqrt\Delta}
\bigl(\sqrt{|k-\ell|L}+L^{1/\kappa+1/2}\bigr) \\
\lesssim\; & 
\underbrace{\l(
\sqrt{\frac{R_1}{|k-\ell|}}
+
\frac{R_2}{|k-\ell|}
+
\sqrt{\frac{R_3}{|k-\ell|}}
+
\frac{\sqrt{R_2R_3}}{|k-\ell|}
\r) }_{=: S}\left\langle
\bar{\mbf f}_{k;1}-\bar{\mbf f}_{\ell;1},\,
\bar{\mbf f}_{k^*;1}
\right\rangle,
\end{align*}
where the second inequality uses \(\Delta\gtrsim L^{2/\kappa}\) and~\eqref{eq:wb:sharp:AB}, and the third one uses $\mu \lesssim \sqrt{A}$ and
$\left\langle
\bar{\mbf f}_{k;1}-\bar{\mbf f}_{\ell;1},\,
\bar{\mbf f}_{k^*;1}
\right\rangle \asymp |k-\ell|\mu^2$. Thus, when  $|k-\ell|\ge c_1R$, 
\[
S \le \frac{2}{\sqrt{c_1}} + \frac{2}{\sqrt{c_1}}.
\]
Thus, choosing $c_1$ sufficiently large makes the deviation smaller than $\left\langle
\bar{\mbf f}_{k;1}-\bar{\mbf f}_{\ell;1},\,
\bar{\mbf f}_{k^*;1}
\right\rangle$, so the comparison has the correct sign.

To account for the random choice of $k^*$, recall that $\mc A_1$ implies $k^*\in\{a^*,b^*\}$. For each of these two deterministic choices, use the deterministic comparison family $\mc Q$ from the original proof, with cardinality $O((\log(n))^2)$. Apply the preceding concentration bound separately to each fixed projection index and each pair in its comparison family, and then take a union bound. This gives
\[
\p(\mc A_1\cap\mc A_2^c)
\lesssim
2(\log(n))^2e^{-4L}
\lesssim
(\log(n))^{-1}.
\]
This together with the deterministic localisation argument from the original proof, with comparison cutoff $c_1R$, completes the proof.
\end{proof}

\begin{prop}[Refinement of Proposition~\ref{p:weibull}]
\label[prop]{p:weibull:sharp}
Let $\{(\mbf x_t,Y_t)\}_{t\in[n]}$ and
$\{(\wt{\mbf x}_t,\wt Y_t)\}_{t\in[n]}$ be two independent samples
generated from model~\eqref{eq:amoc}, and suppose that
\Cref{a:weibull} holds for some $\kappa\in(0,1]\cup\{2\}$.
For arbitrary deterministic weight vectors
$\mbf w=(w_1,\ldots,w_n)^\top$ and
$\wt{\mbf w}=(\wt w_1,\ldots,\wt w_n)^\top$ in $\R^n$, define
\[
\bm\gamma
:= \sum_{t=1}^{\cp} w_t\bm\beta_0
 + \sum_{t=\cp+1}^{n} w_t\bm\beta_1,
\qquad
\wt{\bm\gamma}
:= \sum_{t=1}^{\cp} \wt w_t\bm\beta_0
 + \sum_{t=\cp+1}^{n} \wt w_t\bm\beta_1.
\]
Then there exists a constant $C_\kappa\in(0,\infty)$, depending
only on $\kappa$, such that, for every $z\ge0$,
\begin{align*}
&\p\l\{\biggl\lvert \Bigl\langle\sum_{t = 1}^n w_t \mbf x_t Y_t, \, \sum_{t = 1}^n\wt{w}_t \wt{\mbf x}_t \wt{Y}_t\Bigr\rangle -\Bigl\langle\sum_{t = 1}^n w_t \E[\mbf x_t Y_t], \, \sum_{t = 1}^n\wt{w}_t \E[\wt{\mbf x}_t \wt{Y}_t]\Bigr\rangle \biggr\rvert \ge z\r\}  \\ 
\le\;& 2\exp\Biggl(-C_{\kappa}\min\Biggl\{
\frac{z^2}{\omega^4 \Psi^2\lVert\bm\Sigma\rVert\l(\lvert\mbf w\rvert_2 \lvert\bm\Sigma{\wt{\bm\gamma}}\rvert_2 +  \lvert\wt{\mbf w}\rvert_2 \lvert\bm\Sigma{{\bm\gamma}}\rvert_2\r)^2},\;
\frac{z}{\omega^2 \Psi\lVert\bm\Sigma\rVert^{\frac{1}{2}}\l(\lvert\mbf w\rvert_\infty \lvert\bm\Sigma{\wt{\bm\gamma}}\rvert_2 +  \lvert\wt{\mbf w}\rvert_\infty \lvert\bm\Sigma{{\bm\gamma}}\rvert_2\r)},\\
&\quad 
\l(\frac{z}{\omega^2 \Psi\lVert\bm\Sigma\rVert^{\frac{1}{2}}\l(\lvert\mbf w\rvert_\infty \lvert\bm\Sigma{\wt{\bm\gamma}}\rvert_2 +  \lvert\wt{\mbf w}\rvert_\infty \lvert\bm\Sigma{{\bm\gamma}}\rvert_2\r)}\r)^{\frac{\kappa}{2}},\;
 \frac{z^2}{\omega^8 \Psi^4\lVert\bm\Sigma\rVert_{\text{F}}^2\lvert\mbf w\rvert_{2}^2 \lvert\wt{\mbf w}\rvert_{2}^2}, \;
\frac{z}{\omega^4 \Psi^2\lVert\bm\Sigma\rVert\lvert\mbf w\rvert_{2} \lvert\wt{\mbf w}\rvert_{2}}, \\
&\quad
\frac{z}{\omega^4 \Psi^2\lVert\bm\Sigma\rVert_{\text{F}}(\lvert\mbf w\rvert_{2} \lvert\wt{\mbf w}\rvert_{\infty}+\lvert\mbf w\rvert_{\infty} \lvert\wt{\mbf w}\rvert_{2})}, \;
\l(\frac{z}{\omega^4 \Psi^2\lVert\bm\Sigma\rVert\lvert\mbf w\rvert_{2} \lvert\wt{\mbf w}\rvert_{2}}\r)^{\frac{2\kappa}{2+\kappa}}, \\
&\quad
\l(\frac{z}{\omega^4 \Psi^2\lVert\bm\Sigma\rVert_{\text{F}}(\lvert\mbf w\rvert_{2} \lvert\wt{\mbf w}\rvert_{\infty}+\lvert\mbf w\rvert_{\infty} \lvert\wt{\mbf w}\rvert_{2})}\r)^{\frac{2\kappa}{2+\kappa}}, \;
\l(\frac{z}{\omega^{4} \Psi^{2}\lVert\bm\Sigma\rVert_{\text{F}}\lvert\mbf w\rvert_{\infty} \lvert\wt{\mbf w}\rvert_{\infty}}\r)^{\frac{2}{3}},\\
&\quad
 \l(\frac{z}{\omega^{4} \Psi^{2}\lVert\bm\Sigma\rVert(\lvert\mbf w\rvert_{\infty} \lvert\wt{\mbf w}\rvert_{2}+\lvert\mbf w\rvert_{2} \lvert\wt{\mbf w}\rvert_{\infty})}\r)^{\frac{2}{3}}, \;
\l(\frac{z}{\omega^{4} \Psi^{2}\lVert\bm\Sigma\rVert_{\text{F}}\lvert\mbf w\rvert_{\infty} \lvert\wt{\mbf w}\rvert_{\infty}}\r)^{\frac{2\kappa}{4+\kappa}},\\
&\quad
\l(\frac{z}{\omega^{4} \Psi^{2}\lVert\bm\Sigma\rVert(\lvert\mbf w\rvert_{\infty} \lvert\wt{\mbf w}\rvert_{2}+\lvert\mbf w\rvert_{2} \lvert\wt{\mbf w}\rvert_{\infty})}\r)^{\frac{2\kappa}{4+\kappa}}, \; 
\l(\frac{z}{\omega^4 \Psi^2 \lVert\bm\Sigma\rVert\lvert\mbf w\rvert_{\infty} \lvert\wt{\mbf w}\rvert_{\infty}}\r)^{\frac{1}{2}},\\
&\quad
\l(\frac{z}{\omega^4 \Psi^2 \lVert\bm\Sigma\rVert\lvert\mbf w\rvert_{\infty} \lvert\wt{\mbf w}\rvert_{\infty}}\r)^{\frac{\kappa}{4}}\Biggr\}\Biggr).
\end{align*}
\end{prop}

\begin{proof}
We now consider the improvement for $\kappa\in(0,1]\cup\{2\}$ using  \citet[Theorem~1.3]{GSS21} and \citet[Theorem~1.4]{adamczak2015concentration}.  Recall that, for a partition $\mc J = \{J_1, \ldots, J_\ell\}$ of $[d]$, the tensor product norm (first introduced in \citealp{Lat06}) of a $d$-indexed tensor $\mbf C = (c_{i_1, \ldots, i_d})_{i_1, \ldots,  i_d \in [q]}$ is defined as
\begin{align}\label{e:tpn}
\Vert \mbf C \Vert_{\mc J} := \sup\l\{ \sum_{\mbf i \in [q]^d} c_{\mbf i} \prod_{l = 1}^\ell \mbf z^{(l)}_{\mbf i_{J_l}} : \, \Vert \mbf z^{(l)} \Vert_{\text{F}} \le 1, \, 1 \le l \le \ell \r\},
\end{align}
where $\mbf z^{(l)}$ is a $\vert J_l \vert$-indexed tensor. For a set $A$, $\mc P(A)$ denotes the collection of its partitions. 

We further need to bound the tensor product norms of  $\E[\partial^d f_{\ell}(\mbf u)]$ for $d\in \{2,4\}$ and $\ell \in [4]$. For $d = 2$ and $\mc J = \bigl\{\{1\},\{2\}\bigr\}$, we have
\begin{align*}
\lVert\E[\partial^2 f_{1}(\mbf u)]\rVert_{\mc J} & = \lVert\E[\partial^2 f_{1}(\mbf u)]\rVert \lesssim\max_{t\in[n]}\lvert{\mbf b}_t\rvert_2  \l( \lvert\mbf w\rvert_{\infty} \lvert\bm\Sigma^{\frac32}{\wt{\bm\gamma}}\rvert_2 +  \lvert\wt{\mbf w}\rvert_{\infty} \lvert\bm\Sigma^{\frac32}{{\bm\gamma}}\rvert_2 \r), \\
\lVert\E[\partial^2 f_{2}(\mbf u)]\rVert_{\mc J}&  = \lVert\E[\partial^2 f_{2}(\mbf u)]\rVert \lesssim \sigma \lvert\wt{\mbf w}\rvert_{\infty}\lvert\bm\Sigma^{\frac32}{\bm\gamma}\rvert_2,\\
\lVert\E[\partial^2 f_{3}(\mbf u)]\rVert_{\mc J}&  = \lVert\E[\partial^2 f_{3}(\mbf u)]\rVert \lesssim \sigma \lvert{\mbf w}\rvert_{\infty}\lvert\bm\Sigma^{\frac32}\wt{\bm\gamma}\rvert_2,\\
\lVert\E[\partial^2 f_{4}(\mbf u)]\rVert_{\mc J} & = 0,
\end{align*}
which implies, for $\ell \in [4]$,  
\begin{align}\label{e:L22}
\lVert\E[\partial^2 f_{\ell}(\mbf u)]\rVert_{\mc J} \lesssim \Psi \lVert\bm\Sigma\rVert^{\frac{1}{2}}\l(\lvert\mbf w\rvert_{\infty} \lvert\bm\Sigma{\wt{\bm\gamma}}\rvert_2 +  \lvert\wt{\mbf w}\rvert_{\infty} \lvert\bm\Sigma{{\bm\gamma}}\rvert_2\r):= L_{2,2}.
\end{align}
Recall that for $\mc J = \{1, 2\}$ and $\ell \in [4]$,
\begin{align}\label{e:L21}
\lVert\E[\partial^2 f_{\ell}(\mbf u)]\rVert_{\mc J} =  \lVert\E[\partial^2 f_{\ell}(\mbf u)]\rVert_{\text{F}}\lesssim \Psi \lVert\bm\Sigma\rVert^{\frac{1}{2}}\l(\lvert\mbf w\rvert_2 \lvert\bm\Sigma{\wt{\bm\gamma}}\rvert_2 +  \lvert\wt{\mbf w}\rvert_2 \lvert\bm\Sigma{{\bm\gamma}}\rvert_2\r) := L_{2,1}.
\end{align}

\bigskip

For $d = 4$ and $\mc J = \bigl\{\{1\}, \{2\}, \{3\}, \{4\}\bigr\}$, we have
\begin{align*}
\lVert\E[\partial^4 f_{1}(\mbf u)]\rVert_{\mc J} & \lesssim \lvert\mbf w\rvert_{\infty} \lvert\wt{\mbf w}\rvert_{\infty}\max_{t\in[n]}\lvert{\mbf b}_t\rvert_2^2 \lVert\bm\Sigma\rVert, \\
\lVert\E[\partial^4 f_{2}(\mbf u)]\rVert_{\mc J} & \lesssim  \lvert\mbf w\rvert_{\infty} \lvert\wt{\mbf w}\rvert_{\infty}\max_{t\in[n]}\lvert{\mbf b}_t\rvert_2 \sigma \lVert\bm\Sigma\rVert, \\
\lVert\E[\partial^4 f_{3}(\mbf u)]\rVert_{\mc J} & \lesssim  \lvert\mbf w\rvert_{\infty} \lvert\wt{\mbf w}\rvert_{\infty}\max_{t\in[n]}\lvert{\mbf b}_t\rvert_2 \sigma \lVert\bm\Sigma\rVert, \\
\lVert\E[\partial^4 f_{4}(\mbf u)]\rVert_{\mc J} &\lesssim \lvert\mbf w\rvert_{\infty} \lvert\wt{\mbf w}\rvert_{\infty} \sigma^2\lVert\bm\Sigma\rVert,
\end{align*}
which leads to, for $\ell \in [4]$,
\begin{align}\label{e:L44}
\lVert\E[\partial^4 f_{\ell}(\mbf u)]\rVert_{\mc J} \lesssim \lvert\mbf w\rvert_{\infty} \lvert\wt{\mbf w}\rvert_{\infty} \Psi^2 \lVert\bm\Sigma\rVert := L_{4,4}.
\end{align}

\bigskip

For $d = 4$ and $\mc J = \bigl\{\{1, 2\}, \{3\}, \{4\}\bigr\}$, we have
\begin{align*}
\lVert\E[\partial^4 f_{1}(\mbf u)]\rVert_{\mc J}& \lesssim \lvert\mbf w\rvert_{2} \lvert\wt{\mbf w}\rvert_{\infty}\max_{t\in[n]}\lvert{\mbf b}_t\rvert_2^2 \lVert\bm\Sigma\rVert,\\
\lVert\E[\partial^4 f_{2}(\mbf u)]\rVert_{\mc J}&\lesssim \lvert\mbf w\rvert_{2} \lvert\wt{\mbf w}\rvert_{\infty}\max_{t\in[n]}\lvert{\mbf b}_t\rvert_2 \sigma \lVert\bm\Sigma\rVert, \\
\lVert\E[\partial^4 f_{3}(\mbf u)]\rVert_{\mc J}&\lesssim \lvert\mbf w\rvert_{2} \lvert\wt{\mbf w}\rvert_{\infty}\max_{t\in[n]}\lvert{\mbf b}_t\rvert_2 \sigma \lVert\bm\Sigma\rVert, \\
\lVert\E[\partial^4 f_{4}(\mbf u)]\rVert_{\mc J} & \lesssim  \lvert\mbf w\rvert_{2} \lvert\wt{\mbf w}\rvert_{\infty} \sigma^2\lVert\bm\Sigma\rVert.
\end{align*}

For $d = 4$ and $\mc J = \bigl\{\{1, 3\}, \{2\}, \{4\}\bigr\}$, we have
\begin{align*}
\lVert\E[\partial^4 f_{1}(\mbf u)]\rVert_{\mc J}& \lesssim \lvert\mbf w\rvert_{\infty} \lvert\wt{\mbf w}\rvert_{\infty}\max_{t\in[n]}\lvert{\mbf b}_t\rvert_2^2 \lVert\bm\Sigma\rVert,\\
\lVert\E[\partial^4 f_{2}(\mbf u)]\rVert_{\mc J}&\lesssim \lvert\mbf w\rvert_{\infty} \lvert\wt{\mbf w}\rvert_{\infty}\max_{t\in[n]}\lvert{\mbf b}_t\rvert_2 \sigma \lVert\bm\Sigma\rVert, \\
\lVert\E[\partial^4 f_{3}(\mbf u)]\rVert_{\mc J}&\lesssim \lvert\mbf w\rvert_{\infty} \lvert\wt{\mbf w}\rvert_{\infty}\max_{t\in[n]}\lvert{\mbf b}_t\rvert_2 \sigma \lVert\bm\Sigma\rVert, \\
\lVert\E[\partial^4 f_{4}(\mbf u)]\rVert_{\mc J} & \lesssim \lvert\mbf w\rvert_{\infty} \lvert\wt{\mbf w}\rvert_{\infty} \sigma^2\lVert\bm\Sigma\rVert_{\text{F}}.
\end{align*}

For $d = 4$ and $\mc J = \bigl\{\{1, 4\}, \{2\}, \{3\}\bigr\}$, we have
\begin{align*}
\lVert\E[\partial^4 f_{1}(\mbf u)]\rVert_{\mc J}& \lesssim \lvert\mbf w\rvert_{\infty} \lvert\wt{\mbf w}\rvert_{\infty}\max_{t\in[n]}\lvert{\mbf b}_t\rvert_2^2 \lVert\bm\Sigma\rVert,\\
\lVert\E[\partial^4 f_{2}(\mbf u)]\rVert_{\mc J}&\lesssim \lvert\mbf w\rvert_{\infty} \lvert\wt{\mbf w}\rvert_{\infty}\max_{t\in[n]}\lvert{\mbf b}_t\rvert_2 \sigma \lVert\bm\Sigma\rVert , \\
\lVert\E[\partial^4 f_{3}(\mbf u)]\rVert_{\mc J}&\lesssim \lvert\mbf w\rvert_{\infty} \lvert\wt{\mbf w}\rvert_{\infty}\max_{t\in[n]}\lvert{\mbf b}_t\rvert_2 \sigma \lVert\bm\Sigma\rVert_{\text{F}} , \\
\lVert\E[\partial^4 f_{4}(\mbf u)]\rVert_{\mc J} & \lesssim \lvert\mbf w\rvert_{\infty} \lvert\wt{\mbf w}\rvert_{\infty} \sigma^2\lVert\bm\Sigma\rVert.
\end{align*}

For $d = 4$ and $\mc J = \bigl\{\{1\}, \{2, 3\}, \{4\}\bigr\}$, we have
\begin{align*}
\lVert\E[\partial^4 f_{1}(\mbf u)]\rVert_{\mc J}& \lesssim \lvert\mbf w\rvert_{\infty} \lvert\wt{\mbf w}\rvert_{\infty}\max_{t\in[n]}\lvert{\mbf b}_t\rvert_2^2 \lVert\bm\Sigma\rVert,\\
\lVert\E[\partial^4 f_{2}(\mbf u)]\rVert_{\mc J}&\lesssim\lvert\mbf w\rvert_{\infty} \lvert\wt{\mbf w}\rvert_{\infty}\max_{t\in[n]}\lvert{\mbf b}_t\rvert_2 \sigma \lVert\bm\Sigma\rVert_{\text{F}}, \\
\lVert\E[\partial^4 f_{3}(\mbf u)]\rVert_{\mc J}&\lesssim\lvert\mbf w\rvert_{\infty} \lvert\wt{\mbf w}\rvert_{\infty}\max_{t\in[n]}\lvert{\mbf b}_t\rvert_2 \sigma \lVert\bm\Sigma\rVert, \\
\lVert\E[\partial^4 f_{4}(\mbf u)]\rVert_{\mc J} & \lesssim \lvert\mbf w\rvert_{\infty} \lvert\wt{\mbf w}\rvert_{\infty} \sigma^2\lVert\bm\Sigma\rVert.
\end{align*}
For $d = 4$ and $\mc J = \bigl\{\{1\}, \{3\}, \{2, 4\}\bigr\}$, we have
\begin{align*}
\lVert\E[\partial^4 f_{1}(\mbf u)]\rVert_{\mc J}& \lesssim  \lvert\mbf w\rvert_{\infty} \lvert\wt{\mbf w}\rvert_{\infty} \max_{t\in[n]}\lvert{\mbf b}_t\rvert_2^2 \lVert\bm\Sigma\rVert_{\text{F}},\\
\lVert\E[\partial^4 f_{2}(\mbf u)]\rVert_{\mc J}&\lesssim  \lvert\mbf w\rvert_{\infty} \lvert\wt{\mbf w}\rvert_{\infty} \max_{t\in[n]}\lvert{\mbf b}_t\rvert_2 \sigma \lVert\bm\Sigma\rVert, \\
\lVert\E[\partial^4 f_{3}(\mbf u)]\rVert_{\mc J}&\lesssim  \lvert\mbf w\rvert_{\infty} \lvert\wt{\mbf w}\rvert_{\infty} \max_{t\in[n]}\lvert{\mbf b}_t\rvert_2 \sigma \lVert\bm\Sigma\rVert, \\\lVert\E[\partial^4 f_{4}(\mbf u)]\rVert_{\mc J} & \lesssim  \lvert\mbf w\rvert_{\infty} \lvert\wt{\mbf w}\rvert_{\infty}  \sigma^2\lVert\bm\Sigma\rVert.
\end{align*}

For $d = 4$ and $\mc J = \bigl\{\{1\}, \{2\}, \{3, 4\}\bigr\}$, we have
\begin{align*}
\lVert\E[\partial^4 f_{1}(\mbf u)]\rVert_{\mc J}& \lesssim \lvert\mbf w\rvert_{\infty} \lvert\wt{\mbf w}\rvert_{2}\max_{t\in[n]}\lvert{\mbf b}_t\rvert_2^2 \lVert\bm\Sigma\rVert,\\
\lVert\E[\partial^4 f_{2}(\mbf u)]\rVert_{\mc J}&\lesssim \lvert\mbf w\rvert_{\infty} \lvert\wt{\mbf w}\rvert_{2}\max_{t\in[n]}\lvert{\mbf b}_t\rvert_2 \sigma \lVert\bm\Sigma\rVert, \\
\lVert\E[\partial^4 f_{3}(\mbf u)]\rVert_{\mc J}&\lesssim \lvert\mbf w\rvert_{\infty} \lvert\wt{\mbf w}\rvert_{2}\max_{t\in[n]}\lvert{\mbf b}_t\rvert_2 \sigma \lVert\bm\Sigma\rVert, \\
\lVert\E[\partial^4 f_{4}(\mbf u)]\rVert_{\mc J} & \lesssim \lvert\mbf w\rvert_{\infty} \lvert\wt{\mbf w}\rvert_{2} \sigma^2\lVert\bm\Sigma\rVert.
\end{align*}

Thus, for $d=4$, $\ell\in[4]$, and  $\mc J\in\mc P([4])$ with $|\mc J| = 3$, 
\begin{align}\label{e:L43}
\lVert\E[\partial^4 f_{\ell}(\mbf u)]\rVert_{\mc J}\lesssim {\Psi^2}\max\bigl\{\lvert\mbf w\rvert_{\infty}\lvert\wt{\mbf w}\rvert_{\infty}\lVert\bm\Sigma\rVert_{\text{F}},  \l({\lvert\mbf w\rvert_2}{\lvert\wt{\mbf w}\rvert_{\infty}}+{\lvert\wt{\mbf w}\rvert_2}{\lvert{\mbf w}\rvert_{\infty}}\r)\lVert\bm\Sigma\rVert\bigr\} := L_{4,3}.
\end{align}

\bigskip

For $d = 4$ and $\mc J = \bigl\{\{1, 2\}, \{3, 4\}\bigr\}$, we have
\begin{align*}
\lVert\E[\partial^4 f_{1}(\mbf u)]\rVert_{\mc J} & \lesssim \lvert\mbf w\rvert_{2}\lvert\wt{\mbf w}\rvert_{2}\max_{t\in[n]}\lvert{\mbf b}_t\rvert_2^2 \lVert\bm\Sigma\rVert , \\
\lVert\E[\partial^4 f_{2}(\mbf u)]\rVert_{\mc J}& \lesssim \lvert\mbf w\rvert_{2}\lvert\wt{\mbf w}\rvert_{2}\max_{t\in[n]}\lvert{\mbf b}_t\rvert_2 \sigma \lVert\bm\Sigma\rVert,\\
\lVert\E[\partial^4 f_{3}(\mbf u)]\rVert_{\mc J}& \lesssim \lvert\mbf w\rvert_{2}\lvert\wt{\mbf w}\rvert_{2}\max_{t\in[n]}\lvert{\mbf b}_t\rvert_2 \sigma \lVert\bm\Sigma\rVert,\\
\lVert\E[\partial^4 f_{4}(\mbf u)]\rVert_{\mc J} &\lesssim \lvert\mbf w\rvert_{2}\lvert\wt{\mbf w}\rvert_{2} \sigma^2\lVert\bm\Sigma\rVert.
\end{align*}

For $d = 4$ and $\mc J = \bigl\{\{1, 3\}, \{2, 4\}\bigr\}$, we have
\begin{align*}
\lVert\E[\partial^4 f_{1}(\mbf u)]\rVert_{\mc J} & \lesssim \lvert\mbf w\rvert_{\infty}\lvert\wt{\mbf w}\rvert_{\infty}\max_{t\in[n]}\lvert{\mbf b}_t\rvert_2^2 \lVert\bm\Sigma\rVert_{\text{F}},\\
\lVert\E[\partial^4 f_{2}(\mbf u)]\rVert_{\mc J} & \lesssim \lvert\mbf w\rvert_{\infty}\lvert\wt{\mbf w}\rvert_{\infty}\max_{t\in[n]}\lvert{\mbf b}_t\rvert_2 \sigma \lVert\bm\Sigma\rVert, \\
\lVert\E[\partial^4 f_{3}(\mbf u)]\rVert_{\mc J} & \lesssim \lvert\mbf w\rvert_{\infty}\lvert\wt{\mbf w}\rvert_{\infty}\max_{t\in[n]}\lvert{\mbf b}_t\rvert_2 \sigma \lVert\bm\Sigma\rVert, \\
\lVert\E[\partial^4 f_{4}(\mbf u)]\rVert_{\mc J}& \lesssim \lvert\mbf w\rvert_{\infty}\lvert\wt{\mbf w}\rvert_{\infty} \sigma^2\lVert\bm\Sigma\rVert_{\text{F}}.
\end{align*}

For $d = 4$ and $\mc J = \bigl\{\{1, 4\}, \{2, 3\}\bigr\}$, we have
\begin{align*}
\lVert\E[\partial^4 f_{1}(\mbf u)]\rVert_{\mc J}& \lesssim \lvert\mbf w\rvert_{\infty}\lvert\wt{\mbf w}\rvert_{\infty} \max_{t\in[n]}\lvert{\mbf b}_t\rvert_2^2 \lVert\bm\Sigma\rVert,\\
\lVert\E[\partial^4 f_{2}(\mbf u)]\rVert_{\mc J}&\lesssim \lvert\mbf w\rvert_{\infty}\lvert\wt{\mbf w}\rvert_{\infty} \max_{t\in[n]}\lvert{\mbf b}_t\rvert_2 \sigma \lVert\bm\Sigma\rVert_{\text{F}}, \\
\lVert\E[\partial^4 f_{3}(\mbf u)]\rVert_{\mc J}&\lesssim \lvert\mbf w\rvert_{\infty}\lvert\wt{\mbf w}\rvert_{\infty} \max_{t\in[n]}\lvert{\mbf b}_t\rvert_2 \sigma \lVert\bm\Sigma\rVert_{\text{F}}, \\
\lVert\E[\partial^4 f_{4}(\mbf u)]\rVert_{\mc J} & \lesssim \lvert\mbf w\rvert_{\infty}\lvert\wt{\mbf w}\rvert_{\infty} \sigma^2\lVert\bm\Sigma\rVert.
\end{align*}

For $d = 4$ and $\mc J = \bigl\{\{1, 2, 3\}, \{4\}\bigr\}$, we have
\begin{align*}
\lVert\E[\partial^4 f_{1}(\mbf u)]\rVert_{\mc J}& \lesssim \lvert\mbf w\rvert_{2} \lvert\wt{\mbf w}\rvert_{\infty}\max_{t\in[n]}\lvert{\mbf b}_t\rvert_2^2 \lVert\bm\Sigma\rVert,\\
\lVert\E[\partial^4 f_{2}(\mbf u)]\rVert_{\mc J}&\lesssim \lvert\mbf w\rvert_{2} \lvert\wt{\mbf w}\rvert_{\infty}\max_{t\in[n]}\lvert{\mbf b}_t\rvert_2 \sigma \lVert\bm\Sigma\rVert_{\text{F}}, \\
\lVert\E[\partial^4 f_{3}(\mbf u)]\rVert_{\mc J}&\lesssim \lvert\mbf w\rvert_{2} \lvert\wt{\mbf w}\rvert_{\infty}\max_{t\in[n]}\lvert{\mbf b}_t\rvert_2 \sigma \lVert\bm\Sigma\rVert, \\
\lVert\E[\partial^4 f_{4}(\mbf u)]\rVert_{\mc J} & \lesssim \lvert\mbf w\rvert_{2} \lvert\wt{\mbf w}\rvert_{\infty}\sigma^2\lVert\bm\Sigma\rVert_{\text{F}}.
\end{align*}

For $d = 4$ and $\mc J = \bigl\{\{1, 2, 4\}, \{3\}\bigr\}$, we have
\begin{align*}
\lVert\E[\partial^4 f_{1}(\mbf u)]\rVert_{\mc J}& \lesssim \lvert\mbf w\rvert_{2} \lvert\wt{\mbf w}\rvert_{\infty}\max_{t\in[n]}\lvert{\mbf b}_t\rvert_2^2 \lVert\bm\Sigma\rVert_{\text{F}},\\
\lVert\E[\partial^4 f_{2}(\mbf u)]\rVert_{\mc J}&\lesssim \lvert\mbf w\rvert_{2} \lvert\wt{\mbf w}\rvert_{\infty}\max_{t\in[n]}\lvert{\mbf b}_t\rvert_2 \sigma \lVert\bm\Sigma\rVert , \\
\lVert\E[\partial^4 f_{3}(\mbf u)]\rVert_{\mc J}&\lesssim \lvert\mbf w\rvert_{2} \lvert\wt{\mbf w}\rvert_{\infty}\max_{t\in[n]}\lvert{\mbf b}_t\rvert_2 \sigma \lVert\bm\Sigma\rVert_{\text{F}}, \\
\lVert\E[\partial^4 f_{4}(\mbf u)]\rVert_{\mc J} & \lesssim \lvert\mbf w\rvert_{2} \lvert\wt{\mbf w}\rvert_{\infty} \sigma^2\lVert\bm\Sigma\rVert_{\text{F}}.
\end{align*}

For $d = 4$ and $\mc J = \bigl\{\{1, 3, 4\}, \{2\}\bigr\}$, we have
\begin{align*}
\lVert\E[\partial^4 f_{1}(\mbf u)]\rVert_{\mc J}& \lesssim \lvert\mbf w\rvert_{\infty} \lvert\wt{\mbf w}\rvert_{2} \max_{t\in[n]}\lvert{\mbf b}_t\rvert_2^2 \lVert\bm\Sigma\rVert,\\
\lVert\E[\partial^4 f_{2}(\mbf u)]\rVert_{\mc J}&\lesssim \lvert\mbf w\rvert_{\infty} \lvert\wt{\mbf w}\rvert_{2}\max_{t\in[n]}\lvert{\mbf b}_t\rvert_2 \sigma \lVert\bm\Sigma\rVert, \\
\lVert\E[\partial^4 f_{3}(\mbf u)]\rVert_{\mc J}&\lesssim \lvert\mbf w\rvert_{\infty} \lvert\wt{\mbf w}\rvert_{2}\max_{t\in[n]}\lvert{\mbf b}_t\rvert_2 \sigma \lVert\bm\Sigma\rVert_{\text{F}}, \\
\lVert\E[\partial^4 f_{4}(\mbf u)]\rVert_{\mc J} & \lesssim \lvert\mbf w\rvert_{\infty} \lvert\wt{\mbf w}\rvert_{2}\sigma^2\lVert\bm\Sigma\rVert_{\text{F}}.
\end{align*}

For $d = 4$ and $\mc J = \bigl\{\{2, 3, 4\}, \{1\}\bigr\}$, we have
\begin{align*}
\lVert\E[\partial^4 f_{1}(\mbf u)]\rVert_{\mc J}& \lesssim \lvert\mbf w\rvert_{\infty} \lvert\wt{\mbf w}\rvert_{2} \max_{t\in[n]}\lvert{\mbf b}_t\rvert_2^2 \lVert\bm\Sigma\rVert_{\text{F}},\\
\lVert\E[\partial^4 f_{2}(\mbf u)]\rVert_{\mc J}&\lesssim \lvert\mbf w\rvert_{\infty} \lvert\wt{\mbf w}\rvert_{2} \max_{t\in[n]}\lvert{\mbf b}_t\rvert_2 \sigma \lVert\bm\Sigma\rVert_{\text{F}}, \\
\lVert\E[\partial^4 f_{3}(\mbf u)]\rVert_{\mc J}&\lesssim \lvert\mbf w\rvert_{\infty} \lvert\wt{\mbf w}\rvert_{2} \max_{t\in[n]}\lvert{\mbf b}_t\rvert_2 \sigma \lVert\bm\Sigma\rVert, \\
\lVert\E[\partial^4 f_{4}(\mbf u)]\rVert_{\mc J} & \lesssim \lvert\mbf w\rvert_{\infty} \lvert\wt{\mbf w}\rvert_{2}  \sigma^2\lVert\bm\Sigma\rVert.
\end{align*}

Thus, for $d=4$, $\ell\in[4]$, and $\mc J\in\mc P([4])$ with $|\mc J| = 2$, 
\begin{align}\label{e:L42}
\lVert\E[\partial^4 f_{\ell}(\mbf u)]\rVert_{\mc J}\lesssim
\Psi^2\max\bigl\{\lvert\mbf w\rvert_{2}\lvert\wt{\mbf w}\rvert_{2}  \lVert\bm\Sigma\rVert,\; \l({\lvert\mbf w\rvert_{\infty}}{\lvert\wt{\mbf w}\rvert_{2}}+{\lvert\wt{\mbf w}\rvert_{\infty}}{\lvert{\mbf w}\rvert_{2}}\r)\lVert\bm\Sigma\rVert_{\text{F}}\bigr\} := L_{4,2}.
\end{align}

\bigskip

From earlier calculation, for $d=4$, $\ell\in[4]$, and $\mc J\in\mc P([4])$ with $|\mc J| = 1$, 
\begin{align}\label{e:L41}
\lVert\E[\partial^4 f_{\ell}(\mbf u)]\rVert_{\mc J} = \lVert\E[\partial^4 f_{\ell}(\mbf u)]\rVert_{\text{F}}\lesssim  \lvert\mbf w\rvert_{2} \lvert\wt{\mbf w}\rvert_{2} \Psi^2\lVert\bm\Sigma\rVert_{\text{F}} := L_{4,1}.
\end{align}

\bigskip

\Cref{e:L22,e:L21,e:L44,e:L43,e:L42,e:L41}, together with \citet[Theorem~1.4]{adamczak2015concentration}, imply, for $\kappa = 2$,
\begin{align*}
& \p\l(\lvert T -\E[T] \rvert \ge z\r)
\\
\le & \, 2\exp\l(-C_{\kappa}\min_{d\in\{2,4\}}\min_{\mc J \in \mc P([d])}\l(\frac{z}{\omega^d \max_{\ell \in [4]}\lVert\E[\partial^d f_{\ell}(\mbf u)]\rVert_{\mc J}}\r)^{{2}/{|\mc J|}}\r) \\
\le & \, 2\exp\l(-C_{\kappa}\min_{d\in\{2,4\}}\min_{\lvert\mc J\rvert \in [d]}\l(\frac{z}{\omega^dL_{d, \lvert\mc J\rvert}}\r)^{{2}/{|\mc J|}}\r) \\
\le & \, 2\exp\Biggl(-C_{\kappa}\min\Biggl\{\frac{z^2}{\omega^4 \Psi^2\lVert\bm\Sigma\rVert\l(\lvert\mbf w\rvert_2 \lvert\bm\Sigma{\wt{\bm\gamma}}\rvert_2 +  \lvert\wt{\mbf w}\rvert_2 \lvert\bm\Sigma{{\bm\gamma}}\rvert_2\r)^2},\; \frac{z^2}{\omega^8 \Psi^4\lVert\bm\Sigma\rVert_{\text{F}}^2 \lvert\mbf w\rvert_{2}^2 \lvert\wt{\mbf w}\rvert_{2}^2 },\\
&\qquad\qquad\qquad\qquad\frac{z}{\omega^2 \Psi\lVert\bm\Sigma\rVert^{1/2}\l(\lvert\mbf w\rvert_{\infty} \lvert\bm\Sigma{\wt{\bm\gamma}}\rvert_2 +  \lvert\wt{\mbf w}\rvert_{\infty} \lvert\bm\Sigma{{\bm\gamma}}\rvert_2\r)},\; \frac{z}{\omega^4 \Psi^2\lVert\bm\Sigma\rVert \lvert\mbf w\rvert_{2} \lvert\wt{\mbf w}\rvert_{2}},\\
&\qquad\qquad\qquad\qquad
\frac{z}{\omega^4 \Psi^2\lVert\bm\Sigma\rVert_{\text{F}} (\lvert\mbf w\rvert_{2} \lvert\wt{\mbf w}\rvert_{\infty} + \lvert\mbf w\rvert_{\infty} \lvert\wt{\mbf w}\rvert_{2})},\; \l(\frac{z}{\omega^{4} \Psi^{2}\lVert\bm\Sigma\rVert_{\text{F}}\lvert\mbf w\rvert_{\infty} \lvert\wt{\mbf w}\rvert_{\infty}}\r)^{2/3},\\
&\qquad\qquad\qquad\qquad
\l(\frac{z}{\omega^{4} \Psi^{2}\lVert\bm\Sigma\rVert (\lvert\mbf w\rvert_{2} \lvert\wt{\mbf w}\rvert_{\infty} + \lvert\mbf w\rvert_{\infty} \lvert\wt{\mbf w}\rvert_{2})}\r)^{2/3},\;
\l(\frac{z}{\omega^4 \Psi^2 \lVert\bm\Sigma\rVert\lvert\mbf w\rvert_{\infty} \lvert\wt{\mbf w}\rvert_{\infty}}\r)^{1/2}
\Biggr\}\Biggr).
\end{align*}

Let $\mbf C = (c_{i_1, \ldots, i_d})_{i_1, \ldots,  i_d \in [q]}$ be a $d$-indexed tensor. Fix $I \subset [d]$ and $\mbf i_I = (i_j)_{j\in I}$. We define a  $(d-|I|)$-indexed tensor $\mbf{C}_{\mbf i_I}$ as the sub-tensor of $\mbf C$ by fixing $i_j$ for $j \in I$. In particular, $\mbf{C}_{\mbf i_\emptyset} = \mbf C$ and $\mbf{C}_{\mbf i_{[d]}} = c_{i_1,\ldots, i_d}$. For $I \subsetneq [d]$ and $\mc J \in \mc P([d] \setminus I)$, we define  $\lVert\mbf{C}_{\mbf i_{I}}\rVert_{\mc J}$ as in~\eqref{e:tpn}. For $I = [d]$, we set $\lVert\mbf{C}_{\mbf i_{[d]}}\rVert_{\mc J} = |c_{\mbf i}| = |c_{i_1,\ldots,i_d}|$ and $\mc J = \emptyset$ by convention. As fixing the coordinates in $I$ is dominated by treating them as singleton blocks, we have
\[
\lVert\mbf{C}_{\mbf i_{I}}\rVert_{\mc J} \le \lVert\mbf{C}\rVert_{\{\{j\}: j \in I\} \cup \mc J}.
\]
Thus, 
for $d \in \{2,4\}$, $I \subseteq [d]$ and $\mc J \in \mc P([d]\setminus I)$,
\[
\max_{\mbf i_I}\max_{\ell\in[4]}
\|(\E[\partial^d f_{\ell}(\mbf u)])_{\mbf i_I}\|_{\mathcal J}
\lesssim
L_{d,|I|+|\mathcal J|},
\]
with $L_{d,i}$, $i\in[d]$, in \Cref{e:L22,e:L21,e:L44,e:L43,e:L42,e:L41}. Then, by \citet[Theorem~1.3]{GSS21}, 
\begin{align*}
&\p\l(\lvert T -\E[T] \rvert \ge z\r)\\
\le\; & 2\exp\l(-C_{\kappa}\min_{d\in\{2,4\}}\min_{I \subseteq [d]}\min_{\mc J \in \mc P(I^c)}\l(\frac{z}{\omega^d \max_{\mbf i_I}\max_{\ell \in  [4]}\lVert(\E[\partial^d f_{\ell}(\mbf u)])_{\mbf i_I}\rVert_{\mc J}}\r)^{\frac{2\kappa}{2|I|+\kappa |\mc J|}}\r) \\
\le\; & 2\exp\l(-C_{\kappa}\min_{d\in\{2,4\}}\min_{|I| + |\mc J| \le d }\l(\frac{z}{\omega^d L_{d, |I|+|\mc J|}}\r)^{\frac{2\kappa}{2|I|+\kappa |\mc J|}}\r) \\
\le\;& 2\exp\Biggl(-C_{\kappa}\min\Biggl\{\frac{z^2}{\omega^4 \Psi^2\lVert\bm\Sigma\rVert\l(\lvert\mbf w\rvert_2 \lvert\bm\Sigma{\wt{\bm\gamma}}\rvert_2 +  \lvert\wt{\mbf w}\rvert_2 \lvert\bm\Sigma{{\bm\gamma}}\rvert_2\r)^2},\;
\frac{z}{\omega^2 \Psi\lVert\bm\Sigma\rVert^{\frac{1}{2}}\l(\lvert\mbf w\rvert_\infty \lvert\bm\Sigma{\wt{\bm\gamma}}\rvert_2 +  \lvert\wt{\mbf w}\rvert_\infty \lvert\bm\Sigma{{\bm\gamma}}\rvert_2\r)},\\
&\qquad\qquad\qquad\quad \l(\frac{z}{\omega^2 \Psi\lVert\bm\Sigma\rVert^{\frac{1}{2}}\l(\lvert\mbf w\rvert_\infty \lvert\bm\Sigma{\wt{\bm\gamma}}\rvert_2 +  \lvert\wt{\mbf w}\rvert_\infty \lvert\bm\Sigma{{\bm\gamma}}\rvert_2\r)}\r)^{\frac{\kappa}{2}}, \frac{z^2}{\omega^8 \Psi^4\lVert\bm\Sigma\rVert_{\text{F}}^2\lvert\mbf w\rvert_{2}^2 \lvert\wt{\mbf w}\rvert_{2}^2}, \\
&\qquad\qquad\qquad\quad 
\frac{z}{\omega^4 \Psi^2\lVert\bm\Sigma\rVert\lvert\mbf w\rvert_{2} \lvert\wt{\mbf w}\rvert_{2}}, \; \frac{z}{\omega^4 \Psi^2\lVert\bm\Sigma\rVert_{\text{F}}(\lvert\mbf w\rvert_{2} \lvert\wt{\mbf w}\rvert_{\infty}+\lvert\mbf w\rvert_{\infty} \lvert\wt{\mbf w}\rvert_{2})}, \\
&\qquad\qquad\qquad\quad 
\l(\frac{z}{\omega^4 \Psi^2\lVert\bm\Sigma\rVert\lvert\mbf w\rvert_{2} \lvert\wt{\mbf w}\rvert_{2}}\r)^{\frac{2\kappa}{2+\kappa}}, \; 
\l(\frac{z}{\omega^4 \Psi^2\lVert\bm\Sigma\rVert_{\text{F}}(\lvert\mbf w\rvert_{2} \lvert\wt{\mbf w}\rvert_{\infty}+\lvert\mbf w\rvert_{\infty} \lvert\wt{\mbf w}\rvert_{2})}\r)^{\frac{2\kappa}{2+\kappa}}, \\
&\qquad\qquad\qquad\quad 
\l(\frac{z}{\omega^{4} \Psi^{2}\lVert\bm\Sigma\rVert_{\text{F}}\lvert\mbf w\rvert_{\infty} \lvert\wt{\mbf w}\rvert_{\infty}}\r)^{\frac{2}{3}},\; \l(\frac{z}{\omega^{4} \Psi^{2}\lVert\bm\Sigma\rVert(\lvert\mbf w\rvert_{\infty} \lvert\wt{\mbf w}\rvert_{2}+\lvert\mbf w\rvert_{2} \lvert\wt{\mbf w}\rvert_{\infty})}\r)^{\frac{2}{3}}, \\
&\qquad\qquad\qquad\quad 
\l(\frac{z}{\omega^{4} \Psi^{2}\lVert\bm\Sigma\rVert_{\text{F}}\lvert\mbf w\rvert_{\infty} \lvert\wt{\mbf w}\rvert_{\infty}}\r)^{\frac{2\kappa}{4+\kappa}},\; \l(\frac{z}{\omega^{4} \Psi^{2}\lVert\bm\Sigma\rVert(\lvert\mbf w\rvert_{\infty} \lvert\wt{\mbf w}\rvert_{2}+\lvert\mbf w\rvert_{2} \lvert\wt{\mbf w}\rvert_{\infty})}\r)^{\frac{2\kappa}{4+\kappa}}, \\
&\qquad\qquad\qquad\quad 
\l(\frac{z}{\omega^4 \Psi^2 \lVert\bm\Sigma\rVert\lvert\mbf w\rvert_{\infty} \lvert\wt{\mbf w}\rvert_{\infty}}\r)^{\frac{1}{2}},\;
\l(\frac{z}{\omega^4 \Psi^2 \lVert\bm\Sigma\rVert\lvert\mbf w\rvert_{\infty} \lvert\wt{\mbf w}\rvert_{\infty}}\r)^{\frac{\kappa}{4}}\Biggr\}\Biggr),
\end{align*}
for $\kappa \in (0,1]$. The above upper bound evaluated at $\kappa =2$ matches the earlier derived one for $\kappa =2$, which thus completes the proof.
\end{proof}

\clearpage

\section{Implementation details}
\label[appendix]{app:implementation}

The R package \texttt{tacos} implements six procedures for detecting and locating a single change point in high-dimensional linear regression models. Besides R implementations, a single-threaded C\texttt{++}17 backend, called through Rcpp, evaluates the tail-robust grid statistics and permutation scans. It caches the vector contrasts for the maximum scan and the scalar scores for the quadratic scan for reuse in the comparisons made in Lepskii's method. The R code generates permutation indices, computes covariance estimates and $p$-values, and carries out the location refinement. The default automatically selects the compiled backend when the package's shared library is loaded.

The function \texttt{taro\_scan\_1cp()} implements the three tail-robust procedures proposed in this paper, namely TaRo.McScan, TaRo.QcScan and TaRo.Scan. For all the three methods, by default, we set $\eps=1$, use the grid in~\eqref{eq:grid} generated with $\rho=1/2$ and retain the points at least two time stamps from either endpoint on the relevant sample scale. Following detection, the optimistic search refines the grid maximiser by pairwise comparisons, with exhaustive search inside the final bracket once its length is at most five. Each tail-robust scan compares probe points $k$ and $\ell$ at the common truncation level $\wh\vartheta|k-\ell|^{1/(1+\eps)}$, where $\wh\vartheta$ is the truncation factor for the component being refined, as in Section~\ref{sec:tau}. We also provide the full-search option as a standard alternative, which evaluates every admissible split after trimming and reports the grid maximiser. By default, the truncation factor is tuned by Lepskii's method and the fixed detection threshold is zero.\footnote{how about we change the truncation-based calibration as default?} Setting \texttt{trunc.fct = NA} enables Lepskii's selection (Section~\ref{sec:tau}), and setting \texttt{detect.thd = NA} enables permutation calibration (Section~\ref{sec:permutation}), with nominal level $\alpha=0.10$ and $B=100$ permutations by default. 

\paragraph{TaRo.McScan.} It truncates each coordinate of $\mbf x_tY_t$ and scans the maximum absolute coordinate of the resulting CUSUM vector. For Lepskii's method, let $\mc A_+$ consist of the positive values of $|x_{it} Y_t|$ over $t\in[n]$ and $i\in[p]$. We set
\[
\vartheta_{\max}=\max\mc A_+ \text{ \ and \ }
\vartheta_{\min}=\frac{\min\mc A_+}{(n/4)^{1/(1+\eps)}}.
\]
If all product magnitudes are zero, we use $\mc A_+=\{1\}$ in these formulas. Substituting the two bounds into~\eqref{eq:lepski:grid} gives the candidate factors. The truncation parameter~$\tau_k$ for the $m$th candidate at split $k$ is $\vartheta_{[m]}\{k(n-k)/n\}^{1/(1+\eps)}$. The procedure takes the smallest factor satisfying~\eqref{eq:lepski:mcscan} with $C=1$. For permutation calibration, each replicate permutes the $n$ product rows and recomputes the grid maximum, including Lepskii's method when enabled. A change point is declared when the inclusive Monte Carlo $p$-value of Section~\ref{sec:permutation} is at most $\alpha$.

\paragraph{TaRo.QcScan.} It truncates each product vector by its Euclidean norm and uses the inner product of two CUSUM vectors. For Lepskii's method, we compute $\vartheta_{\min}$ and $\vartheta_{\max}$ as for TaRo.McScan, using positive product-vector norms in $\mc A_+$. For the stand-alone scan, $\mc A_+$ consists of the positive norms $\vert \mbf x_tY_t \vert_2$ over all $n$ rows. A split at $k$ is evaluated at $\lfloor k/2\rfloor$ in each of the odd and even halves, omitting the last observation from the contrasts when $n$ is odd. The truncation level and CUSUM scaling use the original index $k$ and full sample size $n$.

Within TaRo.Scan, the quadratic component instead uses the common grid of the two halves, with $n$ equal to the size of one half and $\mc A_+$ formed from the positive norms in both halves. Its scores are mapped to the full-sample grid by nearest neighbour in relative index, with midpoint ties resolved towards the smaller index. TaRo.Scan also accepts an independent sample of equal size in place of the odd/even split. In this case, $\mc A_+$ uses both samples, and both components use the same index grid.

The comparisons in~\eqref{eq:lepski:qcscan} use $C=1/\sqrt{2}$ and $c=1/(2\sqrt{2})$. The package uses $\max\{1,\log\log(n)\}$ for constructing $a_{[r]}$ and estimates the effective rank by $\er(\wh{\bm\Sigma})=\operatorname{tr}(\wh{\bm\Sigma})/\|\wh{\bm\Sigma}\|$, where $\wh{\bm\Sigma}$ is the sample covariance of the full design, pooled across both designs if an independent copy is supplied. The effective rank factor drops out at the default $\eps=1$. For stand-alone permutation calibration, each replicate permutes the full set of product rows before forming the two halves, repeats Lepskii's method when enabled, and uses the same inclusive permutation test as TaRo.McScan.

\paragraph{TaRo.Scan.} It combines TaRo.McScan applied to all observations, and TaRo.QcScan applied to odd and even halves. When Lepskii's method is enabled, the two factors are selected separately using their respective rules and grids.

With fixed detection thresholds, the two components use a common supplied threshold or a supplied pair of component-specific thresholds. If both scans exceed their thresholds, we employ a permutation-based selection approach by default. We recompute their grid maxima on the shared permutations and calculate the marginal $p$-values as in~\eqref{eq:permutation:component:pvalue}. TaRo.Scan reports the estimate associated with the smaller $p$-value, choosing TaRo.McScan on a tie. The supplied thresholds determine the detection decisions. 

Alternatively, we can use the score-ratio variant described in Section~\ref{sec:sim:comparison} to select between the two components when they exceed their respective detection thresholds. The ratio in~\eqref{eq:Cmq} is computed as
\(
C_{\Mc / \Qc}
= {\bigl(T^{\Mc}_{\wh\cp_{\Mc}}/\wh\zeta_{\Mc}\bigr)^2}
       {\bigl(T^{\Qc}_{\wh\cp_{\Qc}}/\wh\zeta_{\Qc}\bigr)^{-1}}.
\)
The normalising scales are based on Corollary~\ref{cor:poly:adapt}, and, with $c_{\Mc}=c_{\Qc}=1$, are chosen as
\[
\wh\zeta_{\Mc} = \wh{\bar\sigma}_X
   \left\{\frac{k\wedge(n-k)}
                {\log(p\log n)}\right\}^{1/(1+\eps)},\qquad
\wh\zeta_{\Qc} = \|\wh{\bm\Sigma}\|
   \er(\wh{\bm\Sigma})^{(3-\eps)\eps/(2+2\eps)}
   \left\{\frac{k\wedge(n-k)}
                {\log(p\log n)}\right\}^{1/(1+\eps)},
\]
where $\wh{\bar\sigma}_X=\{\max_{i\in[p]}\wh\Sigma_{ii}\}^{1/2}$, $\|\wh{\bm\Sigma}\|=\lambda_{\max}(\wh{\bm\Sigma})$, and $\er(\wh{\bm\Sigma})=\operatorname{tr}(\wh{\bm\Sigma})/ \lambda_{\max}(\wh{\bm\Sigma})$, for the sample covariance matrix $\wh{\bm\Sigma}$. For a zero sample covariance, we set the effective rank and the design-scale ratio $\|\wh{\bm\Sigma}\|/\wh{\bar\sigma}_X^2$ to one. When both components detect, this variant selects $\wh\cp_{\Mc}$ if $C_{\Mc/\Qc}>1$ and $\wh\cp_{\Qc}$ otherwise. Empirical results suggest that this approach performs comparably to the default permutation-based selection approach for $\eps = 1$, but is less competitive for $0 < \eps < 1$.

For joint permutation calibration, each replicate uses a common permutation of the original sample for the two components, with the odd/even split performed after permutation. When an independent sample is supplied, it is permuted independently of the original. Both scans are recomputed, including any data-driven truncation, as in Section~\ref{sec:permutation}. The joint test rejects when the resulting $p$-value is at most $\alpha$. The location is selected by the same rule as for fixed thresholds, using the components that reject under the joint calibration.

Finally, the function \texttt{cov\_scan\_1cp()} implements McScan, QcScan and OcScan of \citet{cho2025covariance}. McScan uses the largest absolute coordinate of the untruncated covariance CUSUM vector, whereas QcScan uses its centred squared Euclidean norm. OcScan combines the two by taking the maximum of the normalised squared McScan and centred QcScan scores. In a similar spirit of Section~\ref{sec:permutation}, we further provide permutation-based calibration of these procedures, where the design and response are jointly permuted, and the maximum of the corresponding statistic over the scanning grid is recomputed for each permutation. 

\clearpage

\section{Additional simulation results}\label[appendix]{app:comp}

\subsection{Additional figures}\label[appendix]{app:supp:fig}

\begin{figure}[!ht]
\centering
\includegraphics[width=\linewidth]{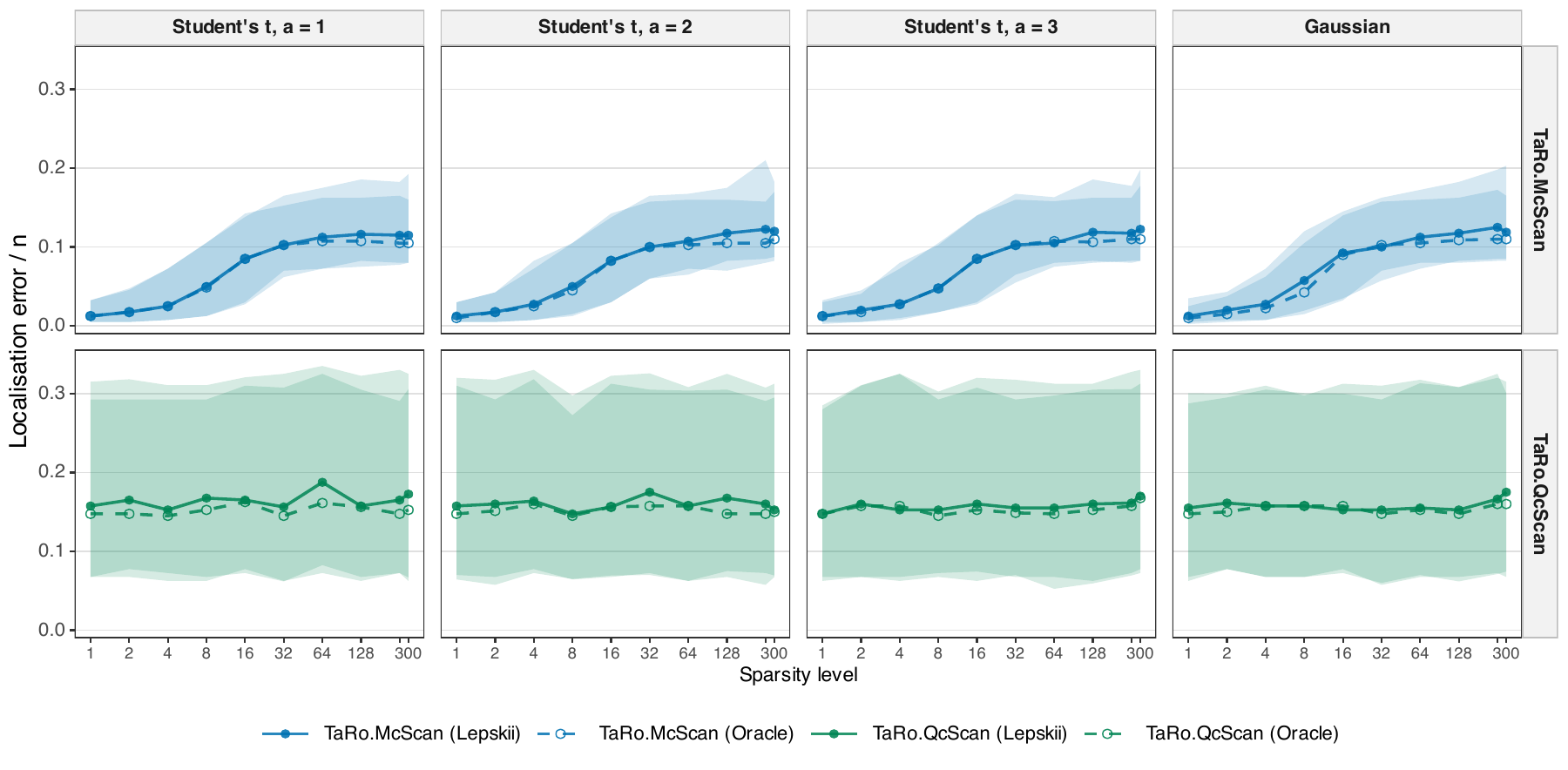}
\caption{Change point estimation errors returned by TaRo.McScan (top) and TaRo.QcScan (bottom, both applied with $\eps = 1$) in combination with Lepskii's method (solid with filled circle) and the oracle choice (dashed with open circle) of the truncation parameters; we set $n=400$, $p=300$ and $\cp=160$ with $|\bm\delta|_2=0.8$. See Figure~\ref{fig:sim:lepskii} for further detail.}
\label{fig:sim:lepskii:one}
\end{figure}

\begin{figure}[!ht]
\centering
\includegraphics[width=\linewidth]{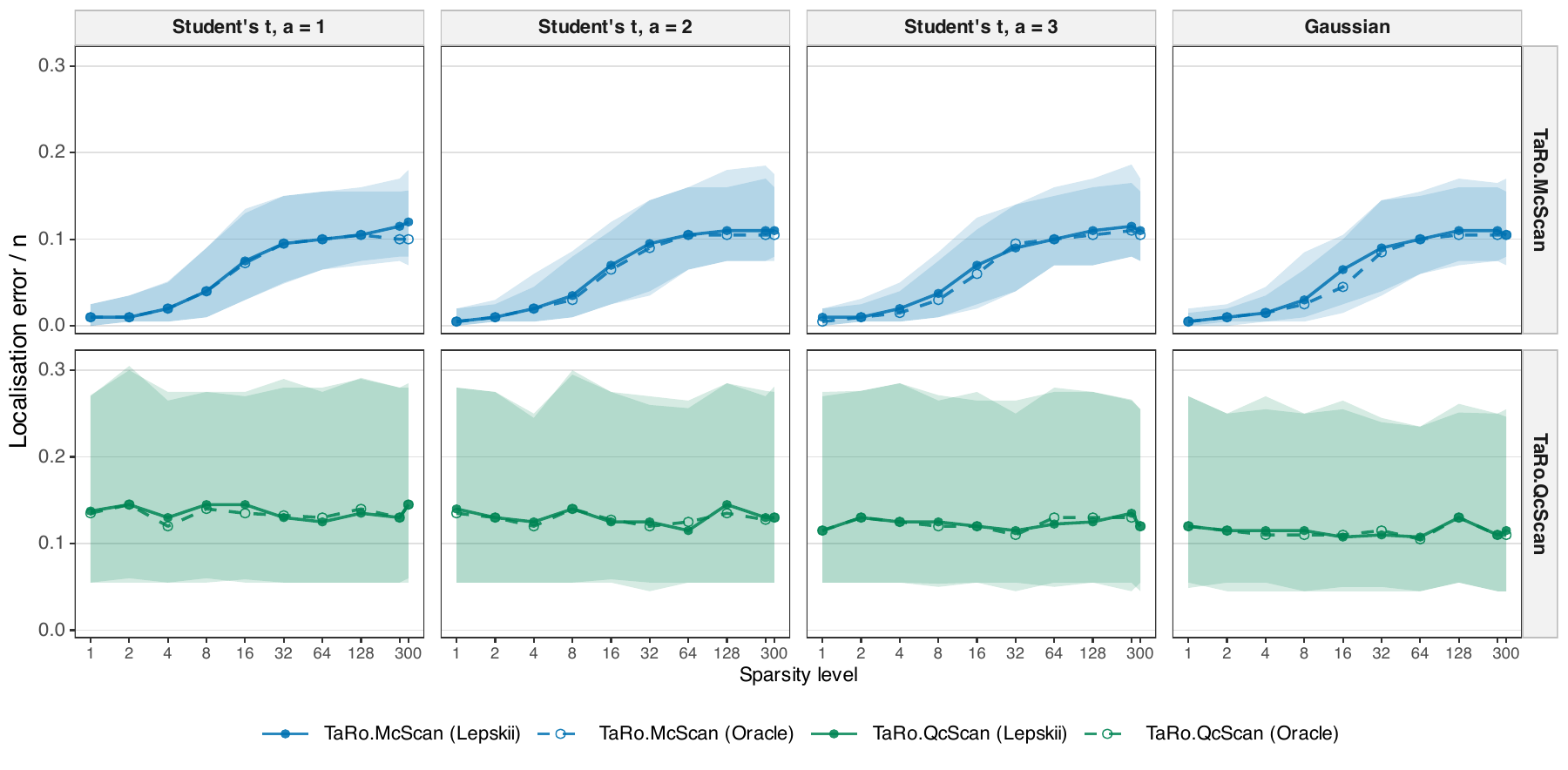}
\caption{Change point estimation errors returned by TaRo.McScan (top) and TaRo.QcScan (bottom, both applied with $\eps = 1$) in combination with Lepskii's method (solid with filled circle) and the oracle choice (dashed with open circle) of the truncation parameters; we set $n=200$, $p=300$ and $\cp=80$ with $|\bm\delta|_2=1.6$. See Figure~\ref{fig:sim:lepskii} for further detail.}
\label{fig:sim:lepskii:two}
\end{figure}

\begin{figure}[!ht]
\centering
\includegraphics[width=\linewidth]{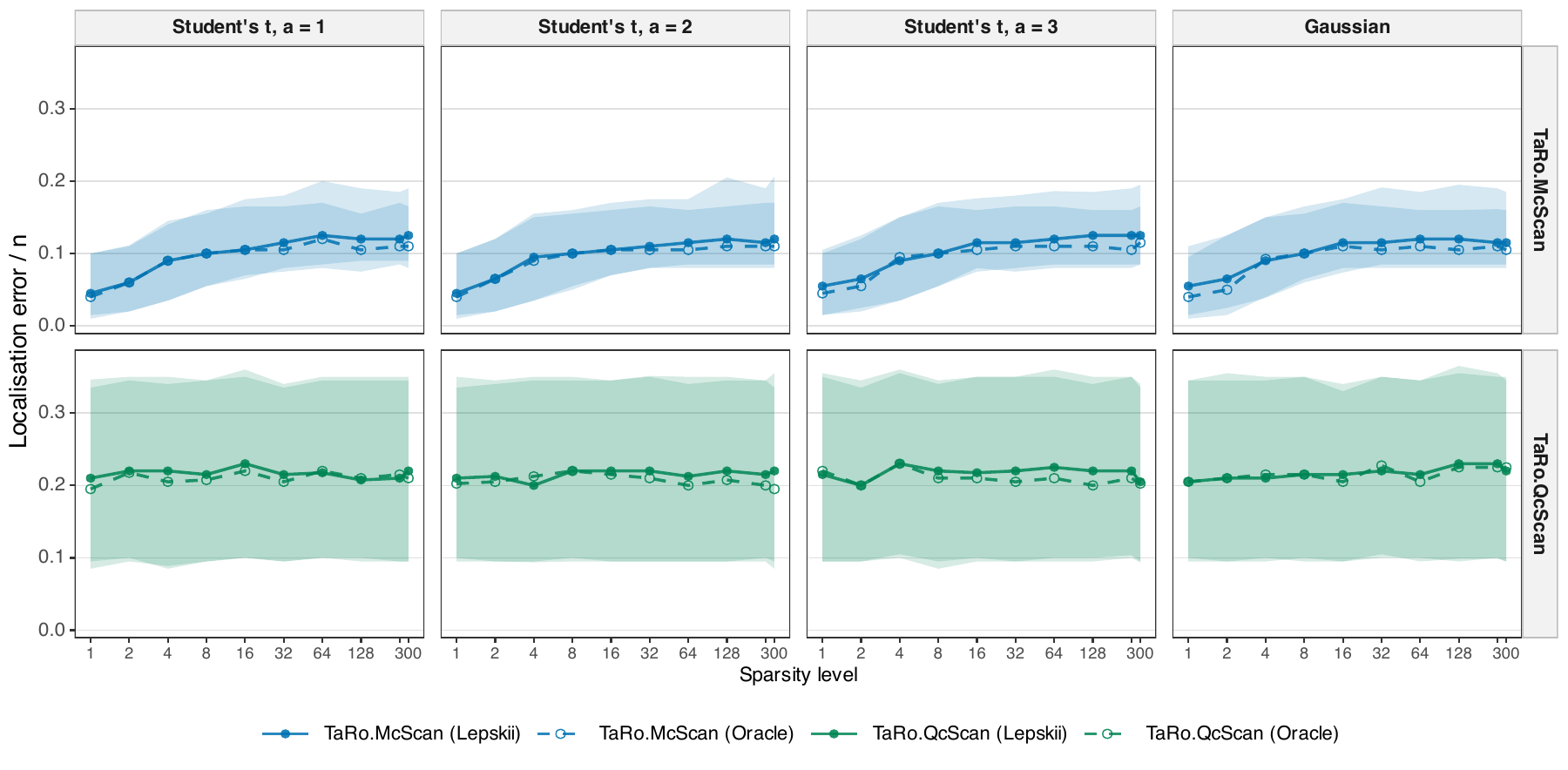}
\caption{Change point estimation errors returned by TaRo.McScan (top) and TaRo.QcScan (bottom, both applied with $\eps = 1$) in combination with Lepskii's method (solid with filled circle) and the oracle choice (dashed with open circle) of the truncation parameters; we set $n=200$, $p=300$ and $\cp=80$ with $|\bm\delta|_2=0.8$. See Figure~\ref{fig:sim:lepskii} for further detail.}
\label{fig:sim:lepskii:three}
\end{figure}

\begin{figure}[!htbp]
\centering
$n = 200$ and $\alpha= 0.05$ \par
\includegraphics[width=.87\linewidth,trim=0 42bp 0 0,clip]{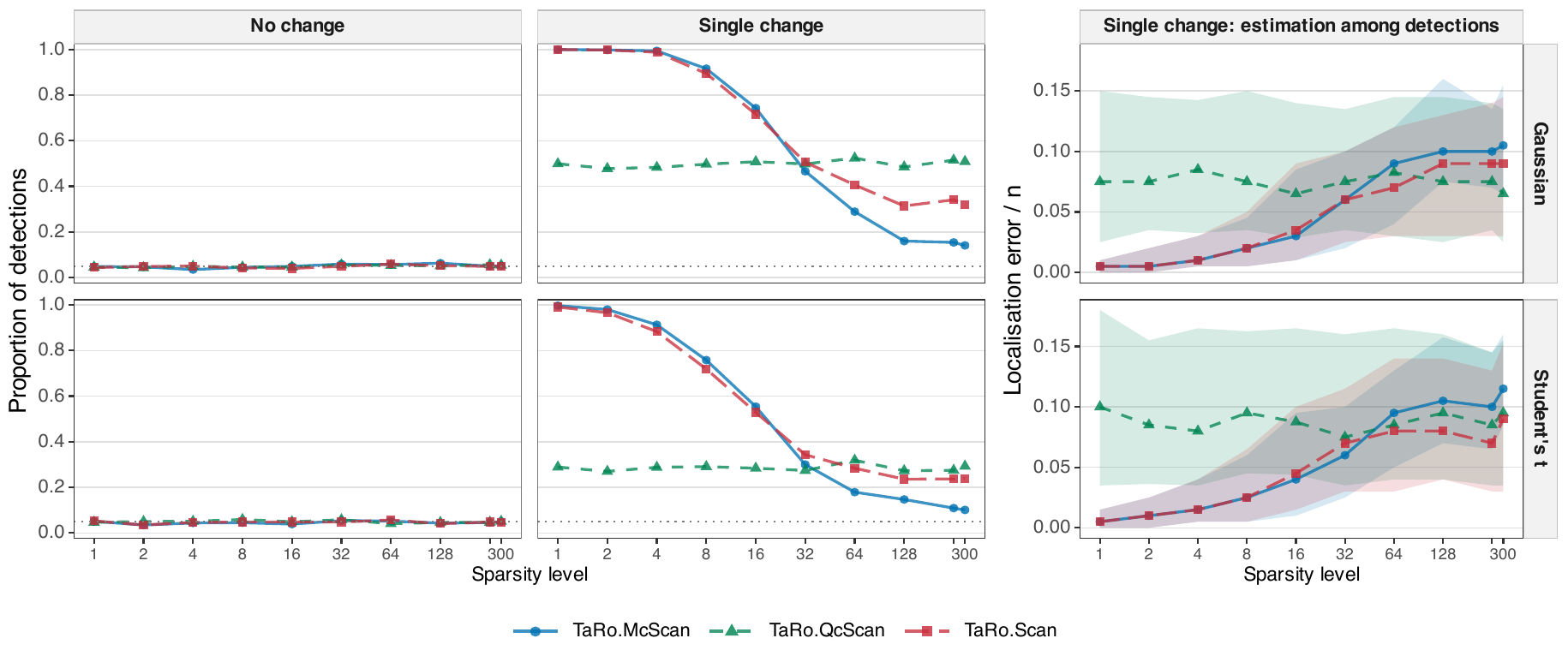}\par
$n = 200$ and $\alpha= 0.1$ \par
\includegraphics[width=.87\linewidth,trim=0 42bp 0 0,clip]{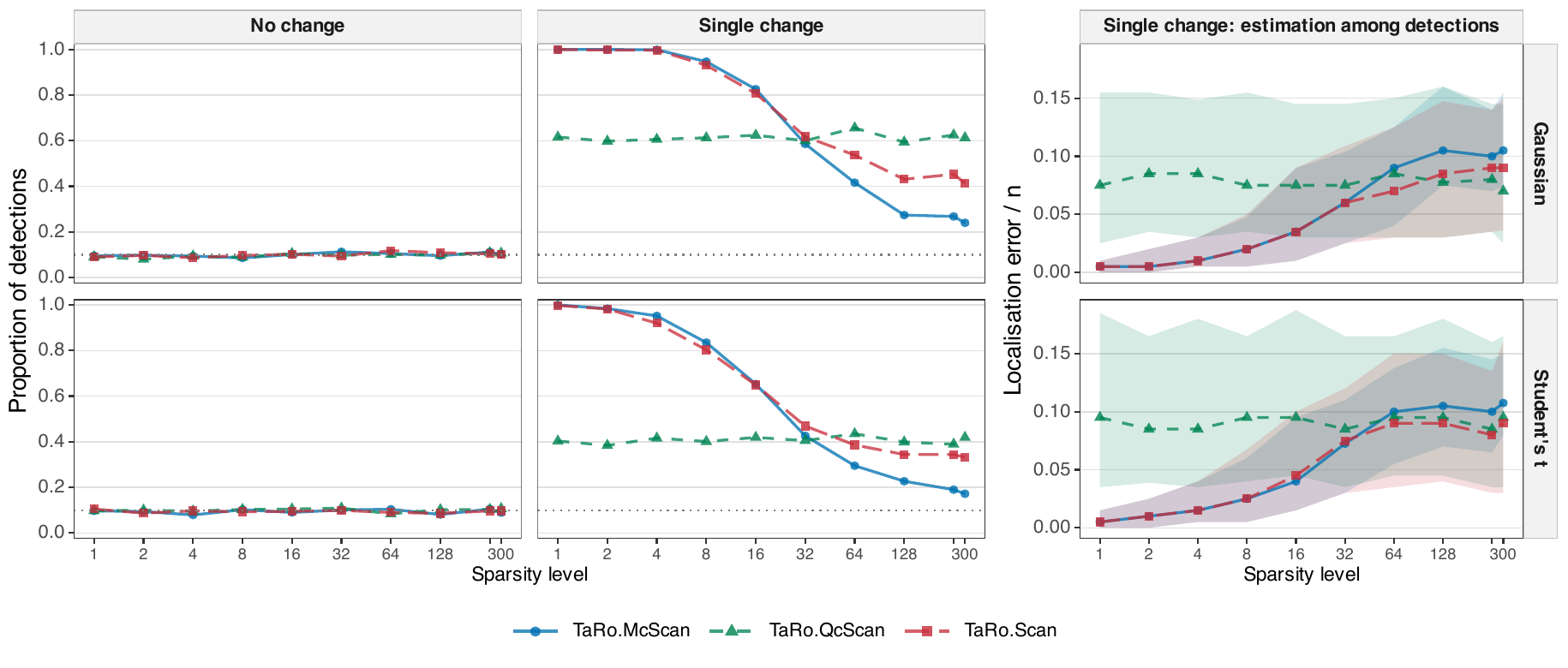}\par
$n = 400$ and $\alpha= {0.10}$ \par
\includegraphics[width=.87\linewidth,trim=0 10bp 0 0,clip]{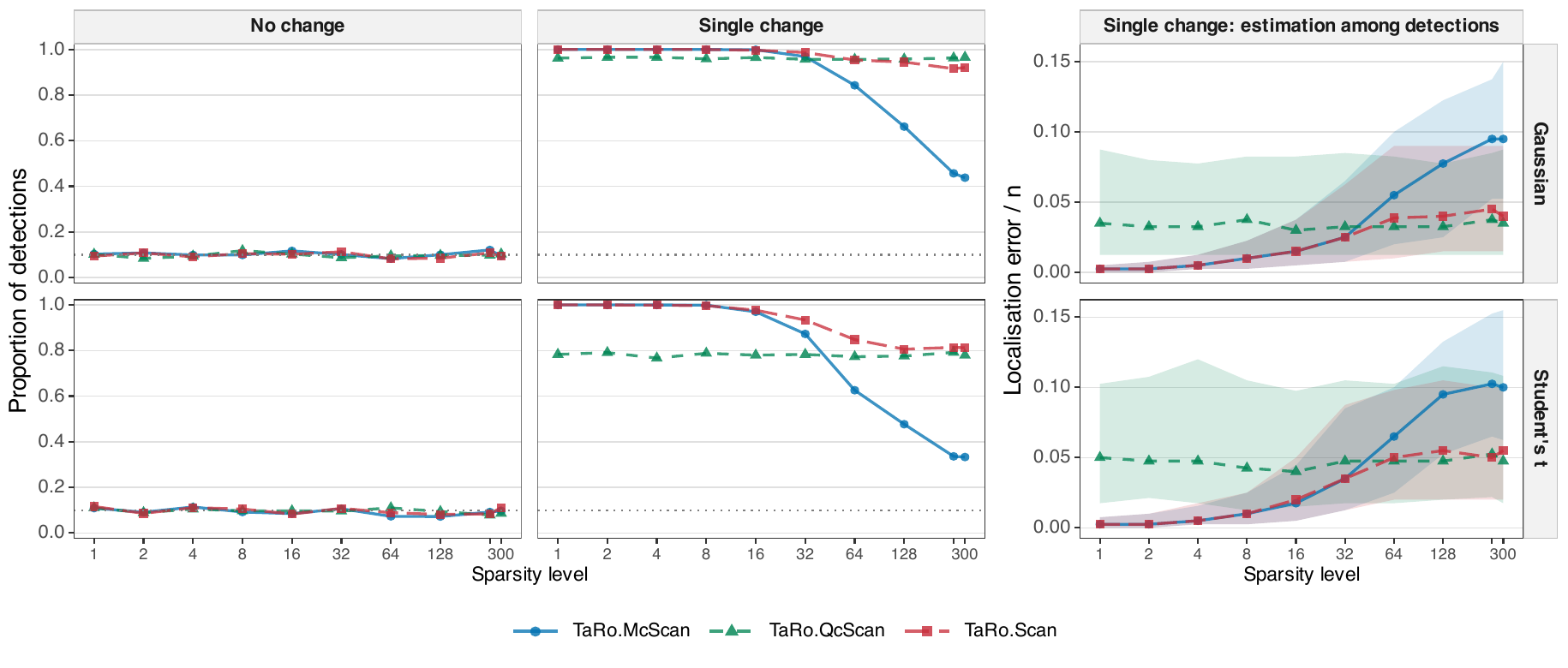}
\caption{Detection and estimation performance with permutation calibration based on $1{,}000$ replicates per setting; we fix $p = 300$ while varying $n$ and $\alpha$. See Figure~\ref{fig:sim:permutation} for further detail.}
\label{fig:sim:permutation:additional}
\end{figure}

\begin{figure}[!htbp]
\centering
\includegraphics[width=\linewidth]{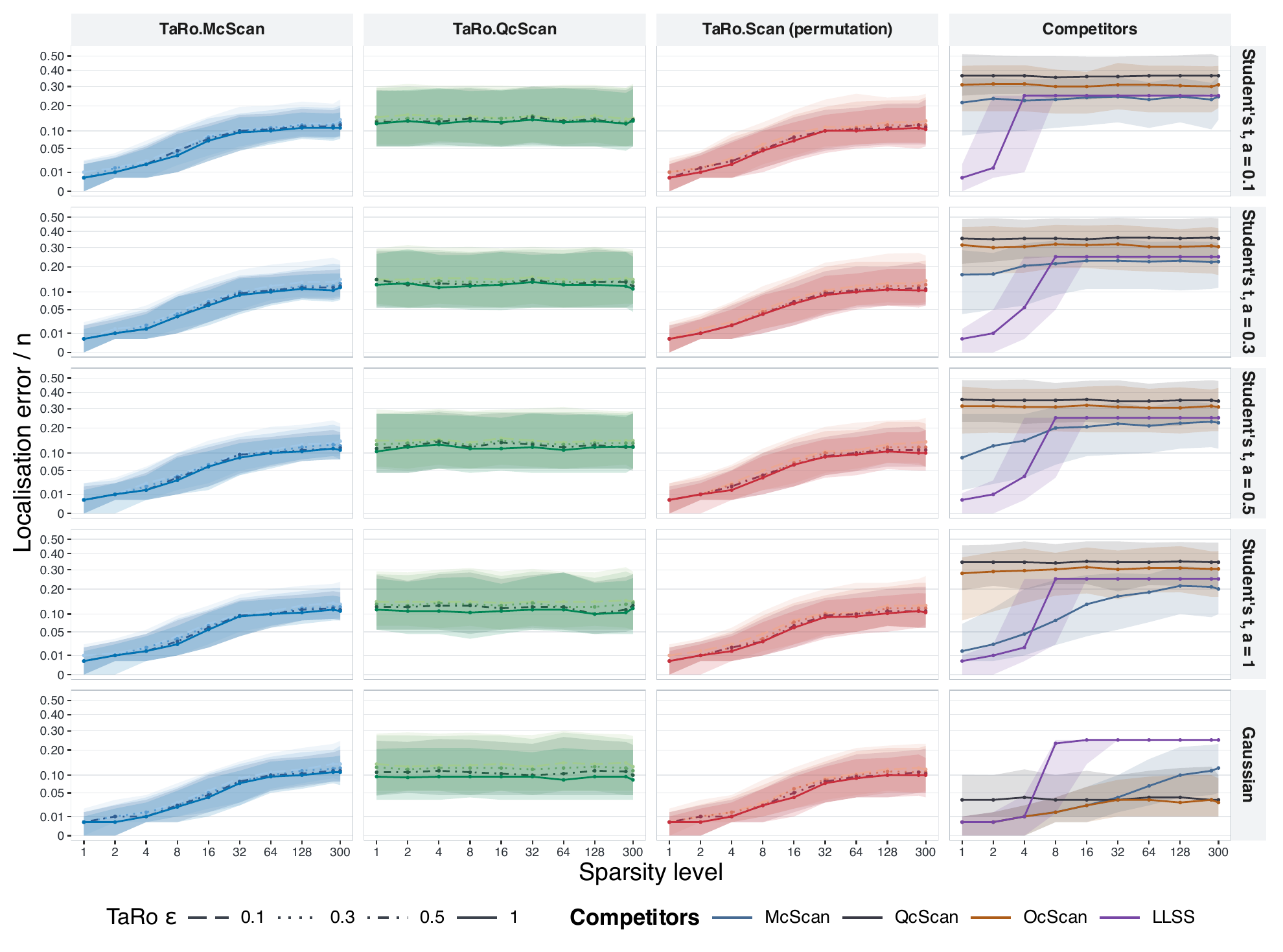}
\caption{Change point estimation errors as in \Cref{fig:sim:comparison}, but with $n=200$ and $|\bm\delta|_2=2$.}
\label{fig:sim:comparison:add1}
\end{figure}

\begin{figure}[!htbp]
\centering
\includegraphics[width=\linewidth]{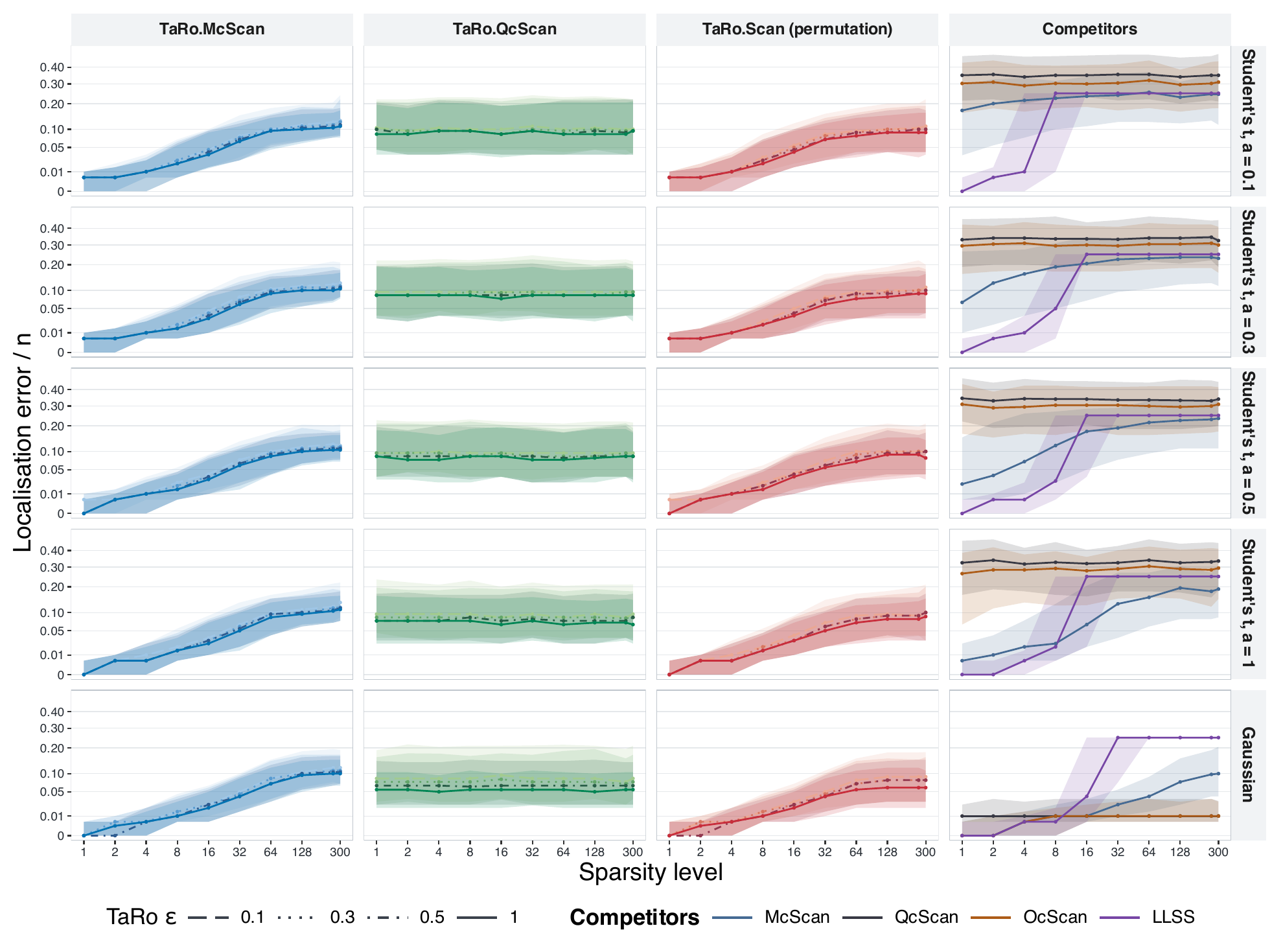}
\caption{Change point estimation errors as in \Cref{fig:sim:comparison}, but with $n=200$ and $|\bm\delta|_2=4$.}
\label{fig:sim:comparison:add2}
\end{figure}

\begin{figure}[!htbp]
\centering
\includegraphics[width=\linewidth]{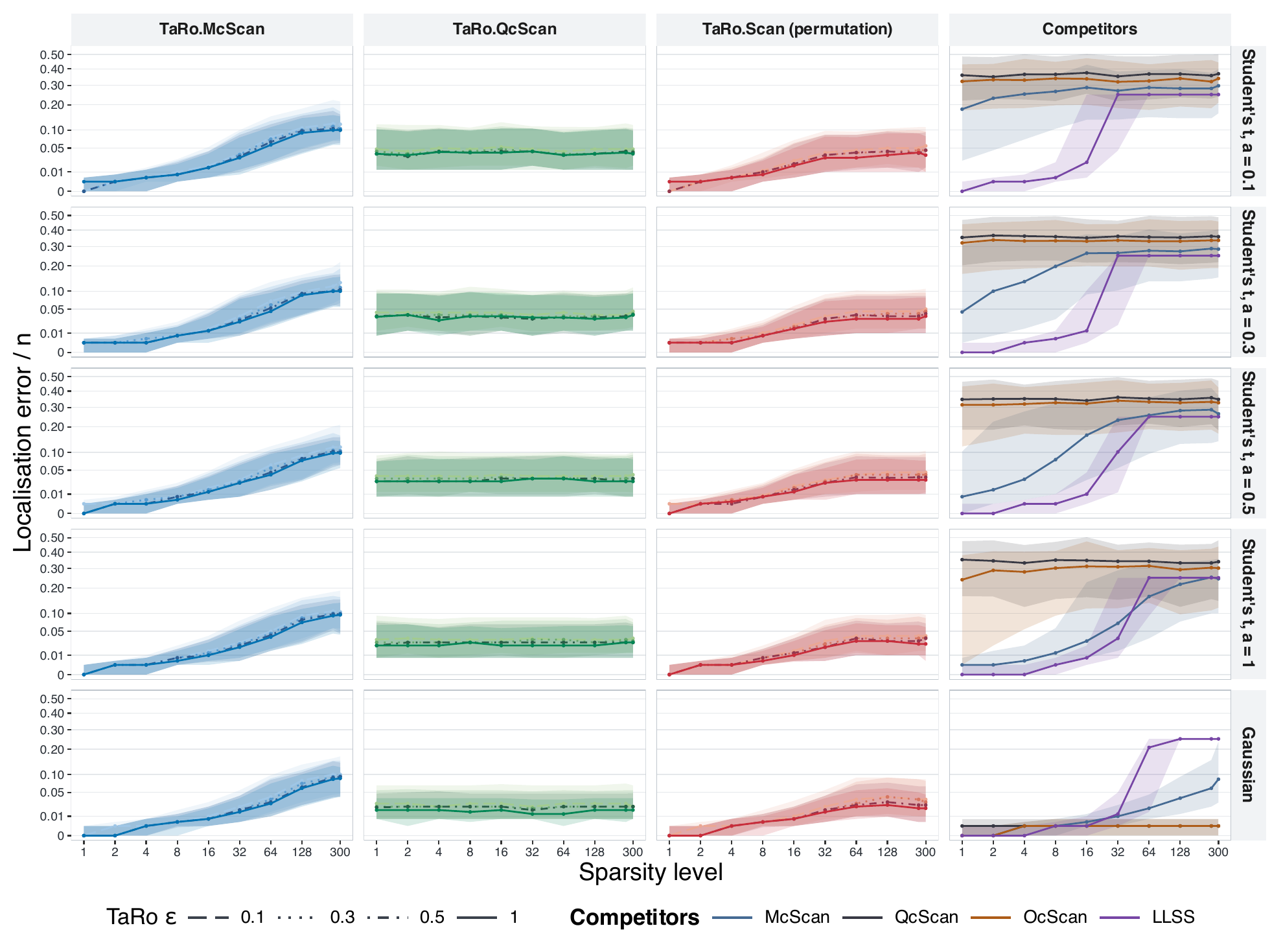}
\caption{Change point estimation errors as in \Cref{fig:sim:comparison}, but with $n=400$ and $|\bm\delta|_2=4$.}
\label{fig:sim:comparison:add3}
\end{figure}

We collect here additional simulation results to \Cref{sec:sim}. Figures~\ref{fig:sim:lepskii:one}--\ref{fig:sim:lepskii:three} extend the Lepskii-versus-oracle comparison in Figure~\ref{fig:sim:lepskii} to other sample sizes and jump magnitudes. Figure~\ref{fig:sim:permutation:additional} supplements Figure~\ref{fig:sim:permutation}, and Figures~\ref{fig:sim:comparison:add1}--\ref{fig:sim:comparison:add3} supplement Figure~\ref{fig:sim:comparison}.

\clearpage

\subsection{Cost of sample splitting}\label[appendix]{app:smp:split}

To assess the localisation cost of the odd--even sample split in TaRo.QcScan-NT (Remark~\ref{rem:smp:split}), we compare it with QcScan of \citet{cho2025covariance}, which uses the full sample with a bias correction. We require each method to return a change point estimate. To assess the role of boundary trimming, we run TaRo.QcScan-NT with its usual search range and with the same admissible range as QcScan, i.e.\ $[7,394]$ at $n=400$. The latter variant restricts both the initial grid and the refinement to this range while retaining the TaRo.QcScan-NT search rule.

\begin{figure}[!ht]
\centering
\includegraphics[width=\textwidth]{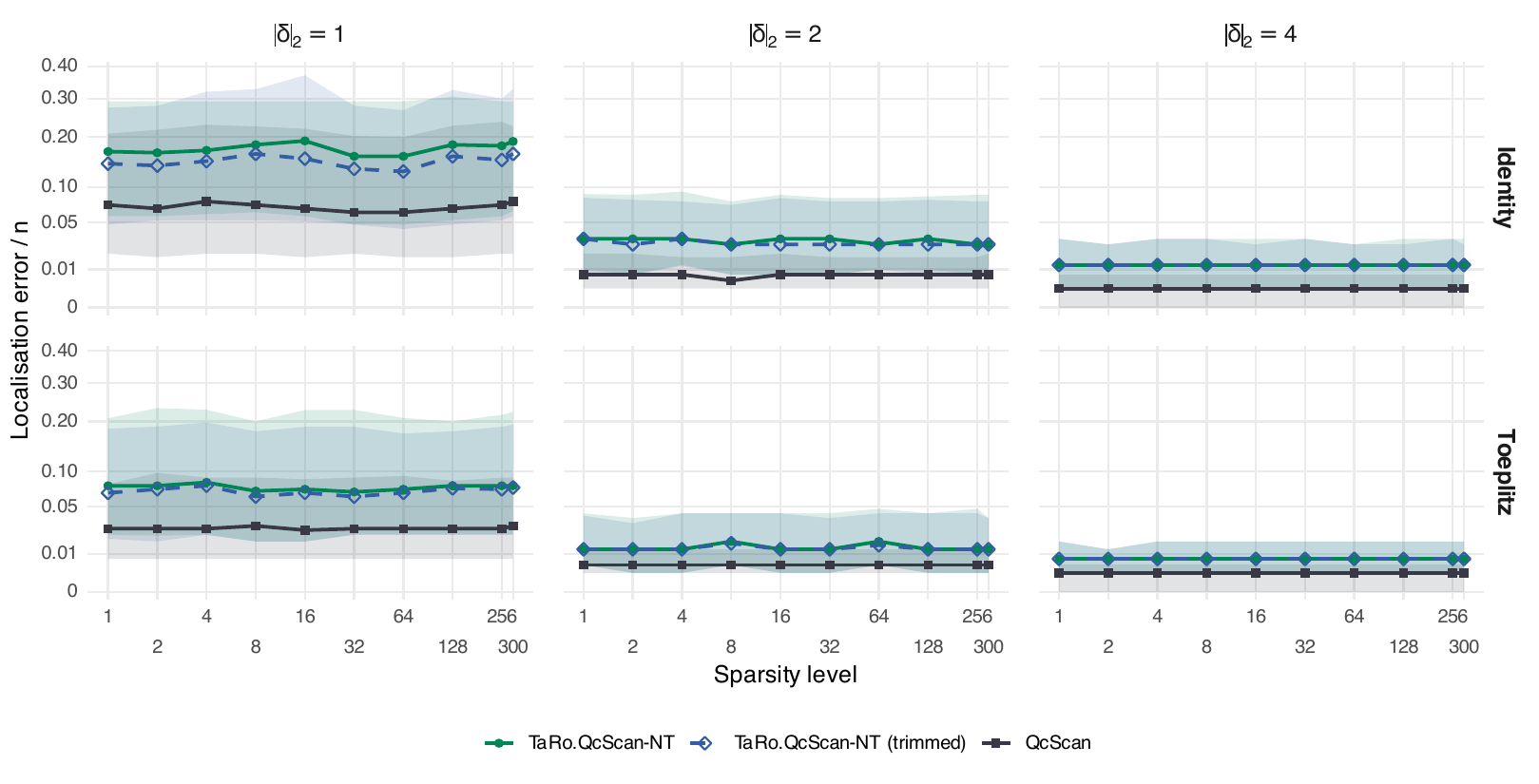}
\caption{Localisation errors for QcScan, TaRo.QcScan-NT and its variant using the same boundary trimming as QcScan. Here $n=400$, $p=300$ and $\cp=120$. Rows show the design covariance and columns show the jump norm $|\bm\delta|_2$. Curves show the median of $|\wh\cp-\cp|/n$ over $1{,}000$ replicates per setting, and ribbons show the interquartile range. The horizontal axis shows the support size of $\bm\delta$ on a $\log_2$ scale, and the vertical axis uses a square-root scale.}
\label{fig:Qc:smp:split}
\end{figure}

We generate Gaussian design vectors with covariance $\mbf I_p$ or $\bm\Sigma = (\Sigma_{ij})$ with $\Sigma_{ij}=0.7^{|i-j|}$, and independent standard Gaussian errors. We vary $|\bm\delta|_2$ over $\{1,2,4\}$ and consider support sizes of 1, 2, 4, 8, 16, 32, 64, 128, 256 and 300. In Figure~\ref{fig:Qc:smp:split}, matching QcScan's boundary trimming reduces the median localisation error of TaRo.QcScan-NT most at $|\bm\delta|_2=1$. At this jump norm, the reduction ranges from $8$ to $15.5$ time stamps under the identity design and from $1$ to $4$ under the Toeplitz design. The reductions are at most two time stamps for $|\bm\delta|_2=2$, and the medians are identical for the two TaRo.QcScan-NT variants when $|\bm\delta|_2=4$. QcScan has the smallest median error in all $60$ settings. At $|\bm\delta|_2=4$, its median error is one time point under both designs, compared with five under the identity design and three under the Toeplitz design for either TaRo.QcScan-NT or its variant. The gap persists with common boundary trimming and may reflect both sample splitting and the remaining differences in the detector statistics and search rules.

\clearpage

\subsection{Effect of boundary trimming on TaRo.McScan-NT}\label[appendix]{app:mc}

Using the Gaussian simulation settings in Appendix~\ref{app:smp:split}, we compare TaRo.McScan-NT with McScan of \citet{cho2025covariance}. We require each method to return a change point estimate and run TaRo.McScan-NT both with its usual search range and with McScan's admissible range, i.e.\ $[16,385]$ at $n=400$. The latter variant applies these bounds to the initial grid and the refinement while retaining the TaRo.McScan-NT search rule.

\begin{figure}[!ht]
\centering
\includegraphics[width=\textwidth]{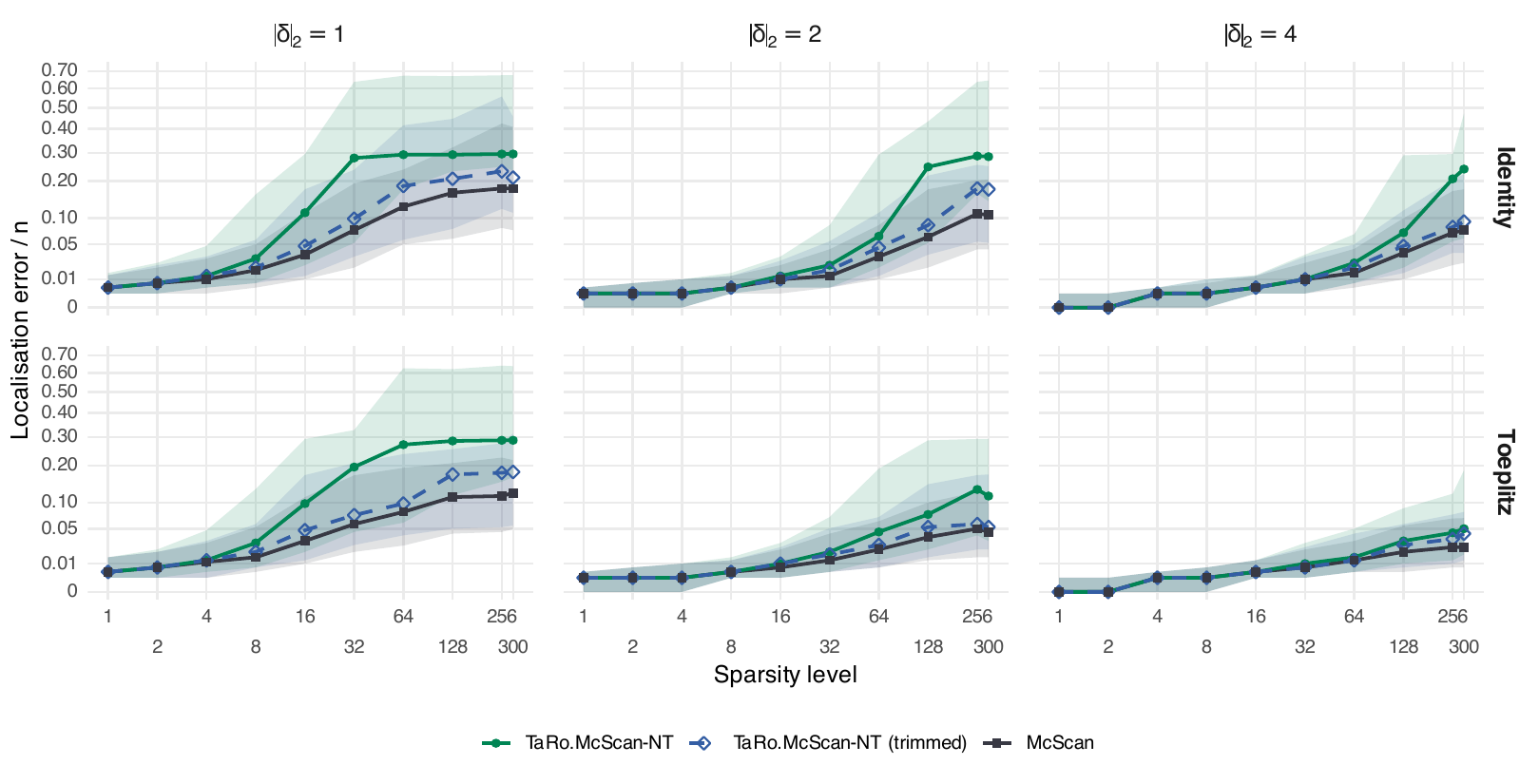}
\caption{Localisation errors for McScan, TaRo.McScan-NT and its variant using the same boundary trimming as McScan. The simulation settings, error summaries and axis transformations are the same as in Figure~\ref{fig:Qc:smp:split}.}
\label{fig:mc:variant}
\end{figure}

Figure~\ref{fig:mc:variant} shows that all three methods have the same median localisation error at support sizes one and two, across both designs and all three jump norms. Matching McScan's boundary trimming reduces the median error of TaRo.McScan-NT in $34$ of the $60$ settings and leaves it unchanged in the other $26$. The largest reduction occurs under the identity design at $|\bm\delta|_2=1$ and support size $32$, where the median error falls from $112$ to $39.5$ time stamps, compared with $30$ for McScan. McScan has a smaller median error than the trimmed variant of TaRo.McScan-NT in $34$ settings and ties it in the remaining $26$. Matching the admissible range therefore narrows the gap mainly for larger support sizes. The comparison with common bounds still allows the scan statistics and search rules to differ.

\clearpage

\subsection{Impact of effective rank estimation}\label[appendix]{app:est:er}

We assess the sensitivity of TaRo.QcScan to the choice of effective rank $\er(\bm\Sigma)=\tr(\bm\Sigma)/|\bm\Sigma|$ used in Lepskii's selection of the truncation factor in~\eqref{eq:lepski:qcscan}. Specifically, we compare the performance of TaRo.QcScan using the default plug-in estimate based on the sample covariance matrix, the true effective rank, and a robust estimate (defined below) motivated by \citet{minsker2018sub}.

To define the robust effective-rank estimate, let $\pi$ be a uniformly random permutation of $[n]$, independent of the design vectors. 
We form $m=\lfloor n/2\rfloor$ disjoint pairs by taking consecutive indices in the permutation, and set $\mbf D_i=(\mbf x_{\pi(2i-1)}-\mbf x_{\pi(2i)})/\sqrt{2}$ and $z_i=|\mbf D_i|_2^2$ for $i \in [m]$. For independent design vectors with covariance $\bm\Sigma$, we have $\E(\mbf D_i\mbf D_i^\top)=\bm\Sigma$. 
We assign the $z_i$ cyclically to $K=\min\{\lceil8\log(2/\eta)\rceil,\lfloor m/5\rfloor\}$ groups and let $\wh t$ be the median of the group means, which estimates $\tr(\bm\Sigma)$. The robust effective-rank estimate 
\[
\wh r_{\rm rob}=\frac{\wh t}{\lambda_{\max}(\wh{\bm\Sigma}_{\rm rob})}
\] 
is the ratio of $\wh t$ to the largest eigenvalue of the clipped covariance estimate $\wh{\bm\Sigma}_{\rm rob}$, defined by
\[
   \wh{\bm\Sigma}_{\rm rob}=\frac{1}{m}\sum_{i=1}^{m}
  \min\left\{1,\frac{\tau_{\rm clip}}{\max\{z_i,10^{-16}\}}\right\}
  \mbf D_i\mbf D_i^\top, \text{ \ where \ } \tau_{\rm clip}=c_{\rm clip}\wh t\sqrt{\frac{m}{\log(2p/\eta)}}.
\]
We use $\eta=0.05$ and $c_{\rm clip}=2$.

\begin{figure}[!ht]
\centering
\includegraphics[width=\textwidth]{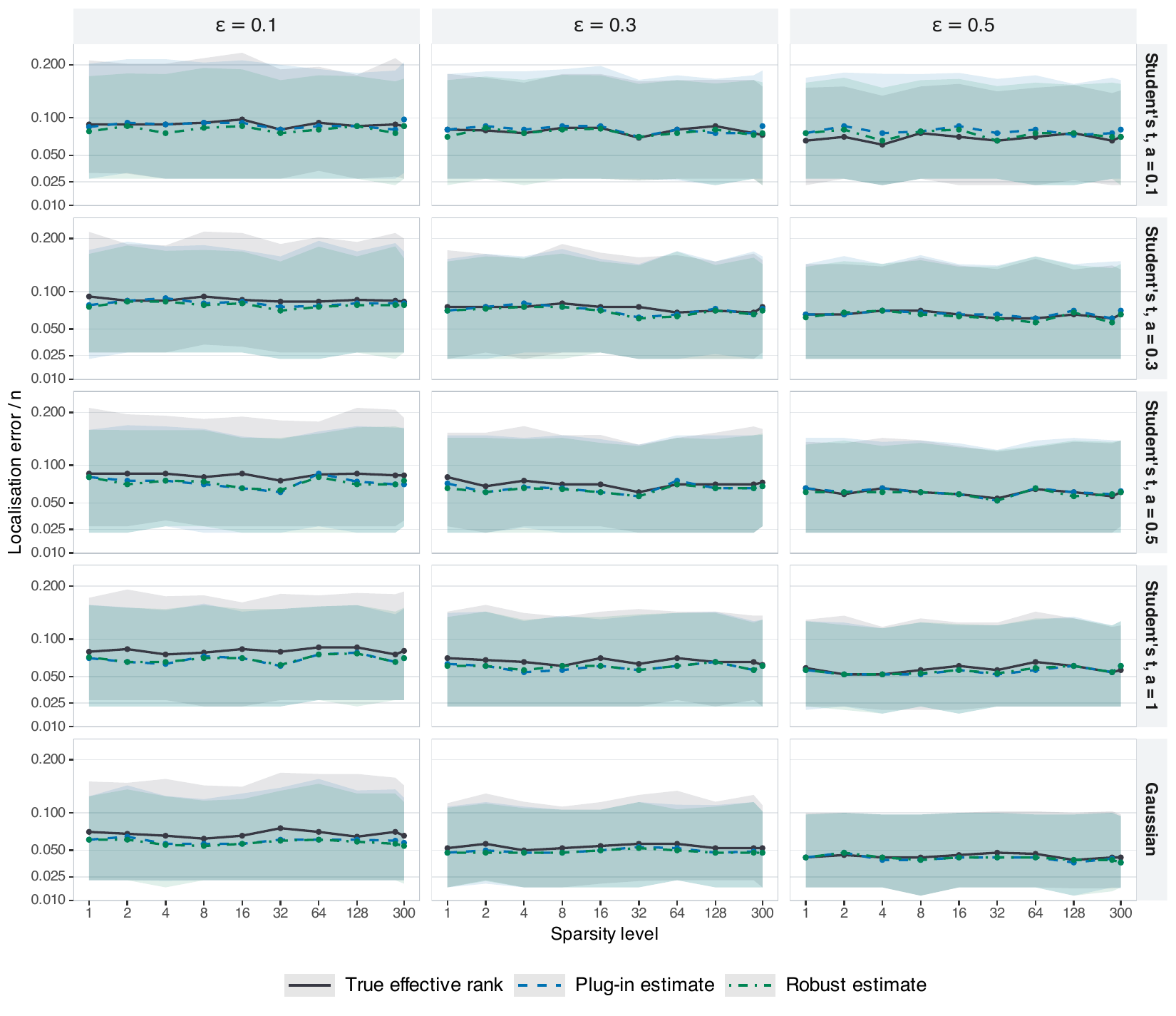}
\caption{Change point estimation errors for TaRo.QcScan in combination with Lepskii's method supplied with the true effective rank $\er(\bm\Sigma)=p$, the sample-covariance plug-in estimate or the robust estimate, with $n=400$, $p=300$, $\cp=160$ and $|\bm\delta|_2=2$. Rows show the Student's $t$ and Gaussian settings in~\eqref{eq:sim:st}, and columns show $\eps\in\{0.1,0.3,0.5\}$. Curves show the median of $|\wh\cp-\cp|/n$ across $1{,}000$ paired replicates per setting, and ribbons span the first to third quartiles. The horizontal axis uses a $\log_2$ scale for the support size of $\bm\delta$, and the vertical axis uses a square-root scale.}
\label{fig:Qc:rank:est}
\end{figure}

Figure~\ref{fig:Qc:rank:est} compares the three effective-rank inputs on the same simulated datasets, with the detection threshold set to zero. Median estimation errors are similar across the three inputs, with substantial overlap in the interquartile ranges. The robust and plug-in estimates yield median errors within two time stamps of each other in $140$ of the $150$ settings, and neither consistently improves on using the true effective rank.

\clearpage

\section{Additional application results}
\label{app:app}

\begin{figure}[!h]
\centering
\includegraphics[width=\textwidth]{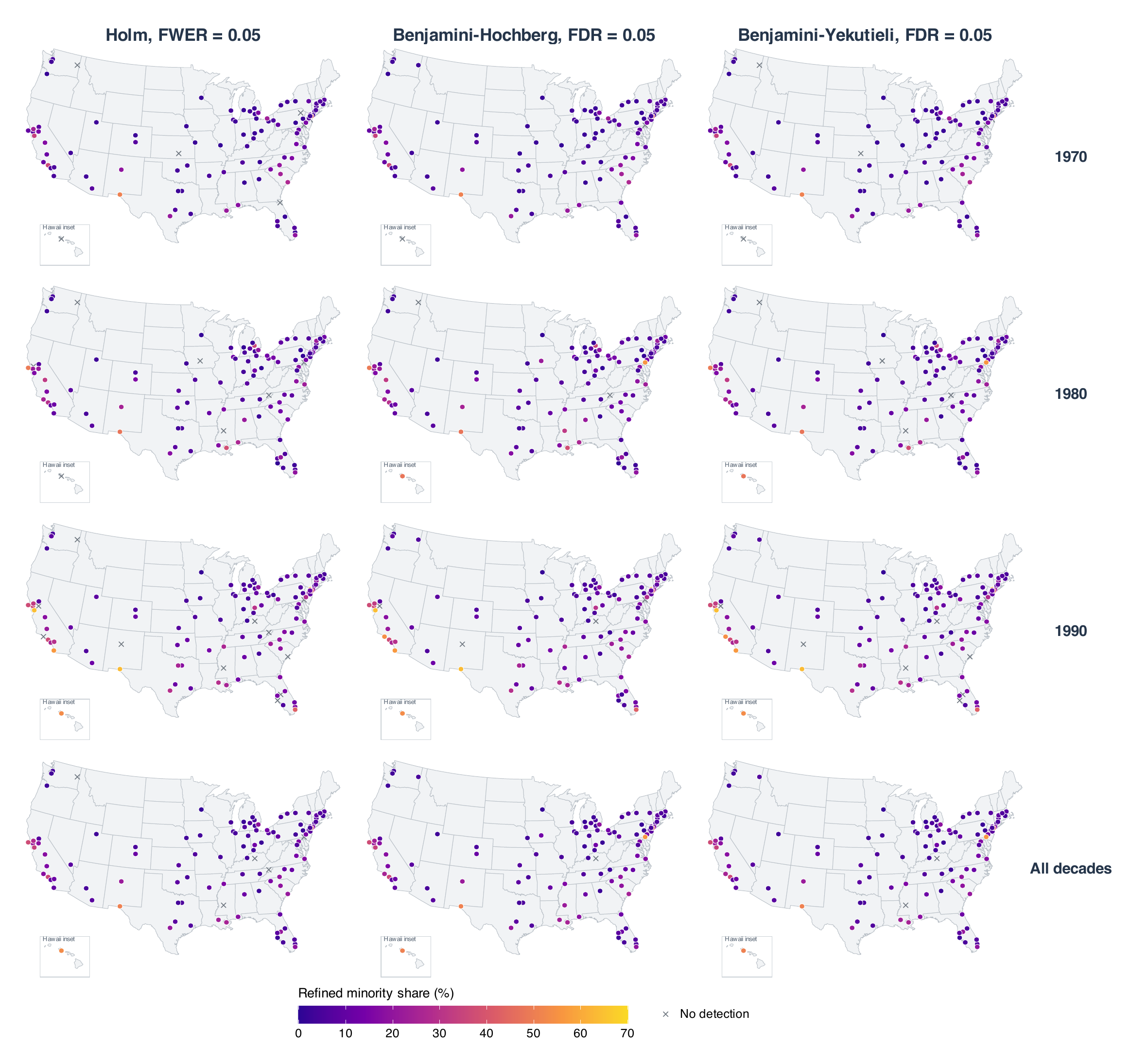}
\caption{TaRo.Scan tipping-point estimates after multiplicity adjustment across all $331$ city--decade tests in~\Cref{fig:tipping:taro}, each based on $50{,}000$ permutations. From left to right, the columns show Holm's procedure at a family-wise error rate of $0.05$, and the Benjamini--Hochberg  and Benjamini--Yekutieli procedures at a false discovery rate of $0.05$. In the three base-year rows, colour shows the estimated tipping-point minority share $Q_{\wh\cp}$, and crosses mark non-detections. The bottom row shows each city's median estimated tipping-point minority share across the decades with a detection.}
\label{fig:tipping:taro:mult}
\end{figure}

\begin{figure}[!ht]
\centering
\includegraphics[width=\textwidth]{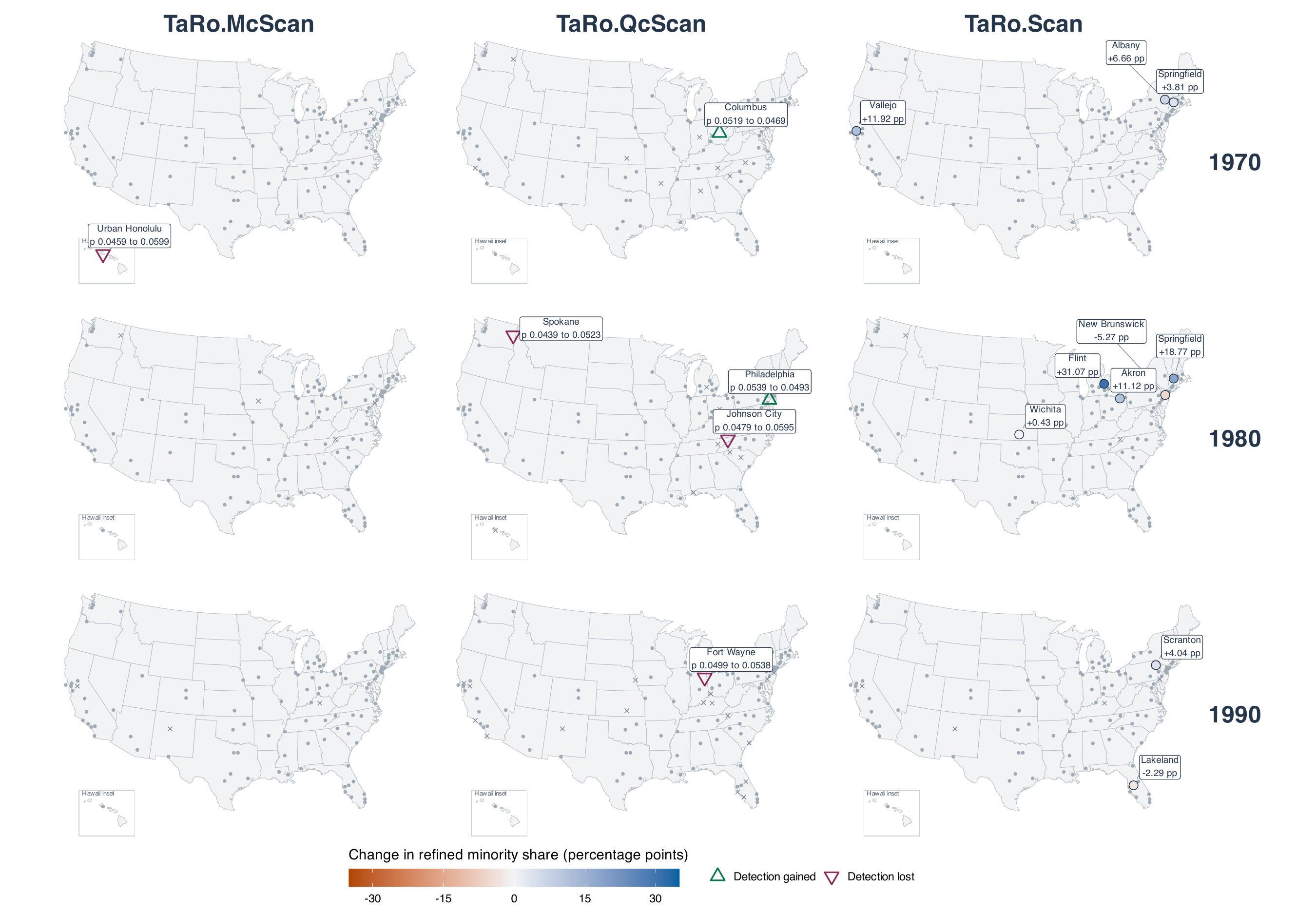}
\caption{Changes in the individual city--decade results when the number of permutations increases from $500$ in Figure~\ref{fig:tipping:taro} to $50{,}000$, at $\alpha=0.05$. Rows show the three base years, and columns show TaRo.McScan, TaRo.QcScan and TaRo.Scan. For detections in both runs, coloured circles show changes in the estimated tipping-point minority share $Q_{\wh\cp}$ in percentage points (pp), with blue indicating an increase and orange a decrease. Upward and downward triangles mark detections gained and lost, respectively, with labels giving the old and new permutation $p$-values. Grey crosses and dots indicate non-detections and unchanged sites in both runs, respectively. }
\label{fig:tipping:diff}
\end{figure}

Figure~\ref{fig:tipping:taro:mult} supplements Figure~\ref{fig:tipping:taro} by comparing three multiplicity adjustments applied to the joint TaRo.Scan permutation $p$-values.  Holm's procedure controls the family-wise error rate under arbitrary dependence \citep{holm1979sequential}. The Benjamini--Hochberg procedure controls the false discovery rate (FDR) under independence or positive regression dependence on the subset of true nulls \citep{benjamini1995controlling,benjamini2001control}. The Benjamini--Yekutieli procedure controls the FDR under arbitrary dependence among valid $p$-values \citep{benjamini2001control}. We use $50{,}000$ permutations instead in order to allow for rejection after multiplicity adjustments. Individual detections remain stable with an increased number of permutations, see Figure~\ref{fig:tipping:diff}.

\begin{rem}[Monte Carlo approximation]
For a fixed family of tests, suppose the Monte Carlo permutation $p$-values converge in probability to the underlying $p$-values as $B\to\infty$. If the underlying $p$-values satisfy the assumptions of a multiplicity procedure and have zero probability of equalling its critical values, the two sets of $p$-values give the same rejection set with probability tending to one. The procedure then inherits the corresponding error bound up to an $o(1)$ term. In particular, this argument transfers the Benjamini--Hochberg guarantee if the underlying $p$-values meet its dependence conditions. Holm's and Benjamini--Yekutieli's finite sample guarantees already apply directly whenever the Monte Carlo permutation $p$-values are valid, as in Proposition~\ref{prop:permutation:level}.
\end{rem}

\end{document}